%% file: main.tex
\documentclass[twoside, twocolumn]{article}

\usepackage[margin=2cm]{geometry}
\usepackage{amsmath,amssymb}
\usepackage{graphicx}
\usepackage{booktabs}
\usepackage{multirow}
\usepackage{hyperref}
\usepackage[numbers,sort&compress]{natbib}
\usepackage{xcolor}
\usepackage{subcaption}
\usepackage{array}
\usepackage{tabularx}
\usepackage{float}
\usepackage{enumitem}
\usepackage{placeins}
\usepackage{stfloats}

\usepackage{titlesec}
\titleformat{\section}{\large\bfseries}{\thesection.}{0.5em}{}
\titleformat{\subsection}{\normalsize\bfseries}{\thesubsection}{0.5em}{}
\titleformat{\subsubsection}{\normalsize\itshape}{\thesubsubsection}{0.5em}{}

\hypersetup{
    colorlinks=true,
    linkcolor=blue!60!black,
    citecolor=blue!60!black,
    urlcolor=blue!60!black
}

\newcommand{\Rtwo}{R$^{2}$}
\newcommand{\HV}{H\!V}
\newcommand{\qLogNEHVI}{qLogNEHVI}

\title{Tabular foundation models for multi-objective Bayesian optimization in materials design}

\author{%
    \parbox{0.94\textwidth}{\centering Sk Md Ahnaf Akif Alvi$^{a,\ast}$ and Raymundo Arr\'{o}yave$^{a,b,c}$}\\[6pt]
    \parbox{0.94\textwidth}{\centering\small
    $^{a}$Department of Materials Science and Engineering, Texas A\&M University, College Station, TX 77843, USA\\
    $^{b}$J.\ Mike Walker '66 Department of Mechanical Engineering, Texas A\&M University, College Station, TX 77843, USA\\
    $^{c}$Wm Michael Barnes '64 Department of Industrial and Systems Engineering, Texas A\&M University, College Station, TX 77843, USA\\[3pt]
    $^{\ast}$Corresponding author. E-mail: ahnafalvi@tamu.edu}
}

\date{}

\begin{document}

\twocolumn[
  \begin{@twocolumnfalse}
    \maketitle
    \begin{abstract}
In this work, we use two tabular foundation models, TabPFN-3.5 and EpICL, as surrogates for multi-objective Bayesian optimization in materials design.
By combining these models with the embeddings of three universal interatomic potentials, we exploit pre-training both in representing the materials and in predicting their properties.
With EpICL, we estimated the epistemic and aleatoric contributions to the predictive uncertainty separately and used the former to identify materials whose evaluation might extend the Pareto front.
We considered 12 problems for which the Pareto fronts were known \emph{a priori}.
After 50 iterations with three materials selected at a time, each of the six combinations yielded a lower mean hypervolume regret than an isotropic Gaussian process on compositional features in at least 9 of the 12 problems with 10 principal components and in at least 10 with 50.
Although the hypervolume regret tended to decrease with increasing accuracy of the ranking of the materials, the latter was of limited use in identifying the most effective combination of surrogate model and materials representation for a given problem.
    \end{abstract}
    \vspace{1cm}
  \end{@twocolumnfalse}
]

\input{sections/introduction}
\input{sections/methods}
\input{sections/results}
\input{sections/conclusions}

\section*{Data availability}
The candidate datasets are built from JARVIS-DFT~\cite{choudhary2020jarvis}, the Materials Project~\cite{jain2013materialsproject,horton2025materialsproject}, OQMD~\cite{saal2013oqmd,kirklin2015oqmd,choudhary2021oqmdsnapshot}, AFLOW~\cite{curtarolo2012aflow,rose2017aflux}, 3DSC~\cite{sommer2023threedsc,sommer2023threedscmp} and the GP-Tc table~\cite{lesser2025gptc}, which each user downloads from its source with the released scripts.
The GP-Tc table and the code of its model and graphlets were used at commit a71e4b9 of the GP-Tc repository.
The code that builds the datasets, the identifiers of their entries, the checksums of the prepared files, the surrogate library, the job scripts and the tables read by the analysis are available at \url{https://github.com/sheikhahnaf/tabfm-umlip-bo}.
The raw result files of the optimization runs, of the two reference runs, of the regression benchmark, of the comparison with GP-Tc and of the multi-task runs are deposited at Zenodo (\url{https://doi.org/10.5281/zenodo.25090386}) with the SHA-256 of every file.
The terms of AFLOW grant no right to redistribute its data, and the ICSD~\cite{bergerhoff1983icsd,zagorac2019icsd} is a licensed database, so no value or structure from either is released.
Each user exports the ICSD entries behind the superconductor dataset under their own license.

\section*{Author contributions}
S.M.A.A.A.: conceptualization, methodology, software, investigation, formal analysis, data curation, visualization, writing of the original draft. R.A.: conceptualization, supervision, funding acquisition, review and editing.

\section*{Conflicts of interest}
There are no conflicts of interest to declare.

\section*{Acknowledgements}
RA acknowledges the support from the U.S. Department of Energy (DOE) ARPA-E CHADWICK Program through Project DE-AR0001988 and from the WoodNext Foundation for their support of the Aggie AI Foundry. The authors acknowledge computational resources provided by the Texas A\&M High Performance Research Computing (HPRC) facility. Sk Md Ahnaf Akif Alvi acknowledges an NSF ACCESS Explore allocation (project MAT250131, ``Advanced Surrogates-based Bayesian Optimization for Materials Discovery in High Entropy Alloy Spaces''). This work used the ACES accelerator testbed at Texas A\&M University through allocation MAT250131 from the Advanced Cyberinfrastructure Coordination Ecosystem: Services \& Support (ACCESS) program, which is supported by U.S. National Science Foundation grants \#2138259, \#2138286, \#2138307, \#2137603, and \#2138296.

\section*{Use of generative AI}
Generative AI was used to assist in carrying out this work and in preparing the manuscript.
The authors have checked the results and the text and take full responsibility for the content of this article.

\bibliographystyle{unsrtnat}
\bibliography{refs}

\end{document}


\maketitle

\section{Selection of the candidate datasets}
\label{sec:si_flow}

To determine the extent to which the choice of representation influenced the results of the optimization, we used the same set of candidate materials for all five representations of a given dataset.
In searching for dielectrics, for example, we found that of the 75\,993 entries in the JARVIS database, only 18\,293 had values reported for both the electronic dielectric constant and the band gap (Fig.~\ref{fig:selection_jarvis_dielectric_gap}).
Upon imposing the additional restrictions indicated in the figure, we were left with 7\,076 compounds, of which we selected 5\,000 at random.
Of these, we retained for the optimization only the 4\,836 compounds for which all five representations as well as the site-symmetry features were available.

Figures~\ref{fig:selection_supercon_kim_icsd}--\ref{fig:selection_jarvis_supercon} give the selection criteria for the 12 materials design problems in the order in which we applied them.
For a given criterion, the two numbers to the right of the corresponding box indicate how many entries we excluded and how many remained.
Criteria that did not result in the exclusion of any entries are listed below the corresponding diagram.

As can be seen in Table~\ref{tab:si_pool_counts}, in seven of the 12 problems more than 5\,000 entries satisfied the selection criteria.
Even when it was unnecessary to sample the dataset, the availability of the representations could further restrict the choice of materials.
For the JARVIS high-$\kappa$ dataset, this requirement reduced the number of compounds from 2\,112 to 2\,051.

\begin{table}[H]
\centering
\caption{Number of entries satisfying the selection criteria (Eligible), retained for the calculation of the descriptors (Retained) and available for optimization (Table~1 of the main text). Whenever more than 5\,000 entries were eligible, we selected 5\,000 at random using seed~0. The column labeled Excluded gives the number of retained entries for which at least one of the five representations or the site-symmetry features was unavailable.}
\label{tab:si_pool_counts}
\small
\begin{tabular}{@{}lrrrrr@{}}
\toprule
Dataset & Figure & Eligible & Retained & Excluded & Available \\
\midrule
JARVIS dielectric & \ref{fig:selection_jarvis_dielectric_gap} & 7\,076 & 5\,000 & 164 & 4\,836 \\
JARVIS thermoelectric & \ref{fig:selection_jarvis_thermoelectric} & 9\,142 & 5\,000 & 145 & 4\,855 \\
JARVIS solar absorber & \ref{fig:selection_jarvis_solar} & 7\,537 & 5\,000 & 154 & 4\,846 \\
JARVIS stiff and light & \ref{fig:selection_jarvis_stiff_light} & 14\,280 & 5\,000 & 88 & 4\,912 \\
JARVIS high-$\kappa$ & \ref{fig:selection_jarvis_highk} & 2\,112 & 2\,112 & 61 & 2\,051 \\
JARVIS superconductor & \ref{fig:selection_jarvis_supercon} & 615 & 615 & 0 & 615 \\
3DSC superconductor & \ref{fig:selection_supercon_3dsc_mp} & 1\,987 & 1\,987 & 0 & 1\,987 \\
GP-Tc superconductor & \ref{fig:selection_supercon_kim_icsd} & 4\,067 & 4\,067 & 28 & 4\,039 \\
MP dielectric & \ref{fig:selection_mp_dielectric_gap} & 6\,454 & 5\,000 & 180 & 4\,820 \\
MP strong and ductile & \ref{fig:selection_mp_strong_ductile} & 9\,434 & 5\,000 & 16 & 4\,984 \\
OQMD stable wide-gap & \ref{fig:selection_oqmd_stable_gap} & 8\,183 & 5\,000 & 141 & 4\,859 \\
AFLOW thermal & \ref{fig:selection_aflow_thermal} & 1\,033 & 1\,033 & 0 & 1\,033 \\
\bottomrule
\end{tabular}
\end{table}

\subsection{Definitions and selection criteria specific to the individual datasets}
\label{sec:selection-notes}

\paragraph{JARVIS.}
For an entry corresponding to an element, we used the formation energy per atom as an estimate of the energy above the convex hull whenever the former was positive and assigned a value of zero otherwise.
In the search for stiff and light materials and for materials of high dielectric constant (JARVIS high-$\kappa$), we calculated the eigenvalues of the symmetrized elastic tensor.

\paragraph{JARVIS solar absorber.}
For the detailed-balance limit we used the Shockley--Queisser efficiency calculated at 300\,K for the TBmBJ band gap of the compound and the AM1.5G spectrum provided in \texttt{jarvis-tools}.
For 708 otherwise unrelated entries, the value reported for the spectroscopic limited maximum efficiency was the same, i.e., 5.84\,\%.
We excluded the entries corresponding to this placeholder value.

\paragraph{JARVIS high-$\kappa$.}
The phonon frequencies at $\Gamma$ were obtained from the finite-difference calculations carried out in determining the elastic constants.
For comparison with the electronic contribution to the dielectric constant obtained using density functional perturbation theory, we used the largest of the three OptB88vdW optical dielectric constants.
We excluded entries for which the finite-difference calculation or any of the three optical dielectric constants was unavailable.

\paragraph{JARVIS superconductor.}
We obtained the calculated superconducting critical temperatures, $T_\mathrm{c}$, from the JARVIS-DFT 3D dataset and the information on dynamical stability from the JARVIS superconductor dataset (Figshare, version~4, January~30, 2023).
For the purposes of the selection, we treated compounds absent from the latter dataset as dynamically unstable.
We also excluded two entries for fcc Mn (JVASP-16080 and JVASP-25344) and one for bcc Cr (JVASP-78338), since the electron--phonon calculations used to estimate $T_\mathrm{c}$ for these magnetic metals did not account for spin polarization.

\paragraph{3DSC superconductor.}
We used the table generated on June~20, 2022 and deposited on November~4, 2023 (Figshare record 24499930, version~1).
For a given entry, the energy above the convex hull was that of the corresponding Materials Project structure.
We excluded entries for which we could not assign the reported $T_\mathrm{c}$ to the listed structure at the stated composition and ambient pressure.
These included measurements on a doped compound assigned to the undoped parent, measurements made only under pressure, values corresponding to another phase and values inconsistent with measurements on the same phase.

\begin{figure}[p]
\begin{minipage}[t]{0.49\textwidth}
\vspace{0pt}%
\includegraphics[width=\linewidth]{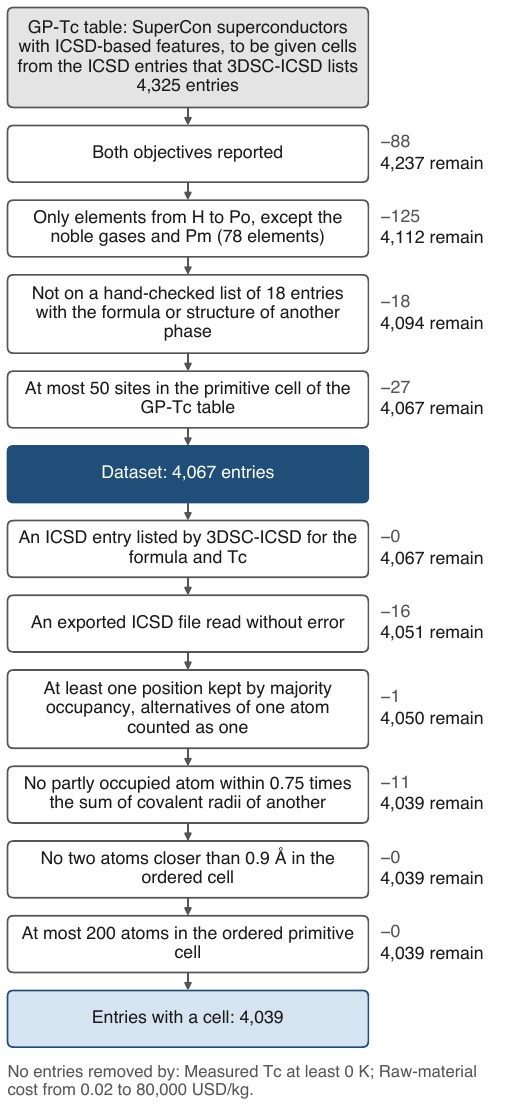}
\caption{Selection of the GP-Tc superconductor dataset from the regression table of GP-Tc (version named in the data availability statement of the main text), with cells from the ICSD entries that 3DSC-ICSD lists for its formulas (ICSD release 2026.2). The objectives are the measured $T_\mathrm{c}$ (maximized, K) and the raw-material cost (minimized, USD\,kg$^{-1}$).}
\label{fig:selection_supercon_kim_icsd}
\end{minipage}\hfill%
\begin{minipage}[t]{0.49\textwidth}
\vspace{0pt}%
\includegraphics[width=\linewidth]{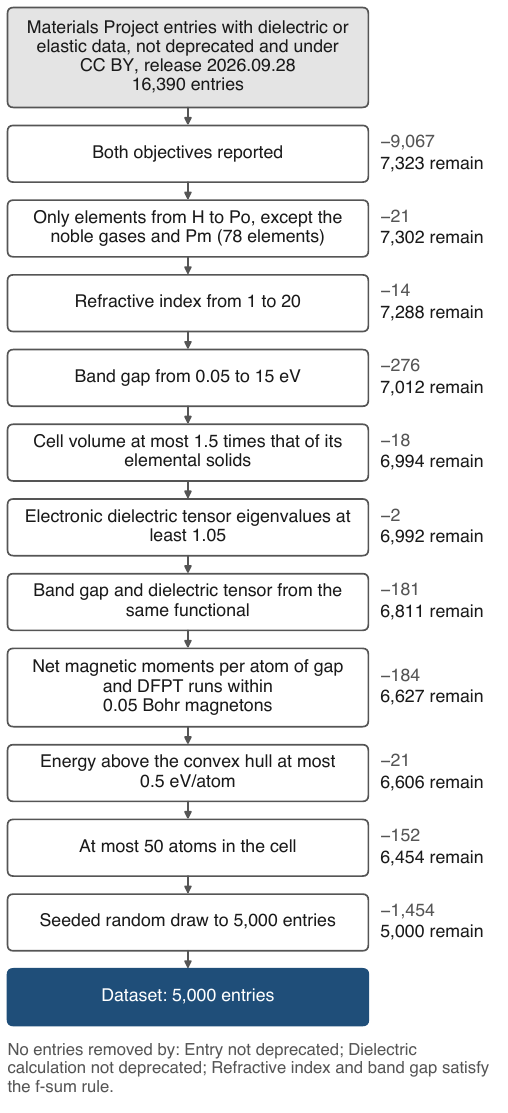}
\caption{Selection of the MP dielectric dataset from the Materials Project entries with dielectric or elastic data, not deprecated and under CC~BY (database release 2026.09.28). The objectives are the refractive index (maximized) and the band gap (maximized, eV), and the dataset is a random draw with seed 0.}
\label{fig:selection_mp_dielectric_gap}
\end{minipage}
\end{figure}

\begin{figure}[p]
\begin{minipage}[t]{0.49\textwidth}
\vspace{0pt}%
\includegraphics[width=\linewidth]{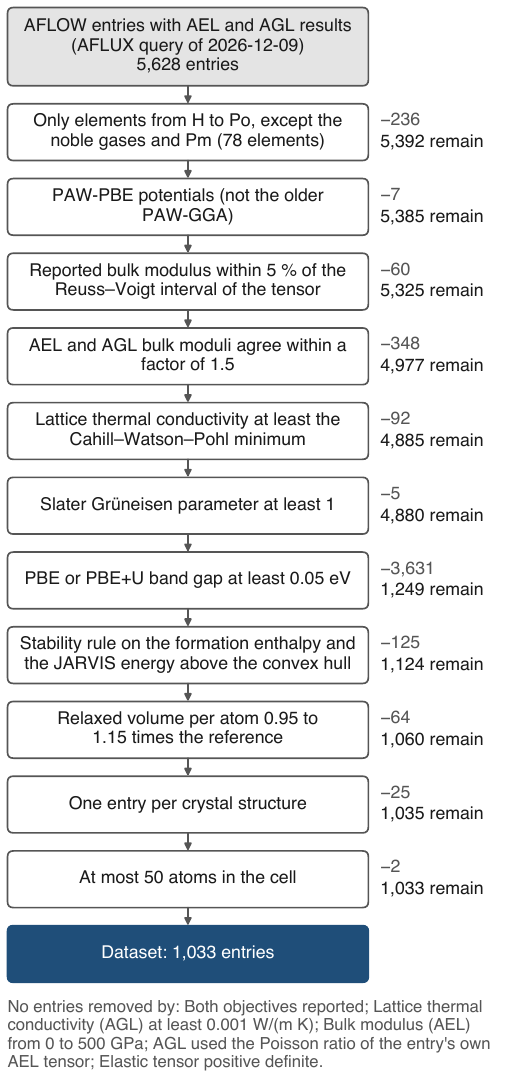}
\caption{Selection of the AFLOW thermal dataset from the AFLOW entries with AEL and AGL results (AFLUX query of 2026-12-09). The objectives are the AGL lattice thermal conductivity at 300\,K (minimized, W\,m$^{-1}$\,K$^{-1}$) and the AEL Voigt--Reuss--Hill bulk modulus (maximized, GPa).}
\label{fig:selection_aflow_thermal}
\end{minipage}\hfill%
\begin{minipage}[t]{0.49\textwidth}
\vspace{0pt}%
\includegraphics[width=\linewidth]{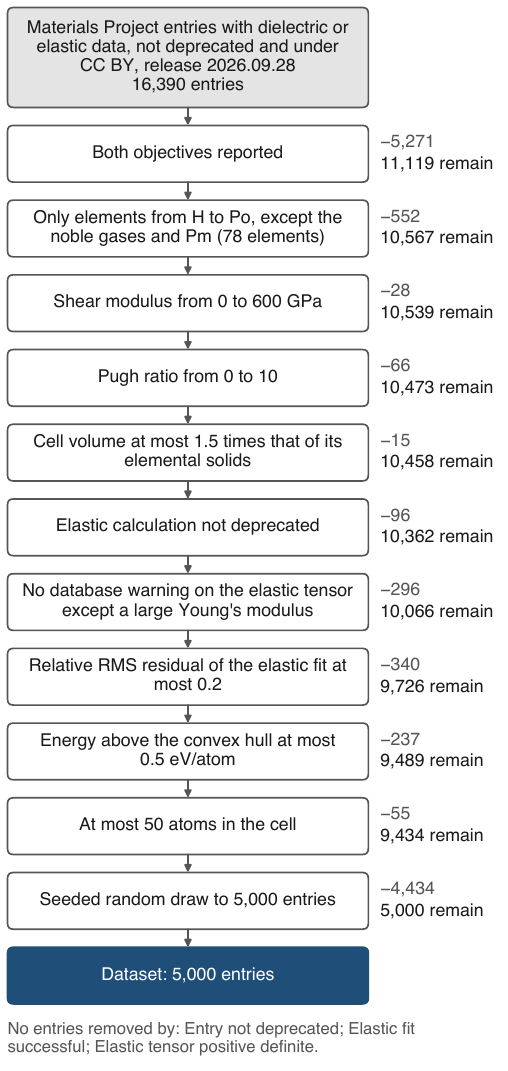}
\caption{Selection of the MP strong and ductile dataset from the Materials Project entries with dielectric or elastic data, not deprecated and under CC~BY (database release 2026.09.28). The objectives are the shear modulus (maximized, GPa) and the Pugh ratio (maximized), and the dataset is a random draw with seed 0.}
\label{fig:selection_mp_strong_ductile}
\end{minipage}
\end{figure}

\begin{figure}[p]
\begin{minipage}[t]{0.49\textwidth}
\vspace{0pt}%
\includegraphics[width=\linewidth]{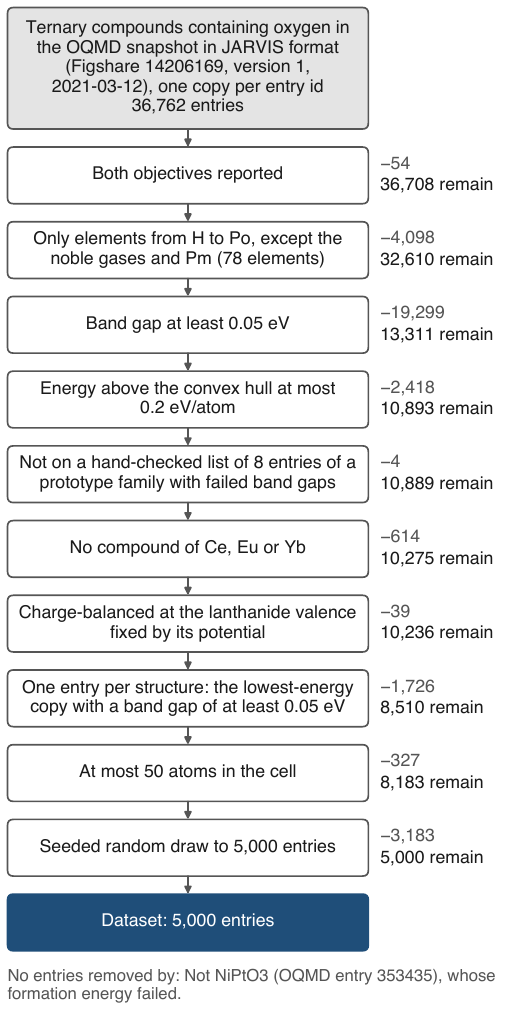}
\caption{Selection of the OQMD stable wide-gap dataset from the ternary compounds containing oxygen in the OQMD snapshot in JARVIS format (Figshare 14206169, version 1, 2021-03-12), one copy per entry identifier. The objectives are the decomposition energy (minimized, eV\,atom$^{-1}$) and the band gap (maximized, eV), and the dataset is a random draw with seed 0.}
\label{fig:selection_oqmd_stable_gap}
\end{minipage}\hfill%
\begin{minipage}[t]{0.49\textwidth}
\vspace{0pt}%
\includegraphics[width=\linewidth]{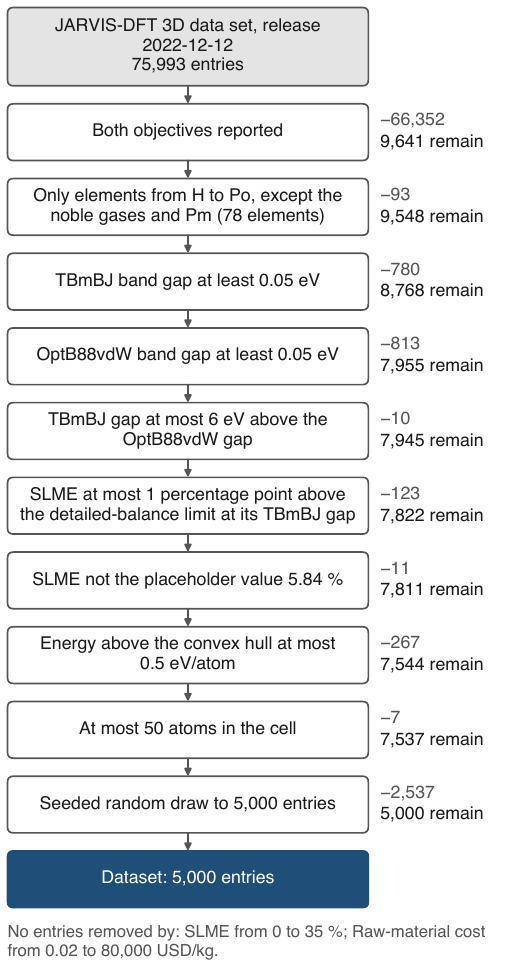}
\caption{Selection of the JARVIS solar absorber dataset from the JARVIS-DFT 3D data set, release 2022-12-12. The objectives are the spectroscopic limited maximum efficiency, SLME (maximized, \%), and the raw-material cost (minimized, USD\,kg$^{-1}$), and the dataset is a random draw with seed 0.}
\label{fig:selection_jarvis_solar}
\end{minipage}
\end{figure}

\begin{figure}[p]
\begin{minipage}[t]{0.49\textwidth}
\vspace{0pt}%
\includegraphics[width=\linewidth]{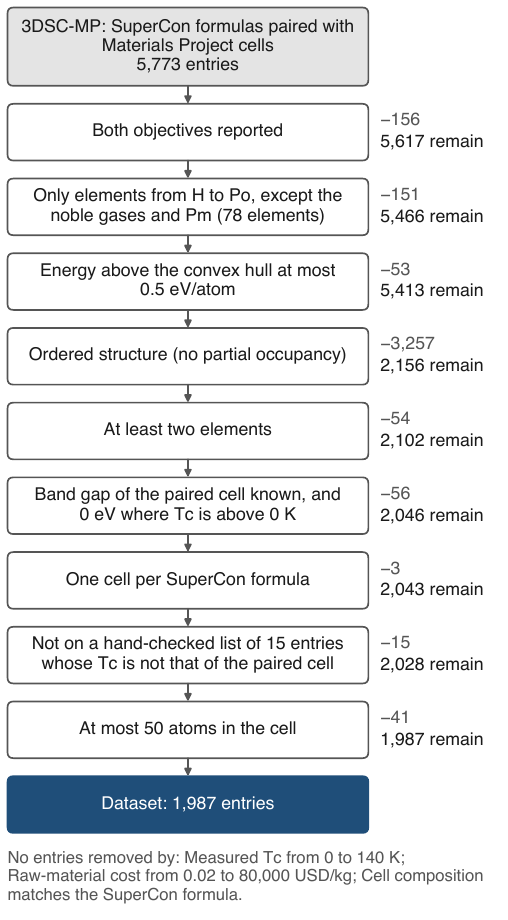}
\caption{Selection of the 3DSC superconductor dataset from 3DSC-MP, SuperCon formulas paired with Materials Project cells (Figshare record 24499930, version 1). The objectives are the measured $T_\mathrm{c}$ (maximized, K) and the raw-material cost (minimized, USD\,kg$^{-1}$).}
\label{fig:selection_supercon_3dsc_mp}
\end{minipage}\hfill%
\begin{minipage}[t]{0.49\textwidth}
\vspace{0pt}%
\includegraphics[width=\linewidth]{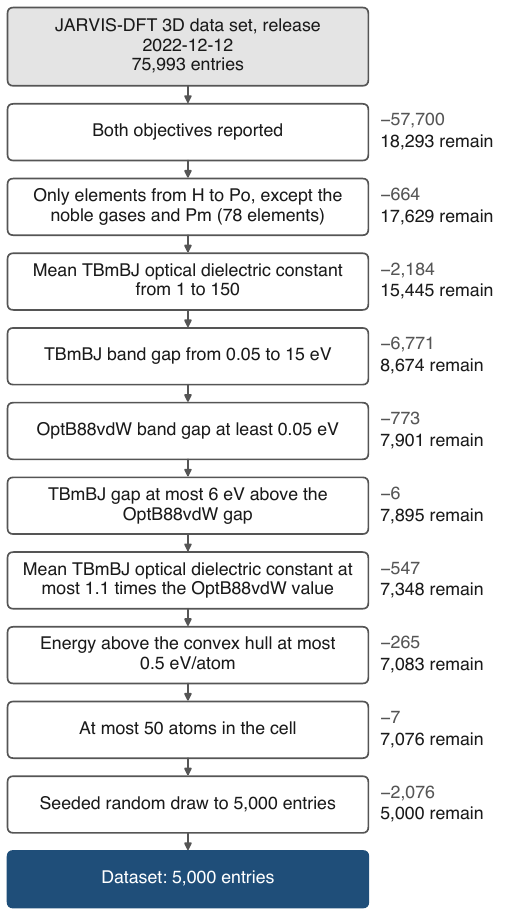}
\caption{Selection of the JARVIS dielectric dataset from the JARVIS-DFT 3D data set, release 2022-12-12. The objectives are the electronic dielectric constant (TBmBJ, maximized) and the TBmBJ band gap (maximized, eV), and the dataset is a random draw with seed 0.}
\label{fig:selection_jarvis_dielectric_gap}
\end{minipage}
\end{figure}

\begin{figure}[p]
\begin{minipage}[t]{0.49\textwidth}
\vspace{0pt}%
\includegraphics[width=\linewidth]{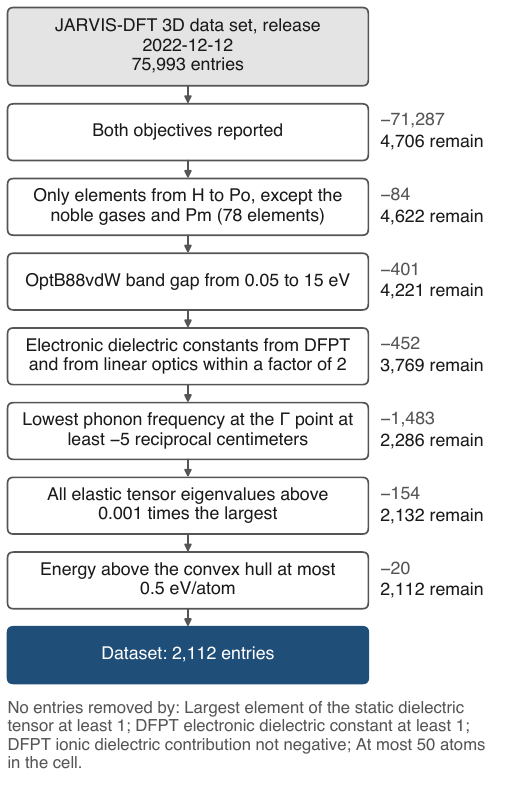}
\caption{Selection of the JARVIS high-$\kappa$ dataset from the JARVIS-DFT 3D data set, release 2022-12-12. The objectives are the largest element of the static dielectric tensor (maximized) and the OptB88vdW band gap (maximized, eV).}
\label{fig:selection_jarvis_highk}
\end{minipage}\hfill%
\begin{minipage}[t]{0.49\textwidth}
\vspace{0pt}%
\includegraphics[width=\linewidth]{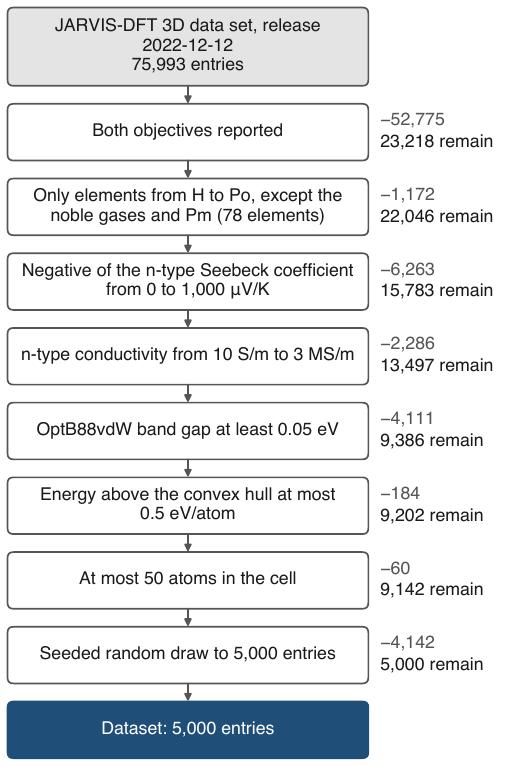}
\caption{Selection of the JARVIS thermoelectric dataset from the JARVIS-DFT 3D data set, release 2022-12-12. The objectives are the negative of the n-type Seebeck coefficient (maximized, $\mu$V\,K$^{-1}$) and the n-type conductivity (maximized, S\,m$^{-1}$), and the dataset is a random draw with seed 0.}
\label{fig:selection_jarvis_thermoelectric}
\end{minipage}
\end{figure}

\begin{figure}[p]
\begin{minipage}[t]{0.49\textwidth}
\vspace{0pt}%
\includegraphics[width=\linewidth]{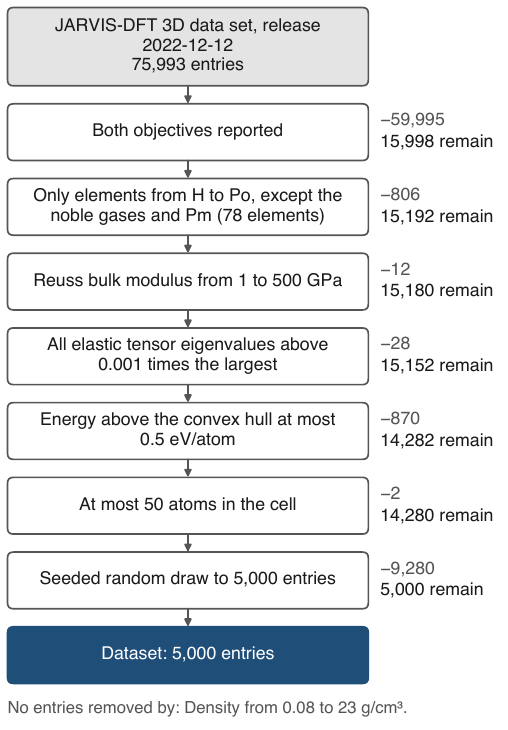}
\caption{Selection of the JARVIS stiff and light dataset from the JARVIS-DFT 3D data set, release 2022-12-12. The objectives are the Reuss bulk modulus (maximized, GPa) and the density (minimized, g\,cm$^{-3}$), and the dataset is a random draw with seed 0.}
\label{fig:selection_jarvis_stiff_light}
\end{minipage}\hfill%
\begin{minipage}[t]{0.49\textwidth}
\vspace{0pt}%
\includegraphics[width=\linewidth]{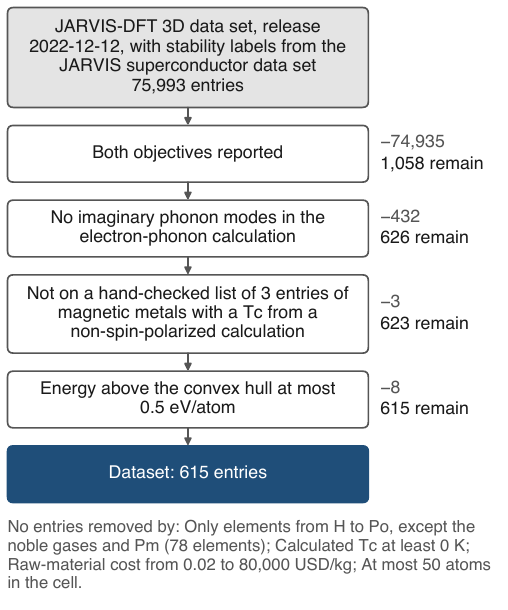}
\caption{Selection of the JARVIS superconductor dataset from the JARVIS-DFT 3D data set, release 2022-12-12, with the stability labels of the JARVIS superconductor data set. The objectives are the calculated $T_\mathrm{c}$ (maximized, K) and the raw-material cost (minimized, USD\,kg$^{-1}$).}
\label{fig:selection_jarvis_supercon}
\end{minipage}
\end{figure}

\paragraph{GP-Tc superconductor.}
While 4\,067 of the 4\,325 entries in the GP-Tc table satisfied the selection criteria (Fig.~\ref{fig:selection_supercon_kim_icsd}), the table did not include the crystal structures required to calculate the embeddings.
We therefore used the chemical formula and $T_\mathrm{c}$ reported for each compound to identify possible matches in the ICSD through 3DSC-ICSD.
Although we found at least one such entry in all 4\,067 cases, in 16 of these we were unable to read any of the corresponding files because of errors in the site multiplicities or composition.

The chemical formula and $T_\mathrm{c}$ alone were often insufficient to identify the crystal structure unambiguously.
Of the structures having the space group reported in the GP-Tc table, we selected the one for which the calculated values of the 11 site-symmetry features most closely reproduced those given in the table.
In 4\,046 of the remaining 4\,051 cases we were able to reproduce these values exactly.
Even with this additional information, however, in 2\,109 cases two or more structures gave equally good agreement.
By giving preference to entries that had not been artificially doped in 3DSC we were able to resolve 81 of these ties.
In the remaining 2\,028 cases we selected the structure having the lowest ICSD collection code.

To construct an ordered cell, we first treated positions less than 0.7\,\AA{} apart as a single position.
We considered two partially occupied positions to be alternative positions of the same atom if the distance between them was less than 0.75 times the sum of the corresponding covalent radii and the sum of the occupancies did not exceed 1.05.
In such cases, involving 12 cells corresponding to 18 entries, we retained the position of higher occupancy.
At a given position we retained the species of highest occupancy provided the sum of the occupancies was at least 0.5.
For one entry no position satisfied this criterion.

After reducing the ordered cells to primitive cells, we examined the distances between atoms assigned to partially occupied positions and their neighbors.
In six cells, corresponding to 11 entries, at least one such distance was less than 0.75 times the sum of the covalent radii of the two atoms.
We excluded these cells even when we had retained only one of two alternative positions for the atom.
We did not impose this restriction on pairs of fully occupied positions in the published structure.
Neither the requirement of a minimum interatomic distance of 0.9\,\AA{} nor the upper limit of 200 atoms in the ordered primitive cell resulted in any further exclusions.

Of the 4\,067 entries for which we could calculate the Magpie features, we were thus able to use 4\,039 in the comparison of the five representations.
It is worth recalling that for the compounds obtained by artificial doping in 3DSC it was the structure of the undoped parent compound that we used in calculating the embeddings.
In these cases the dopant entered only through the compositional features.

\paragraph{Materials Project.}
For both problems we considered entries for which dielectric or elastic data were available and which had not been deprecated.
We restricted the selection to entries under the CC~BY license, excluding those under CC~BY-NC, those for which the license was unspecified and those from the GNoME batches.
For the elemental volumes we used the molar volumes of the solid elements reported in \texttt{pymatgen}.

\paragraph{MP dielectric.}
We assigned a net magnetic moment of zero to calculations carried out without spin polarization.
In applying the $f$-sum rule, we required that $(n^2-1)E^2\leq(\hbar\omega)^2$, where $n$ is the refractive index, $E$ the band gap and $\omega$ the plasma frequency of the PAW valence electrons.

\paragraph{MP strong and ductile.}
The threshold of $10^{12}$\,Pa giving rise to the warning \textit{Large Young's modulus} is comparable to the Young's modulus of diamond.
We therefore retained the five entries carrying this warning, i.e., diamond, lonsdaleite and three other polytypes of carbon.
To determine the relative root-mean-square residual of the elastic fit, we subtracted the stress offset common to all deformations and compared the resulting stresses to those calculated using the fitted elastic tensor.

\paragraph{OQMD stable wide-gap.}
We used the OQMD dataset distributed with \texttt{jarvis-tools}.
The dataset was made available between releases v1.4 (October 2020) and v1.5 (October 2021) of OQMD, although the particular release from which it was obtained was unspecified.
When several entries had the same identifier, we retained the one of lowest formation energy.

For a compound of a given composition, we first determined the minimum formation energy that could be obtained by combining phases of other compositions in the same chemical system so as to reproduce the composition of the compound.
We then compared this energy with the lowest formation energy reported for any of the structures having the composition of the compound.
The lower of the two energies defines the energy of the convex hull at this composition.
We subtracted this value from the formation energy of the compound to obtain its energy above the convex hull.
We used the formation energies in the above dataset and excluded NiPtO$_3$ (OQMD entry 353435) from the construction of the convex hulls.

The entries excluded upon inspection of the band gaps belonged to the same family of oxides containing two alkali metals, with 12 atoms in the unit cell.
The reported band gaps were either zero or between 5.7 and 8.9\,eV.
In determining charge neutrality we used the valences specified by the OQMD potentials, i.e., 3 for Ce, Pr, Nd, Pm, Sm, Gd, Tb, Dy, Ho, Er, Tm and Lu and 2 for Eu and Yb.
For the purposes of identifying duplicate structures, we considered two entries equivalent if they had the same reduced formula, space group and number of atoms.

\paragraph{AFLOW thermal.}
Since AFLOW does not assign release numbers to the database, we recorded the date of retrieval as well as the AFLOW library version and date associated with each entry.
We calculated the Cahill--Watson--Pohl minimum thermal conductivity at 300\,K using the AEL elastic moduli and the density of the material.

Whenever the enthalpy of formation was available in AFLOW, we required that it be nonpositive for a compound and at most 0.5\,eV\,atom$^{-1}$ for an element.
If an entry of the same chemical formula and space group was available in JARVIS-DFT, we further required that its energy above the JARVIS convex hull not exceed 0.5\,eV\,atom$^{-1}$.
In the absence of a formation enthalpy in AFLOW, we retained the material only if we found such an entry in JARVIS-DFT satisfying this last condition.

When the same choice of unit cell was used for the unrelaxed ICSD structure and the relaxed structure, we took the volume of the former as the reference volume.
Otherwise, we used the volume of the corresponding JARVIS-DFT entry.
For five body-centered structures the choice of cell differed and we found no corresponding entry in JARVIS-DFT.
We excluded these five entries.

\clearpage

\section{Graphlet histograms, software and treatment of failed calculations}
\label{sec:si_software}

\subsection{Calculation of the graphlet histograms}

In using the relative positions of the atoms to distinguish among the polymorphs of a compound (Section~2.2 of the main text), we require that crystallographically equivalent descriptions of the same structure give rise to identical graphlet histograms.
Consider, for example, the case of fcc Al. Irrespective of the choice of origin and orientation of the unit cell or of the order in which we specify the positions of the atoms, the number of ways of selecting two of the 12 nearest neighbors of a given atom is $12\times 11/2=66$.
Yet, upon calculating the number of three-site graphlets centered on this atom using the code of Lesser et al.~\cite{lesser2025gptc}, we obtained 35, 48, 60 or 66, depending on which of four descriptions of fcc Al we used.
These were the cubic cell with its edges along the Cartesian axes (35), the same cell reconstructed from the lengths and angles of its edges (48), the cubic cell rotated by 30$^{\circ}$ about the $z$ axis (60) and the primitive cell rotated by 17$^{\circ}$ about the direction $(1,2,3)$ (66).
The corresponding number in the published GP-Tc table was 64.

For the GP-Tc dataset we retained the graphlet histograms published by Lesser et al.
For the remaining 11 datasets we used the GP-Tc code (commit \texttt{a71e4b9}) without altering the original source files.
The file \texttt{PYGraphlets.py} is included in the repository accompanying this work (\texttt{materials\_datasets/third\_party/gp\_tc}), where one of the tests verifies that it is identical to the original.
We called the GP-Tc routines directly to obtain the one-site and two-site graphlets and used the atomic radii, the elemental features and the bin centers distributed with the code.
In calculating the histograms, however, we departed from the procedure of Lesser et al.\ in four respects, which we discuss below.

We implemented these departures in a separate module (\texttt{matdata/features/graphlet.py}) by deriving two classes from those of GP-Tc.
In the first, \texttt{InstanceGraphlets}, we replaced the routines used to identify the neighbors of an atom, to count the three-site graphlets and to assign the distances and angles to the individual graphlets.
In the second, \texttt{RoundedFixedBins2D}, we replaced the routine used to assign a value to a bin.
The site-symmetry features and the criteria for the equivalence of distances and angles were implemented as functions of the same module.
The numbers of graphlets and neighbors quoted in this section for fcc Al and NaCl can be reproduced using the script \texttt{scripts/graphlet\_departures.py}.

\paragraph{Identification of the neighbors of an atom.}
For NaCl in the rock salt structure, a change of the order of $10^{-12}$ in the atomic coordinates was sufficient to increase the number of Voronoi neighbors of a Na ion from 6 to 18.
In fact, if the only requirement for two atoms to be Voronoi neighbors is that their polyhedra have a face in common, as in GP-Tc, a face of vanishingly small area is sufficient.
The solid angles subtended at the Na ion by the additional faces were, however, negligible compared to those subtended by the six faces of the original polyhedron.

We thus considered two atoms to be neighbors only if the solid angle subtended at the central atom by the common face exceeded 1\,\% of the largest solid angle subtended by any of the faces of its Voronoi polyhedron.
As in GP-Tc, we further required that the distance between the two atoms be less than 1.5 times the sum of their radii.

\paragraph{Counting of the three-site graphlets.}
Returning to the example of fcc Al, interchanging the order in which we select two of the neighbors of an Al atom has no effect on the graphlet so obtained.
On the other hand, if we select another pair of neighbors related to the first by a symmetry operation that leaves the central atom invariant, we have a second occurrence of the same arrangement of atoms.
It is precisely the frequency of occurrence of such arrangements that we are interested in determining.

In GP-Tc, the order in which the two neighbors appear in a triplet is determined by their order in the list of neighbors.
A triplet is excluded from the count if the chemical species and Cartesian coordinates of the three atoms coincide with those of a triplet already counted.
Consequently, whether or not a triplet is counted can depend on the ordering of the list.
Furthermore, when several triplets are grouped on the basis of rounded values, it is the geometry of the first of these that is used in assigning all of them to the bins of the histograms.

For each atom in the primitive cell we therefore counted all distinct pairs of its neighbors, irrespective of how many of these pairs were related by symmetry.
We rounded the three distances and three angles of each triplet to six decimal places and assigned the values so obtained to the nearest bin centers.
We thus obtained 66 graphlets per atom for all four descriptions of fcc Al.

\paragraph{Identification of the symmetry operations that leave a site invariant.}
An atom on a face of a unit cell can equally well be assigned to the opposite face.
As a result of rounding, the corresponding fractional coordinate may be very close to zero before application of a symmetry operation and very close to unity afterwards, even if the operation leaves the site invariant.
In comparing the two positions we thus allowed for lattice translations, whereas in GP-Tc the coordinates are compared directly after bringing both positions into the unit cell.

The precision with which we know the lattice parameters and atomic positions also has a bearing on the assignment of the space group.
With the tolerance of $10^{-5}$\,\AA{} employed in GP-Tc, the symmetry analysis failed for 10 of the 400 structures sampled from AFLOW.
All 10 were body-centered cells reconstructed from lattice parameters reported to six significant figures.
For a number of relaxed structures we obtained a subgroup of the reported space group.

Of the 1\,800 structures considered in Table~\ref{tab:si_symmetry_tolerance}, we reproduced the reported space group for 1\,753 using a tolerance of 0.01\,\AA{} and for 1\,782 upon increasing the tolerance to 0.1\,\AA{}.
The improvement was confined to the Materials Project and OQMD datasets.
For some AFLOW and JARVIS structures, however, the larger tolerance resulted in the assignment of a higher symmetry than that reported.
Agreement with the reported space group alone is insufficient to establish whether a departure from symmetry is due to the precision with which the coordinates were reported or to a distortion of the structure upon relaxation.
We thus retained a tolerance of 0.01\,\AA{} both in determining the space group and in identifying the operations that left a given site invariant.

\begin{table}[H]
\centering
\caption{Agreement between the space group obtained from the atomic coordinates and that reported in the source database for the same 1\,800 structures. The tolerance used in this work is indicated in bold.}
\label{tab:si_symmetry_tolerance}
\small
\begin{tabular}{@{}crr@{}}
\toprule
Tolerance (\AA) & Structures in agreement & Agreement (\%) \\
\midrule
$10^{-5}$ & 1\,301 & 72.3 \\
$10^{-4}$ & 1\,459 & 81.1 \\
$10^{-3}$ & 1\,574 & 87.4 \\
$\mathbf{10^{-2}}$ & \textbf{1\,753} & \textbf{97.4} \\
$10^{-1}$ & 1\,782 & 99.0 \\
\bottomrule
\end{tabular}
\end{table}

\paragraph{Equivalence of distances and angles.}
Had we used the same tolerance of 0.01\,\AA{} in comparing the three distances in a graphlet, we would have lost the distinction between distances that differ even in a crystal having the reported symmetry.
In nine structures sampled from 3DSC, we found 378 triplets for which differences of $10^{-3}$ to $10^{-2}$\,\AA{} persisted when the atomic positions satisfied the symmetry of the crystal exactly.
Smaller differences in these structures could be attributed to rounding of the atomic coordinates.

We considered the three distances equal if their standard deviation did not exceed $10^{-3}$\,\AA{} and the three angles equal if the corresponding standard deviation did not exceed $10^{-3}$ degrees.
In GP-Tc the corresponding tolerances were $10^{-6}$\,\AA{} and $10^{-6}$ degrees.
We retained the default tolerance of 0.25\,\AA{} used in GP-Tc to obtain the primitive cell by means of \texttt{pymatgen}.
We used this cell in calculating the graphlet histograms and the standardized primitive cell obtained with \texttt{spglib} in calculating the embeddings.

\subsection{Software and computational resources}
\label{sec:software}
In calculating the descriptors of the materials, we made use of pymatgen~\cite{ong2013pymatgen} and matminer~\cite{ward2018matminer}.
The embeddings were obtained using the codes made available by the developers of MACE, ORB and UMA.
For MACE-MP-0, we used the medium model in double precision (float64) with mace-torch 0.3.14 and PyTorch 2.5.1.
For ORB v3 and UMA, we used the model \texttt{orb\_v3\_conservative\_inf\_omat} in orb-models 0.5.5 and the model \texttt{uma-s-1p1} in fairchem-core 2.14.0, respectively. For the latter we specified the \texttt{omat} task.

The regression and BO calculations were carried out under Python 3.11.14 using BoTorch~\cite{balandat2020botorch} 0.17.0, GPyTorch~\cite{gardner2018gpytorch} 1.15.1, PyTorch 2.8.0 and XGBoost 3.2.0.
For TabPFN-3.5 and EpICL we used the implementations made available by their respective authors (tabpfn 10.3.0 and epicl 0.1.0).
The checkpoint used for TabPFN-3.5 was \texttt{tabpfn-v3.5-20260909}.
Computations ran on NVIDIA A10, A30, A40, A100, H200, RTX 6000 and T4 GPUs of the Grace and FASTER clusters (Texas A\&M High Performance Research Computing) and the Vision cluster (Texas A\&M University System).

\subsection{Treatment of failed calculations}

In implementing the batch selection procedures of Section~2.5 of the main text, we allowed for the possibility that one of the five surrogate models might fail either in fitting the data or in selecting the materials to be evaluated.
Since all five models had access to the same observations, the remaining models could complete the selection without having to be fitted again.
The additional materials would then be selected one at a time in the order prescribed for that iteration.
The starting position was shifted cyclically by one model at every iteration.
The code records the error and the iteration at which it occurred and discards a campaign if all models fail in the same iteration or if a given model fails at every iteration.

When the available GPU memory was insufficient to evaluate the acquisition function for all the candidate materials at once, we repeated the calculation for smaller groups of candidates.
This did not affect the selection of the materials and was not counted as a failure of the surrogate model.
It was necessary to proceed in this manner in 215 of the 18\,000 BO campaigns retained for analysis, all of which involved the GP or the MTGP with batches of five or ten materials.
At other stages of the calculation, insufficient memory was recorded as a model failure.

We retained the record of failed fits.
When a GPU driver error or lack of memory interrupted a calculation outside the fitting procedure, we discarded the results and repeated the calculation under the original conditions.
For TabPFN-3.5 with batches of five materials and 10 principal components, a driver error terminated all 120 jobs within seconds of their initiation.
Since each job comprised the five representations of a given dataset and initial set of materials, we repeated all 600 BO campaigns.
In three of the repeated calculations, which were being carried out concurrently on a single GPU, the available memory was exhausted after 3 to 21 iterations, and these calculations were in turn repeated one to a GPU.

In the calculations with all five surrogate models, the same driver error caused TabPFN-3.5 to fail from the first iteration onward for five combinations of dataset and initial set of materials.
The two materials assigned to TabPFN-3.5 at each iteration were thus selected by the remaining four models, as described above.
Since the batches had not been selected as prescribed in Section~2.5 of the main text, we discarded these results and repeated the calculations.
Finally, one calculation with EpICL was interrupted at iteration 23 for lack of memory on a GPU shared with a GP calculation and was repeated on a GPU of its own.

In none of the 18\,000 BO campaigns retained for analysis did a model fail in fitting the data or in selecting the materials to be evaluated.
The calculations discarded for the reasons given above are not included in this number.
There were no failed fits in the regression calculations for the 12 datasets.

\clearpage
\section{Optimization with five materials selected at a time}
\label{sec:si_q5}

In our search for dielectrics in the JARVIS database, we obtained a mean hypervolume regret of 5.0\,\% after 50 iterations of BO when we selected three materials at a time (Table~\ref{tab:si_A_first}).
Upon increasing the number of materials selected at each iteration to five, the mean regret decreased to 2.8\,\%.
In both calculations we used TabPFN-3.5 in conjunction with the first 10 principal components of the MACE embedding.

\begin{figure}[H]
\centering
\includegraphics[width=0.82\linewidth]{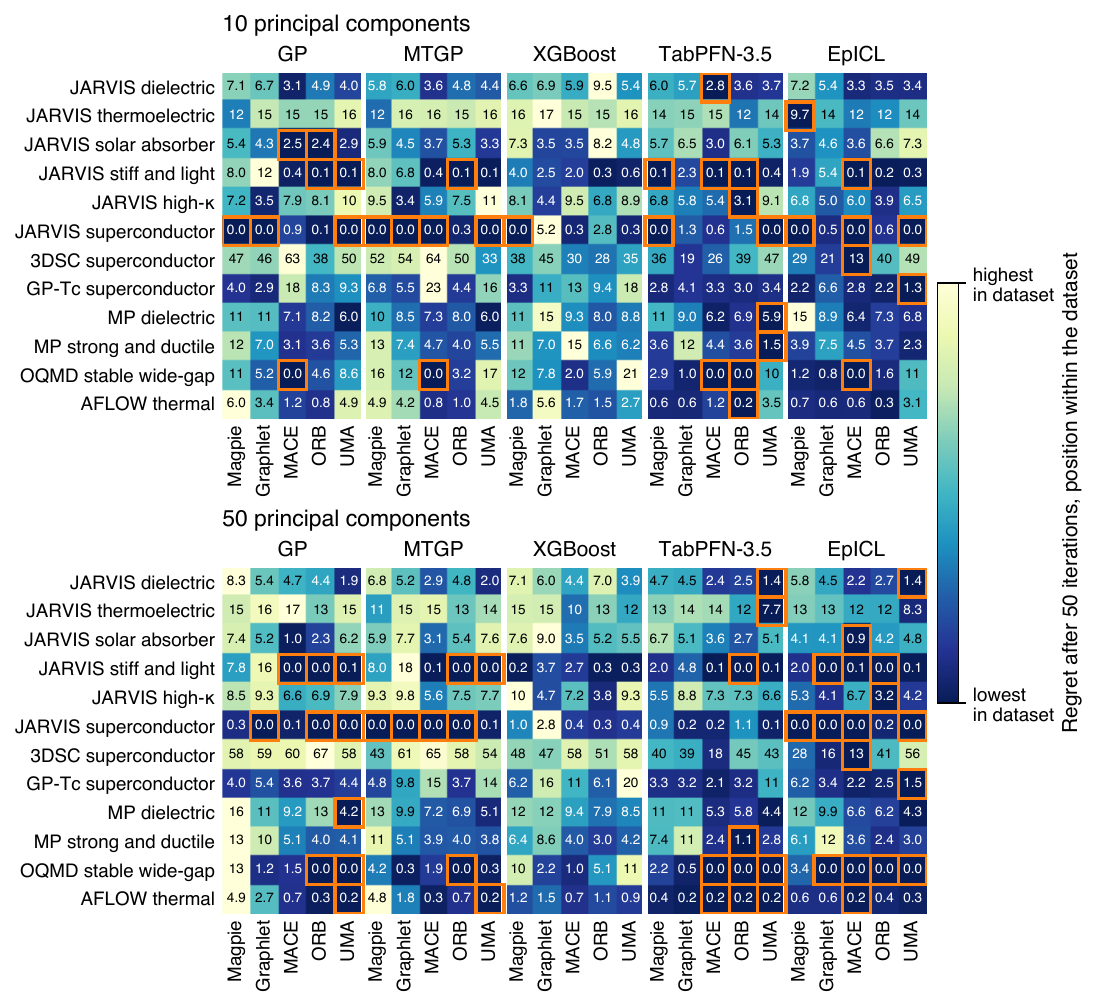}
\caption{Mean hypervolume regret (\%) after 50 iterations of BO with five materials selected at a time. We retained the first 10 (top) and 50 (bottom) principal components and averaged the regret over the same 10 initial sets of 20 materials. For each dataset, the color scale extends from the lowest (blue) to the highest (yellow) mean regret among the 25 combinations of surrogate model and representation in the same row. We outlined the minimum and all values differing from it by less than 0.05 percentage points prior to rounding (Tables~\ref{tab:si_A_first}--\ref{tab:si_A_last}).}
\label{fig:si_regret_q5}
\end{figure}

In comparing Fig.~\ref{fig:si_regret_q5} with Fig.~2 of the main text, we should bear in mind that, including the 20 materials used to initiate the optimization, we had evaluated 170 materials with batches of three and 270 with batches of five.
Had we been limited to a total of 170 evaluations, we could have carried out only 30 iterations with batches of five materials.
The comparison of interest would then have been between the mean regret after these 30 iterations and that obtained after 50 iterations with batches of three.

For TabPFN-3.5 and the MACE embedding in the above example, the mean regret after 30 iterations with batches of five materials was $(4.5\pm1.1)\,\%$, compared to $(5.0\pm1.7)\,\%$ after 50 iterations with batches of three.
The values following the $\pm$ sign correspond to the standard deviations over the 10 initial sets of materials.
Of these 10 sets, however, only four yielded the lower regret with batches of five.

To determine whether either batch size was to be preferred once the number of evaluations had been fixed at 170, we repeated this comparison for all 600 combinations of dataset, surrogate model, representation and number of principal components, pairing the calculations initiated with the same 20 materials.
The mean regret was lower with batches of five in 245 of these combinations and with batches of three in 305, the two means differing by less than 0.05 percentage points in the remaining 50.
The median difference between the two means amounted to only 0.07 percentage points, in favor of batches of three.
After the same number of iterations, on the other hand, the mean regret was lower with batches of five in 573 of the 600 combinations.
Thus, the lower regrets obtained with batches of five in Fig.~\ref{fig:si_regret_q5} can be attributed, for the most part, to the larger number of materials evaluated.

In practice, particularly when the properties of the materials are determined experimentally, we may be able to take advantage of economies of scale by evaluating several materials concurrently.
If the five materials selected at a given iteration are to be subjected to the same heat treatment, we may be able to heat treat all five in the time required to heat treat three.
Since the cost of operating the furnace for the duration of the heat treatment would be approximately the same in either case, the cost per material would be lower for the larger batch.
If most of the time required to evaluate the materials is spent on the heat treatment, a comparison at a fixed number of iterations may thus be of greater practical interest.

\section{Evolution of the hypervolume regret during optimization}
\label{sec:si_curves}

In searching for solar absorbers in the JARVIS database, our choice between the GP and EpICL depended on the number of materials we could afford to evaluate.
Had we been limited to 60 evaluations in addition to the 20 used to initiate the optimization, we would have preferred EpICL.
Using the first 10 principal components of the MACE embedding and selecting three materials at a time, we obtained a lower mean hypervolume regret with EpICL than with the GP after 20 iterations of BO (Fig.~3 of the main text).
Had we based our choice on the results of the same two calculations after 50 iterations, we would have reached the opposite conclusion.
By then, the mean regret had decreased to 3.6\,\% for the GP and to 6.3\,\% for EpICL (Table~\ref{tab:si_A03}).

In practice, even if we knew \emph{a priori} how many materials we could afford to evaluate, it is very unlikely that we would know which of the surrogate models would yield the lowest regret at the end of the optimization.
The difficulty is compounded by the fact that the relative performance of the models may change as we acquire additional information on the properties of the materials.

To establish how frequently such changes occurred, we ranked the five surrogate models according to their mean regrets after 10, 20, 30 and 50 iterations for each of the 240 combinations of dataset, representation, number of principal components and batch size ($q=3$ or 5).
As in Section~2.4 of the main text, we considered two models tied if their mean regrets differed by less than 0.05 percentage points.
In only 88 of the 240 cases was a model yielding the lowest mean regret after 50 iterations already among those yielding the lowest regret after 10 iterations.
The corresponding numbers after 20 and 30 iterations were 128 and 153, respectively.
In 179 cases, the model yielding the lowest regret changed at least once from one of these stages of the optimization to the next.
In a further 55 cases only the order of the remaining models changed, leaving 6 in which the ranking of the five models was the same at all four stages.

It was precisely this uncertainty as to the choice of surrogate model that motivated our earlier work on Bayesian optimization under model uncertainty (BOMU)~\cite{talapatra2018autonomous}.
In that work we weighted the contribution of each model to the expected improvement by its posterior probability, which we updated as additional observations became available.
In the present work we also allowed several surrogate models to participate in the selection of the materials to be evaluated.
In selecting batches of ten materials with all five models, however, we kept the number of materials selected by each model fixed at two throughout the optimization.

\begin{figure}[p]
\centering
\includegraphics[width=0.93\linewidth]{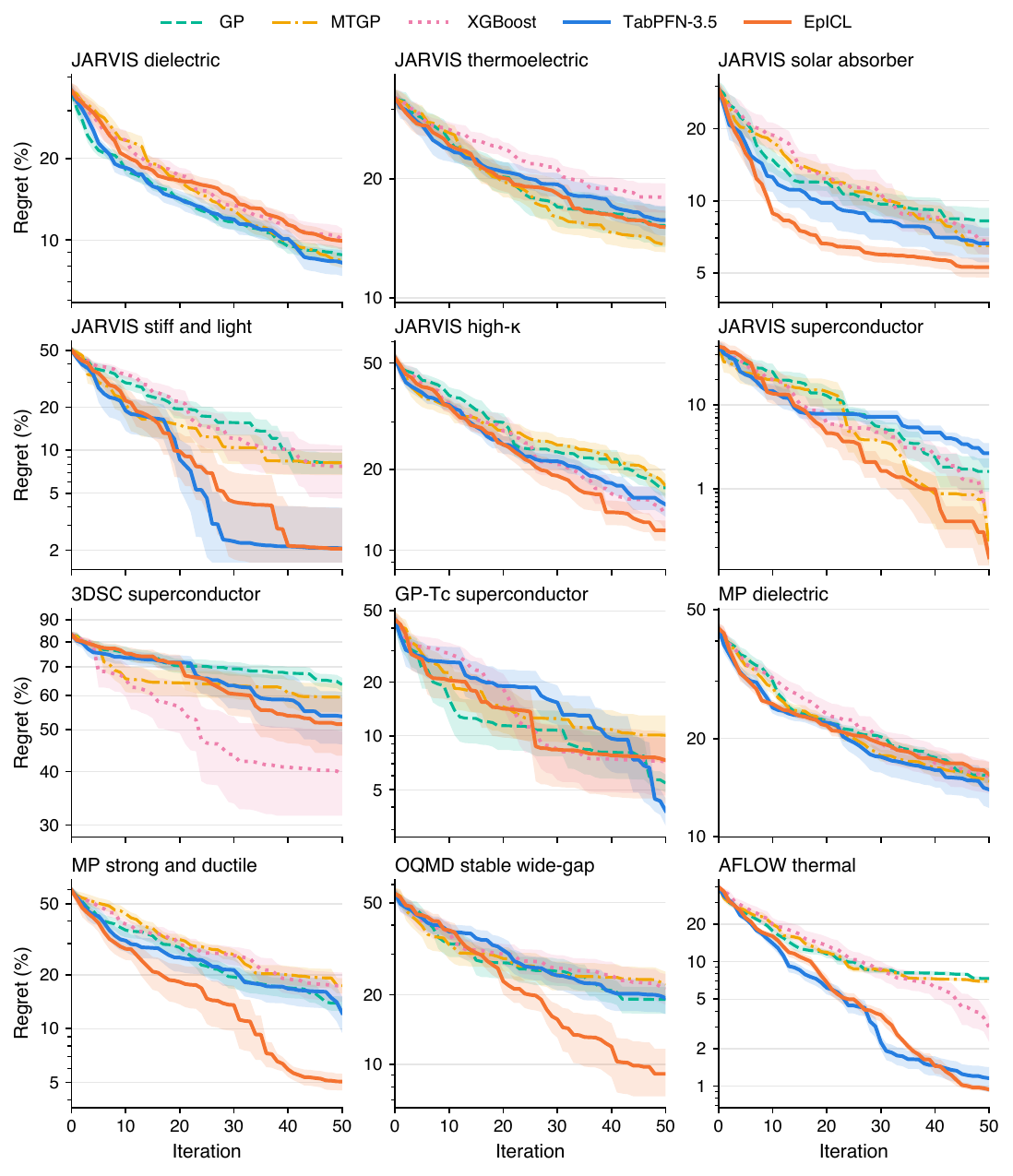}
\caption{Mean hypervolume regret (\%) as a function of the number of iterations of Bayesian optimization using the first 10 principal components of the Magpie features and selecting three materials at a time. For each of the five surrogate models, we averaged the regret over the same 10 initial sets of 20 materials. The shaded bands extend one standard error on either side of the mean. The limits of the logarithmic scale vary from one dataset to another. We plotted zero regret at the lower limit of the scale.}
\label{fig:si_curves_first}
\end{figure}

\begin{figure}[p]
\centering
\includegraphics[width=0.93\linewidth]{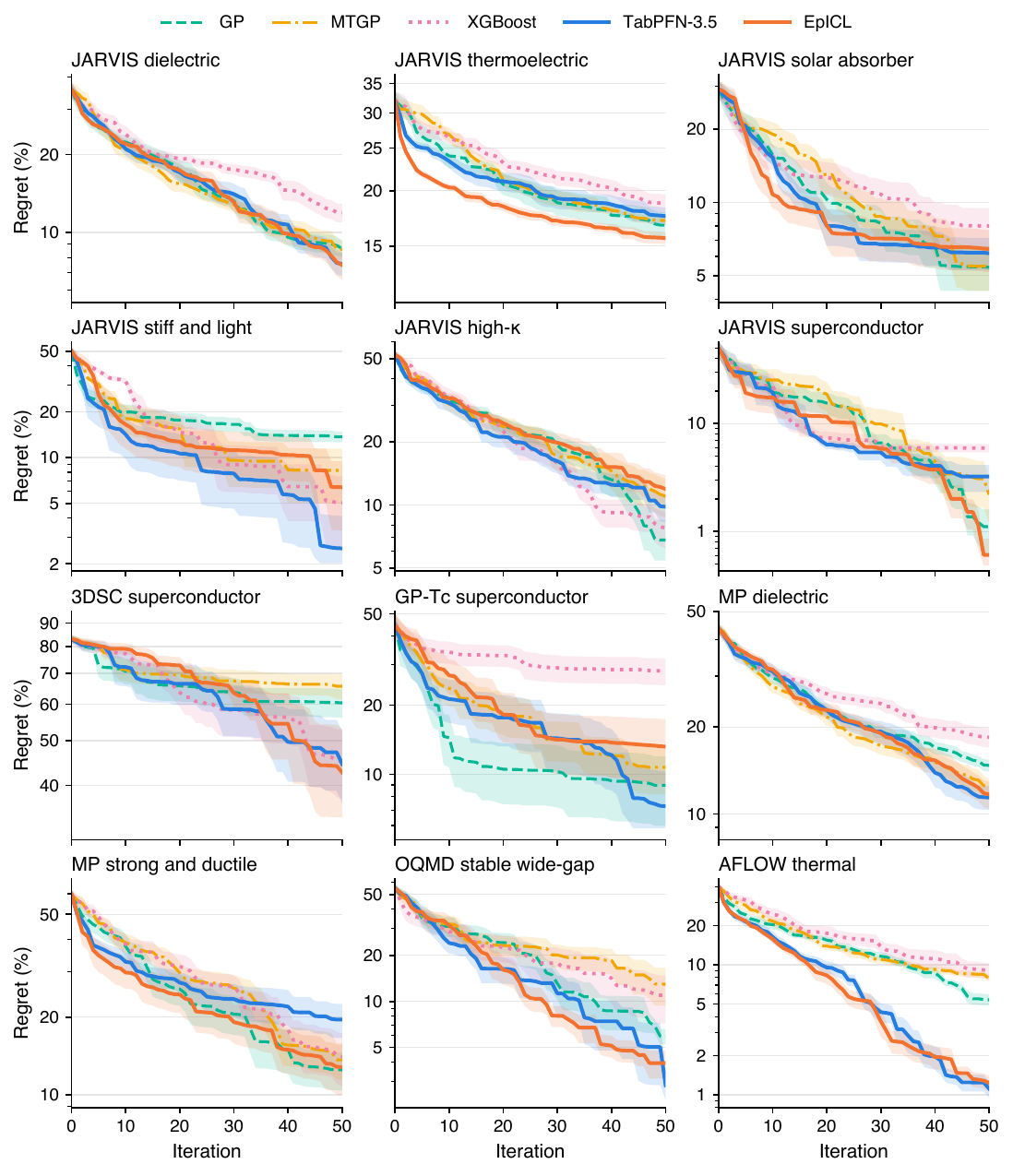}
\caption{Mean hypervolume regret (\%) as a function of the number of iterations of Bayesian optimization using the first 10 principal components of the graphlet histograms and selecting three materials at a time. For each of the five surrogate models, we averaged the regret over the same 10 initial sets of 20 materials. The shaded bands extend one standard error on either side of the mean. The limits of the logarithmic scale vary from one dataset to another. We plotted zero regret at the lower limit of the scale.}
\label{fig:si_curves_q3_pca10_graphlet}
\end{figure}

\begin{figure}[p]
\centering
\includegraphics[width=0.93\linewidth]{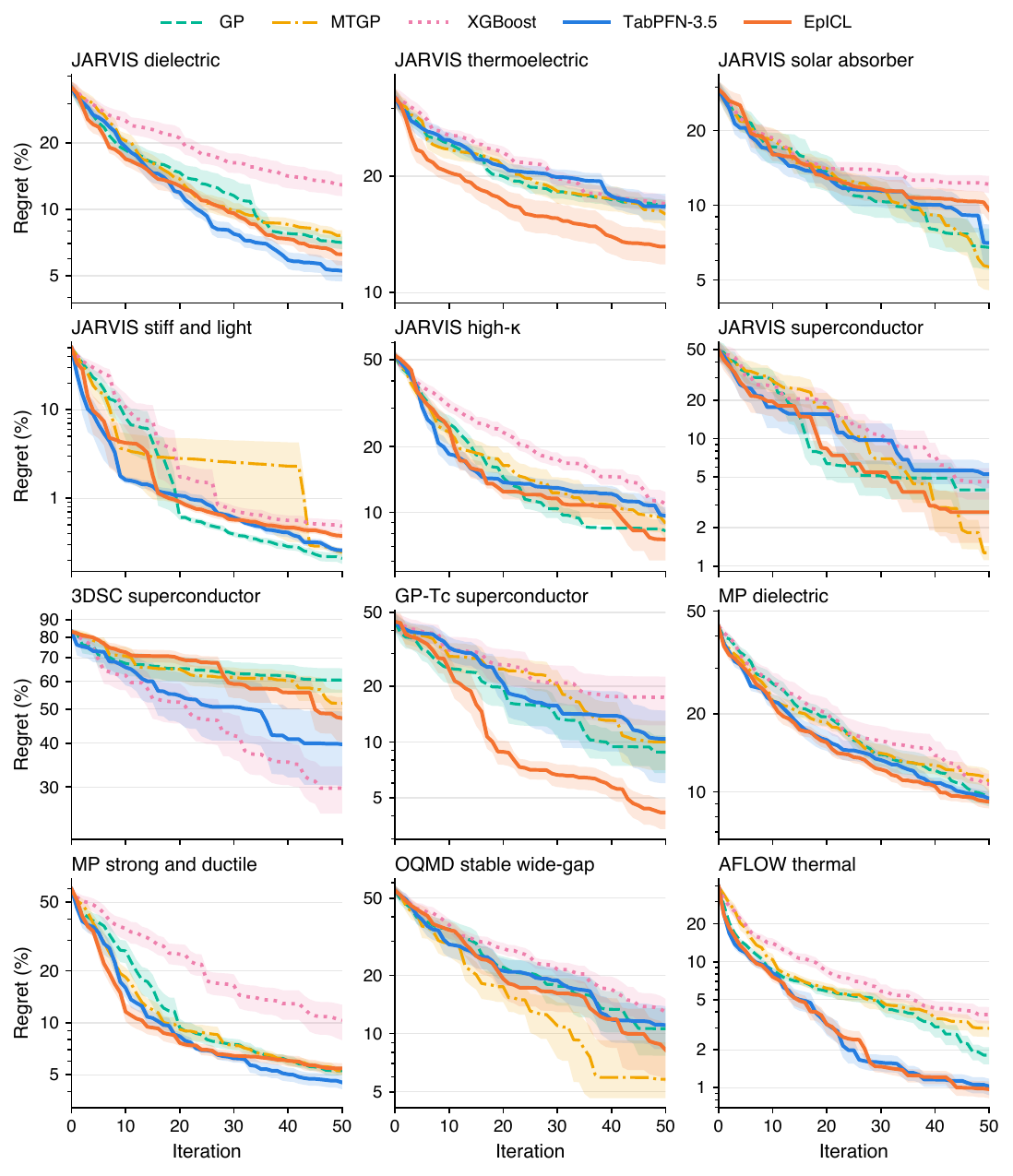}
\caption{Mean hypervolume regret (\%) as a function of the number of iterations of Bayesian optimization using the first 10 principal components of the ORB embedding and selecting three materials at a time. For each of the five surrogate models, we averaged the regret over the same 10 initial sets of 20 materials. The shaded bands extend one standard error on either side of the mean. The limits of the logarithmic scale vary from one dataset to another. We plotted zero regret at the lower limit of the scale.}
\label{fig:si_curves_q3_pca10_orb}
\end{figure}

\begin{figure}[p]
\centering
\includegraphics[width=0.93\linewidth]{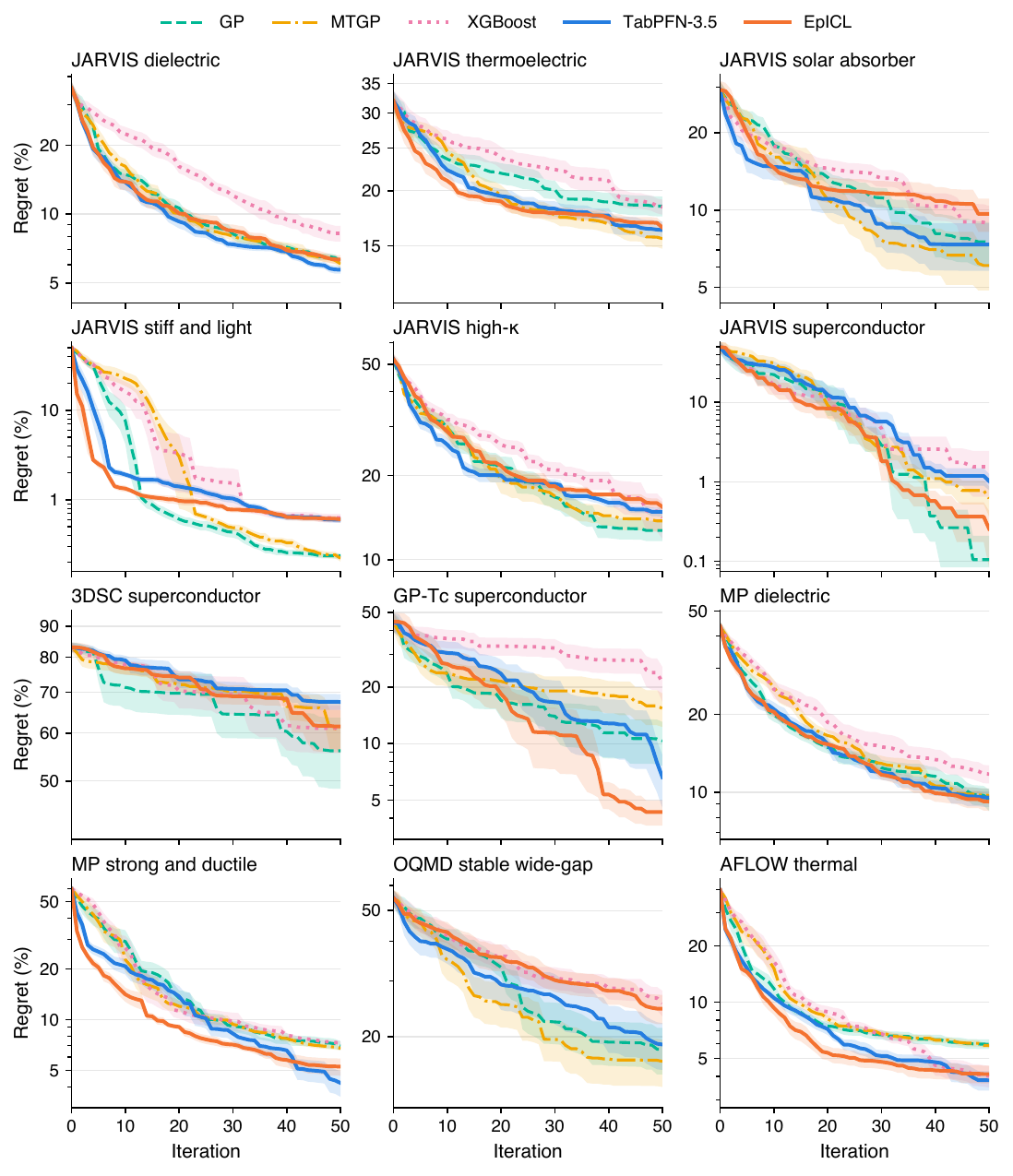}
\caption{Mean hypervolume regret (\%) as a function of the number of iterations of Bayesian optimization using the first 10 principal components of the UMA embedding and selecting three materials at a time. For each of the five surrogate models, we averaged the regret over the same 10 initial sets of 20 materials. The shaded bands extend one standard error on either side of the mean. The limits of the logarithmic scale vary from one dataset to another. We plotted zero regret at the lower limit of the scale.}
\label{fig:si_curves_q3_pca10_uma}
\end{figure}

\begin{figure}[p]
\centering
\includegraphics[width=0.93\linewidth]{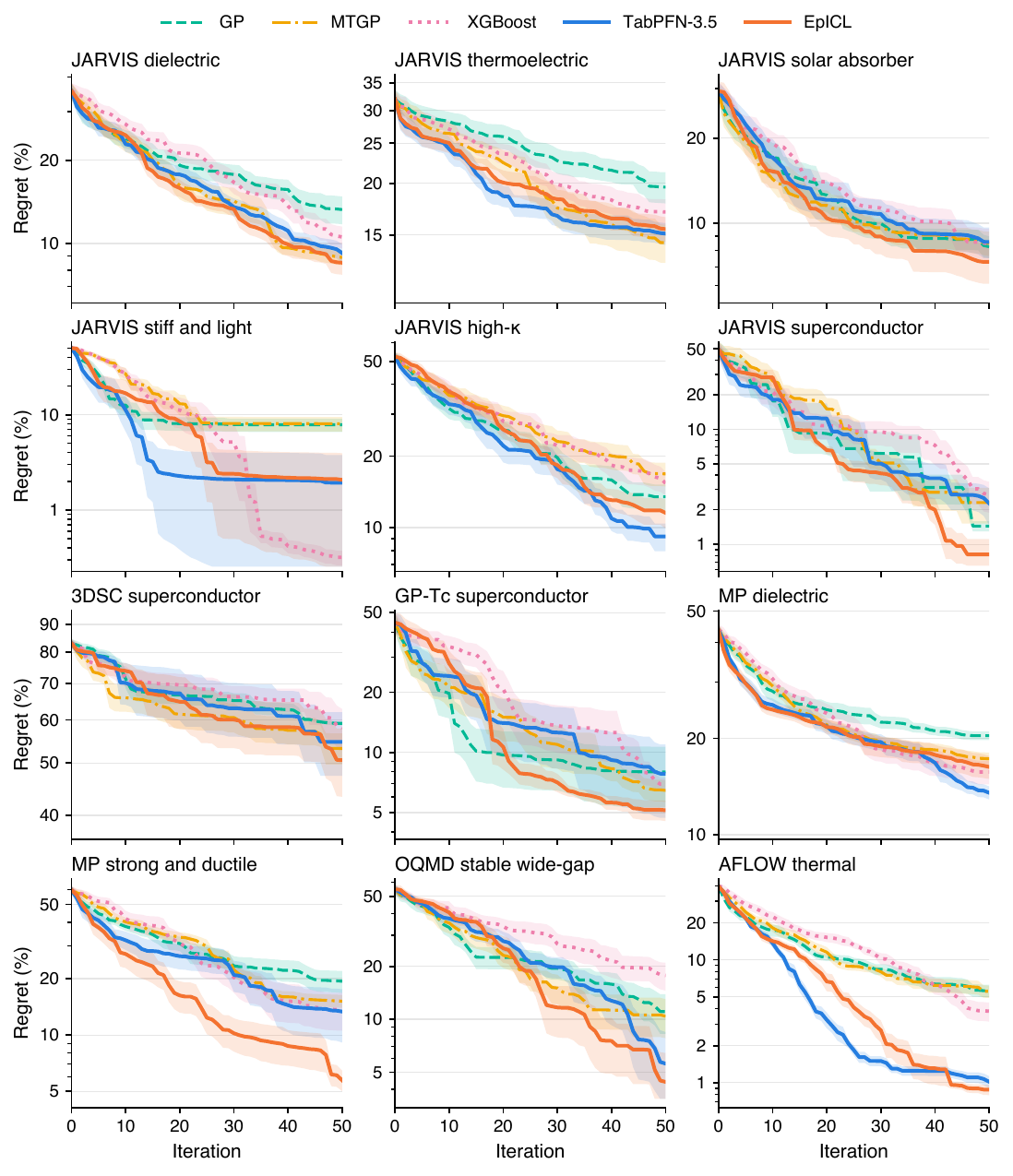}
\caption{Mean hypervolume regret (\%) as a function of the number of iterations of Bayesian optimization using the first 50 principal components of the Magpie features and selecting three materials at a time. For each of the five surrogate models, we averaged the regret over the same 10 initial sets of 20 materials. The shaded bands extend one standard error on either side of the mean. The limits of the logarithmic scale vary from one dataset to another. We plotted zero regret at the lower limit of the scale.}
\label{fig:si_curves_q3_pca50_magpie}
\end{figure}

\begin{figure}[p]
\centering
\includegraphics[width=0.93\linewidth]{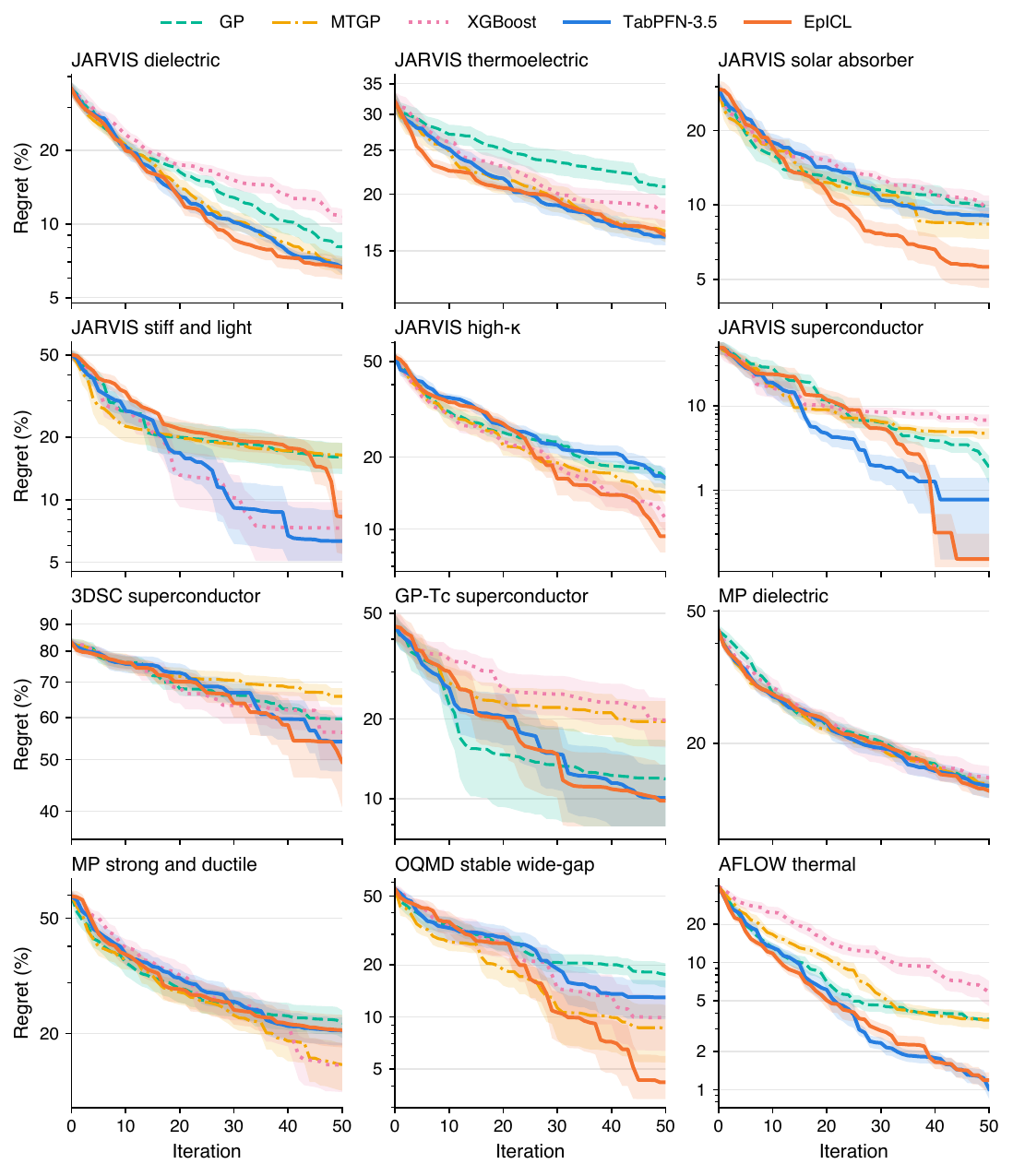}
\caption{Mean hypervolume regret (\%) as a function of the number of iterations of Bayesian optimization using the first 50 principal components of the graphlet histograms and selecting three materials at a time. For each of the five surrogate models, we averaged the regret over the same 10 initial sets of 20 materials. The shaded bands extend one standard error on either side of the mean. The limits of the logarithmic scale vary from one dataset to another. We plotted zero regret at the lower limit of the scale.}
\label{fig:si_curves_q3_pca50_graphlet}
\end{figure}

\begin{figure}[p]
\centering
\includegraphics[width=0.93\linewidth]{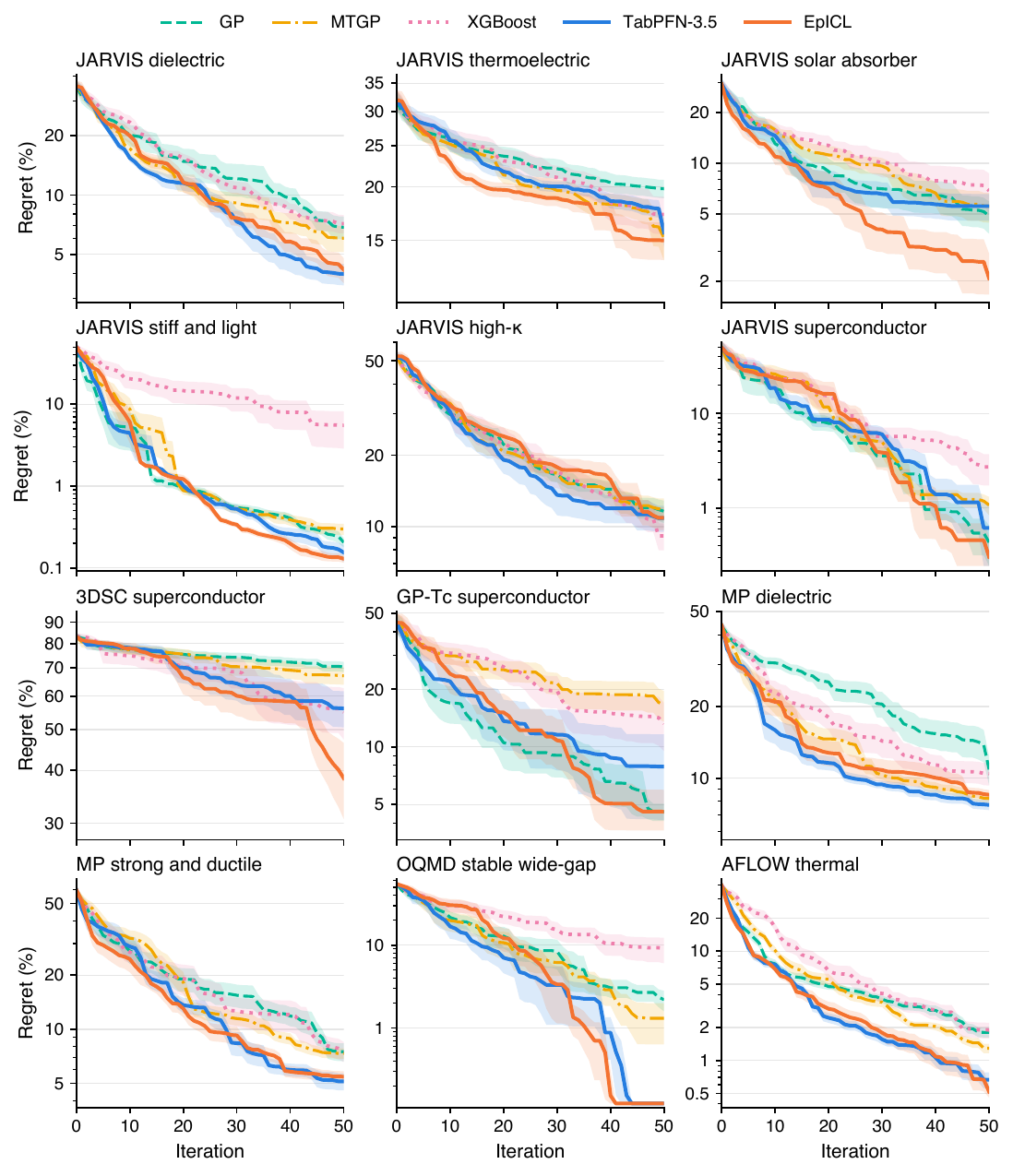}
\caption{Mean hypervolume regret (\%) as a function of the number of iterations of Bayesian optimization using the first 50 principal components of the MACE embedding and selecting three materials at a time. For each of the five surrogate models, we averaged the regret over the same 10 initial sets of 20 materials. The shaded bands extend one standard error on either side of the mean. The limits of the logarithmic scale vary from one dataset to another. We plotted zero regret at the lower limit of the scale.}
\label{fig:si_curves_q3_pca50_mace}
\end{figure}

\begin{figure}[p]
\centering
\includegraphics[width=0.93\linewidth]{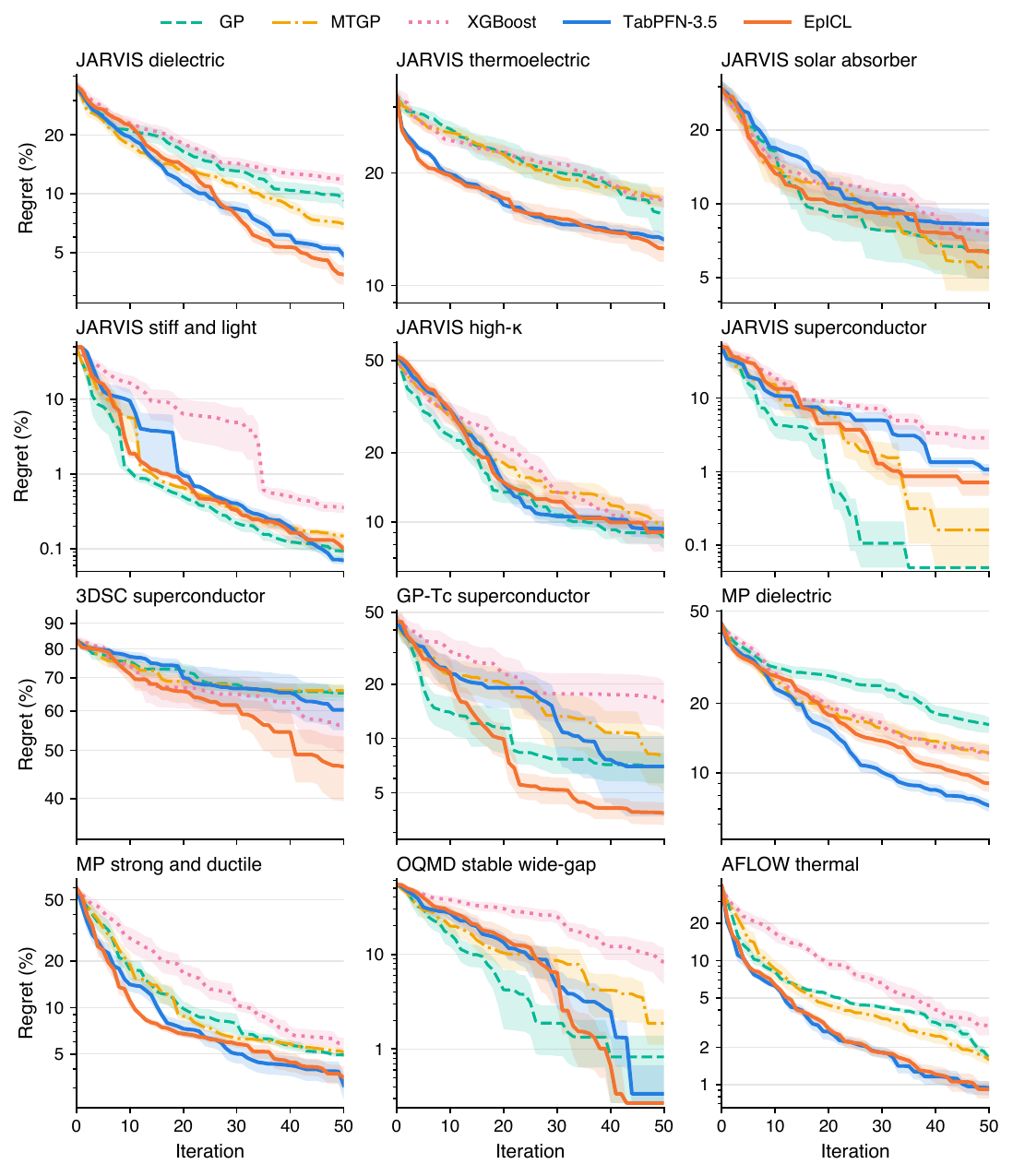}
\caption{Mean hypervolume regret (\%) as a function of the number of iterations of Bayesian optimization using the first 50 principal components of the ORB embedding and selecting three materials at a time. For each of the five surrogate models, we averaged the regret over the same 10 initial sets of 20 materials. The shaded bands extend one standard error on either side of the mean. The limits of the logarithmic scale vary from one dataset to another. We plotted zero regret at the lower limit of the scale.}
\label{fig:si_curves_q3_pca50_orb}
\end{figure}

\begin{figure}[p]
\centering
\includegraphics[width=0.93\linewidth]{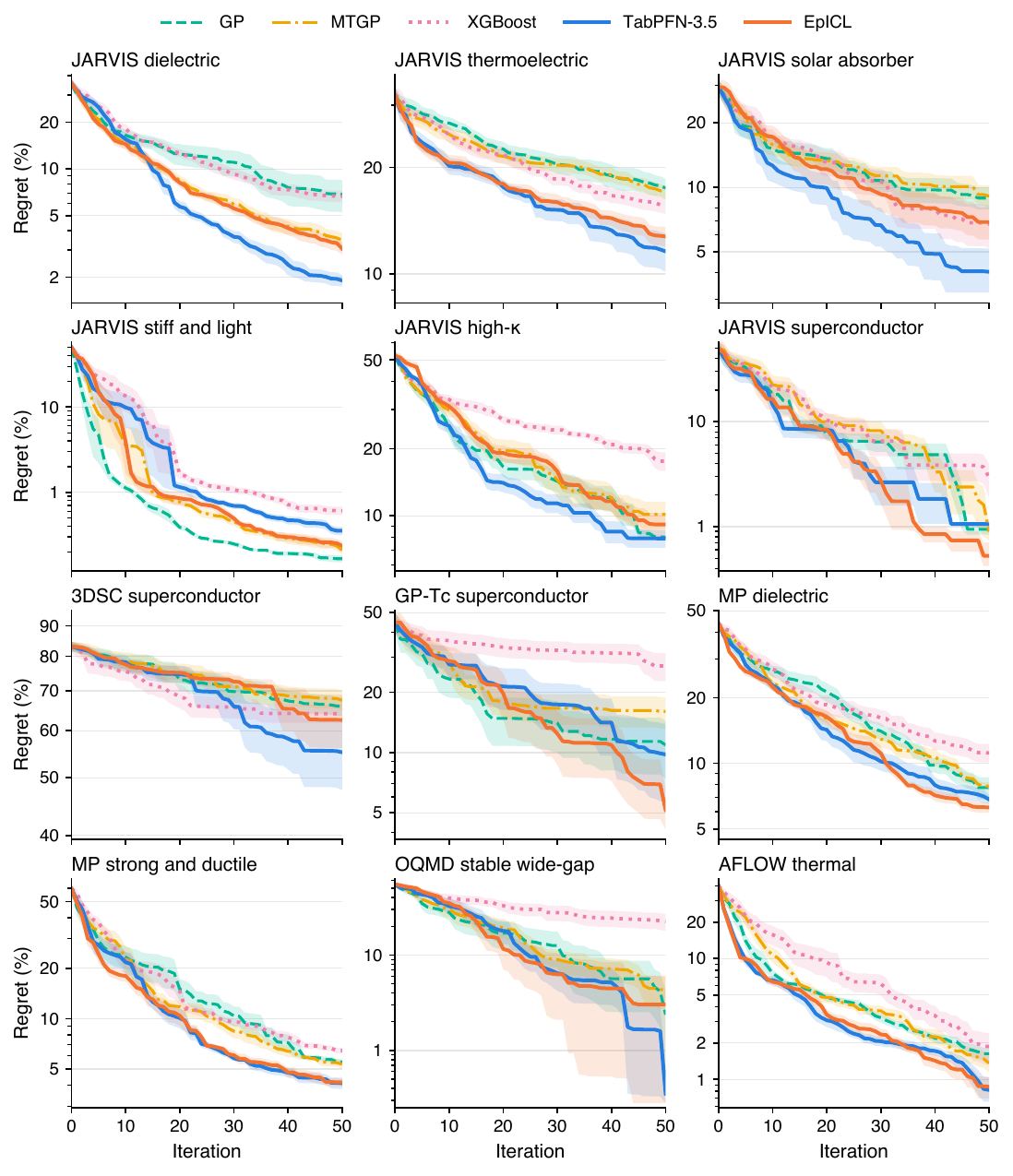}
\caption{Mean hypervolume regret (\%) as a function of the number of iterations of Bayesian optimization using the first 50 principal components of the UMA embedding and selecting three materials at a time. For each of the five surrogate models, we averaged the regret over the same 10 initial sets of 20 materials. The shaded bands extend one standard error on either side of the mean. The limits of the logarithmic scale vary from one dataset to another. We plotted zero regret at the lower limit of the scale.}
\label{fig:si_curves_q3_pca50_uma}
\end{figure}

\begin{figure}[p]
\centering
\includegraphics[width=0.93\linewidth]{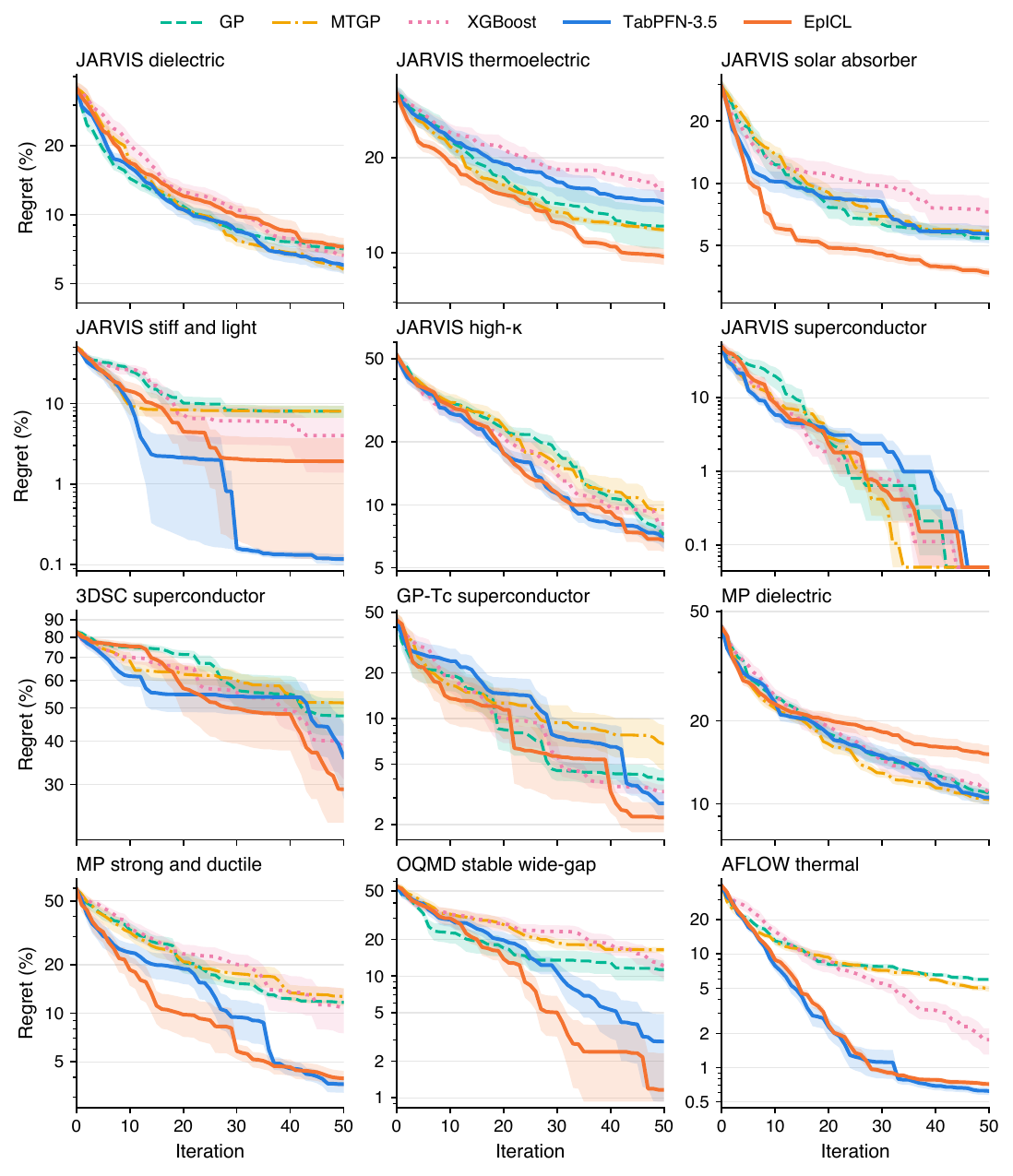}
\caption{Mean hypervolume regret (\%) as a function of the number of iterations of Bayesian optimization using the first 10 principal components of the Magpie features and selecting five materials at a time. For each of the five surrogate models, we averaged the regret over the same 10 initial sets of 20 materials. The shaded bands extend one standard error on either side of the mean. The limits of the logarithmic scale vary from one dataset to another. We plotted zero regret at the lower limit of the scale.}
\label{fig:si_curves_q5_pca10_magpie}
\end{figure}

\begin{figure}[p]
\centering
\includegraphics[width=0.93\linewidth]{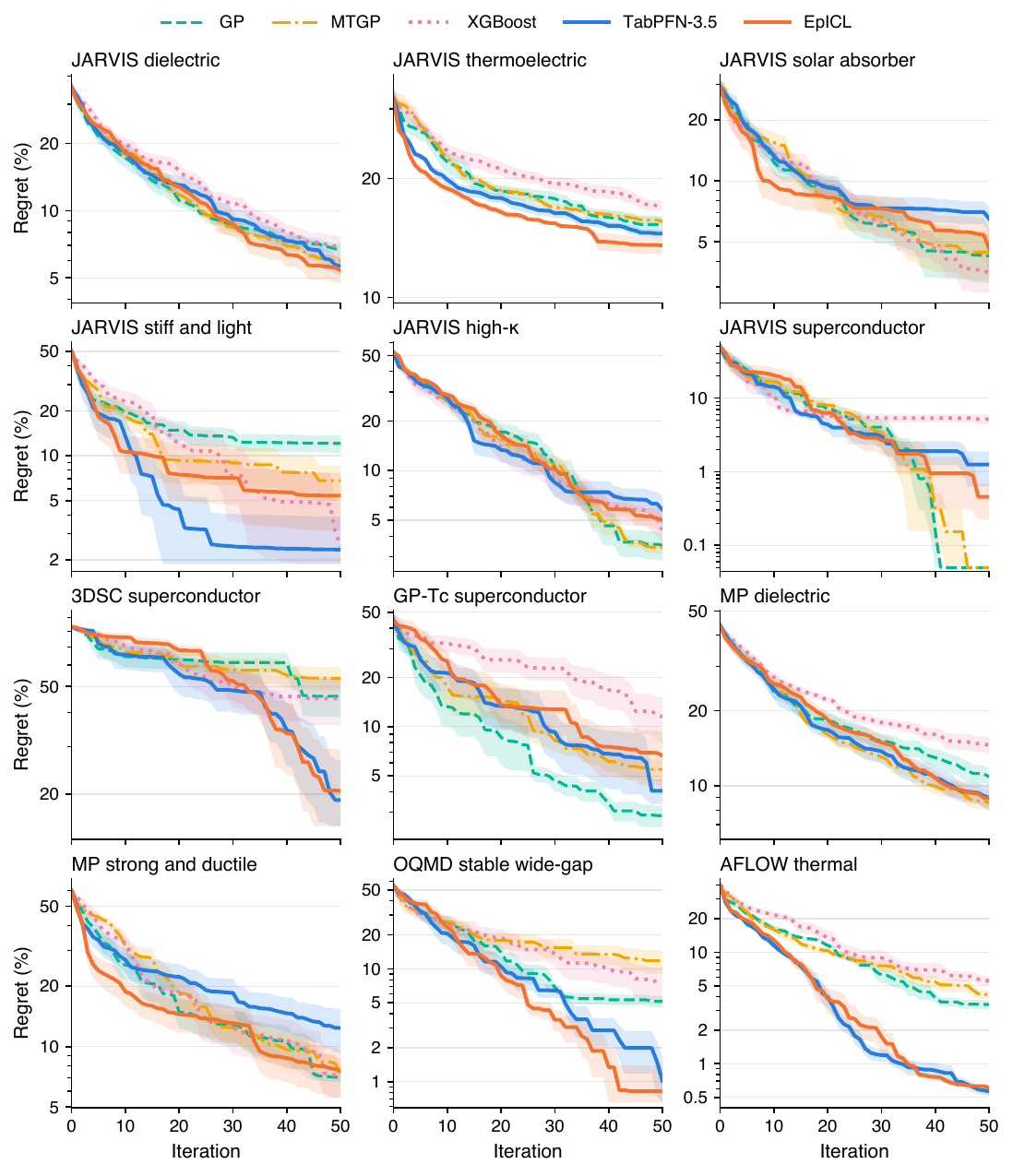}
\caption{Mean hypervolume regret (\%) as a function of the number of iterations of Bayesian optimization using the first 10 principal components of the graphlet histograms and selecting five materials at a time. For each of the five surrogate models, we averaged the regret over the same 10 initial sets of 20 materials. The shaded bands extend one standard error on either side of the mean. The limits of the logarithmic scale vary from one dataset to another. We plotted zero regret at the lower limit of the scale.}
\label{fig:si_curves_q5_pca10_graphlet}
\end{figure}

\begin{figure}[p]
\centering
\includegraphics[width=0.93\linewidth]{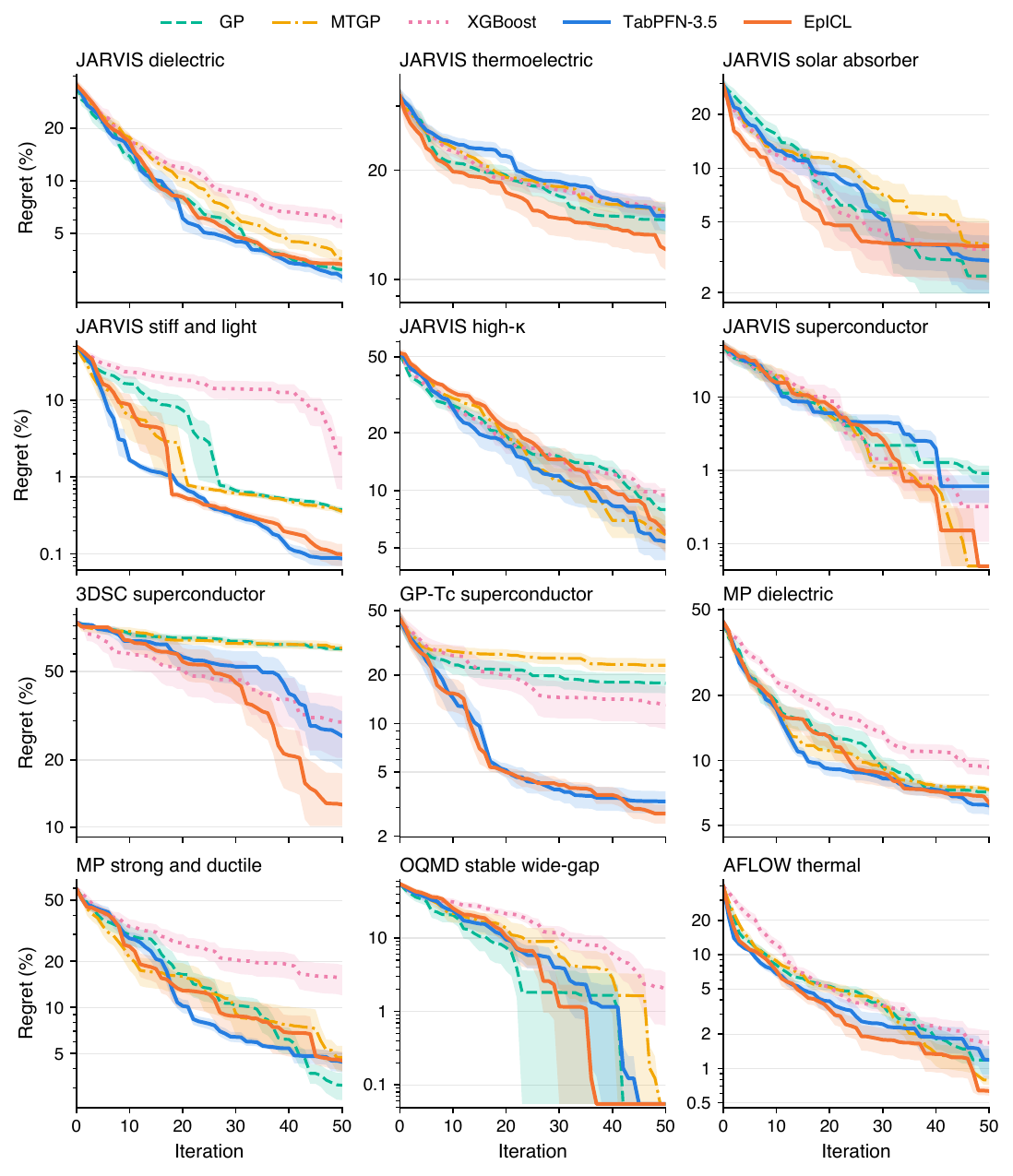}
\caption{Mean hypervolume regret (\%) as a function of the number of iterations of Bayesian optimization using the first 10 principal components of the MACE embedding and selecting five materials at a time. For each of the five surrogate models, we averaged the regret over the same 10 initial sets of 20 materials. The shaded bands extend one standard error on either side of the mean. The limits of the logarithmic scale vary from one dataset to another. We plotted zero regret at the lower limit of the scale.}
\label{fig:si_curves_q5_pca10_mace}
\end{figure}

\begin{figure}[p]
\centering
\includegraphics[width=0.93\linewidth]{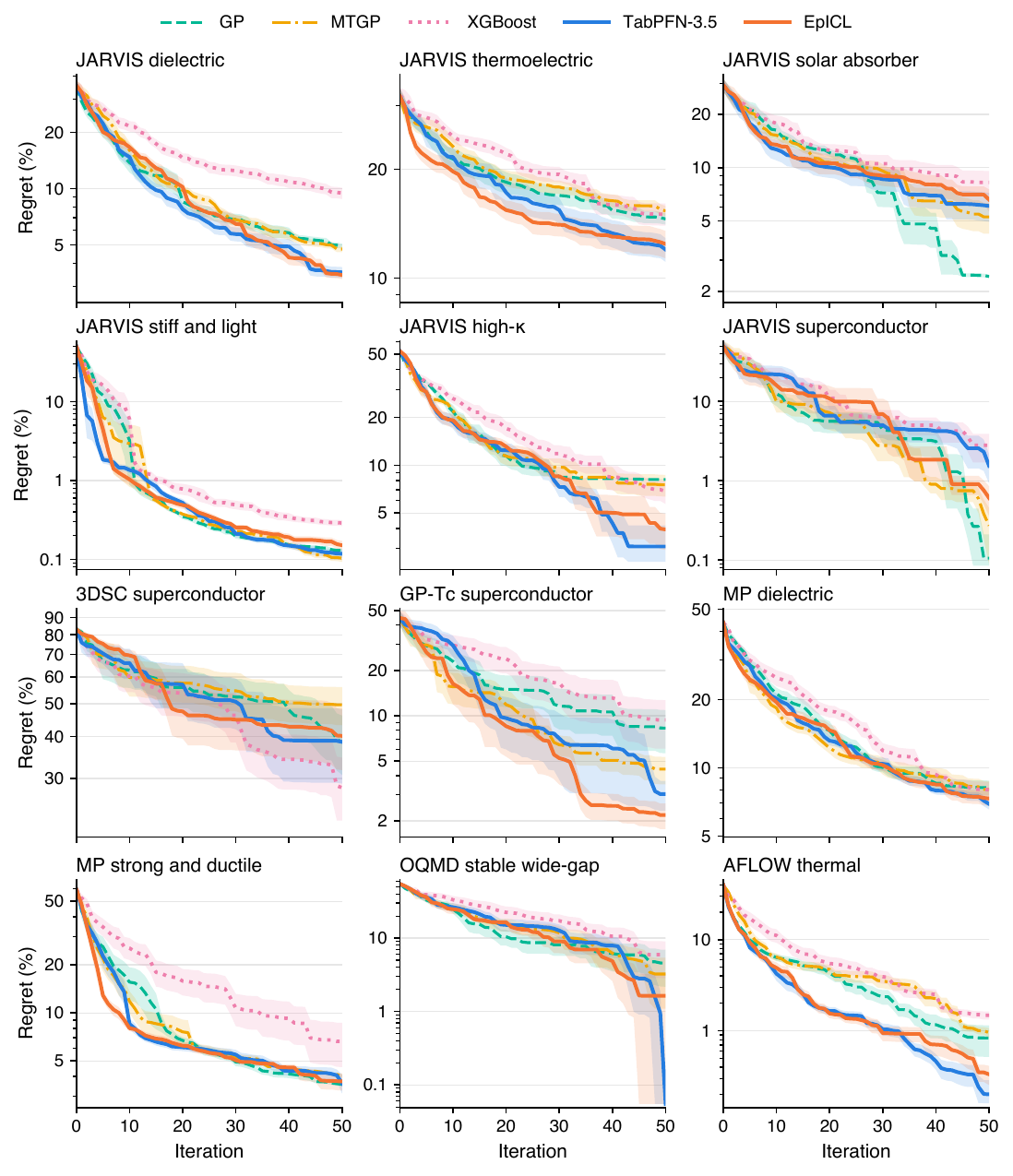}
\caption{Mean hypervolume regret (\%) as a function of the number of iterations of Bayesian optimization using the first 10 principal components of the ORB embedding and selecting five materials at a time. For each of the five surrogate models, we averaged the regret over the same 10 initial sets of 20 materials. The shaded bands extend one standard error on either side of the mean. The limits of the logarithmic scale vary from one dataset to another. We plotted zero regret at the lower limit of the scale.}
\label{fig:si_curves_q5_pca10_orb}
\end{figure}

\begin{figure}[p]
\centering
\includegraphics[width=0.93\linewidth]{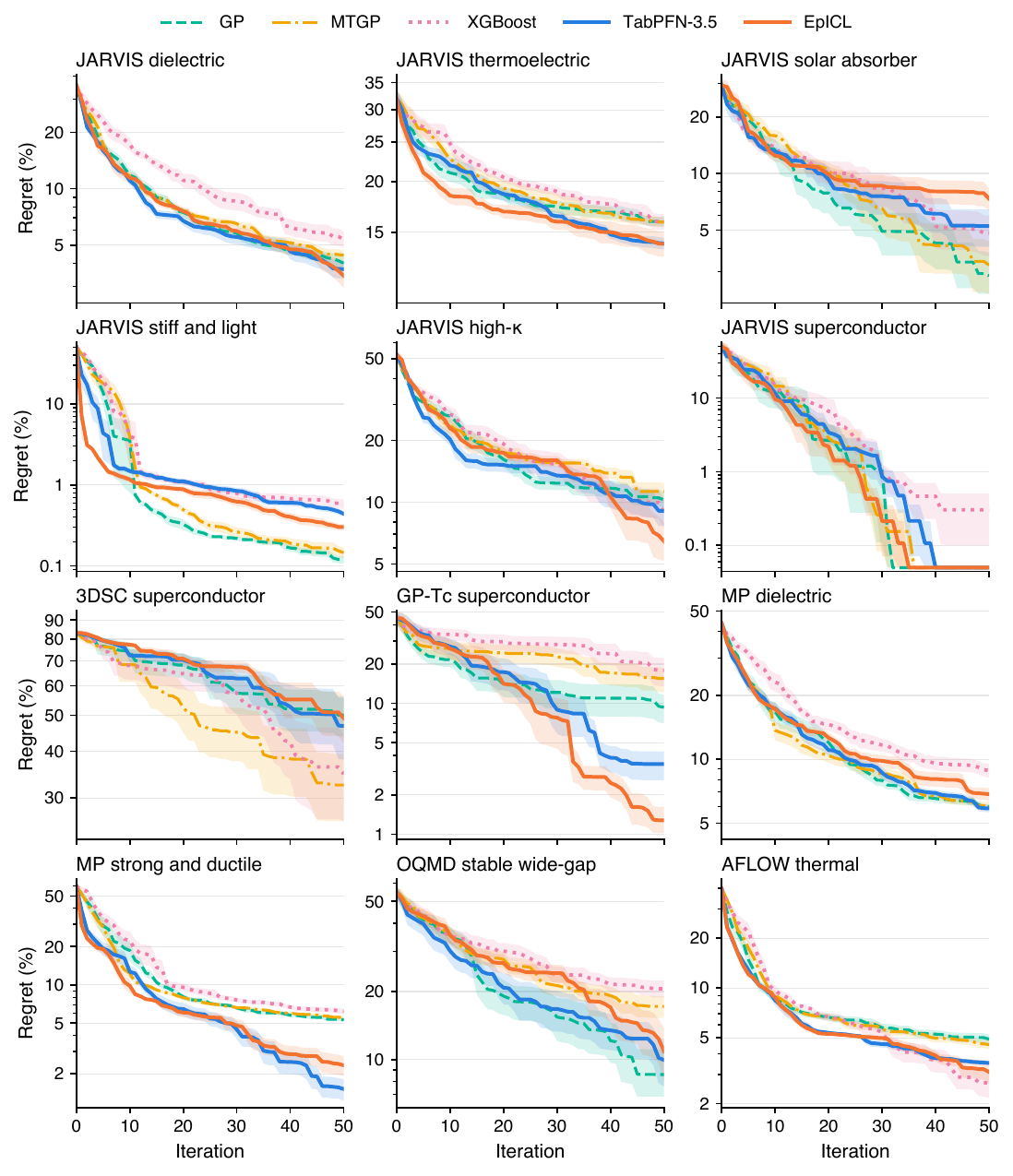}
\caption{Mean hypervolume regret (\%) as a function of the number of iterations of Bayesian optimization using the first 10 principal components of the UMA embedding and selecting five materials at a time. For each of the five surrogate models, we averaged the regret over the same 10 initial sets of 20 materials. The shaded bands extend one standard error on either side of the mean. The limits of the logarithmic scale vary from one dataset to another. We plotted zero regret at the lower limit of the scale.}
\label{fig:si_curves_q5_pca10_uma}
\end{figure}

\begin{figure}[p]
\centering
\includegraphics[width=0.93\linewidth]{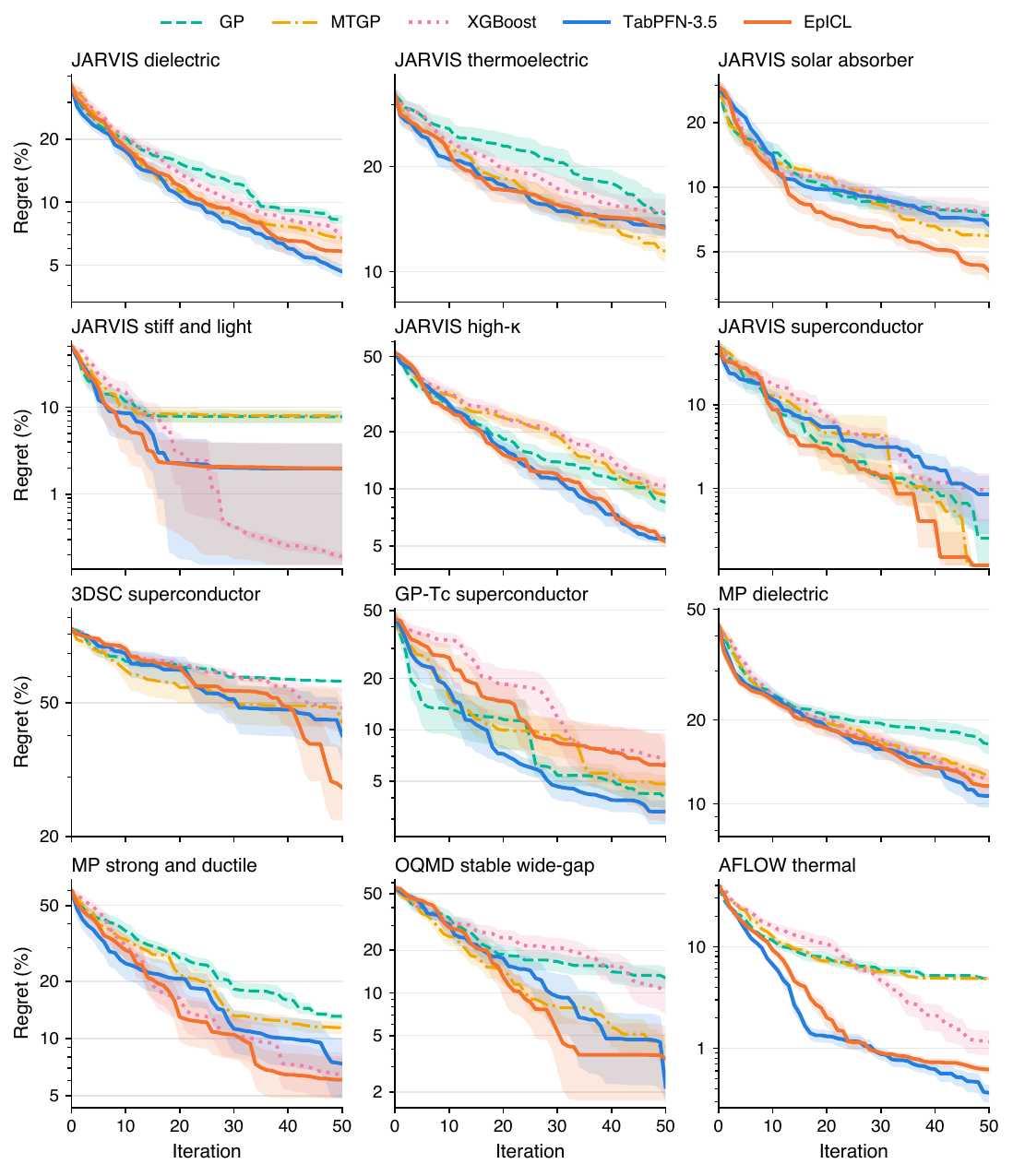}
\caption{Mean hypervolume regret (\%) as a function of the number of iterations of Bayesian optimization using the first 50 principal components of the Magpie features and selecting five materials at a time. For each of the five surrogate models, we averaged the regret over the same 10 initial sets of 20 materials. The shaded bands extend one standard error on either side of the mean. The limits of the logarithmic scale vary from one dataset to another. We plotted zero regret at the lower limit of the scale.}
\label{fig:si_curves_q5_pca50_magpie}
\end{figure}

\begin{figure}[p]
\centering
\includegraphics[width=0.93\linewidth]{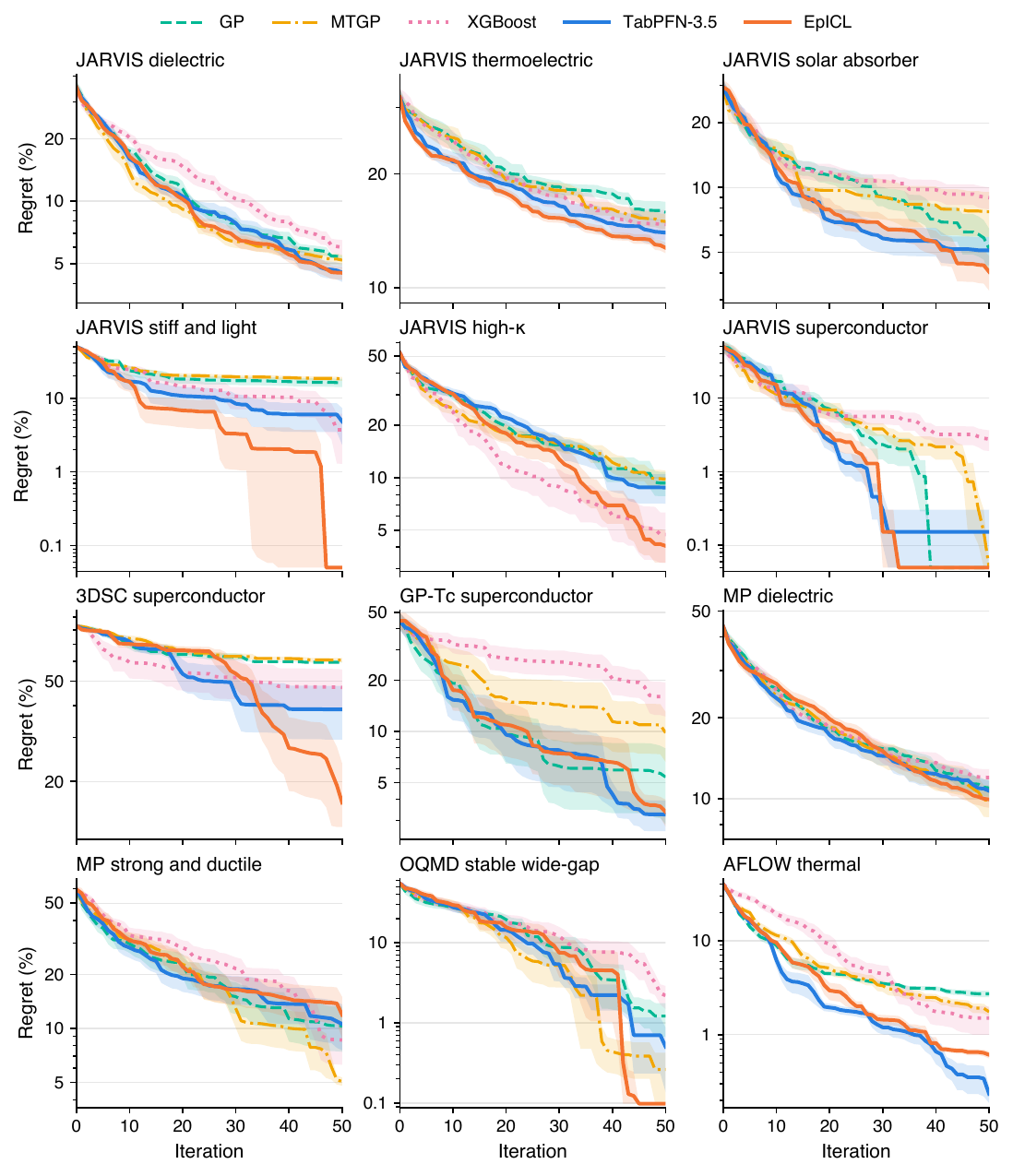}
\caption{Mean hypervolume regret (\%) as a function of the number of iterations of Bayesian optimization using the first 50 principal components of the graphlet histograms and selecting five materials at a time. For each of the five surrogate models, we averaged the regret over the same 10 initial sets of 20 materials. The shaded bands extend one standard error on either side of the mean. The limits of the logarithmic scale vary from one dataset to another. We plotted zero regret at the lower limit of the scale.}
\label{fig:si_curves_q5_pca50_graphlet}
\end{figure}

\begin{figure}[p]
\centering
\includegraphics[width=0.93\linewidth]{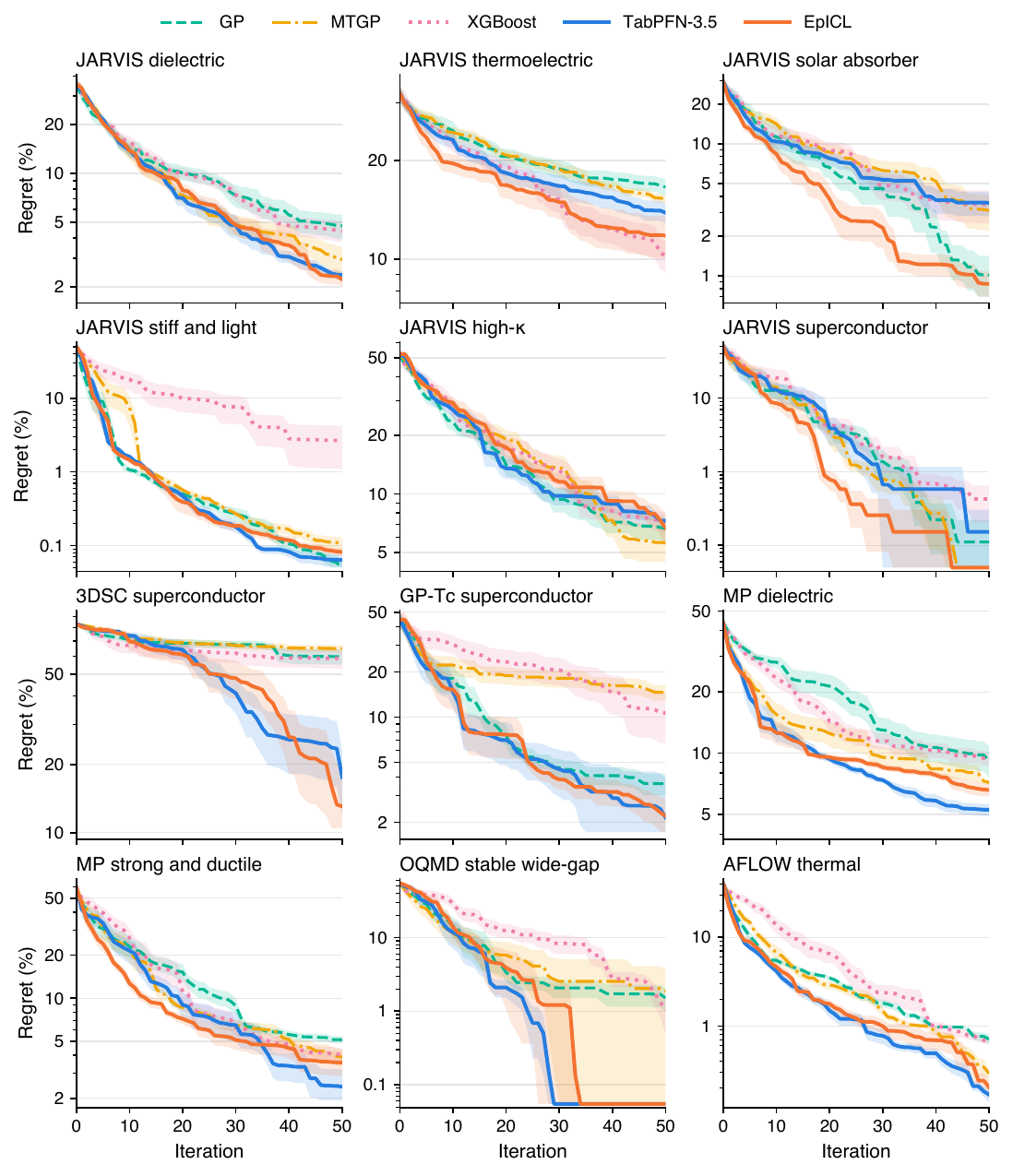}
\caption{Mean hypervolume regret (\%) as a function of the number of iterations of Bayesian optimization using the first 50 principal components of the MACE embedding and selecting five materials at a time. For each of the five surrogate models, we averaged the regret over the same 10 initial sets of 20 materials. The shaded bands extend one standard error on either side of the mean. The limits of the logarithmic scale vary from one dataset to another. We plotted zero regret at the lower limit of the scale.}
\label{fig:si_curves_q5_pca50_mace}
\end{figure}

\begin{figure}[p]
\centering
\includegraphics[width=0.93\linewidth]{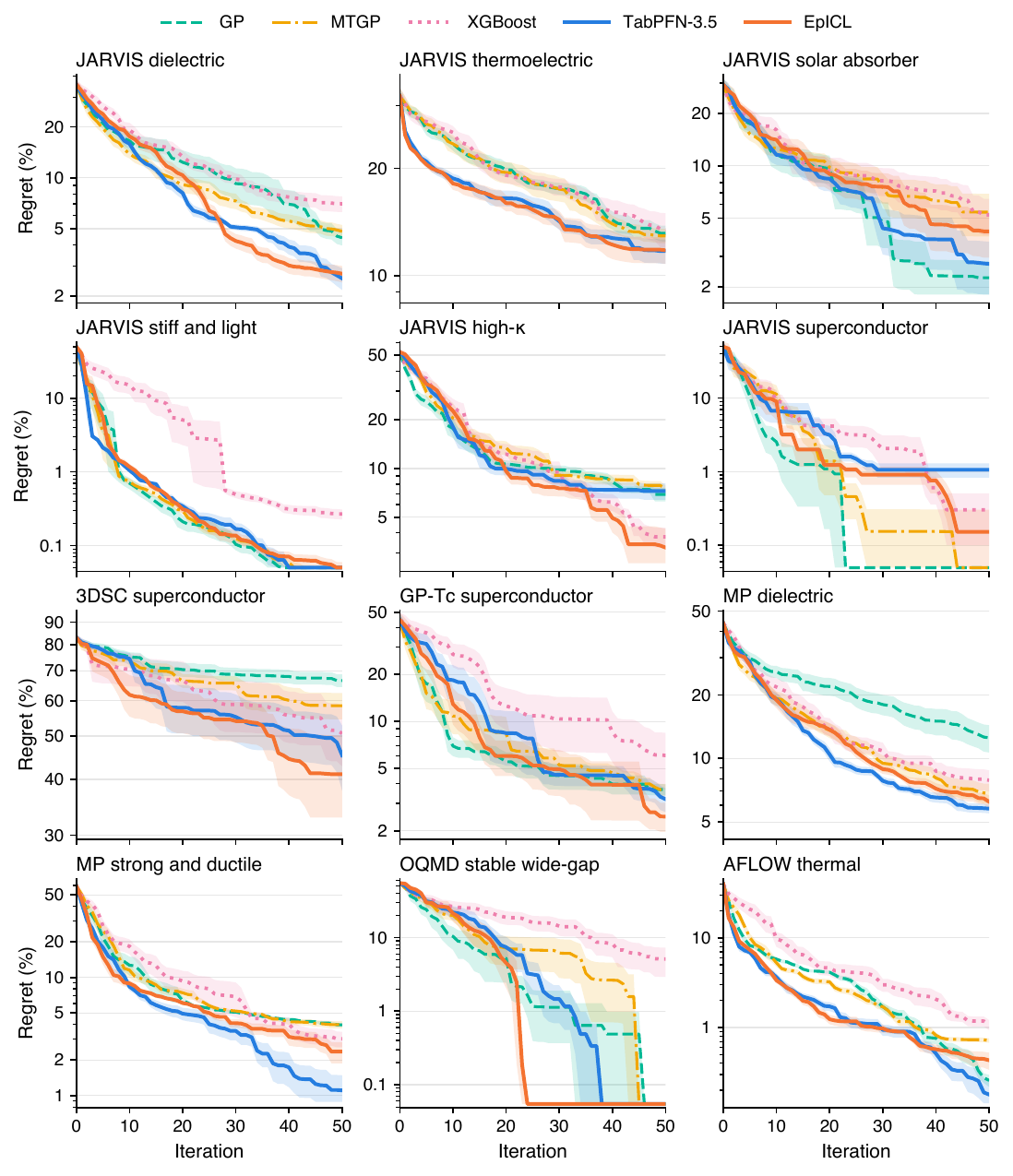}
\caption{Mean hypervolume regret (\%) as a function of the number of iterations of Bayesian optimization using the first 50 principal components of the ORB embedding and selecting five materials at a time. For each of the five surrogate models, we averaged the regret over the same 10 initial sets of 20 materials. The shaded bands extend one standard error on either side of the mean. The limits of the logarithmic scale vary from one dataset to another. We plotted zero regret at the lower limit of the scale.}
\label{fig:si_curves_q5_pca50_orb}
\end{figure}

\begin{figure}[p]
\centering
\includegraphics[width=0.93\linewidth]{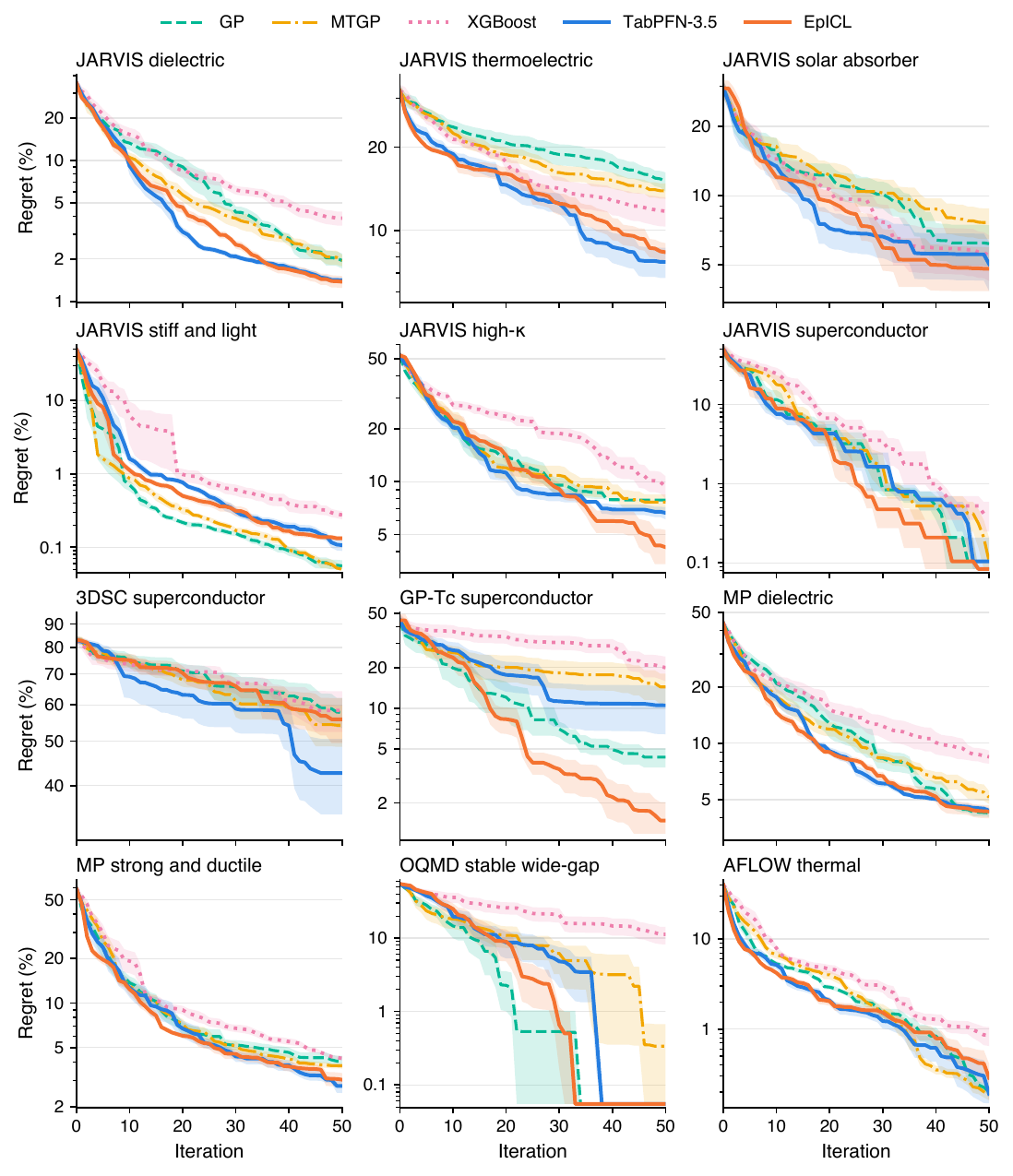}
\caption{Mean hypervolume regret (\%) as a function of the number of iterations of Bayesian optimization using the first 50 principal components of the UMA embedding and selecting five materials at a time. For each of the five surrogate models, we averaged the regret over the same 10 initial sets of 20 materials. The shaded bands extend one standard error on either side of the mean. The limits of the logarithmic scale vary from one dataset to another. We plotted zero regret at the lower limit of the scale.}
\label{fig:si_curves_last}
\end{figure}

In Figs.~\ref{fig:si_curves_first}--\ref{fig:si_curves_last} we report the results of the optimization for the remaining 19 combinations of representation, number of principal components retained and number of materials selected at a time ($q$).
For completeness, we have included Fig.~3 of the main text in the index below.

\begin{center}
\begin{tabular}{@{}lcccc@{}}
\toprule
 & \multicolumn{2}{c}{10 principal components} & \multicolumn{2}{c}{50 principal components}\\
\cmidrule(lr){2-3}\cmidrule(lr){4-5}
Representation & $q=3$ & $q=5$ & $q=3$ & $q=5$\\
\midrule
Magpie features & Fig.~\ref{fig:si_curves_first} & Fig.~\ref{fig:si_curves_q5_pca10_magpie} & Fig.~\ref{fig:si_curves_q3_pca50_magpie} & Fig.~\ref{fig:si_curves_q5_pca50_magpie} \\
Graphlet histograms & Fig.~\ref{fig:si_curves_q3_pca10_graphlet} & Fig.~\ref{fig:si_curves_q5_pca10_graphlet} & Fig.~\ref{fig:si_curves_q3_pca50_graphlet} & Fig.~\ref{fig:si_curves_q5_pca50_graphlet} \\
MACE & Fig.~3 (main text) & Fig.~\ref{fig:si_curves_q5_pca10_mace} & Fig.~\ref{fig:si_curves_q3_pca50_mace} & Fig.~\ref{fig:si_curves_q5_pca50_mace} \\
ORB & Fig.~\ref{fig:si_curves_q3_pca10_orb} & Fig.~\ref{fig:si_curves_q5_pca10_orb} & Fig.~\ref{fig:si_curves_q3_pca50_orb} & Fig.~\ref{fig:si_curves_q5_pca50_orb} \\
UMA & Fig.~\ref{fig:si_curves_q3_pca10_uma} & Fig.~\ref{fig:si_curves_q5_pca10_uma} & Fig.~\ref{fig:si_curves_q3_pca50_uma} & Fig.~\ref{fig:si_curves_last} \\
\bottomrule
\end{tabular}
\end{center}

For each of the five surrogate models we averaged the hypervolume regret at a given iteration over the same 10 initial sets of 20 materials.
Since in some of the datasets the mean regret decreased by more than two orders of magnitude in the course of the optimization, we used a logarithmic scale and adjusted the limits of the ordinate for each dataset.
A mean regret of zero implies that we had recovered the entire hypervolume in all 10 runs.
In these cases we plotted the mean regret at the lower limit of the ordinate.

\clearpage
\clearpage
\clearpage
\clearpage
\clearpage

\section{Results of the optimization and regression calculations}
\label{sec:si_tables}

In carrying out the optimization we used the same representation of the materials for both properties of interest.
For the JARVIS stiff and light dataset, we obtained the best ranking for both properties with TabPFN-3.5 when we used 170 materials for training (Tables~\ref{tab:si_E07} and~\ref{tab:si_E08}).
To do so, however, we had to use the ORB embedding for the bulk modulus and the graphlet histograms for the density.

\begin{center}
\small
\textit{Median Spearman rank correlation coefficients for TabPFN-3.5}\\
10 training sets of 170 materials, 10 principal components\\[3pt]
\begin{tabular}{@{}lcc@{}}
\toprule
Representation & Reuss bulk modulus & Density\\
\midrule
Magpie features & 0.779 & 0.939\\
Graphlet histograms & 0.803 & \textbf{0.952}\\
MACE & 0.882 & 0.808\\
ORB & \textbf{0.889} & 0.789\\
UMA & 0.829 & 0.767\\
\bottomrule
\end{tabular}
\end{center}

Upon replacing the ORB embedding by the graphlet histograms, the median rank correlation coefficient for the density increased from 0.789 to 0.952, whereas that for the bulk modulus decreased from 0.889 to 0.803.
In fitting the two properties independently we could have used a different representation for each.
Whether we would thereby have recovered a larger fraction of the hypervolume in the same number of evaluations remains to be established.
We did not explore this possibility in the BO calculations of Tables~\ref{tab:si_A04} and~\ref{tab:si_B04}.

In the index below, $q$ is the batch size. The order of the properties is that of Table~1 of the main text.

\begin{center}
\small
\begin{tabular}{@{}lcccc@{}}
\toprule
& \multicolumn{2}{c}{Optimization} & \multicolumn{2}{c}{Regression}\\
\cmidrule(lr){2-3}\cmidrule(lr){4-5}
Dataset & $q=3,5$ & $q=10$ & First property & Second property\\
\midrule
JARVIS dielectric & \ref{tab:si_A01} & \ref{tab:si_B01} & \ref{tab:si_E01} & \ref{tab:si_E02} \\
JARVIS thermoelectric & \ref{tab:si_A02} & \ref{tab:si_B02} & \ref{tab:si_E03} & \ref{tab:si_E04} \\
JARVIS solar absorber & \ref{tab:si_A03} & \ref{tab:si_B03} & \ref{tab:si_E05} & \ref{tab:si_E06} \\
JARVIS stiff and light & \ref{tab:si_A04} & \ref{tab:si_B04} & \ref{tab:si_E07} & \ref{tab:si_E08} \\
JARVIS high-$\kappa$ & \ref{tab:si_A05} & \ref{tab:si_B05} & \ref{tab:si_E09} & \ref{tab:si_E10} \\
JARVIS superconductor & \ref{tab:si_A06} & \ref{tab:si_B06} & \ref{tab:si_E11} & \ref{tab:si_E12} \\
3DSC superconductor & \ref{tab:si_A07} & \ref{tab:si_B07} & \ref{tab:si_E13} & \ref{tab:si_E14} \\
GP-Tc superconductor & \ref{tab:si_A08} & \ref{tab:si_B08} & \ref{tab:si_E15} & \ref{tab:si_E16} \\
MP dielectric & \ref{tab:si_A09} & \ref{tab:si_B09} & \ref{tab:si_E17} & \ref{tab:si_E18} \\
MP strong and ductile & \ref{tab:si_A10} & \ref{tab:si_B10} & \ref{tab:si_E19} & \ref{tab:si_E20} \\
OQMD stable wide-gap & \ref{tab:si_A11} & \ref{tab:si_B11} & \ref{tab:si_E21} & \ref{tab:si_E22} \\
AFLOW thermal & \ref{tab:si_A12} & \ref{tab:si_B12} & \ref{tab:si_E23} & \ref{tab:si_E24} \\
\bottomrule
\end{tabular}
\end{center}

\paragraph{Optimization.}
For a given dataset we initiated all the searches with the same 10 sets of 20 materials.
In Tables~\ref{tab:si_A_first}--\ref{tab:si_A_last} and~\ref{tab:si_B_first}--\ref{tab:si_B_last} we report the mean and standard deviation of the hypervolume regret over these 10 sets after 50 iterations of BO.
For batches of three or five materials we compared the 25 combinations of surrogate model and representation at fixed batch size and number of principal components (10 or 50).
For batches of ten, we fixed the representation and the number of principal components and compared coordinated and independent batch selection with the selection of all ten materials by the GP, TabPFN-3.5 or EpICL alone.
In bold we indicate the lowest mean regret and all means differing from it by less than 0.05 percentage points prior to rounding.

Suppose that with two different choices of the initial 20 materials we recover 50 and 80\,\%, respectively, of the hypervolume of the entire Pareto front, $\mathrm{HV}_{\max}$.
If after 50 iterations of BO we have recovered 90\,\% of $\mathrm{HV}_{\max}$ in both searches, the regret is 10\,\% in either case.
Of the hypervolume that remained to be recovered, however, we have gained $(90-50)/(100-50)=80\,\%$ in the first search and only $(90-80)/(100-80)=50\,\%$ in the second.

Denoting by $\mathrm{HV}_0$ the hypervolume associated with the initial set of materials, the fraction of the maximum possible gain realized in the course of the 50 iterations is thus
\[
\frac{\mathrm{HV}_{50}-\mathrm{HV}_0}{\mathrm{HV}_{\max}-\mathrm{HV}_0},
\]
provided $\mathrm{HV}_0<\mathrm{HV}_{\max}$.
The data accompanying this work include this normalized improvement as well as the regret after 10 and 25 iterations.

\paragraph{Regression.}
To assess how much we gained by fitting a surrogate model, we also assigned to a material the value of the property of its nearest neighbor in the training set.
Since the identity of this neighbor depends on the representation, we repeated the comparison for all five representations using the first 10 principal components of each (Tables~\ref{tab:si_E_first}--\ref{tab:si_E_last}).
For training sets of 20, 50, 100, 170 and 520 materials, we report the median Spearman rank correlation coefficient, \Rtwo{} and mean absolute error over 10 random selections of the training set of each size.
The best value in a column is indicated in bold, including ties at the precision reported.

\paragraph{Cross-validation.}
In both five-fold and leave-one-cluster-out cross-validation we limited the training set to 1\,000 materials and excluded partitions with fewer than 20 materials for training or fewer than 10 for testing.
We took the median of each measure of predictive accuracy over the five folds (CV) or over the clusters excluded in turn from the training set.

With the 10 clusters defined using the standardized Magpie features (LOCO-s), we withheld the same materials irrespective of the representation used to predict their properties.
When we used the same representation to define the clusters and to predict the properties (LOCO-o), a change in representation could result in a change in the materials excluded from the training set.
In the latter calculations we varied the number of clusters, $k$, from 2 to 10 and report the median of the medians obtained for the individual values of $k$.

\paragraph{Influence of the choice of clusters.}
For the GP-Tc dataset we used the Magpie features both to define the 10 clusters and to identify the nearest neighbor of each compound withheld from training (Table~\ref{tab:si_E15}).
Upon assigning to each of these compounds the superconducting critical temperature, $T_\mathrm{c}$, of its nearest neighbor in the training set, we obtained a median Spearman rank correlation coefficient of 0.133.
Without changing the partition of the dataset, we obtained a value of 0.329 using the MACE embedding to identify the nearest neighbor.
The corresponding value for the GP using Magpie was 0.040.

In excluding from the training set a group of compounds of similar composition, we need not have excluded the compound closest to the one of interest in terms of the distance between their MACE embeddings.
Had we also used the MACE embedding to define the clusters, we might well have excluded the very compound whose $T_\mathrm{c}$ we used in making the prediction.
The extent to which we require the model to extrapolate depends, therefore, on the criterion used to establish the similarity of the compounds.

When we used the MACE embedding to define the clusters for the nearest-neighbor calculation and the Magpie features for the GP, the median rank correlation coefficients were 0.109 and 0.153, respectively.
In these calculations, however, we also varied $k$ from 2 to 10.
Even for the GP, for which the choice of representation had not changed, the coefficient increased from 0.040 to 0.153.
We cannot, therefore, attribute the reversal in the ranking of the two approaches solely to the choice of representation used to define the clusters.

To separate the two effects, we repeated the comparison keeping the number of clusters fixed at 10 and changing only the representation used to define them.
Since the common partition of LOCO-s was obtained using all 132 Magpie features, we applied the $k$-means algorithm in both cases to the first 10 principal components of the representation in question.
To test the two approaches on the same compounds for a given partition, we fitted the GP to the Magpie features with the compounds withheld according to the clusters obtained using MACE.
Conversely, we identified the nearest neighbors using MACE with the compounds withheld according to the clusters obtained using Magpie.

For the critical temperatures of the GP-Tc compounds, the median rank correlation coefficients for the nearest-neighbor approximation using MACE and for the GP using Magpie were 0.281 and 0.208, respectively, with the clusters defined using Magpie, compared to 0.234 and 0.080 with the clusters defined using MACE.
One of the 10 clusters obtained using MACE was excluded on account of the restrictions on the sizes of the training and test sets.
In this particular case, the nearest-neighbor approximation thus yielded the higher rank correlation irrespective of the representation used to define the clusters.
The reversal noted above can therefore be attributed to the variation of $k$.

With the common partition (LOCO-s), the nearest-neighbor approximation using MACE yielded a higher rank correlation than the GP using Magpie in 12 of the 24 combinations of dataset and property.
Using Magpie also to identify the nearest neighbor reduced this number to 4.
When the 10 clusters were instead obtained from the first 10 principal components of a single representation, the nearest-neighbor approximation using MACE yielded the higher rank correlation in 15 of the 24 cases with the clusters defined using Magpie and in only 2 with the clusters defined using MACE.
Under LOCO-o, the nearest-neighbor approximation using MACE yielded a higher rank correlation than the GP using Magpie in only 3 cases.
Of the five representations, Magpie yielded the highest rank correlation in 5 of the 24 cases under LOCO-o.

\paragraph{Additional comparisons.}
We compared our predictions of $T_\mathrm{c}$ with those of the GP-Tc model, first for the 4\,039 compounds for which we could assign a unit cell (Table~\ref{tab:si_C_icsd}) and then for all 4\,325 entries (Table~\ref{tab:si_C_full}).
The best value in a column is indicated in bold.
Because of the computational cost of fitting the MTGP, we omitted this model from the leave-one-cluster-out calculations in both tables (Section~\ref{sec:gptc}).

Tables~\ref{tab:si_variance}--\ref{tab:si_calibration} give the fraction of the variance retained upon dimensionality reduction, the effect of standardizing the Magpie features, the computing times and the coverage of the predictive intervals, respectively.
In Tables~\ref{tab:si_gp_ard_10} and~\ref{tab:si_gp_ard_50} we compare the results obtained with the two GP kernels and in Table~\ref{tab:si_random} we give the results obtained by selecting the materials at random.
Table~\ref{tab:si_batch_tests} summarizes the comparisons of the batch selection procedures for the 12 datasets and the 60 combinations of dataset and representation.

\subsection{Statistical comparisons of hypervolume regret}
\label{sec:si_comparisons}

In comparing two batch selection procedures, we wished to establish whether the advantage of one over the other in solving a particular materials design problem extended to the remaining 11 problems.
For the JARVIS dielectric dataset, even the sign of the difference in mean regret depended on how we represented the materials (Table~\ref{tab:si_B_first}).
With the first 10 principal components of the Magpie features, the mean regret after 50 iterations decreased from 5.1 to 2.4\,\% upon going from the selection of all ten materials by the isotropic GP to the coordinated selection of two materials by each of the five models.
With the first 10 principal components of the UMA embedding, it increased from 1.8 to 2.3\,\%.

\paragraph{Comparisons averaged over the five representations.}
Since we were selecting from the same set of dielectrics and had initiated the searches with the same 10 sets of 20 materials, it would have been inappropriate to regard the five differences in mean regret as independent observations.
Denoting by $\overline{R}_{ij}^{\,A}$ the regret after 50 iterations with procedure $A$ for dataset $i$ and representation $j$, averaged over the 10 initial sets, we calculated
\[
\Delta_i=\frac{1}{5}\sum_{j=1}^{5}
\left(\overline{R}_{ij}^{\,A}-\overline{R}_{ij}^{\,B}\right).
\]
We thus obtained 12 paired differences, one per dataset, with $\Delta_i<0$ favoring $A$ over $B$.

For batches of ten materials we compared coordinated batch selection with independent batch selection and with the selection of all ten materials by the GP, TabPFN-3.5 or EpICL alone (Table~\ref{tab:si_batch_tests}).
We also compared TabPFN-3.5 and EpICL separately with the GP, repeating these two comparisons for batches of three materials.
With 10 and 50 principal components, this gave rise to 16 tests.

\paragraph{Choice of both surrogate model and representation.}
In comparing EpICL using the MACE-MP-0 embedding with the isotropic GP using the Magpie features, we were also changing the representation of the materials.
We thus took the difference in mean regret directly for each dataset, without averaging over representations.
We compared all six combinations of TabPFN-3.5 and EpICL with the embeddings of MACE-MP-0, ORB v3 and UMA to the isotropic GP using Magpie.
In these 24 tests we cannot attribute a difference in regret to either choice alone.

\begin{center}
\small
\begin{tabular}{@{}p{0.49\linewidth}crr@{}}
\toprule
Comparison & Batch size $q$ & Tests for each $d$ & Total tests \\
\midrule
Batch selection procedures (Table~\ref{tab:si_batch_tests}) & 10 & 6 & 12 \\
TabPFN-3.5 or EpICL vs. the isotropic GP & 3 & 2 & 4 \\
Six model and embedding combinations vs. the isotropic GP using Magpie & 3 and 5 & $6\times 2$ & 24 \\
\midrule
Total & & 20 & 40 \\
\bottomrule
\end{tabular}

$d$ denotes the number of principal components retained ($d=10$ or 50).
\end{center}

\paragraph{Statistical significance of the differences in regret.}
We applied the two-sided Wilcoxon signed-rank test~\cite{wilcoxon1945individual} to the 12 paired differences, using Pratt's convention for zero differences~\cite{pratt1959remarks} and calculating exact $p$-values whenever possible.
To control the probability of rejecting at least one true null hypothesis in the course of the 40 tests, we applied Holm's procedure~\cite{holm1979simple} to all 40 $p$-values as a single family.
The unadjusted and adjusted values of $p$ for the 40 comparisons are given in Table~\ref{tab:si_family_tests}.

With 10 principal components, coordinated batch selection yielded a lower mean regret than the GP alone in 41 of the 60 combinations of dataset and representation (Table~\ref{tab:si_batch_tests}).
Upon averaging over representations, the mean regret was lower in 9 of the 12 datasets, higher in 2 and tied in the remaining dataset.
The adjusted $p$-value of 0.21 depends on the signed ranks of the 12 differences and cannot be inferred from these counts alone.
For the purposes of the counts, two means differing by less than 0.05 percentage points prior to rounding were considered tied, even if their difference was nonzero.
The 12 differences entered the test as calculated, without rounding, and Pratt's convention applied only to differences that were exactly zero.
For individual runs initiated with the same materials, a tie required identical final hypervolumes.

\paragraph{Comparisons within a dataset.}
The tests described above address the consistency of a difference in mean regret over the 12 datasets.
To determine whether, for a given dataset, the 10 initial sets of materials were sufficient to distinguish two combinations of surrogate model and representation, we applied the same test to the 10 differences in regret between calculations initiated with the same 20 materials.
For batches of three materials, we compared each of the remaining 24 combinations in turn with the combination yielding the lowest mean regret after 50 iterations (Table~\ref{tab:si_within_dataset}).
Since we were interested in identifying the combinations that could not be distinguished from the latter, we did not correct for multiple comparisons. Such a correction can only increase their number.
In the same manner, we compared the combination yielding the lowest mean regret with the two combinations that best reproduced the ranking of the materials according to either property of a given dataset (Section~3.1 of the main text).
These tests were not included in the 40 comparisons considered above.

It is worth pointing out that the statistical significance of the difference in regret obtained with two optimization procedures gives us little indication of the practical importance of this difference.
In fact, of all the materials constituting the Pareto front, the one whose inclusion results in the smallest increase in hypervolume may well be the one of greatest interest to us for a particular application.

\input{tables_si/one_surrogate}
\clearpage
\input{tables_si/batches}
\clearpage
\input{tables_si/gptc}
\clearpage
\input{tables_si/regression}

\paragraph{Principal component analysis.}
For the 12 datasets considered in this work, the first 10 principal components accounted, on average, for 98.0 and 53.9\,\% of the variance of the UMA and ORB embeddings, respectively (Table~\ref{tab:si_variance}).
The difference was particularly pronounced in the case of the MP strong and ductile dataset.
While 10 principal components were sufficient to account for 97.1\,\% of the variance of the UMA embedding, in the case of ORB we were able to account for only 39.5\,\% of the variance with 10 principal components and 71.2\,\% with 50.
Even when we used the same set of features to describe the same materials, the fraction of the variance accounted for by the first 10 principal components depended on how we scaled the features.
For these same materials, we obtained values of 99.9 and 70.8\,\% using the Magpie features before and after standardization, respectively.
\input{tables_si/variance}
\paragraph{Standardization of the Magpie features.}
For the MP strong and ductile dataset, we were thus able to account for essentially all of the variance of the unstandardized Magpie features with only 10 principal components.
To ascertain whether we would have been able to obtain a lower hypervolume regret had we used these features, we repeated the optimization without first standardizing the Magpie features.
We did this for all 12 datasets, selecting three materials at a time (Table~\ref{tab:si_magpie_z}).
In the case of EpICL, the mean hypervolume regret for the MP strong and ductile dataset decreased from 7.0 to 5.1\,\% upon standardization of the features.
The opposite was the case for the remaining four surrogate models, the largest increase in mean regret, from 9.2 to 17.4\,\%, corresponding to XGBoost.

With EpICL, we obtained a lower mean regret upon standardization of the Magpie features in 9 of the 12 datasets when we retained the first 10 principal components.
Averaged over all 12 datasets, the decrease amounted to 2.1 percentage points.
When we extended the comparison to all five surrogate models, we obtained a lower mean regret with the standardized features in 38 of the 60 combinations of dataset and surrogate model.
Interestingly, we obtained the same count when we increased the number of principal components from 10 to 50.
Of the 38 combinations for which standardization resulted in a decrease in the mean regret with 10 principal components, only 25 exhibited a decrease with 50.

With 10 principal components, one of the three interatomic potential embeddings yielded the lowest mean regret of the five representations in 48 of the 60 cases prior to standardization of the Magpie features and in 41 after standardization.
With 50 principal components, the corresponding number was 51 in both cases.
\input{tables_si/magpie_z}

\paragraph{Computing time.}
In selecting ten materials at a time, we used either a single surrogate model to select all ten materials or five surrogate models to select two materials each.
For batches of ten materials and 50 principal components, we used the same type of GPU (H200) in all cases (Table~\ref{tab:si_run_time}).
When we used the GP, TabPFN-3.5 or EpICL to select all ten materials, the median times required to complete the 50 iterations of the optimization were 510, 584 and 547\,s, respectively.
When we used all five models, the corresponding times were 1\,455 and 1\,423\,s, depending on whether we coordinated the selection of the materials or allowed the models to select them independently.
In this case, therefore, the additional time required to use all five surrogate models was considerably larger than the difference in computing time between the two procedures used to select the materials.

In practice, whether the additional computational expense associated with the use of several surrogate models is warranted will depend, in part, on the time and resources required to evaluate the properties of the materials selected at a given iteration.
\input{tables_si/run_time}

\paragraph{Reproducibility of the selection of materials on different GPUs.}
In order to establish whether the choice of GPU had any influence on the selection of the materials, we repeated 15 of the BO calculations on a different type of GPU.
In one instance, the materials selected differed within the first two iterations.
It is worth pointing out that, once a different material has been selected and its properties evaluated, a comparison of the materials selected at subsequent iterations is complicated by the fact that the information available to the surrogate model is no longer the same in the two calculations.

Although the same 20 materials were used to initiate the two searches in a given comparison, the two calculations were not always carried out on the same type of GPU.
For a given batch size and number of principal components, the 10 initial sets of materials, five representations and 12 datasets gave rise to 600 pairs of calculations.
For batches of ten materials and 10 principal components, only 8 of the 600 comparisons of coordinated and independent batch selection involved a change in the type of GPU.
The corresponding number was also 8 when the GP alone was used as the basis for comparison with coordinated batch selection.
For either TabPFN-3.5 or EpICL alone, however, this number increased to 308, irrespective of whether the comparison was made with coordinated batch selection or with the GP alone.

For batches of five materials and 10 principal components, most of the comparisons of either foundation model with the GP involved different types of GPUs.
With 50 principal components, both calculations of a pair were carried out on the same type of GPU in all the comparisons described above and in Table~\ref{tab:si_batch_tests}.
This was also the case in comparing either foundation model with the GP for batches of three materials, irrespective of the number of principal components retained.

\paragraph{Predictive intervals.}
The uncertainty associated with the result of a measurement of a property of a material is, in general, different from that associated with our lack of knowledge of the dependence of this property on the composition and structure of the material.
An increase in the number of materials for which the property has been measured may well result in a decrease in the latter without affecting the reproducibility of the measurement itself.
It is this epistemic contribution to the uncertainty that is of particular interest in BO, as it provides an indication of the possibility of finding, in a region of the design space that has yet to be explored, a combination of properties that improves upon those already attained.

For EpICL, only the estimated epistemic contribution to the predictive variance was used in the calculation of the acquisition function.
In the case of the GP and the MTGP, the variance was that of the latent function and thus excluded the contribution of the noise estimated in fitting the model.
For XGBoost and TabPFN-3.5, the standard deviation was estimated as half the difference between the 0.84 and 0.16 quantiles of the predictive distribution.
As indicated in the main text, it is not possible to ascertain from this difference alone what fraction of the uncertainty is epistemic.

For the materials excluded from the training set, we determined the fraction of the reported values of a given property that fell within the central 95\,\% interval of the normal distribution obtained using the mean and variance employed in the optimization (Table~\ref{tab:si_calibration}).
For EpICL, the median of the fractions so obtained was 0.90 when 170 materials were selected at random for training and 0.92 when all the materials belonging to a given cluster were excluded from training.
Even an exact estimate of the epistemic component of the variance would not, in general, result in 95\,\% of the observed values falling within an interval calculated using this component alone.
A similar consideration applies to the GP and the MTGP.
The proximity of the fractions in Table~\ref{tab:si_calibration} to 0.95 is thus of limited use in establishing which of the five models provides the better estimate of the epistemic uncertainty.

\input{tables_si/calibration}

\paragraph{Influence of the assumption of isotropy of the GP kernel.}
The first principal component of a representation of a material accounts for a larger fraction of the variance of the features than does the fiftieth. It does not follow that the first component is of greater relevance than the fiftieth in predicting a property of interest.
There is, however, no reason to assume \emph{a priori} that the property in question should be equally sensitive to a change in either component.
As discussed in the main text, once the scores have been scaled to the interval $[0,1]$, two materials differing only in the first score have the same covariance under the isotropic kernel as two materials differing by the same amount only in the fiftieth.

To assess the consequences of this assumption, we repeated the optimization for batches of three materials allowing for a different length scale along each of the principal components (Tables~\ref{tab:si_gp_ard_10} and~\ref{tab:si_gp_ard_50}).
In the search for solar absorbers in the JARVIS database using the first 10 principal components of the MACE embedding, this modification resulted in a decrease in the mean hypervolume regret from 3.6 to 1.6\,\%.
Had the comparison been restricted to the search for dielectrics in the same database, the opposite conclusion would have been reached.
For this choice of representation and number of principal components, the mean regret increased from 5.8 to 7.4\,\%.
Although the specification of the GP was otherwise unchanged, different types of GPUs were used in 1\,100 of the 1\,200 pairs of calculations.

In assessing the effect of increasing the number of principal components, it is useful to distinguish between the effect of including additional components and that of allowing for differences in their relative importance.
Of the 60 combinations of dataset and representation, increasing the number of principal components from 10 to 50 resulted in a decrease in mean regret in 31 cases for the isotropic GP and in 36 for the GP with a separate length scale for each component.
The results obtained upon changing the kernel for a fixed number of principal components are summarized below. As in Section~\ref{sec:si_comparisons}, differences in mean regret of less than 0.05 percentage points in absolute value prior to rounding were considered ties for the purpose of these counts.
\begin{center}
\small
\begin{tabular}{@{}lccc@{}}
\toprule
 & \multicolumn{3}{c}{Change in mean regret}\\
\cmidrule(l){2-4}
Principal components & Lower & Higher & Tied \\
\midrule
\multicolumn{4}{@{}l}{\emph{60 combinations of dataset and representation}}\\
10 & 25 & 31 & 4 \\
50 & 34 & 23 & 3 \\
\addlinespace
\multicolumn{4}{@{}l}{\emph{12 datasets, after averaging over the five representations}}\\
10 & 6 & 6 & 0 \\
50 & 7 & 5 & 0 \\
\bottomrule
\end{tabular}
\end{center}

Of more direct relevance to the present work is the extent to which the advantage of using a foundation model in lieu of the GP depended on the assumption of isotropy.
Upon averaging over the five representations, the mean regret obtained with EpICL was lower than that obtained with the GP in 11 of the 12 datasets even after this assumption was relaxed.
This was the case for both choices of the number of principal components.
For TabPFN-3.5 the corresponding numbers were 8 and 10.
When the comparison was made separately for a given representation, EpICL yielded a lower mean regret than the GP in 43 of the 60 cases with 10 principal components and in 50 cases with 50 principal components.
For TabPFN-3.5 the corresponding numbers were 37 and 44.

In going from the GP using the Magpie features to EpICL using the MACE embedding (Table~3 of the main text), we changed both the surrogate model and the representation of the materials.
Upon allowing the length scale of the GP to vary from one principal component of the Magpie features to another, EpICL in conjunction with MACE yielded a lower mean regret in 9 of the 12 datasets with 10 principal components and in all 12 with 50.
Over the six combinations of foundation model and embedding considered in Table~3, the corresponding numbers ranged from 8 to 10 and from 9 to 12, respectively.

\paragraph{Comparison with random selection.}
In the search for superconductors in the 3DSC dataset, the lowest mean hypervolume regret obtained after 50 iterations of BO with batches of three materials and 10 principal components was 29.8\,\% (XGBoost in conjunction with the ORB embedding, Table~\ref{tab:si_A07}).
Increasing the number of materials selected at a time from three to five, without changing either the surrogate model or the representation of the materials, resulted in a decrease in the mean regret to 28.2\,\%.
In arriving at the latter value, however, it was necessary to evaluate the properties of 100 additional materials.

Of interest in this case is the extent to which the additional evaluations would have resulted in a decrease in regret had the materials been selected at random.
Starting with the 20 materials used to initiate the optimization, we obtained a mean regret of 40.5\,\% upon selecting an additional 150 materials at random, compared to 31.1\,\% upon selecting 250 (Table~\ref{tab:si_random}).
Thus, although a lower mean regret was obtained with the larger batch, the improvement over random selection in this case was greater for the smaller batch.
Using the rounded values reported in Tables~\ref{tab:si_A07} and~\ref{tab:si_random} and comparing searches involving the same number of evaluations, we obtained improvements of 10.7 percentage points for batches of three materials and only 2.9 for batches of five.
The smaller batch was favored, however, in only 10 of the 25 combinations of surrogate model and representation.
Upon increasing the batch size from three to five, the mean regret obtained with EpICL and the MACE embedding decreased, for example, from 53.8 to 12.6\,\%, while the corresponding decrease for random selection was from 40.5 to 31.1\,\%.

Even for batches of three materials, the improvement over random selection depended considerably on the number of principal components retained.
Upon including an additional 40 principal components of the ORB embedding, the mean regret obtained with XGBoost increased from 29.8 to 56.1\,\%.
Of the 25 combinations of surrogate model and representation, five yielded a lower mean regret than random selection with 10 principal components.
With 50 principal components, this was the case only for EpICL in conjunction with the MACE embedding (38.3\,\%).

In both the 3DSC and GP-Tc datasets we sought to maximize the measured superconducting critical temperature while minimizing the cost of the raw materials. The extent to which we were able to improve upon random selection, however, differed considerably in the two cases.
For the GP-Tc superconductor dataset, 19 and 22 of the 25 combinations yielded a lower mean regret than random selection with 10 and 50 principal components, respectively.
For the remaining 10 datasets, all 25 combinations improved upon random selection with 10 principal components.
With 50 principal components, this was the case in 9 of these datasets, the exception being the JARVIS thermoelectric dataset for which 24 of the 25 combinations improved upon random selection.

For batches of five materials, all 25 combinations yielded a lower mean regret than random selection in 10 of the 12 datasets for both choices of the number of principal components.
For batches of ten materials, coordinated batch selection resulted in a lower mean regret than random selection for all five representations in all 12 datasets with 10 principal components and in 11 with 50.
When all ten materials were selected by the GP, the corresponding number was 10 in both cases.
\begin{landscape}
\input{tables_si/references}
\end{landscape}

\input{tables_si/batch_tests}
\input{tables_si/family_tests}
\input{tables_si/within_dataset}

\section{Multi-task use of the foundation models}
\label{sec:si_multitask}

\paragraph{Availability of the auxiliary property.}
In the preliminary calculations described below, we assumed that both properties were known for exactly the same set of materials.
For the JARVIS dielectric dataset, this implied that knowledge of the dielectric constant was restricted to those compounds for which the band gap had already been determined.
For a compound for which neither property was known, the dielectric constant was first estimated and this estimate was, in turn, used as an additional input in the prediction of the band gap.

It is worth pointing out that the dielectric constant so estimated is itself a function of the representation of the compound.
Thus, if two compounds having different band gaps happen to be indistinguishable on the basis of this representation, the inclusion of the predicted value of the dielectric constant as an additional input to the second model will not distinguish them either.
Had the dielectric constants of the two compounds been determined independently, it might well have been possible to distinguish between them on the basis of this additional information.

To assess the consequences of having to estimate the auxiliary property, we repeated the prediction of the target property using the actual value of the auxiliary property for the materials in the test set. In both calculations the two properties were known for the same 50 or 170 training materials.
The six datasets considered were JARVIS dielectric, JARVIS stiff and light, JARVIS superconductor, MP strong and ductile, OQMD stable wide-gap and AFLOW thermal.
With either property taken in turn as the target, this gave rise to 24 comparisons for a given foundation model.
For these calculations we used the first 10 principal components of the ORB embedding and three random seeds.

If the value of the auxiliary property was known for the material whose target property was to be predicted, a decrease of more than 1\,\% in the mean absolute error (MAE) relative to that of the single-task model was obtained in 20 of the 24 cases for TabPFN-3.5 and in 18 for EpICL.
If this value had to be estimated, however, a decrease in the MAE of more than 1\,\% was about as frequent as an increase of more than 1\,\%.

Of particular interest to us was the possibility of improving the prediction of the band gap of a compound for which \emph{neither} property was known by making use of the dielectric constants of \emph{other} compounds for which the band gaps had yet to be determined.
To this end, we assumed that both properties were known for 30 or 50 materials and that the auxiliary property alone was known for an additional 200 or 500. For the JARVIS superconductor dataset, only the calculations involving 200 additional materials were carried out.

For comparison, we also fitted a single model to the data for both properties. In this case, the two sets of observations were combined in a single table (stacked table) and an additional input was used to identify the property to which a given observation corresponded.

\begin{center}
\small
\begin{tabular}{@{}llrrrr@{}}
\toprule
 & & \multicolumn{2}{c}{TabPFN-3.5} & \multicolumn{2}{c}{EpICL}\\
\cmidrule(lr){3-4}\cmidrule(l){5-6}
Auxiliary property known for & Model & Lower MAE & Higher MAE & Lower MAE & Higher MAE\\
\midrule
Same materials (24 cases) & Chain & 3 & 3 & 7 & 8\\
 & Stacked table & 0 & 23 & 2 & 18\\
\addlinespace
Additional materials (44 cases) & Chain & 37 & 1 & 34 & 2\\
 & Stacked table & 13 & 26 & 17 & 23\\
\bottomrule
\end{tabular}
\end{center}
\noindent In both sets of calculations the auxiliary property was unknown for the materials in the test set. The counts refer to changes in the MAE of more than 1\,\% relative to the corresponding single-task model.

Thus, even though the value of the auxiliary property had to be estimated for the material of interest, a decrease in the MAE was obtained in 37 of the 44 cases for TabPFN-3.5 and in 34 for EpICL.
It was on the basis of these preliminary results that the chain was selected for the remainder of this work.

\paragraph{Influence of the correlation between the two properties.}
For the JARVIS dielectric dataset, the first set of columns in Table~\ref{tab:si_mt_reg_epicl} corresponds to the case in which the band gaps of 30 compounds and the dielectric constants of these and 200 additional compounds were known.
The Spearman rank correlation coefficient between the values of the band gap predicted by EpICL using the representation of the compound alone and those reported in the database was 0.625.
Upon using the 230 values of the dielectric constant to estimate this property for the compounds in the test set and incorporating these estimates in the prediction of the band gap, the rank correlation coefficient increased to 0.758.
Had the dielectric constants of the compounds in the test set been known, the corresponding value would have been 0.864.

The decreases in the MAE relative to that of the single-task model amounted to 20.0 and 35.6\,\%, respectively.
Of particular interest is the first of these two values, since the entire decrease in the error was obtained without knowledge of either property of the compound in question and without increasing the number of compounds for which the band gap was known.

\begin{figure}[H]
\centering
\includegraphics[width=0.9\linewidth]{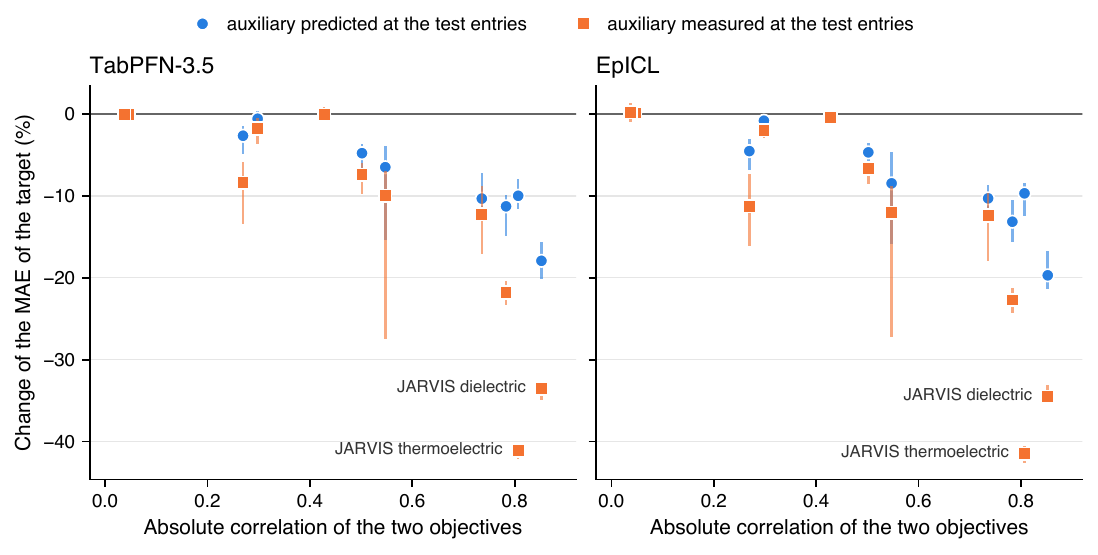}
\caption{Percentage change in the MAE in the prediction of the target property relative to the single-task model as a function of the absolute value of the Spearman rank correlation coefficient between the two properties. Circles and squares correspond to the use of the predicted and known values of the auxiliary property, respectively, for the materials in the test set. For a given dataset the symbols indicate the median and the bars the first and third quartiles over the two choices of target property, five representations and four combinations of training set sizes (two for the JARVIS superconductor dataset). The results for a given combination were averaged over 10 random seeds.}
\label{fig:si_mt_regression}
\end{figure}

The extent to which a decrease in the error of this magnitude can be expected depends, among other things, on the degree of correlation between the two properties.
In assessing this dependence (Fig.~\ref{fig:si_mt_regression}), it is important to distinguish between the number of datasets and the number of comparisons made for a given dataset.
For either choice of target property there were five representations and four choices of training set sizes, since both properties were known for 30 or 50 materials and the auxiliary property alone for an additional 200 or 500.
This gave rise to 40 comparisons for a given dataset.
For the JARVIS superconductor dataset, only 200 additional materials were considered, reducing the number of comparisons to 20.
Thus, although the number of comparisons for a given foundation model amounted to $11\times 2\times 5\times 4+2\times 5\times 2=460$, there were only 12 values of the rank correlation coefficient, $\rho$, between the two properties.

\begin{center}
\small
\begin{tabular}{@{}lrrrrr@{}}
\toprule
 & & \multicolumn{2}{c}{TabPFN-3.5} & \multicolumn{2}{c}{EpICL}\\
\cmidrule(lr){3-4}\cmidrule(l){5-6}
Absolute rank correlation & Cases & Lower MAE & Higher MAE & Lower MAE & Higher MAE\\
\midrule
$|\rho|\geq 0.5$ & 240 & 240 & 0 & 240 & 0\\
$0.1\leq|\rho|<0.5$ & 120 & 56 & 5 & 66 & 4\\
$|\rho|<0.1$ & 100 & 2 & 2 & 12 & 10\\
\midrule
Total & 460 & 298 & 7 & 318 & 14\\
\bottomrule
\end{tabular}
\end{center}

\noindent The counts refer to changes in MAE of more than 1\,\% relative to the single-task model when the auxiliary property was predicted for the materials in the test set. The results for two choices of training set sizes are given in Tables~\ref{tab:si_mt_reg_tabpfn} and~\ref{tab:si_mt_reg_epicl}.

For the six datasets for which the absolute value of the rank correlation coefficient was at least 0.5, a decrease in the MAE was obtained irrespective of which of the two properties was to be predicted, how the materials were represented or how many materials were used for training.
For the three datasets for which $0.1\leq|\rho|<0.5$, this was the case in approximately half of the comparisons.
For the remaining three datasets ($|\rho|<0.1$), an increase in the MAE was almost as frequent as a decrease.
In fact, for TabPFN-3.5, in 96 of the 100 comparisons the change in the MAE did not exceed 1\,\% in either direction.
When the auxiliary property was known for the materials in the test set, the MAE decreased by more than 1\,\% in 315 of the 460 cases for TabPFN-3.5 and in 331 for EpICL, increasing by more than 1\,\% in 8 and 23 cases, respectively.

\paragraph{Comparison with the multi-task GP.}
In comparing two approaches to the prediction of the band gap, it is important to establish how much of the difference in predictive accuracy can be attributed to the use made of the information on the dielectric constant.
The rank correlation coefficient obtained with the MTGP in the example discussed above was 0.592.
Even in the absence of any information on the dielectric constant, the corresponding value obtained with EpICL was already higher (0.625).
Thus, the increase from 0.625 to 0.758 is a measure of the improvement resulting from the inclusion of the predicted dielectric constant as an additional input to EpICL.
The difference between 0.592 and 0.758, on the other hand, includes the effect of changing the surrogate model itself.

Over the 460 comparisons, the rank correlation coefficient obtained using the chain exceeded that of the MTGP by more than 0.01 in 449 cases for TabPFN-3.5 and in 445 for EpICL when the auxiliary property was itself predicted.
The reverse was observed in 3 and 4 cases, respectively.
When the auxiliary property was known for the materials in the test set, the corresponding numbers of cases favoring the chain were 447 and 444.
In comparing the single-task foundation models with the GP fitted to the target property alone, however, the numbers were already 419 and 406.

For the six datasets for which $|\rho|\geq 0.5$, the correlation between the objectives, expressed in the form used in the optimization, was negative.
This is of some consequence since the particular implementation of the MTGP used in this work does not allow for negative values of the covariance between tasks.

In assessing the reproducibility of this comparison, it is worth noting that the task covariance was initialized at random and that the seed used in this initialization was not fixed.
Upon repeating the calculations for one combination of dataset and representation, the rank correlation coefficient averaged over the seeds used in selecting the training sets changed by at most 0.03.
For comparison, the median difference between the coefficients obtained with the chain using the predicted auxiliary property and the MTGP was 0.11 over the 460 cases.
The counts involving the MTGP should thus be regarded as approximate.

\paragraph{Selection of materials.}
In the regression calculations, the only use made of the dielectric constant was in the prediction of the band gap.
In the search for dielectrics, however, the dielectric constant is itself one of the properties to be maximized.
Thus, even if knowledge of the dielectric constant of a compound contributed very little to improving the estimate of its band gap, this information could be of considerable consequence in deciding whether to evaluate the compound.

For this reason, whenever the dielectric constant of a candidate compound was known, its value was used in calculating the expected hypervolume improvement and the uncertainty associated with this value was set to zero in both the single-task and the multi-task calculations.
In both instances, all the available dielectric constants were used to fit the model for this property.
The only difference between the two calculations was the use made of the dielectric constant in the prediction of the band gap.

For all 12 datasets, both properties were initially known for 20 materials and the auxiliary property alone for an additional 200.
The expected hypervolume improvement was estimated using 32 joint samples of the two properties.
The three materials comprising a batch were selected in succession, the predicted means of the two properties of the material just selected being added to the Pareto front prior to the selection of the next material.

For the JARVIS dielectric dataset, the mean hypervolume regret obtained after 10 iterations of BO using EpICL and the first 10 principal components of the ORB embedding decreased from 27.1 to 15.2\,\% upon including the dielectric constant as an additional input in the prediction of the band gap (Table~\ref{tab:si_mt_bo_epicl}).
At this point in the search the band gaps of only 50 compounds were known, i.e., those of the 20 compounds used to initiate the search and of the 30 selected in the course of the optimization.
By the time the band gaps of 170 compounds had been determined (50 iterations), the corresponding values of the mean regret were 7.7 and 6.1\,\%.

In Tables~\ref{tab:si_mt_bo_tabpfn} and~\ref{tab:si_mt_bo_epicl}, the results obtained upon interchanging the roles of the two properties are given separately.
For the purpose of comparing the two approaches over the 12 datasets, the regret was averaged over both choices of target property and the 10 initial sets of materials.
The mean regret obtained with the single-task models was then subtracted from that obtained with the chain, so that a negative difference is indicative of an improvement upon using the chain.

\begin{center}
\small
\begin{tabular}{@{}lrrrrr@{}}
\toprule
 & & \multicolumn{2}{c}{Difference (percentage points)} & \multicolumn{2}{c}{Regret with the chain}\\
\cmidrule(lr){3-4}\cmidrule(l){5-6}
Model & Iteration & Mean & Median & Lower & Higher\\
\midrule
TabPFN-3.5 & 10 & $-1.2$ & $-0.6$ & 133 & 87\\
 & 20 & $-1.3$ & $-1.0$ & 137 & 77\\
 & 30 & $-0.7$ & $-0.3$ & 131 & 85\\
 & 50 & $+0.1$ & $-0.2$ & 107 & 98\\
\addlinespace
EpICL & 10 & $-2.4$ & $-1.7$ & 145 & 68\\
 & 20 & $-2.3$ & $-1.5$ & 146 & 71\\
 & 30 & $-1.9$ & $-2.3$ & 136 & 77\\
 & 50 & $-1.1$ & $-0.6$ & 129 & 79\\
\bottomrule
\end{tabular}
\end{center}

\noindent The mean and median refer to the 12 differences in mean regret. The last two columns give the number of the 240 pairs of calculations (12 datasets, two choices of target property and 10 initial sets) in which the regret obtained with the chain was lower or higher.

For EpICL, the mean regret obtained with the chain was higher in only one of the 12 datasets after 10, 20 and 30 iterations and in four after 50 iterations.
For TabPFN-3.5, the mean regret was lower in 6, 10, 10 and 6 datasets and higher in 5, 2, 1 and 5, respectively.

When the two choices of target property were considered separately, the chain yielded a lower mean regret after 50 iterations in 13 of the 24 cases for EpICL and in 11 for TabPFN-3.5.
The corresponding numbers of cases in which the regret was higher were 7 and 9, respectively.
For both models the absolute difference in mean regret was less than 0.05 percentage points in the remaining 4 cases.

In the case of TabPFN-3.5, even the sign of the difference in regret after 50 iterations depended on whether the mean ($+0.1$ percentage points) or the median ($-0.2$ percentage points) of the 12 differences was used.
In interpreting this result it is useful to examine the contribution of the 3DSC superconductor dataset, for which the regrets were the largest and the two objectives were essentially uncorrelated.
For this dataset alone the use of the chain resulted in an increase in mean regret of 5.3 percentage points for TabPFN-3.5 and a decrease of 5.2 percentage points for EpICL.
Both differences were of the order of one standard error of the paired differences.

In practice, the number of materials for which it is possible to determine the target property may be considerably smaller than that for which the auxiliary property is already known.
Had we been able to determine the band gaps of only 30 additional compounds in the search for dielectrics, the decrease in mean regret of interest to us would have been 11.9 percentage points (Table~\ref{tab:si_mt_bo_epicl}). An assessment of the utility of the additional information based on the decrease of 1.6 percentage points obtained after evaluating 150 additional compounds would have given little indication of the extent to which this information had been useful early in the search.
\begin{landscape}
\input{tables_si/multitask}
\end{landscape}

\section{Representation of the superconductors in the GP-Tc dataset}
\label{sec:si_gptc}

In describing a compound of nominal composition $\mathrm{A}_{1-x}\mathrm{B}_{x}\mathrm{C}$ by means of the Magpie features, the concentration of the dopant B enters explicitly into the calculation of the mean values of the elemental properties.
If $p_i$ is the value of one such property for element $i$, the corresponding mean is given by
\[
\overline{p}(x)=\frac{(1-x)p_\mathrm{A}+xp_\mathrm{B}+p_\mathrm{C}}{2}.
\]
Provided $p_\mathrm{A}\ne p_\mathrm{B}$, this particular feature is thus a linear function of $x$ with a nonzero slope.

In the case of a compound obtained by artificial doping in 3DSC, it was the unit cell of the parent compound that was used in this work to calculate the interatomic potential embeddings (Section~\ref{sec:si_flow}).
In the above example, this would be equivalent to using the structure of AC to represent $\mathrm{A}_{1-x}\mathrm{B}_{x}\mathrm{C}$ irrespective of the value of $x$.
Under these circumstances, even if the superconducting critical temperature, $T_\mathrm{c}$, were a strong function of $x$, it would be impossible to reproduce this dependence on the basis of the embedding alone.

Of the 4\,051 entries in the GP-Tc dataset for which we were able to read an ICSD file, 3\,123 corresponded to compounds obtained by artificial doping in 3DSC.
The graphlet histograms published by Lesser et al.~\cite{lesser2025gptc} corresponded to the doped structures.
In such instances, a comparison of the predictions obtained using the graphlet histograms with those obtained using the embeddings thus involves a change in the composition of the compound being represented.

\subsection{Comparison with the GP-Tc model of Lesser et al.}
\label{sec:gptc}

Of the 4\,325 compounds in the table of Lesser et al., 3\,460 were used by the authors in fitting the GP-Tc model and 865 in assessing the accuracy of its predictions.
The information contained in this table is sufficient to repeat the calculations of Lesser et al.\ and to calculate the Magpie features, but is insufficient to calculate the interatomic potential embeddings.
Of the 4\,039 compounds to which we were able to assign a unit cell, 3\,230 belonged to the original training set and the remaining 809 to the test set.
In restricting the comparison to these compounds we retained the original assignment of a compound to either set.
The results obtained using the 4\,039 and 4\,325 compounds are given in Tables~\ref{tab:si_C_icsd} and~\ref{tab:si_C_full}, respectively.

\paragraph{Reproduction of the results of Lesser et al.}
The two trained models made available by Lesser et al.\ differ in the number of graphlet histograms used to describe a compound.
In both instances the kernel of the exact GP is a function of the earth mover's distances between the corresponding histograms of two compounds and of the similarity of their environments as described by 11 site-symmetry features.
For the latter, an RBF kernel with a separate length scale for each feature is used.

Of the 66 histograms that vary from one compound to another, only 4 enter into the first model and 21 into the second.
Since the predictions of both models were also made available, it was possible to calculate \Rtwo{} directly from the values of $T_\mathrm{c}$ reported for the 865 compounds in the test set.
The results are compared below with those obtained upon repeating the calculations (Table~\ref{tab:si_C_full}).
\begin{center}
\small
\begin{tabular}{@{}lccc@{}}
\toprule
 & \multicolumn{3}{c}{Number of graphlet histograms}\\
\cmidrule(l){2-4}
Source of the predictions & 4 & 21 & 66\\
\midrule
\Rtwo{} calculated from the predictions supplied by Lesser et al. & 0.908 & 0.919 & --\\
\Rtwo{} obtained in this work & 0.911 & 0.920 & 0.931\\
\bottomrule
\end{tabular}
\end{center}

The differences in \Rtwo{} amounted to 0.003 and 0.001, respectively.
It is of interest that the value of \Rtwo{} reported in the paper by Lesser et al.\ (0.931) coincides with that obtained in this work upon including all 66 histograms.
The selection of the two subsets of histograms involved the use of the test set, a circumstance that favors the GP-Tc model in the comparison with the other models.

In repeating these calculations we retained the code, kernel and training parameters of Lesser et al.
The calculation of the earth mover's distance was based on a transcription of the corresponding routine in the POT library.
A random seed was specified for each fit and the versions of the libraries differed from those specified in the original implementation.

\paragraph{Comparison with the models used in the optimization.}
Although only the predictions of $T_\mathrm{c}$ were of interest in this comparison, the two objectives of the optimization were the maximization of $T_\mathrm{c}$ and the minimization of the cost of the raw materials.
Since we retained both objectives in fitting the surrogate models, the absence of prices for 72 of the 3\,460 compounds in the original training set reduced the number available for training to 3\,388.
The nearest neighbor of a compound in the test set was also identified among these 3\,388 compounds.
No such restriction was necessary in assessing the accuracy of the predictions of $T_\mathrm{c}$ and the original test set of 865 compounds was retained.

For the five surrogate models as well as the nearest-neighbor approximation, a compound was represented by its Magpie features, its graphlet histograms or a combination of the histograms and the 11 site-symmetry features.
For the 4\,039 compounds to which a unit cell could be assigned, the MACE, ORB and UMA embeddings were also used.
Only the training set was used in the standardization of the Magpie features and in the calculation of the first 10 principal components of a representation.

\paragraph{Exclusion of compounds of similar composition.}
In predicting $T_\mathrm{c}$ of $\mathrm{A}_{1-x}\mathrm{B}_{x}\mathrm{C}$ at a particular value of $x$, the availability of measurements at slightly different concentrations of B may be of considerable advantage.
In fact, the exclusion of a compound from the training set of Lesser et al.\ does not imply that other members of the same series of compounds have also been excluded.
To examine the effect of excluding compounds of similar composition, we partitioned the dataset into $k$ clusters using the standardized Magpie features ($k=2,\ldots,10$).
In predicting $T_\mathrm{c}$ for a compound belonging to a given cluster, the entire cluster was excluded from training.
The choice of compounds to be excluded was thus independent of the representation used to predict $T_\mathrm{c}$.

This procedure was applied to both the original dataset and the subset of 4\,039 compounds.
Of the two published sets of features, the one resulting in the higher value of \Rtwo{} (21 histograms and the 11 site-symmetry features) was used with the GP-Tc model.
The computational cost associated with fitting the MTGP every time a cluster was excluded precluded its inclusion in this comparison.

\subsection{Results}
\label{sec:res_gptc}

\paragraph{Original partition of the GP-Tc dataset.}
In the absence of a model for the dependence of $T_\mathrm{c}$ on composition, it is possible to assign to a compound the critical temperature of the compound most similar to it for which this property has been measured.
Using the distance between compounds in the space of the Magpie features as a measure of their similarity, this approximation resulted in a value of \Rtwo{} of 0.890 for the 809 compounds in the test set (Table~\ref{tab:si_gptc_selected}).
It is worth pointing out that the six values of \Rtwo{} obtained using either TabPFN-3.5 or EpICL in conjunction with any of the three interatomic potential embeddings fall within the rather narrow range of 0.889 to 0.893.

\input{tables_si/gptc_selection}

For both TabPFN-3.5 and EpICL the best agreement with experiment was obtained using the Magpie features (\Rtwo{} of 0.942 and 0.946, respectively).
With the graphlet histograms and the site-symmetry features the corresponding values were 0.917 and 0.925, within the range obtained with the GP-Tc model (0.917 to 0.932).
In fact, for EpICL a slightly higher value of \Rtwo{} (0.930) was obtained upon excluding the site-symmetry features (Table~\ref{tab:si_C_icsd}).

The extent to which the use of the parent structure accounts for the poorer agreement with experiment obtained with the embeddings cannot be established from this comparison.
To do so would require, for a given interatomic potential, a second set of calculations in which the change in composition associated with doping is explicitly taken into account in the construction of the unit cell.

The use of three different random seeds in fitting the GP-Tc model resulted in changes in \Rtwo{} of less than 0.0004.
With the exception of the MTGP, the values obtained with the remaining surrogate models did not change.
The nearest-neighbor approximation involved a single calculation.
Since the 809 compounds used to assess the accuracy of the predictions were the same in all three instances, the dispersion in the values of \Rtwo{} gives us no indication of the sensitivity of the results to the choice of these compounds.
The individual predictions were not retained and confidence intervals for the differences in \Rtwo{} of the order of 0.01 to 0.03 relative to the GP-Tc model are thus unavailable.

\paragraph{Influence of the choice of compounds included in the training set.}
For EpICL and the Magpie features the mean absolute error (MAE) in the prediction of $T_\mathrm{c}$ of the 809 compounds was 2.66\,K.
When the compounds belonging to a given cluster were excluded in turn from the training set, the corresponding error, averaged over the nine values of $k$, was 15.8\,K.
In arriving at the latter value, the critical temperature of each of the 4\,039 compounds had been predicted once for a given $k$ (Section~\ref{sec:gptc}).

In interpreting the values of \Rtwo{} reported in this work, it is important to specify which compounds entered into the calculation of the mean critical temperature.
In the regression calculations of Section~\ref{sec:si_tables} (Table~\ref{tab:si_E15}), \Rtwo{} was calculated separately for the compounds in a given cluster.
The reference value in this case was the mean critical temperature of the compounds belonging to this cluster.
For EpICL and the graphlet histograms the median of the 10 values of \Rtwo{} so obtained was $-0.70$, although it was with this combination of model and representation that the highest median Spearman rank correlation coefficient ($\rho=0.45$) was obtained.

In Table~\ref{tab:si_C_icsd}, the predictions for the compounds in all the clusters were combined prior to the calculation of \Rtwo{}.
The reference value was thus the mean critical temperature of the 4\,039 compounds, irrespective of the number of clusters.
For every value of $k$ considered, the sum of the squared errors in the predictions of $T_\mathrm{c}$ exceeded that obtained by assigning this mean to all the compounds, irrespective of the choice of model or representation.
The resulting values of \Rtwo{} were thus negative.

Neither of these means, however, would have been available to us at the time of making the prediction since, in order to calculate them, it would have been necessary to know the very values of $T_\mathrm{c}$ that we wished to predict.
A somewhat different comparison is possible if the quantity of interest is the MAE.
Of all the constants that could be assigned to the compounds in the training set, it is the median of their critical temperatures that minimizes the sum of the absolute errors.
We thus assigned this value to each of the compounds in the excluded cluster and repeated the calculation of the MAE.

For the 4\,039 compounds, the MAE obtained in this manner, averaged over the nine values of $k$, was 19.3\,K.
For all 31 combinations of model and representation the corresponding errors were smaller (15.8 to 18.6\,K).
This was also the case for the complete set of 4\,325 compounds, for which the MAE obtained using the median was 17.5\,K.

The result for the 4\,039 compounds was particularly sensitive to the inclusion of the partition corresponding to $k=2$.
In this case, the median critical temperature of the compounds in one cluster was assigned to all the compounds in the other and vice versa.
The MAE obtained by doing so was 31.4\,K.
Upon excluding this partition from the average, the MAE decreased to 17.8\,K, a value smaller than those obtained with the nearest-neighbor approximation using the ORB embedding (18.2\,K) or the Magpie features (17.9\,K).

With all nine partitions included, the smallest MAE was obtained with EpICL and the Magpie features (15.8\,K), followed by EpICL and the graphlet histograms in conjunction with the site-symmetry features (16.1\,K).
The nearest-neighbor approximation using MACE ranked fourth among the 31 combinations (16.3\,K), ahead of the GP-Tc model (16.8\,K).
For seven of the nine values of $k$ the smallest MAE was obtained with EpICL and for the remaining two with the nearest-neighbor approximation using MACE.
The difference of 0.5\,K between the averages obtained with EpICL using Magpie and the nearest-neighbor approximation using MACE is based on a single choice of random seed.

\paragraph{Selection of superconductors.}
In searching for superconductors of high critical temperature and low raw-material cost, we were interested in identifying the compounds constituting the Pareto front.
The results obtained with EpICL using the first 10 principal components of the Magpie features and of the MACE embedding illustrate the consequences of basing the choice of representation for this purpose on the accuracy of the predictions of $T_\mathrm{c}$ alone (Table~5 of the main text and Tables~\ref{tab:si_A08} and~\ref{tab:si_gptc_selected}).
\begin{center}
\small
\begin{tabular}{@{}lrr@{}}
\toprule
 & Magpie & MACE\\
\midrule
MAE in the prediction of $T_\mathrm{c}$ of the 809 compounds (K) & 2.66 & 4.39\\
Mean hypervolume regret after 50 iterations of BO ($q=3$) (\%) & 7.3 & 3.8\\
\bottomrule
\end{tabular}
\end{center}

Of the two representations, the one resulting in the larger error in the prediction of $T_\mathrm{c}$ (MACE) yielded the lowest mean regret (3.8\,\%) of the 25 combinations of surrogate model and representation considered.
With 50 principal components the same value was obtained using the ORB embedding.
Over both choices of the number of components, the mean regret obtained with the Magpie features and the three embeddings ranged from 3.8 to 7.3\,\% for EpICL and from 4.6 to 23.5\,\% for the GP.
With the published graphlet histograms, the values obtained with EpICL were 13.2 and 9.8\,\% for 10 and 50 principal components, respectively.

In calculating the MAE, an error of 1\,K in the prediction of $T_\mathrm{c}$ of any one of the 809 compounds contributes as much to the error as one of the same magnitude in the prediction of $T_\mathrm{c}$ of any other compound.
In the optimization, the extent to which this error affects the selection of a compound depends on its cost, the uncertainty in the predictions and the properties of the compounds that have already been evaluated.
If a compound of considerably higher $T_\mathrm{c}$ and lower cost has already been identified, a change of 1\,K in the predicted value of $T_\mathrm{c}$ of the compound in question may be of little consequence.
For two compounds of comparable cost and comparable epistemic uncertainty in the vicinity of the Pareto front, a change of this magnitude may well determine which of the two is selected for evaluation.
Since only the initial set of 20 compounds was prescribed, a difference in the selection of even one of the three compounds comprising the first batch may in turn affect the selection of the compounds in subsequent iterations.

\bibliographystyle{unsrtnat}
\bibliography{refs}

%% file: sections/introduction.tex
\section{Introduction}
\label{sec:introduction}

The discovery of materials with optimal combinations of properties often requires the exploration of vast materials design spaces.
Given the computational and/or experimental cost associated with the determination of the properties of interest, it is generally only possible to evaluate a small fraction of the available candidates.
Bayesian optimization (BO) has emerged as a particularly attractive approach to the efficient exploration of materials design spaces under such conditions~\cite{frazier2018tutorial,liang2021benchmarking,arroyave2022perspective}.
In the context of materials design, however, one is typically interested in the simultaneous optimization of multiple, often competing, objectives.
In previous work, we have demonstrated the applicability of multi-objective Bayesian optimization (MO-BO) to the design of multi-principal element alloys under multiple design constraints~\cite{khatamsaz2022constraints}, as well as the advantages of exploiting correlations among the properties of interest to accelerate materials discovery~\cite{khatamsaz2023multitask,alvi2025hierarchical,alvi2026deep}.

Central to the implementation of BO is the choice of the surrogate model used to approximate the relationships between the design variables and the properties of interest.
In addition to providing estimates of these properties, the surrogate model must provide a measure of the uncertainty associated with its predictions, which can subsequently be exploited to guide the exploration of the design space.
Gaussian processes (GPs) have been extensively used for this purpose~\cite{rasmussen2006gp}, although other approaches, including random forests~\cite{hutter2011smac}, have also been successfully employed in the context of materials discovery~\cite{liang2021benchmarking}.
In the case of MO-BO, the availability of multiple objectives provides the additional opportunity to exploit correlations among the properties of interest through the use of multi-task GPs~\cite{bonilla2008mtgp,khatamsaz2023multitask} or hierarchical GP architectures~\cite{alvi2025hierarchical,alvi2026deep}.

A common feature of the surrogate models discussed above is the need to retrain them as additional observations become available during the course of the BO campaign.
This can be particularly challenging during the early stages of the optimization, when only a limited number of observations are available.
Recently, a new class of machine learning models, referred to as tabular foundation models (TFMs), has demonstrated considerable promise in the prediction of properties from limited amounts of data.
TabPFN, for example, is a transformer-based model pretrained on a large number of synthetically generated datasets that exploits in-context learning to make predictions on previously unseen data without the need for additional training~\cite{hollmann2023tabpfn,hollmann2025tabpfn}.

An important consideration in the use of TFMs as surrogate models in the context of BO is the nature of the uncertainty associated with their predictions.
In general, the predictive uncertainty can be decomposed into an aleatoric component, associated with the inherent variability of the process under consideration, and an epistemic component, associated with our lack of knowledge of the underlying relationships between the design variables and the properties of interest.
The distinction between these two sources of uncertainty is particularly relevant in the context of BO, as it is the epistemic component of the uncertainty that can, in principle, be reduced through the acquisition of additional information.
Consequently, the inability to distinguish between these two sources of uncertainty may result in the allocation of resources to regions of the design space in which additional observations are unlikely to improve our knowledge of the underlying response.
In this regard, Braun et al.~\cite{braun2026epicl} have recently introduced EpICL, a tabular foundation model that explicitly accounts for both sources of uncertainty.

In the context of BO, M{\"u}ller et al.~\cite{muller2023pfns4bo} investigated the use of prior-fitted networks as surrogate models for the optimization of hyperparameters.
Of more direct relevance to the present work, Hu et al.~\cite{hu2026ical} found that, in 8 of the 10 materials datasets considered in their study, TabPFN required fewer additional evaluations to identify the optimal candidate than either a GP or a random forest.
Similarly, Fl{\"o}ge et al.~\cite{floge2026tfmbo} found TabPFN to be competitive with conventional surrogate models in two materials discovery benchmarks.
In both of these studies, however, the objective was to identify the material that maximized or minimized a single property of interest.
When we are interested in the simultaneous optimization of several competing properties, there is, in general, no single material that optimizes all of the properties of interest.
The question then arises as to whether, for a given number of evaluations, the use of TFMs allows us to recover a larger fraction of the hypervolume associated with the Pareto front.

In addition to the choice of the surrogate model, we need to consider the manner in which we represent the materials design space.
In the case of crystalline materials, for example, knowledge of the chemical composition is sufficient to calculate a number of descriptors based on the properties of the constituent elements, as is the case with Magpie~\cite{ward2016magpie}.
Consider, however, two polymorphs of a given compound.
Regardless of the extent to which their properties differ, the use of compositional descriptors alone would result in identical inputs to the surrogate model.
In order to account for these differences, we can incorporate information on the local atomic environments through the use of histograms of the properties of graphlets extracted from the crystal structure~\cite{lesser2025gptc}.

In the course of training universal machine-learned interatomic potentials, such as MACE-MP-0~\cite{batatia2023macemp}, ORB v3~\cite{rhodes2025orbv3} and UMA~\cite{wood2025uma}, one obtains representations of the local chemical and structural environments of the atoms in a crystal.
To the extent that these environments also determine properties other than the energy of the crystal, it is of interest to establish whether the same representations can be used to predict these properties.
Kim et al.~\cite{kim2026hacknip}, for example, found that for four of five Matbench tasks, predictions based on ORB embeddings were at least as accurate as those obtained by fine-tuning ORB.
Similarly, Stepurko and Laulainen~\cite{stepurko2026frozen} obtained more accurate predictions using ORB and UMA embeddings than with compositional descriptors alone for all nine properties investigated.
In previous work~\cite{alvi2026gated}, we used a GP trained on ORB embeddings to select, from among the structures proposed by a generative model, those to be evaluated.

Of particular relevance to the present work is the recent study by Wang et al.~\cite{wang2026lattice}, who used TabPFN in conjunction with ORB embeddings to predict the lattice thermal conductivity of crystalline materials.
Interestingly, this combination yielded the lowest mean absolute error both when the test set was selected at random and when it consisted of compounds belonging to space groups not represented in the training set.
When the values of the thermal conductivity of the compounds in the test set fell outside the range of those used in training, however, the same combination yielded the largest error.
In the context of MO-BO, we are interested in the extent to which the ability of a surrogate to rank materials according to the individual properties of interest translates into the ability to identify materials that lie on or near the Pareto front.

In this work, we address this question through a systematic comparison of five surrogate models in combination with five different representations of crystalline materials.
To this end, we have selected twelve datasets for which both properties of interest are known for all the materials in the design space.
Since the Pareto front is known \emph{a priori}, we can determine whether the combination of surrogate model and materials representation that yields the best ranking of the materials also results in the recovery of the largest fraction of the hypervolume for a given number of evaluations.
In addition, we investigate whether there is any advantage to distributing the selection of a batch of candidates among several surrogate models.
In previous work~\cite{alvi2026deep}, we made use of deep Gaussian processes (DGPs) to implement a cost-aware, heterotopic querying strategy in the context of batch BO.
In the present work, we consider the case in which, at the outset of the campaign, one of the two properties of interest is known for a larger number of materials than the other.
We investigate whether the use of this additional information as an input to a TFM for the prediction of the less extensively sampled property can accelerate the search for materials along the Pareto front.

%% file: sections/methods.tex
\section{Methods}
\label{sec:methods}

\subsection{Candidate datasets}
\label{sec:pools}

In the 12 materials design problems investigated in this work, the values of both properties to be optimized were known for all the materials comprising a given dataset (Table~\ref{tab:pools}).
It was thus possible to determine, prior to the optimization, which of these materials constituted the Pareto front and to calculate the fraction of the corresponding hypervolume recovered as the optimization proceeded.

We restricted ourselves to compounds formed from a set of 78 elements and having at most 50 atoms in the unit cell.
The extent to which it was necessary to further restrict the choice of compounds depended on the application.
For example, in the search for dielectrics using the JARVIS database we considered only compounds having a TBmBJ band gap between 0.05 and 15\,eV and an electronic dielectric constant between 1 and 150.
In the search for stable wide-gap compounds in OQMD, an upper bound of 0.2\,eV\,atom$^{-1}$ was imposed on the energy above the convex hull.
Whenever more than 5\,000 compounds satisfied the selection criteria, 5\,000 of these were selected at random using a fixed seed.

Knowledge of the composition of a compound is sufficient to calculate its Magpie features, even in the absence of any information on its crystal structure.
If such a compound were included in the optimization using the Magpie features, it would be possible to select it for evaluation in this calculation but not in any of the calculations requiring knowledge of the crystal structure.
To ensure that the choice of representation had no bearing on the availability of a compound for selection, we excluded from all the comparisons those entries for which any of the five descriptors or the site-symmetry features were unavailable.
At most 180 entries per dataset were excluded on this basis (Table~S1 in Section~S1 of the Supplementary Information).

The original GP-Tc table does not include the crystal structures needed to calculate the embeddings.
We therefore used the chemical formula and the superconducting critical temperature of each entry to identify, through 3DSC-ICSD, the corresponding entries of the Inorganic Crystal Structure Database (ICSD)~\cite{bergerhoff1983icsd,zagorac2019icsd} (Section~S1 of the Supplementary Information).
Of the 4\,067 entries satisfying the selection criteria, we were able to assign a unit cell to 4\,039. Only these 4\,039 entries were considered in the optimization.
The number of different unit cells was considerably smaller (1\,457) since, in the case of compounds generated by artificially doping a parent compound in 3DSC, it was the structure of the parent compound that was used to calculate the embedding.
Consequently, a change in the concentration of the dopant alone did not result in a change in the embedding.

\begin{table*}[t]
\centering
\footnotesize
\caption{Materials design problems considered in this work, the sources of the data and the two objectives to be optimized in each case. The columns labeled Entries and Front give the number of candidates available for optimization and the number of nondominated entries among them, respectively. The direction of optimization is indicated by max or min. Objectives identified by the superscript $\ell$ were transformed using the base-10 logarithm prior to optimization. The raw-material cost was estimated from the mass fractions of the constituent elements and their respective prices as provided in pymatgen~\cite{ong2013pymatgen}. With the exception of the measured critical temperatures and the raw-material cost, the objectives were obtained from density functional theory calculations or models based on these calculations.}
\label{tab:pools}
\begin{tabularx}{\textwidth}{@{}l>{\raggedright\arraybackslash}p{2.9cm}rr>{\raggedright\arraybackslash}X>{\raggedright\arraybackslash}X@{}}
\toprule
Dataset & Source & Entries & Front & Objective 1 & Objective 2 \\
\midrule
JARVIS dielectric & JARVIS-DFT~\cite{choudhary2020jarvis,choudhary2018optoelectronic} & 4\,836 & 51 & max electronic dielectric constant (TBmBJ)$^{\ell}$ & max band gap (TBmBJ), eV \\
JARVIS thermoelectric & JARVIS-DFT~\cite{choudhary2020jarvis,choudhary2020thermoelectric} & 4\,855 & 32 & max $-S$, n-type, 600\,K, $10^{20}$\,cm$^{-3}$, $\mu$V\,K$^{-1}$ & max conductivity$^{\ell}$, n-type, 600\,K, $10^{20}$\,cm$^{-3}$, S\,m$^{-1}$ \\
JARVIS solar absorber & JARVIS-DFT~\cite{choudhary2020jarvis,choudhary2019solar} & 4\,846 & 7 & max SLME, \% & min raw-material cost$^{\ell}$, USD\,kg$^{-1}$ \\
JARVIS stiff and light & JARVIS-DFT~\cite{choudhary2020jarvis,choudhary2018elastic} & 4\,912 & 28 & max bulk modulus (Reuss), GPa & min density, g\,cm$^{-3}$ \\
JARVIS high-$\kappa$ & JARVIS-DFT~\cite{choudhary2020jarvis,choudhary2020dfpt} & 2\,051 & 11 & max largest static dielectric tensor element (DFPT)$^{\ell}$ & max band gap (OptB88vdW), eV \\
JARVIS superconductor & JARVIS-DFT~\cite{choudhary2020jarvis,choudhary2022superconductors} & 615 & 4 & max computed $T_\mathrm{c}$ (DFPT), K & min raw-material cost$^{\ell}$, USD\,kg$^{-1}$ \\
3DSC superconductor & 3DSC-MP~\cite{sommer2023threedsc,sommer2023threedscmp,stanev2018supercon,nims2024supercon} & 1\,987 & 12 & max measured $T_\mathrm{c}$, K & min raw-material cost$^{\ell}$, USD\,kg$^{-1}$ \\
GP-Tc superconductor & GP-Tc table~\cite{lesser2025gptc,stanev2018supercon,nims2024supercon}, ICSD cells & 4\,039$^{a}$ & 13 & max measured $T_\mathrm{c}$, K & min raw-material cost$^{\ell}$, USD\,kg$^{-1}$ \\
MP dielectric & Materials Project~\cite{jain2013materialsproject,horton2025materialsproject,petousis2016benchmarking,petousis2017dielectric,naccarato2019refractive} & 4\,820 & 37 & max refractive index (DFPT)$^{\ell}$ & max band gap, eV \\
MP strong and ductile & Materials Project~\cite{jain2013materialsproject,horton2025materialsproject,dejong2015elastic} & 4\,984 & 32 & max shear modulus (VRH), GPa & max Pugh ratio $K/G$ \\
OQMD stable wide-gap & OQMD~\cite{saal2013oqmd,kirklin2015oqmd,choudhary2021oqmdsnapshot} & 4\,859 & 4 & min decomposition energy, eV\,atom$^{-1}$ & max band gap, eV \\
AFLOW thermal & AFLOW~\cite{curtarolo2012aflow,rose2017aflux,toher2014agl,toher2017ael} & 1\,033 & 21 & min thermal conductivity$^{\ell}$ (AGL, 300\,K), W\,m$^{-1}$\,K$^{-1}$ & max bulk modulus (AEL), GPa \\
\bottomrule
\end{tabularx}

\smallskip
\parbox{\textwidth}{\footnotesize
$^{a}$Of the 4\,067 GP-Tc entries satisfying the selection criteria, 4\,039 could be assigned an ICSD cell. We used the published GP-Tc graphlet histograms. The principal components of the Magpie and graphlet descriptors were fitted using all 4\,067 entries.}
\end{table*}

\subsection{Descriptors and their reduction}
\label{sec:descriptors}

The minimum, maximum, range, mean, average deviation and mode of 22 properties of the elements constituting a compound were used to generate the 132 Magpie features~\cite{ward2016magpie,ward2018matminer}.
Since the only information required to calculate these features is the composition of the compound, it is not possible to distinguish among its different polymorphs on the basis of these features alone.

Information on the relative positions of the atoms in the crystal was incorporated through the use of the one-, two- and three-site graphlets of Lesser et al.~\cite{lesser2025gptc}.
A three-site graphlet, for example, is obtained by choosing an atom in the primitive cell and two of its neighbors, the order in which the latter are chosen being immaterial.
The distribution of values of a given graphlet feature was represented by a normalized cumulative histogram consisting of 20 fixed bins.
The 67 features associated with the three types of graphlets thus gave rise to a total of 1\,340 components.

In fcc Al, the choice of two of the 12 nearest neighbors of an atom gives rise to 66 three-site graphlets centered on that atom.
This number should be independent of the choice of unit cell. As discussed in Section~S2 of the Supplementary Information, this is not always the case if the original GP-Tc procedure is used to count the graphlets.
For eleven of the twelve datasets, the criteria for the identification of the neighbors of an atom and the counting of the three-site graphlets were thus modified, as were the tolerance used in the symmetry analysis and the criteria for establishing the equivalence of distances and angles.
For GP-Tc, the published histograms were used. In the case of the artificially doped compounds, these histograms describe the doped structure, although the embeddings correspond to the undoped parent compound.

In the case of the three interatomic potentials considered in this work, the information on the arrangement of the atoms in the crystal is available in the form of a vector, \(\mathbf{z}_i\), describing the local environment of the \(i\)-th atom.
Since we were interested in predicting the properties of the crystal as a whole, the average of \(\mathbf{z}_i\) over the atoms in the primitive cell was used as a representation of the crystal, \(\mathbf{z}\), i.e.,
\[
\mathbf{z}=\frac{1}{N}\sum_{i=1}^{N}\mathbf{z}_i,
\]
where \(N\) is the number of atoms in the standardized primitive cell obtained using spglib~\cite{togo2024spglib}.
Two crystals differing in the number of atoms in the primitive cell can thus be represented by vectors of the same dimensionality, that of \(\mathbf{z}_i\).
In the case of MACE-MP-0 (medium)~\cite{batatia2022mace,batatia2023macemp}, the 256 invariant descriptors were used for this purpose, while for the conservative ORB v3 model for OMat24~\cite{rhodes2025orbv3} we used the 256 node features.
Of the components of the node embeddings of UMA (small 1.1)~\cite{wood2025uma} obtained for the OMat24 task, only the 128 corresponding to \(l=0\) were retained.

The number of features used to describe a crystal varied from 128 in the case of UMA to 1\,340 in the case of the graphlet histograms.
In order to compare the different representations at the same dimensionality, we carried out a principal component analysis (PCA) of the features corresponding to a given representation of the materials in a dataset.
We standardized the Magpie features to zero mean and unit variance before this calculation, since the elemental properties from which they are derived differ in units and scale, and used the features of the other four representations without standardization.
Since only the descriptors of the materials, all of which were known prior to the optimization, were required for the calculation of the principal components, it was possible to include the entire dataset in this calculation without making use of the values of either objective.
The optimization was carried out using the first 10 principal components and repeated using the first 50 to assess the effect of increasing the dimensionality of the representation.
In both cases, the scores along a given principal component were scaled to the interval $[0,1]$.

\subsection{Surrogate models}
\label{sec:surrogates}

While the principal component scores were available for all the materials in a dataset, the values of the two properties of interest supplied to the surrogate models at a given iteration of the optimization were restricted to those of the materials evaluated up to that point.
The values of the two properties were standardized separately.

We used the single-task GP implemented in BoTorch~\cite{balandat2020botorch} to fit the two properties independently, thus neglecting any correlation between them. The underlying GP model was implemented in GPyTorch~\cite{gardner2018gpytorch}.
An isotropic radial basis function (RBF) kernel with an output scale was used, the prior distribution of the length scale being given by $\mathrm{Gamma}(3,\,6/\sqrt{d})$, where $d$ is the number of principal components retained.
Although no noise was added to the values of the objectives, the noise variance of the Gaussian likelihood was estimated along with the output scale and the remaining hyperparameters by maximizing the posterior density using L-BFGS-B.

As a consequence of the isotropy of the kernel, a given displacement along the last principal component contributes as much to the squared distance between two materials as a displacement of the same magnitude along the first, provided the displacements are expressed in terms of the scores scaled to $[0,1]$.
Thus, in going from 10 to 50 principal components, the same weight is given to a displacement along any one of the additional components, irrespective of the fraction of the variance of the original features accounted for by that component.
The contribution of components 11 through 50 to the total variance depends, in turn, on the choice of representation (Table~S53).

In order to account for the possibility that the two properties of interest may be correlated, we also made use of the multi-task Gaussian process (MTGP) implemented in BoTorch~\cite{balandat2020botorch}.
In this case, the covariance between the values of two properties, $i$ and $j$, evaluated at $\mathbf{x}$ and $\mathbf{x}'$, respectively, is given by the product of an RBF kernel with a separate length scale for each input and the corresponding element of the task covariance matrix~\cite{bonilla2008mtgp}.
We note that the particular implementation of the MTGP used in this work constrains the elements of this matrix to be non-negative.
In 9 of the 12 datasets, however, the Spearman rank correlation between the two objectives is negative.

In the case of XGBoost~\cite{chen2016xgboost}, the 0.16, 0.50 and 0.84 quantiles of the predictive distribution of a given property were estimated by fitting a separate ensemble of trees to each of the three quantiles.
The three ensembles were trained independently by quantile regression, using 100 trees of depth 3 and a learning rate of 0.1.
To estimate the same quantiles using TabPFN-3.5~\cite{jaeger2026tabpfn35,hollmann2025tabpfn}, the observations available at the iteration in question were supplied as context to a separate regressor for each property.
This required no further training of TabPFN-3.5. We used the checkpoint dated 9 September 2026, the default settings and a fixed random state.

In BO, the decision as to which materials to evaluate at a given iteration of the optimization depends on both the predicted values of the properties of interest and the uncertainty associated with these predictions.
In particular, a material whose predicted properties would not warrant its consideration for further evaluation may, nevertheless, have a sufficiently large epistemic uncertainty associated with these predictions that the possibility of extending the Pareto front identified up to that point cannot be discounted.
It is through the exploitation of this uncertainty that regions of the materials design space that have been insufficiently explored may be identified as promising.
EpICL~\cite{braun2026epicl,braun2026epiclcode} allows for the estimation of the epistemic contribution to the predictive uncertainty separately from the aleatoric contribution.
In developing EpICL, Braun et al.\ kept the parameters of Kumo-Tabular fixed except for those of the last two in-context layers, which were trained along with the prediction head of a Student-$t$ process model.
To reduce the computational cost, we used a separate instance of the large model for each property and limited the number of estimators to one (a single pass over the data), the default being 16.

In order to use the predictions of XGBoost, TabPFN-3.5 and EpICL in the calculation of the acquisition function, the marginal distributions of the two properties were assumed to be Gaussian and independent.
Denoting by $q_p$ the $p$-th quantile of the predictive distribution, the mean and standard deviation used for XGBoost and TabPFN-3.5 were taken to be
\[
\mu=q_{0.50},\qquad
\sigma=\frac{q_{0.84}-q_{0.16}}{2},
\]
respectively.
Although $q_{0.84}-q_{0.16}$ is a measure of the spread in the predicted values of a property, it is not possible to ascertain from the width of this interval alone what fraction of the uncertainty is epistemic.
For EpICL, on the other hand, we used the predictive mean and the epistemic standard deviation in the calculation of the acquisition function.

\subsection{Bayesian optimization protocol and performance metrics}
\label{sec:protocol}

The extent to which it is possible to recover the Pareto front of a given dataset in a prescribed number of iterations depends, in part, on the choice of materials used to initiate the optimization.
To account for this dependence, 10 sets of 20 materials were selected at random from each of the 12 datasets (seeds 0 through 9).
For a given dataset, all the comparisons of surrogate models, representations, numbers of principal components and batch sizes were carried out starting from the same 10 sets of materials.
Subsequent random draws were specific to the combination of surrogate model, representation, number of principal components and batch size.
In each case, the optimization was carried out for 50 iterations, selecting $q=3$ or $q=5$ additional materials at each iteration, for a total of 150 or 250 additional evaluations, respectively.
For the single-surrogate benchmark, we completed 12\,000 BO campaigns across 12 datasets, five surrogate models, five representations, two choices of the number of principal components (10 and 50), two batch sizes and 10 initial sets of materials.

In order to estimate the improvement in hypervolume that would result from the evaluation of $q$ additional materials, we made use of \qLogNEHVI~\cite{daulton2021qnehvi,ament2023logei}, the logarithmic formulation of the noisy expected hypervolume improvement.
The acquisition function was evaluated using 128 quasi-Monte Carlo samples and all previously evaluated materials as baseline points.
Denoting by $f_i^{\min}$ and $f_i^{\max}$ the minimum and maximum values of the $i$-th objective over the dataset, the corresponding coordinate of the reference point was taken to be
\[
r_i=f_i^{\min}-0.10\left(f_i^{\max}-f_i^{\min}\right).
\]
These extrema were determined after taking the base-10 logarithms of the objectives indicated in Table~\ref{tab:pools} and reversing the sign of those to be minimized.

The first material selected for inclusion in a batch was that for which the acquisition function attained its maximum over the set of materials that had yet to be evaluated.
In selecting the second material, it was necessary to account for the fact that the first material had already been selected, although the values of its properties would only be known upon evaluation of the entire batch.
The first material was thus treated as a pending evaluation and the acquisition function was again maximized over the remaining materials.
In selecting subsequent materials, all those previously selected for inclusion in the batch were treated as pending evaluations. Only after all $q$ materials had been selected were the values of both properties made available for the entire batch.
When two or more materials had the same maximum value of the acquisition function to ten significant digits, we selected the one that appeared first in the dataset.
Candidates having the same descriptor as a pending entry were considered only when no alternative remained.

After each iteration, $k$, we determined the Pareto front of the materials evaluated up to that point and calculated the corresponding hypervolume, $\HV_k$.
We denote by $\HV_{\max}$ the hypervolume associated with the Pareto front of the entire dataset.
The percentage of $\HV_{\max}$ yet to be recovered after $k$ iterations is the hypervolume regret, $R_k$, i.e.,
\[
R_k=100\left(1-\frac{\HV_k}{\HV_{\max}}\right).
\]
We used the same transformations of the objectives in calculating the hypervolumes as in determining the reference point.
For the purposes of ranking the different approaches, we averaged the regret over the 10 initial sets of materials and treated two means as tied if their absolute difference was less than 0.05 percentage points. This criterion was applied before rounding the values for presentation.

Since the five representations of a given dataset correspond to the same set of materials, it would be inappropriate to consider the results obtained with the different representations as independent observations.
For the comparisons of batch selection strategies (Section~\ref{sec:multimodel}) and of the two TFMs individually with the isotropic GP, we therefore averaged the differences in mean regret over the five representations of a given dataset.
To assess the combined effect of changing the surrogate model and the representation, we also compared each TFM on each of the three interatomic potential embeddings directly with the isotropic GP on Magpie features.
In either case, we obtained 12 paired differences, one for each dataset.
We used a two-sided Wilcoxon signed-rank test~\cite{wilcoxon1945individual} with Pratt's treatment of zero differences~\cite{pratt1959remarks}, calculating exact $p$-values whenever possible.
We applied Holm's procedure~\cite{holm1979simple} to all 40 comparisons as a single family (Section~S5.1 of the Supplementary Information).

In order to determine to what extent the performance of the GP could be attributed to the assumption of isotropy, the calculations for $q=3$ were repeated allowing the length scale to vary from one principal component to another.
No other change was made to the specification of the GP.

Depending on the choice of the initial 20 materials, a considerable fraction of the hypervolume associated with the Pareto front of the entire dataset may have already been recovered prior to carrying out the first iteration of the optimization.
In order to assess the improvement in the efficiency of the search resulting from the use of BO, we thus initiated the random search with the same 20 materials used to initiate the corresponding BO campaign.
For each of the 10 initial sets, the random search was repeated 100 times for batch sizes of 3, 5 and 10.
The results of the random search and those obtained on relaxing the assumption of isotropy of the GP were excluded from the 40 statistical comparisons.

\subsection{Coordinated and independent batch selection}
\label{sec:multimodel}

In the BO campaigns described in the previous subsection, the same surrogate model was used throughout the optimization.
In general, however, it is difficult to establish \emph{a priori} which of the surrogate models is likely to perform best for a given materials design problem.
Furthermore, the relative performance of the different models may change as additional information becomes available in the course of the optimization.
We were thus interested in establishing whether there was any advantage to allowing several surrogate models to participate in the selection of the materials to be evaluated at a given iteration.

To this end, we increased the size of the batch to 10 and allowed each of the five surrogate models to select two materials.
All five models had access to the same observations at the beginning of the iteration.
The order in which the models made their selections was shifted cyclically by one position from one iteration to the next.

The distinction between the two procedures used to select the batch can be illustrated by considering the selection of the third material, i.e., the first material selected by the second surrogate.
By the time this selection was made, two materials had already been selected by the first surrogate.
In what we refer to as \emph{coordinated batch selection}, both materials were treated as pending evaluations in the calculation of the acquisition function of the second surrogate.
In \emph{independent batch selection}, neither of the two entered this calculation.
In selecting the fourth material, however, the third was treated as a pending evaluation in both cases, since it had been selected by the second surrogate itself.

In general, under coordinated batch selection, all the materials previously selected for inclusion in the batch were treated as pending evaluations, whereas under independent batch selection only those selected by the surrogate in question were considered as such.
Irrespective of the procedure used, a material selected by any one of the five models was excluded from further consideration for inclusion in the same batch, as were, whenever possible, materials having the same descriptor.

To establish whether there was any advantage to using more than one surrogate, we also considered the case in which all 10 materials were selected by the GP, TabPFN-3.5 or EpICL alone.
For a given dataset, representation and number of principal components, the five strategies were compared starting from the same 10 initial sets of 20 materials.
The optimization was carried out for 50 iterations, corresponding to 500 additional evaluations per campaign.
Of the 18\,000 BO campaigns retained for analysis, 6\,000 corresponded to the comparison of these five strategies and the remaining 12\,000 to the single-surrogate campaigns with batches of 3 or 5 materials.

In comparing two campaigns initiated with the same set of materials, we considered their outcomes to be tied only if the final hypervolumes were identical.
For the purposes of ranking the strategies, however, we considered two mean regrets, each calculated over the 10 initial sets, to be tied if they differed by less than 0.05 percentage points before rounding (Section~\ref{sec:protocol}).

\subsection{Regression benchmark}
\label{sec:regression}

For a given dataset and random seed, the five surrogate models used in the single-surrogate BO campaigns were initially fitted to the properties of the same 20 materials.
Even if the representation of the materials and the size of the batch were kept fixed, however, the materials selected for evaluation at the first iteration by one of the surrogates were not necessarily those selected by another.
Thus, by the second iteration, the two models had been fitted to the same number of observations, although the information available to them could have been quite different.
Under these circumstances, it would have been difficult to attribute differences in the predictive accuracy of the models to the choice of surrogate alone.

In order to compare the predictive accuracy of the five surrogates, the choice of materials to be added to the training set was thus made independently of the predictions of the models.
To the 20 materials used to initiate a given BO campaign, we added 30 selected at random from the remainder of the dataset.
The resulting set of 50 materials constituted the training set for all five models and was in turn augmented by the random selection of another 50 materials.
Proceeding in this manner, we increased the size of the training set from 100 to 170 and finally to 520 materials.
The latter two numbers correspond to the number of materials evaluated after 50 iterations of BO for $q=3$ and $q=10$ (Section~\ref{sec:multimodel}), respectively.
For a training set of a given size, including the initial set of 20 materials, the properties of all the materials remaining in the dataset were predicted.
This procedure was repeated for the 10 initial sets used in the optimization and for the five representations, retaining in all cases the first 10 principal components.

A surrogate model may, for example, systematically overestimate the bulk moduli of the materials in a given dataset and still correctly identify the material with the highest bulk modulus.
Whether the bulk modulus of this material is sufficiently high for a particular application is a separate problem.
In our recent work on alloy design, we were interested in identifying alloys that simultaneously satisfied a number of prescribed constraints on their properties~\cite{maguire2026good}.

In the case of the JARVIS stiff and light dataset, we were interested in maximizing the bulk modulus while minimizing the density.
If the materials are correctly ranked in order of decreasing bulk modulus and, independently, in order of increasing density, including any ties, it is possible to identify all the materials constituting the Pareto front even if the predicted values of both properties differ considerably from their actual values.
Thus, for the purposes of the optimization, the ability of a surrogate model to rank the materials correctly may be more important than the accuracy with which it predicts their properties.

For both objectives of a given dataset, we calculated the mean absolute error (MAE), the coefficient of determination (\Rtwo{}) and the Spearman rank correlation coefficient between the predicted and actual values of the property in question.
In calculating the regression errors, we used the same transformations of the objectives as in the calculation of the hypervolume. Consequently, the MAE of a logarithmically transformed objective is expressed in decades.
For a given size of the training set, the values reported correspond to the medians of these quantities over the 10 random seeds.

When the materials used to train a model are selected at random, it is quite possible that a material in the test set will be very similar to one or more of the materials used for training.
Under these circumstances, the predictive accuracy of the model may be a poor indication of its ability to predict the properties of materials in regions of the design space that have been insufficiently explored.
In addition to five-fold cross-validation, we thus carried out leave-one-cluster-out cross-validation following Meredig et al.~\cite{meredig2018loco}, in which all the materials belonging to a given cluster were excluded from the training set and their properties predicted on the basis of the information available for the other clusters.

The degree of similarity between two materials depends, however, on the manner in which they are represented.
Two polymorphs of a given compound, for example, are indistinguishable on the basis of the Magpie features alone.
Thus, if the representation used to predict the properties of the materials is also used to group them into clusters, a change in representation may result in a change in the materials used to test the model.
We therefore carried out two sets of calculations.
In one, the standardized inputs to the model were used to partition the dataset into $k$ clusters, varying $k$ from 2 to 10.
In the other, the partition obtained using the standardized Magpie features for $k=10$ was used irrespective of the representation employed to predict the properties.
For a given representation and value of $k$, the $k$-means algorithm implemented in scikit-learn was run once using ten initializations.

For both types of cross-validation, we report the median of each measure of predictive accuracy over the folds or the clusters withheld in turn. The restrictions on the sizes of the training and test sets and the procedure used to combine the results for different values of $k$ are described in Section~S5 of the Supplementary Information.

As a reference, we also estimated the properties of a material in the test set by assigning to it the corresponding properties of its nearest neighbor in the training set.
Since the identity of the nearest neighbor depends on the representation of the material, this procedure was repeated for all five representations and for each of the three regression protocols.

In order to compare our predictions of the superconducting critical temperature to those of the GP-Tc model of Lesser et al.~\cite{lesser2025gptc}, we retained the original assignment of the compounds to the training and test sets.
In this particular case, only the compounds in the training set were used in the standardization of the Magpie features and in the calculation of the principal components for the five surrogate models.
The comparison was also carried out using leave-one-cluster-out cross-validation. Given the computational cost of fitting the MTGP for a given representation every time a cluster was excluded from the training set, this model was omitted from the latter comparison.
The results of these comparisons, as well as the treatment of compounds for which prices or crystal structures were unavailable, are given in Section~S7 of the Supplementary Information.

\subsection{Multi-task use of the foundation models}
\label{sec:multitask}

In the BO campaigns described in Sections~\ref{sec:protocol} and~\ref{sec:multimodel}, both properties of interest were known for the same set of materials.
In previous work~\cite{alvi2026deep}, we used deep Gaussian processes to implement a cost-aware, heterotopic querying strategy in batch BO.
Here we considered the case in which, prior to initiating the optimization, one of the two properties was known for a larger number of materials than the other.
In the search for materials of high stiffness and low density, for example, we may have information on the density of a considerably larger number of compounds than those for which the bulk modulus has been determined.
Under these circumstances, it is of interest to establish to what extent knowledge of the density of the additional compounds can be used to improve the predictions of the bulk modulus and, ultimately, to accelerate the identification of the materials constituting the Pareto front.

\begin{figure*}[tp]
\centering
\includegraphics[width=0.72\textwidth]{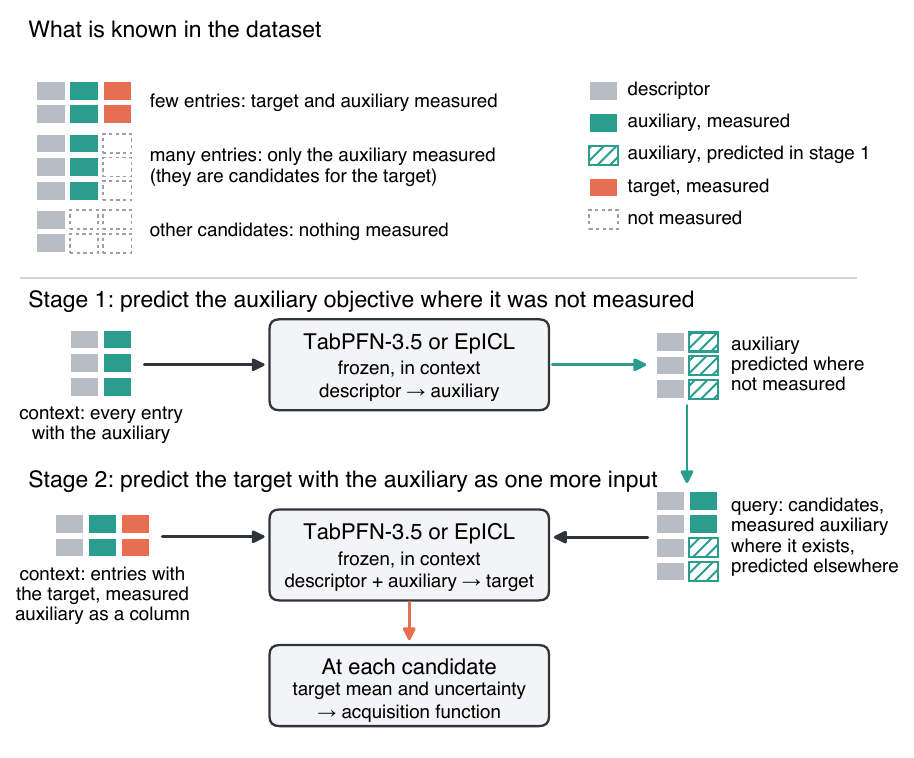}
\caption{Multi-task chain for an auxiliary objective that is known at more entries than the target objective. In the first stage TabPFN-3.5 or EpICL predicts the auxiliary objective where it was not measured, and in the second the same model predicts the target from the descriptor and the auxiliary objective as one more input, measured where it exists and predicted elsewhere.}
\label{fig:mt_schematic}
\end{figure*}

For this purpose, we used TabPFN-3.5 and EpICL to construct the multi-task chain illustrated in Fig.~\ref{fig:mt_schematic}.
Referring to the above example, we first fitted a model to the densities of all the compounds for which this information was available.
For those compounds for which both properties were known, the density was then added to the representation of the compound as an additional input to a second model of the same type, this time for the prediction of the bulk modulus.
In predicting the bulk modulus of a compound for which the density was unknown, we used the value predicted by the first model.
We refer to the bulk modulus and density in this example as the target and auxiliary properties, respectively.

In the regression calculations, we considered each of the two properties of a given dataset in turn as the target.
Both properties were assumed to be known for 30 or 50 materials and the auxiliary property alone for an additional 200 or 500 materials.
For the JARVIS superconductor dataset, only the calculations involving 200 additional materials were carried out.
Up to 1\,000 of the remaining materials were used to test the models.
The calculations were repeated for the five representations of the materials, retaining the first 10 principal components, and for 10 random seeds.

To determine how much the accuracy of the prediction of the target property depended on that of the auxiliary property, we repeated the calculations using the known values of the auxiliary property for the materials in the test set in place of the predictions of the first model.
In both cases, the predictions of the target property were compared to those obtained using the corresponding single-task model and the multi-task GP implemented in BoTorch.

In the BO campaigns, the values of both properties were initially made available for 20 materials and those of the auxiliary property alone for an additional 200.
In comparing the single-task and multi-task approaches, we used all the available values of the auxiliary property to fit the model for this property in both cases.
Furthermore, whenever the auxiliary property of a candidate material was known, this value was used in the calculation of the acquisition function and the corresponding uncertainty was set to zero.
Thus, the two approaches differed only in that, in the multi-task case, the auxiliary property was also used as an input to the model for the target property.

For both approaches, we used the first 10 principal components of the ORB embedding and selected three materials at a time for 50 iterations.
Upon evaluation of a batch, the values of both properties were made available for all three materials.
The optimization was repeated for 10 random seeds.

At a given iteration, we determined the Pareto front using only the materials for which both properties were known.
In the BO campaigns described in Sections~\ref{sec:protocol} and~\ref{sec:multimodel}, neither property of a candidate material was known prior to its evaluation.
The implementation of \qLogNEHVI{} used in those campaigns thus makes no provision for a candidate material for which one of the two properties has already been determined.
In the present calculations, however, the auxiliary property of 200 of the candidate materials was known at the outset.
Only the target property of such a material thus remained uncertain.
We therefore estimated the expected hypervolume improvement~\cite{daulton2020qehvi} relative to the above front directly, using 32 joint samples of the two properties drawn from independent normal distributions having the predicted means and standard deviations.
For all the candidate materials at a given iteration, the same 32 draws from the standard normal distribution were used.
In selecting the three materials comprising a batch, we proceeded one at a time, adding the predicted values of the two properties of the material just selected to the front prior to selecting the next.
The same procedure was used in the single-task and multi-task calculations.
Since the acquisition function differed from \qLogNEHVI{} used in the preceding BO campaigns, we restricted the comparison of the hypervolume regrets to the single-task and multi-task calculations reported in Section~\ref{sec:res_multitask}.

Details regarding the software, pretrained models and computational resources used in the calculations described in this section are provided in Section~S2 of the Supplementary Information.

%% file: sections/results.tex
\section{Results}
\label{sec:results}
\subsection{Regression accuracy}
\label{sec:res_regression}

As can be seen in Table~\ref{tab:regression}, of the five surrogate models considered in this work, TabPFN-3.5 was the most accurate in ranking the materials in the JARVIS stiff and light dataset according to their bulk modulus as well as their density. The representation of the materials for which the best agreement between the predicted and actual rankings was obtained depended, however, on the property in question. In the case of the bulk modulus, the use of the ORB embedding resulted in a Spearman rank correlation coefficient of 0.89, while for the density the best agreement was obtained using the graphlet histograms ($\rho=0.95$).

For the purposes of this comparison, 170 materials were selected at random for training, corresponding to the number of materials evaluated after 50 iterations of BO for $q=3$. With only the initial 20 materials available for training, the single-task GP yielded the best agreement in 4 of the 24 cases considered, i.e., two properties for each of the 12 datasets. Upon increasing the number of materials to 50, either TabPFN-3.5 or EpICL yielded the best agreement in all 24 cases. This was also the case for the larger training sets.

Of the 24 combinations of surrogate model and representation identified in Table~\ref{tab:regression} for a training set of 170 materials, 21 involved the use of an embedding derived from an interatomic potential, 17 of which corresponded to ORB. The advantage of the two foundation models persisted even when the choice of representation was fixed. In fact, for a given property, irrespective of which of the five representations was used, the best ranking was obtained with either TabPFN-3.5 or EpICL in all 120 comparisons.

In the case of leave-one-cluster-out cross-validation, the result of the comparison depended to some extent on the manner in which the clusters were defined. When the same partition based on the Magpie features was used for all five representations, one of the two foundation models yielded the best ranking in 115 of the 120 comparisons. An embedding was part of the best combination in 21 of the 24 cases, 13 of which corresponded to ORB.
The apparent advantage of the nearest-neighbor approximation using MACE over the GP trained on the Magpie features was considerably reduced when the clusters were determined separately for each representation (Section~S5 of the Supplementary Information).

As discussed in Section~\ref{sec:regression}, the ability of a model to rank the materials according to a given property does not necessarily imply that the values of the property are accurately predicted.
For example, of the 24 combinations yielding the best rankings when the clusters were defined using the Magpie features, 3 had negative values of \Rtwo{}, compared to only one when 170 materials were selected at random for training.
All four instances involved the two superconducting datasets for which the critical temperatures were determined experimentally.
In a separate comparison using the training and test sets of Lesser et al., both foundation models predicted the critical temperatures of the compounds in the GP-Tc dataset most accurately using the Magpie features. For both models the use of the published graphlet histograms together with the site-symmetry features also resulted in higher values of \Rtwo{} than those obtained using any of the three interatomic potential embeddings (Section~S7 of the Supplementary Information).

In the case of the AFLOW thermal dataset, the same combination of surrogate model and representation, i.e., EpICL and ORB, yielded the best ranking of the materials according to both their thermal conductivity ($\rho=0.86$) and bulk modulus ($\rho=0.97$). With the MACE embedding, the corresponding coefficients obtained with EpICL were 0.79 and 0.96. On the basis of these results alone, one would have been inclined to use EpICL in conjunction with ORB in the optimization. As can be seen in Table~S14, very little would have been gained by changing the representation from ORB to MACE, although it was the latter that resulted in the lowest mean hypervolume regret after 50 iterations of BO with $q=3$ (0.9\% compared to 1.0\% for ORB). The difference between the two mean regrets was not, however, consistent over the 10 initial sets of materials, MACE yielding the lower regret for six of these and ORB for the remaining four.

In only 3 of the 12 datasets was one of the combinations that best reproduced the ranking of the materials according to either property also among those with the lowest mean regret. In the remaining nine datasets, the 10 initial sets of materials were nevertheless insufficient to distinguish at least one of these combinations from the combination yielding the lowest mean regret (Section~S5.1 of the Supplementary Information). There was, however, a tendency for the regret to decrease with increasing accuracy of the ranking. For each of the 25 combinations of surrogate model and representation, we averaged the two rank correlation coefficients obtained using 170 materials for training. For a given dataset, we then calculated the correlation between these averages and the corresponding mean regrets after 50 iterations of BO with $q=3$ and 10 principal components. The resulting Spearman correlation was negative in 10 of the 12 datasets, the median being $-0.41$.

If the only error in the ranking of the materials according to a given property consists of interchanging two consecutive ranks, the decrease in the Spearman rank correlation coefficient is independent of the position of the two materials in the ranking, provided there are no ties. The consequences for the selection of the next material to be evaluated may, however, be quite different depending on whether the two materials lie in the immediate vicinity of the Pareto front or are far removed from it. Furthermore, the ranking of the materials on the basis of the predicted values of their properties alone gives no indication of the extent to which the estimates of the epistemic uncertainty are useful in identifying materials likely to extend the Pareto front.

\input{tables/regression_best}

\FloatBarrier
\subsection{Optimization with one surrogate}
\label{sec:res_single}

\begin{figure*}[tp]
\centering
\includegraphics[width=0.92\textwidth]{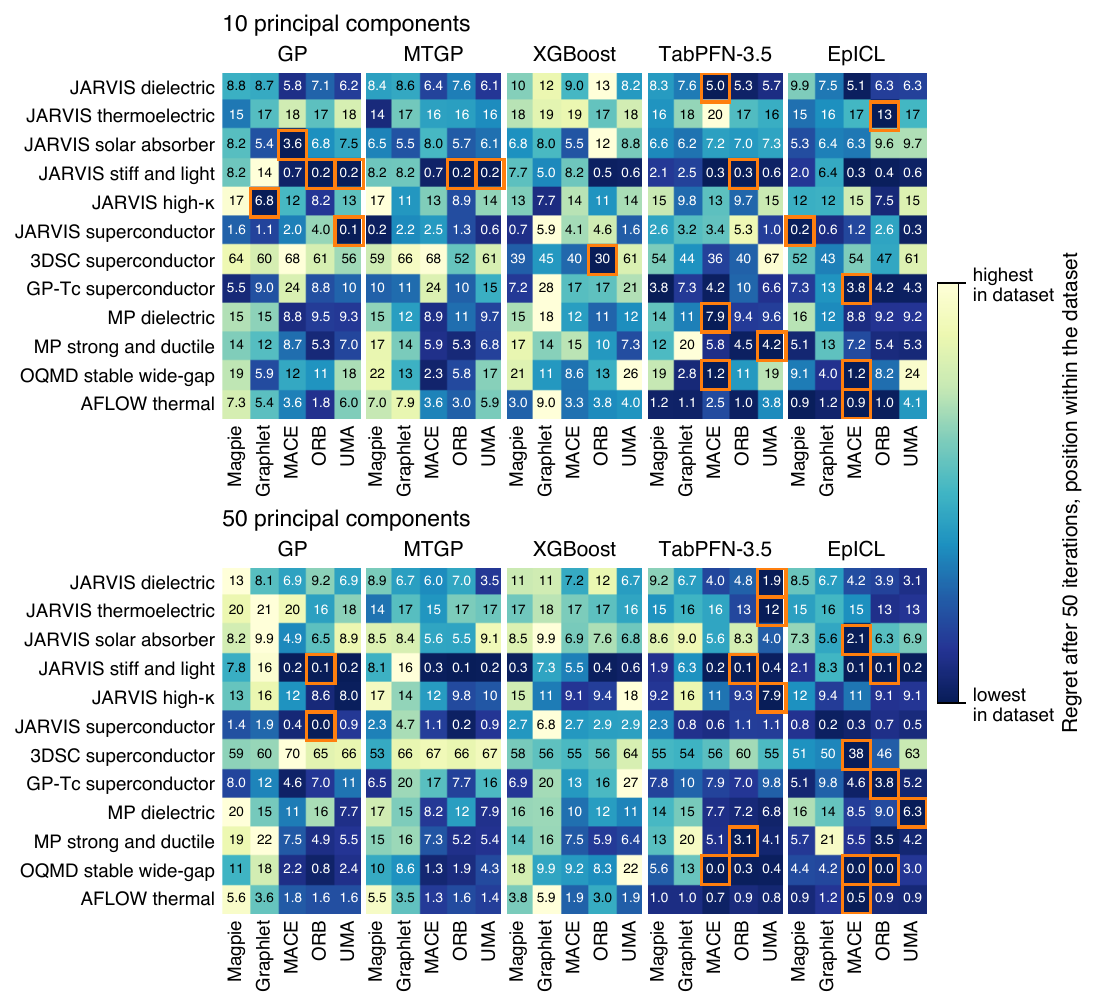}
\caption{Hypervolume regret in percent after 50 iterations of three entries, mean of 10 seeds, for every dataset (rows), surrogate and descriptor (columns), with 10 and with 50 principal components. Cells show one decimal below 10 and whole numbers from 10 on. The shade of a cell gives its position between the lowest and the highest regret of its dataset in that panel. The lowest regret of a dataset is outlined, together with every value less than 0.05 percentage points above it.}
\label{fig:regret_q3}
\end{figure*}

In the search for materials having a high electronic dielectric constant and a large band gap (JARVIS dielectric), the use of EpICL in conjunction with the MACE embedding resulted in a reduction of the mean hypervolume regret from 8.8 to 5.1\% relative to that obtained using a GP and the Magpie features (Fig.~\ref{fig:regret_q3}).
In both cases, the first 10 principal components were used to represent the materials and the optimization was carried out for 50 iterations, selecting three materials at a time.
Since both the surrogate model and the representation of the materials were changed, it is instructive to examine the effect of changing only one of the two.
When the MACE embedding was used in conjunction with the GP, the regret decreased from 8.8 to 5.8\%.
When the Magpie features were retained and the GP was replaced by EpICL, however, the regret increased slightly, from 8.8 to 9.9\%.
Thus, in this particular case, most of the improvement could be accounted for by a change in the representation of the materials alone.

As can be seen in Table~\ref{tab:fixed}, the use of EpICL in conjunction with MACE resulted in a lower mean regret than that obtained with the GP and Magpie, in 11 of the 12 problems with 10 principal components and in all 12 with 50.
When the MACE embedding was also used to represent the materials in the calculations with the GP, the number of problems for which EpICL yielded a lower regret decreased to 9 and 11, respectively.
For all six combinations of foundation model and embedding, the improvement over the GP on Magpie was observed in at least 9 of the 12 problems with 10 principal components and in at least 10 with 50.
Upon using the same embedding for the GP and the foundation model, however, this number varied from 5 to 9 for 10 principal components and from 7 to 11 for 50.

\input{tables/fixed_combinations}

It is interesting to note that even for a given materials design problem and a given surrogate, the representation of the materials yielding the lowest regret depended on the number of principal components retained.
In the case of the JARVIS dielectric dataset, for example, the lowest mean regret with the GP was obtained using MACE for 10 principal components. With 50 components, the mean regrets obtained with MACE and UMA both amounted to 6.9\% to the precision reported in Table~\ref{tab:one_selected}.
Considering the five surrogates and the 12 datasets, there are 60 such comparisons of the different representations.
In 41 of these, an embedding derived from an interatomic potential yielded the lowest mean regret when 10 principal components were retained. This number increased to 51 upon retaining 50 principal components.
Omitting the standardization of the Magpie features prior to the PCA did not alter the general trend (Table~S54).

\input{tables/best_per_pool}

\input{tables/one_surrogate_selected}

Of particular interest is the extent to which the ability of the foundation models to reproduce the ranking of the materials translated into an improvement in the efficiency of the optimization.
As discussed in Section~\ref{sec:res_regression}, when 170 materials were used for training and 10 principal components were retained, either TabPFN-3.5 or EpICL best reproduced the ranking of the materials according to either property, irrespective of the choice of dataset or representation.
After the evaluation of the same number of materials in the course of the optimization ($q=3$), however, a foundation model yielded a lower mean regret than all three of the other surrogates (GP, MTGP and XGBoost) in only 40 of the 60 comparisons.
In arriving at this number, differences in mean regret of less than 0.05 percentage points were not counted in favor of either model (Section~\ref{sec:protocol}).

\begin{figure*}[tp]
\centering
\includegraphics[width=0.9\textwidth]{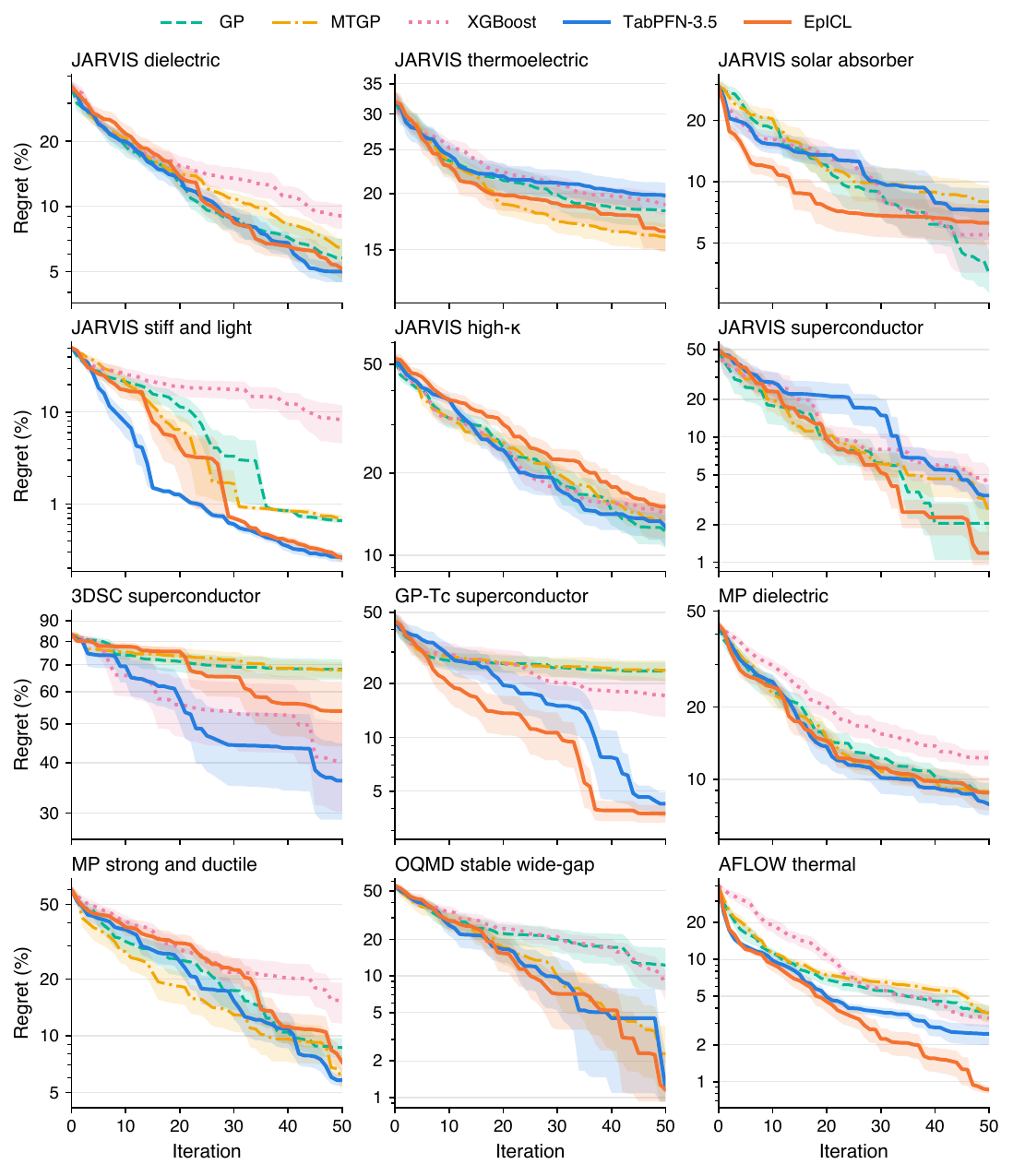}
\caption{Hypervolume regret in percent against the iteration for the five surrogates on the MACE embedding with 10 principal components and three entries per iteration, one panel per dataset. Lines give the mean of 10 seeds and bands one standard error of the mean. The regret axis is logarithmic and has its own range in each panel.}
\label{fig:curves}
\end{figure*}

Had the comparison been made after only 10 iterations, we would have arrived at essentially the same result, i.e., 38 of the 60 comparisons would have favored the foundation models.
With 50 principal components, however, the comparison depended to a much greater extent on the number of iterations of the optimization. The number of comparisons favoring the foundation models increased from 32 after 10 iterations to 42 after 25 and to 50 after 50 iterations, compared to 38, 35 and 40, respectively, for 10 principal components.
Figure~\ref{fig:curves} illustrates the evolution of the regret for the MACE embedding with 10 principal components (see also Section~S4 of the Supplementary Information).
When five materials were selected at a time, the corresponding counts after 50 iterations were 36 and 41 for 10 and 50 principal components, respectively (Tables~S3 to S14).

On increasing the number of principal components from 10 to 50, the final regret decreased in 43 of the 60 cases considered for EpICL and in 41 for TabPFN-3.5.
For the GP the corresponding number was 31, compared to 36 and 37 for the MTGP and XGBoost, respectively.
When we allowed the length scale of the GP to vary from one principal component to another, the corresponding number increased from 31 to 36 (Tables~S57 and~S58).

The distinction between changing the surrogate alone and changing both the surrogate and the representation is also apparent in the statistical analysis.
For example, the difference in mean regret between EpICL on MACE and the GP on Magpie was statistically significant for both 10 and 50 principal components ($q=3$, $p = 0.04$ and $0.02$, respectively, after correction for multiple comparisons).
For the analogous comparisons of TabPFN-3.5 on the three embeddings to the GP on Magpie, the corrected values of $p$ ranged from 0.23 to 0.57 with 10 principal components and from 0.02 to 0.11 with 50.
When the difference in regret between EpICL and the GP was calculated for the same representation and subsequently averaged over the five representations of a given dataset, the difference in favor of EpICL was significant only for 50 principal components ($p = 0.02$).
For TabPFN-3.5 the corresponding values of $p$ were 0.57 and 0.06 for 10 and 50 principal components, respectively.
The unadjusted and adjusted values of $p$ for all 40 comparisons are given in Table~S61.

In practice, both the surrogate model and the representation of the materials must be chosen prior to the optimization. In Table~\ref{tab:best}, on the other hand, we identified the combination yielding the lowest mean regret for a given dataset after carrying out the optimization for all 25 combinations.
In 7 of the 12 datasets only combinations involving a foundation model yielded the minimum regret for 10 principal components. This number increased to 10 for 50 principal components.
The identification of a single combination in Table~\ref{tab:best} does not imply that the minimum was unique.
For example, in the case of the JARVIS stiff and light dataset, the difference in mean regret between the GP and TabPFN-3.5 using ORB was less than 0.05 percentage points for both choices of the number of principal components (Table~S6).
Thus, although the GP and TabPFN-3.5 appear in different columns of Table~\ref{tab:best}, the two were considered tied in both cases (Section~\ref{sec:protocol}).

Furthermore, the 10 initial sets of materials were not always sufficient to distinguish the combination identified in Table~\ref{tab:best} from the remaining 24.
For each of the latter, we compared the regrets obtained for the 10 initial sets with those obtained using the combination with the lowest mean regret, pairing the calculations initiated with the same 20 materials (Section~S5.1 of the Supplementary Information).
With 10 principal components, the difference was not statistically significant for 5 to 15 of the 24 combinations, depending on the dataset (two-sided Wilcoxon signed-rank test, $p\geq0.05$ without correction for multiple comparisons).
In 11 of the 12 datasets, these included at least one combination involving the GP, the MTGP or XGBoost (Table~S62).
With 50 principal components, the number of such combinations ranged from 0 to 14.

In 10 of the 12 datasets, all 25 combinations of surrogate model and representation yielded a lower mean regret after 50 iterations of BO with $q=3$ than that obtained by selecting the materials at random starting from the same 20 materials (Tables~\ref{tab:best} and~S59). Here we retained 10 principal components. With 50 principal components, this was the case in 9 datasets.
For the JARVIS thermoelectric dataset with 50 principal components, 24 of the 25 combinations improved upon random selection.
In the case of the GP-Tc dataset, 19 of the 25 combinations yielded a lower regret than random selection when 10 principal components were retained and 22 when 50 were retained. In both cases these included all the combinations involving a foundation model.

The results obtained for the 3DSC superconductor dataset illustrate the importance of including the random search in the comparison.
With 10 principal components, only 5 of the 25 combinations resulted in a lower mean regret than that obtained by selecting the materials at random.
Two of these five involved a foundation model in conjunction with an interatomic potential embedding (Table~\ref{tab:fixed}). Upon increasing the number of principal components to 50, EpICL in conjunction with MACE was the only one of the 25 combinations to yield a lower mean regret than random selection.
The change from the GP and Magpie to EpICL and MACE resulted in a reduction of the mean regret from 59.1 to 38.3\%.
The mean regret obtained by selecting the materials at random, however, was 40.5\%.
Thus, while the improvement relative to the GP and Magpie amounted to 20.8 percentage points, that relative to random selection was only 2.1 percentage points.

\subsection{Coordinated and independent batch selection}
\label{sec:res_multi}

In the case of the 3DSC superconductor dataset discussed above, the mean hypervolume regret after 50 iterations of BO was 47.2\% when the GP was used to select all 10 materials to be evaluated at a given iteration (Table~\ref{tab:batch_pools}).
Upon allowing the GP to select only two of the materials and distributing the selection of the remaining eight equally among the other four surrogate models, the regret decreased to 3.0\% and 3.2\% for coordinated and independent batch selection, respectively.
In all three calculations, the materials were represented by the first 10 principal components of the MACE embedding.

On the basis of these results alone, one would be inclined to conclude that there was a considerable advantage to using more than one surrogate model in the selection of a batch.
The extent of this advantage depended, however, on which of the models was used for the comparison.
When the selection of all 10 materials was left to TabPFN-3.5, the mean regret was 8.6\%, while the use of EpICL alone resulted in a regret of only 1.1\%.

To determine to what extent the improvement over the GP observed in the case of the 3DSC dataset could be generalized to the other materials design problems, we calculated the difference in mean regret between coordinated batch selection and the use of the GP alone for a given representation and averaged this difference over the five representations of the materials (Tables~S15 to S26).
As can be seen in Table~S60, coordinated batch selection resulted in a lower regret than the use of the GP alone in 9 of the 12 datasets when 10 principal components were retained and in 11 when 50 were retained.
After correction for multiple comparisons, the difference was statistically significant only when 50 principal components were retained ($p=0.21$ and $0.030$ for 10 and 50 components, respectively).

When either EpICL or TabPFN-3.5 alone selected all ten materials, the mean regret was lower than that obtained with the GP in 10 of the 12 datasets with 10 principal components. With 50 components, the corresponding numbers were 11 and 10, respectively.
In fact, with 10 principal components, coordinated batch selection resulted in a lower regret than the use of EpICL alone in 5 of the 12 datasets, a higher regret in 4 and essentially the same regret in the remaining 3.
With 50 principal components, the corresponding numbers were 3, 5 and 4.
For neither choice of the number of principal components was the difference between coordinated batch selection and the use of either foundation model alone statistically significant after correction for multiple comparisons ($p=1.00$ in all four cases).

In selecting a material for inclusion in a batch, there appeared to be little advantage to accounting for the pending evaluations of the other surrogates (Section~\ref{sec:multimodel}).
In fact, with 10 principal components the mean regret averaged over the five representations was lower for independent batch selection in 7 of the 12 datasets and higher in one, the two procedures being tied in the remaining 4 (Section~\ref{sec:protocol}).
The average decrease in regret over the 12 datasets, however, amounted to only 0.22 percentage points.
With 50 principal components, independent selection resulted in a lower regret in 4 datasets and coordinated selection in 1, the two procedures being tied in the remaining 7.
For neither choice of the number of principal components was the difference statistically significant after correction for multiple comparisons ($p=0.57$ in both cases, respectively).

In interpreting these results, it is important to recall that the relative performance of the different surrogate models is, in general, unknown prior to initiating the optimization.
In our previous work on Bayesian optimization under model uncertainty (BOMU)~\cite{talapatra2018autonomous}, the contribution of a given model to the expected improvement was weighted by the posterior probability of the model, which was updated as additional observations became available.
In the present work, the number of materials selected by each of the five models was fixed at two throughout the optimization.

In the case of the 3DSC superconductor dataset, for example, the mean regret obtained using coordinated batch selection with the first 10 principal components of the MACE embedding exceeded that obtained using EpICL alone by 1.9 percentage points.
Relative to the GP alone, on the other hand, the same procedure resulted in a decrease in the mean regret of 44.2 percentage points.
Thus, even if the use of several models does not improve upon the best of the individual models, distributing the selection of a batch among them may reduce the penalty associated with a poor choice of surrogate prior to initiating the optimization.

\input{tables/batch_per_pool}

\FloatBarrier
\subsection{Multi-task use of the foundation models}
\label{sec:res_multitask}

\begin{figure*}[tp]
\centering
\includegraphics[width=0.86\textwidth]{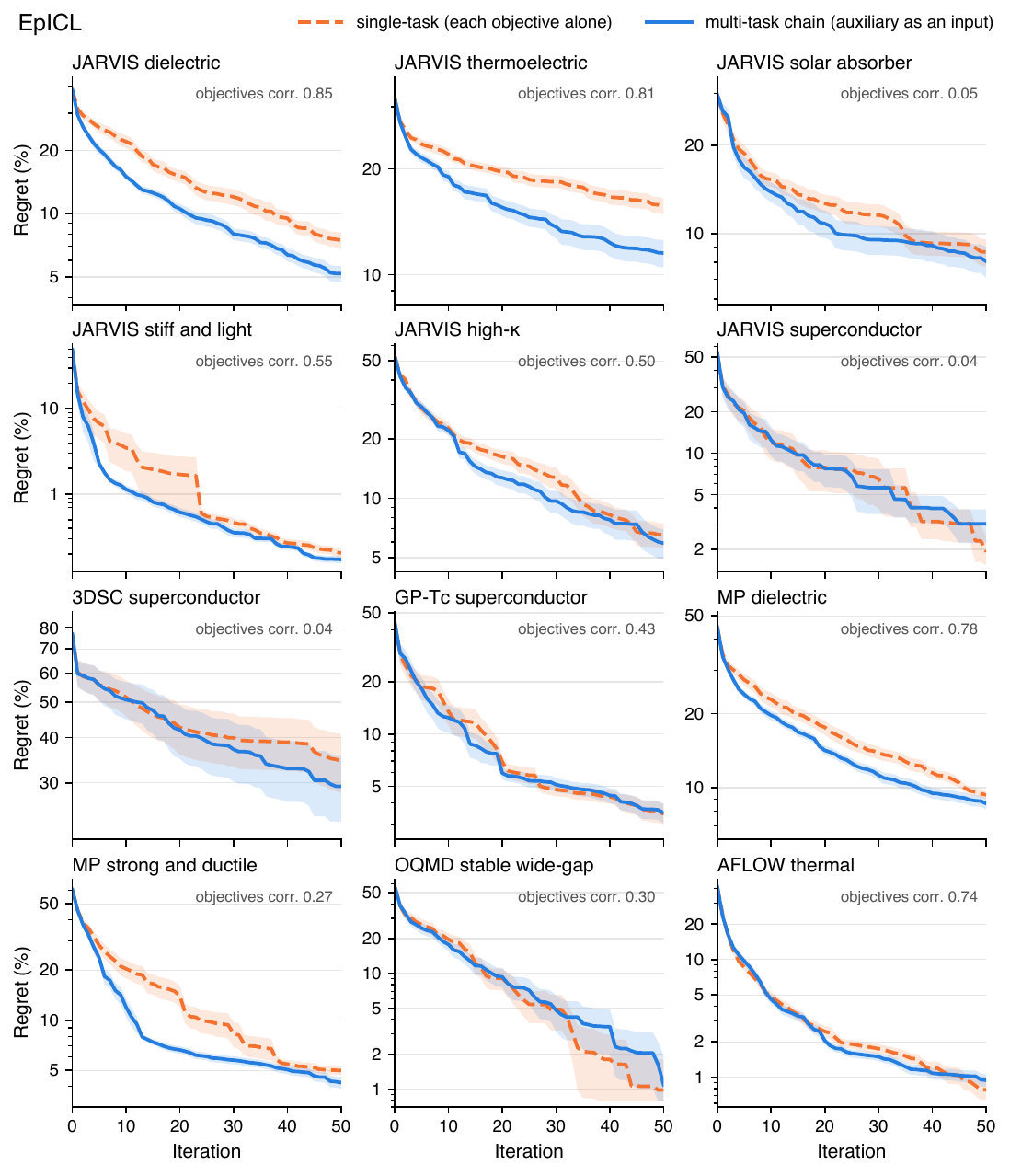}
\caption{Hypervolume regret in percent against the iteration with EpICL for the multi-task chain (solid) and single-task models (dashed), one panel per dataset, when both objectives are known at 20 entries and the auxiliary objective alone at 200 more. The runs use the ORB embedding with 10 principal components and three entries per iteration, and lines give the mean of 20 runs, two targets with 10 seeds each, with bands of one standard error of the mean. The regret axis is logarithmic with its own range in each panel, and the correlation printed in each panel is the absolute rank correlation of the two objectives of the dataset.}
\label{fig:mt_bo_epicl}
\end{figure*}
\begin{figure*}[tp]
\centering
\includegraphics[width=0.86\textwidth]{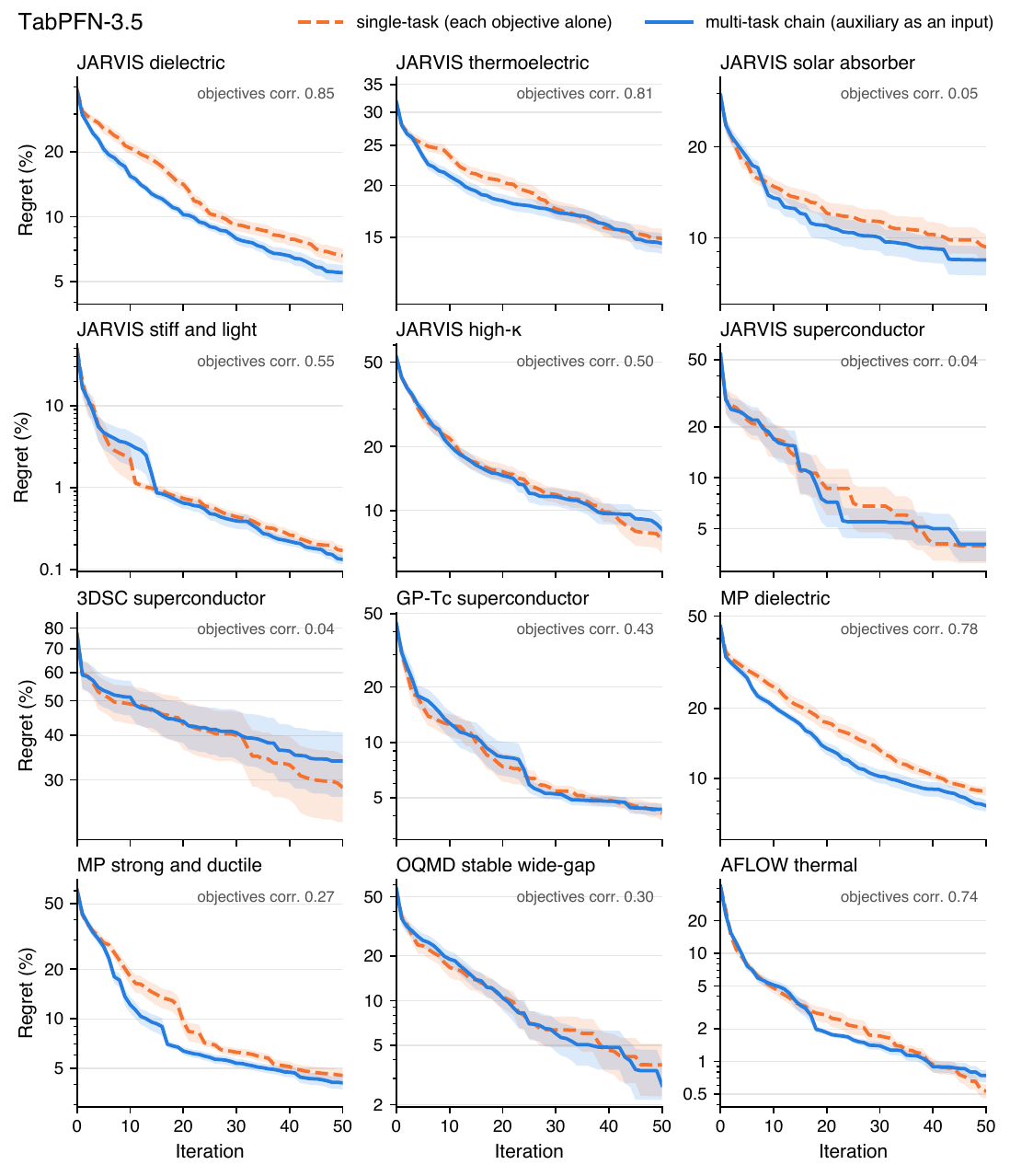}
\caption{Hypervolume regret in percent against the iteration with TabPFN-3.5 for the multi-task chain (solid) and single-task models (dashed), one panel per dataset, with the start, descriptor and batch size of Fig.~\ref{fig:mt_bo_epicl}. Lines give the mean of 20 runs, two targets with 10 seeds each, and bands one standard error of the mean. Axes and the correlation printed in each panel are as in Fig.~\ref{fig:mt_bo_epicl}.}
\label{fig:mt_bo_tabpfn}
\end{figure*}
Returning to the example discussed in Section~\ref{sec:multitask}, we assumed that the bulk moduli and densities of 30 materials in the JARVIS stiff and light dataset, as well as the densities of an additional 200 materials, were known.
We first used EpICL to predict the densities of the materials in the test set and subsequently used these predictions as additional inputs in estimating their bulk moduli (Fig.~\ref{fig:mt_schematic}).
Averaged over the five representations of the materials and the 10 initial sets of training data, the decrease in the mean absolute error in the prediction of the bulk modulus relative to that obtained with the single-task model amounted to 10.4\,\% (Table~S64).
When we used the actual densities of the materials in the test set in place of the predicted values, the decrease in the error amounted to 17.1\,\%.
The corresponding decreases for TabPFN-3.5 were 10.9 and 16.8\,\%, respectively (Table~S63).

Of particular interest is the fact that in the first of these calculations the density of the material for which we wished to estimate the bulk modulus was itself unknown.
We were thus able to improve the estimate of the bulk modulus of a given material by making use of the densities of \emph{other} materials.
In preliminary calculations involving six of the datasets, we had assumed that the two properties of interest were known for exactly the same set of materials.
Under these circumstances, very little was gained by using the predicted value of one of the properties as an additional input in the prediction of the other (Section~S6 of the Supplementary Information).

The extent to which knowledge of one of the properties contributed to improving the prediction of the other depended, however, on the degree of correlation between the two (Fig.~S33).
Consider, for example, the six datasets for which the absolute value of the Spearman rank correlation coefficient was greater than or equal to 0.5.
For a given dataset, we could take either of the two properties as the property to be predicted and represent the materials in five different ways.
For the four combinations of training set sizes considered here (Section~\ref{sec:multitask}), we had a total of 240 comparisons with the corresponding single-task model.
In all 240 cases, the use of the predicted value of the auxiliary property resulted in a decrease in the mean absolute error for both EpICL and TabPFN-3.5.

As in the case of the bulk modulus, the magnitude of this decrease depended on whether or not the auxiliary property of the material in question was known.
For EpICL, for example, the median decrease in the error amounted to 11\,\% when we had to estimate this property and to 22\,\% when its value was known.
The corresponding decreases for TabPFN-3.5 were 10 and 21\,\%, respectively.
On the other hand, when the absolute value of the rank correlation coefficient was between 0.1 and 0.5, the median decrease in the error obtained using the predicted value of the auxiliary property was of the order of 1\,\% or less.
For values below 0.1, the decrease was negligible.

In comparing these results to those obtained with the MTGP (Tables~S63 and~S64), it is worth pointing out that for all six datasets discussed above the rank correlation between the two objectives, expressed in the form used in the optimization, was negative.
As discussed in Section~\ref{sec:surrogates}, the particular implementation of the MTGP used in this work precludes negative values of the covariance between tasks.

In the search for materials of high stiffness and low density, the density plays a dual role.
Thus, whenever the density of a candidate material was known, we made use of it in evaluating the acquisition function irrespective of whether we used the single-task or the multi-task model.
What we wished to establish was the extent to which making use of this same information in estimating the bulk modulus would enable us to identify materials of high stiffness and low density in fewer iterations.

For this purpose, we assumed that the bulk moduli and densities of 20 materials and the densities of an additional 200 materials were known.
After 10 iterations of BO using EpICL, the hypervolume regret amounted to $(5.6\pm10.0)\,\%$ when the two properties were modeled independently and to $(0.8\pm0.3)\,\%$ when the density was also used in estimating the bulk modulus (Table~S66).
The values following the $\pm$ sign correspond to the standard deviations over the 10 initial sets of materials.
As can be seen from the dispersion in the results of the first set of calculations, the mean regret in this case depended considerably on the initial choice of materials.
After 50 iterations, the mean regrets were 0.2 and 0.1\,\%, respectively.

When we repeated the calculations assuming that the bulk moduli of the additional 200 materials were known instead of their densities, we obtained essentially the same mean regret after 10 iterations with the single-task and multi-task models, i.e., $(1.4\pm0.3)\,\%$ and $(1.5\pm0.5)\,\%$, respectively (Table~S66).

In Figs.~\ref{fig:mt_bo_epicl} and~\ref{fig:mt_bo_tabpfn} we have averaged the regret over the two choices of target property and the 10 initial sets of materials.
After 30 iterations, for example, the mean regret obtained with EpICL was lower for the multi-task model in 11 of the 12 datasets, the median difference over the 12 datasets amounting to 2.3 percentage points.
The mean regret was also lower in 11 datasets after 10 and 20 iterations.
By the end of the optimization, however, the median difference had decreased to 0.6 percentage points.
In the case of TabPFN-3.5, the mean regret was lower for the multi-task model in 10 of the 12 datasets after 20 and 30 iterations and in six after 10 and 50 iterations (Table~S65).
These comparisons were restricted to the ORB embedding and the initial training set sizes and acquisition function described in Section~\ref{sec:multitask}.
The differences in regret were not subjected to the multiple-comparison tests of Section~\ref{sec:protocol}.

In interpreting these results, it is useful to recall that at the beginning of the optimization the auxiliary property was known for 220 materials and the property we wished to predict for only 20.
Since we evaluated three additional materials at a time, by the end of the optimization we had increased the number of materials for which the latter property was known from 20 to 170.
One would thus expect the availability of additional information on a correlated property to be of greater consequence during the earlier stages of the search, when relatively few measurements of the property of interest are available.

\subsection{Limitations}
\label{sec:limitations}

In the search for stiff and light materials, for example, we had at our disposal the bulk moduli and densities of 4\,912 compounds (Table~\ref{tab:pools}).
Of these, 28 constituted the Pareto front.
Had we included in the search all the compounds satisfying the selection criteria of Section~\ref{sec:pools}, some of these 28 compounds might have ceased to be Pareto optimal.
In seven of the 12 problems considered in this work, we selected at random 5\,000 of the compounds satisfying these criteria prior to excluding those for which the requisite descriptors were unavailable.
Furthermore, the values of 18 of the 24 objectives were obtained from density functional theory calculations or from models based on these calculations.
Thus, even if we were to restrict ourselves to the same set of compounds, the Pareto front determined experimentally need not coincide with that obtained in this work.

In the case of the JARVIS superconductors and the OQMD stable wide-gap compounds, only four materials constituted the Pareto front.
With three materials selected at a time, the entire front was recovered in 22 to 46\,\% of the runs.
Once all four materials had been identified, the hypervolume regret was zero, irrespective of the number of evaluations required to identify them.
For these runs, a comparison of the regrets at the end of the optimization gives no indication of how much sooner one would have identified the four materials using one surrogate model as opposed to another.

In comparing the performance of the surrogate models over the 12 materials design problems, it is also useful to recall that a given compound could have been considered in more than one of these problems.
Six of the datasets were derived from the same JARVIS table, with as many as 3\,254 compounds common to two datasets.
In four problems, one of the objectives was to minimize the raw-material cost.
Since the price assigned to Fe was approximately one fourth that of the next least expensive element, Fe-containing compounds predominated at the low-cost end of the corresponding Pareto fronts.
The 12 comparisons cannot, therefore, be considered independent.

In the case of the GP-Tc dataset, the composition of the unit cell used to calculate the embedding did not always correspond to that of the compound for which the superconducting critical temperature was measured.
In ordering the partially occupied sites or sites occupied by more than one element, at least one of the elements present in the reported structure was lost in 1\,512 of the 4\,039 entries.
Furthermore, as discussed in Section~\ref{sec:pools}, for compounds obtained by artificially doping a parent compound, a change in the concentration of the dopant alone had no effect on the embedding.

While we assumed that the properties of the materials in the test set were unknown, we made use of their descriptors in calculating the principal components.
This is precisely the information we would have at our disposal if we wished to select, from a prescribed set of materials, those whose properties we were to measure.
The regression calculations thus give no indication of the accuracy with which we could predict the properties of materials added to this set at a later date.
We also restricted these calculations to the first 10 principal components.
In the separate comparison with GP-Tc, only the compounds in the training set were used to calculate the principal components (Section~S7).

Finally, the fact that we did not have to fit the foundation models did not imply that less time was required to carry out the optimization.
For example, when we retained 10 principal components and selected three materials at a time, the median time required to complete the 50 iterations was 46\,s for the GP, 128\,s for EpICL and 244\,s for TabPFN-3.5 (Table~S55).
These times are only indicative, since the calculations were carried out on different types of GPUs and in some cases several calculations were carried out simultaneously on the same GPU.
The extent to which the choice of GPU affected the reproducibility of the calculations is discussed in Section~S5.1 of the Supplementary Information.

%% file: tables/regression_best.tex
\begin{table*}[t]
\centering
\caption{Regression on the candidate datasets with 10 principal components: for each dataset and objective, the surrogate and descriptor with the highest Spearman correlation $\rho$ on held-out entries and the \Rtwo{} of that combination, beside $\rho$ of the GP on Magpie features (GP/M) and of the best nearest-neighbor baseline (1-NN), with random training sets of 170 entries (median of 10 seeds) and under leave-one-cluster-out cross-validation with shared clusters (median of the 9 or 10 clusters). The highest of the three values of $\rho$ is in bold, and a negative \Rtwo{} means a larger squared error than predicting the mean of the held-out entries. Tab: TabPFN-3.5; Ep: EpICL; Gra: graphlet histograms. All surrogates, descriptors and protocols are in the supplementary information.}
\label{tab:regression}
\footnotesize
\setlength{\tabcolsep}{3pt}
\begin{tabular}{@{}llcrrrrcrrrr@{}}
\toprule
 & & \multicolumn{5}{c}{170 training entries} & \multicolumn{5}{c}{Leave-one-cluster-out} \\
\cmidrule(lr){3-7}\cmidrule(l){8-12}
Dataset & Objective & Highest & $\rho$ & \Rtwo{} & GP/M & 1-NN & Highest & $\rho$ & \Rtwo{} & GP/M & 1-NN \\
\midrule
JARVIS dielectric & dielectric constant & Ep, ORB & \textbf{0.88} & 0.69 & 0.81 & 0.76 & Ep, UMA & \textbf{0.87} & 0.68 & 0.72 & 0.70 \\
 & band gap & Ep, ORB & \textbf{0.81} & 0.70 & 0.71 & 0.64 & Ep, ORB & \textbf{0.80} & 0.66 & 0.64 & 0.60 \\
JARVIS thermoelectric & Seebeck coefficient & Ep, ORB & \textbf{0.54} & 0.27 & 0.39 & 0.36 & Ep, ORB & \textbf{0.54} & 0.28 & 0.31 & 0.33 \\
 & conductivity & Ep, ORB & \textbf{0.66} & 0.36 & 0.55 & 0.48 & Ep, ORB & \textbf{0.60} & 0.28 & 0.40 & 0.43 \\
JARVIS solar absorber & SLME & Ep, ORB & \textbf{0.75} & 0.48 & 0.63 & 0.58 & Tab, ORB & \textbf{0.70} & 0.40 & 0.50 & 0.48 \\
 & raw-material cost & Ep, Gra & \textbf{0.62} & 0.40 & 0.51 & 0.46 & Tab, Magpie & \textbf{0.58} & 0.17 & 0.24 & 0.36 \\
JARVIS stiff and light & bulk modulus & Tab, ORB & \textbf{0.89} & 0.77 & 0.75 & 0.74 & Tab, ORB & \textbf{0.86} & 0.73 & 0.68 & 0.72 \\
 & density & Tab, Gra & \textbf{0.95} & 0.90 & 0.93 & 0.81 & Tab, Gra & \textbf{0.89} & 0.75 & 0.84 & 0.66 \\
JARVIS high-$\kappa$ & static dielectric element & Tab, ORB & \textbf{0.71} & 0.44 & 0.61 & 0.56 & Tab, ORB & \textbf{0.69} & 0.42 & 0.46 & 0.54 \\
 & band gap & Ep, ORB & \textbf{0.85} & 0.78 & 0.74 & 0.69 & Ep, ORB & \textbf{0.76} & 0.70 & 0.56 & 0.55 \\
JARVIS superconductor & $T_\mathrm{c}$ & Tab, ORB & \textbf{0.61} & 0.09 & 0.26 & 0.44 & Tab, ORB & \textbf{0.69} & 0.08 & 0.23 & 0.43 \\
 & raw-material cost & Ep, MACE & \textbf{0.82} & 0.71 & 0.71 & 0.65 & Ep, MACE & \textbf{0.79} & 0.47 & 0.41 & 0.65 \\
3DSC superconductor & $T_\mathrm{c}$ & Tab, ORB & \textbf{0.28} & $-$0.07 & 0.10 & 0.24 & Tab, ORB & \textbf{0.30} & $-$0.21 & 0.16 & 0.22 \\
 & raw-material cost & Ep, MACE & \textbf{0.74} & 0.53 & 0.65 & 0.56 & Ep, MACE & \textbf{0.78} & 0.55 & 0.45 & 0.57 \\
GP-Tc superconductor & $T_\mathrm{c}$ & Tab, ORB & \textbf{0.86} & 0.77 & 0.80 & 0.82 & Ep, Gra & \textbf{0.45} & $-$0.70 & 0.04 & 0.33 \\
 & raw-material cost & Ep, Magpie & \textbf{0.76} & 0.60 & 0.68 & 0.67 & Tab, MACE & \textbf{0.56} & $-$0.04 & 0.11 & 0.45 \\
MP dielectric & refractive index & Tab, ORB & \textbf{0.91} & 0.76 & 0.85 & 0.81 & Tab, UMA & \textbf{0.90} & 0.74 & 0.77 & 0.77 \\
 & band gap & Ep, ORB & \textbf{0.82} & 0.72 & 0.68 & 0.65 & Ep, ORB & \textbf{0.79} & 0.71 & 0.51 & 0.55 \\
MP strong and ductile & shear modulus & Tab, UMA & \textbf{0.88} & 0.81 & 0.73 & 0.72 & Tab, UMA & \textbf{0.85} & 0.79 & 0.60 & 0.68 \\
 & Pugh ratio & Tab, ORB & \textbf{0.62} & 0.24 & 0.43 & 0.42 & Tab, ORB & \textbf{0.68} & 0.26 & 0.46 & 0.48 \\
OQMD stable wide-gap & decomposition energy & Ep, UMA & \textbf{0.39} & 0.15 & 0.17 & 0.24 & Tab, UMA & \textbf{0.49} & 0.24 & 0.20 & 0.28 \\
 & band gap & Ep, ORB & \textbf{0.82} & 0.69 & 0.61 & 0.67 & Tab, ORB & \textbf{0.84} & 0.68 & 0.40 & 0.68 \\
AFLOW thermal & thermal conductivity & Ep, ORB & \textbf{0.86} & 0.77 & 0.76 & 0.72 & Ep, UMA & \textbf{0.83} & 0.64 & 0.61 & 0.62 \\
 & bulk modulus & Ep, ORB & \textbf{0.97} & 0.93 & 0.90 & 0.90 & Ep, ORB & \textbf{0.94} & 0.89 & 0.69 & 0.81 \\
\bottomrule
\end{tabular}
\end{table*}

%% file: tables/fixed_combinations.tex
\begin{table*}[t]
\centering
\caption{Fixed combinations of a foundation model and an interatomic-potential embedding with three entries per iteration, compared dataset by dataset with the GP on Magpie features (GP/M), with the GP on the same embedding (GP/E) and with the GP that has one length scale per input on Magpie features (GP$_\ell$/M): the number of the 12 datasets in which the mean regret after 50 iterations of 10 seeds of the combination is lower by at least 0.05 percentage points, and the range over the datasets of the regret of the GP on Magpie features minus that of the combination, in percentage points. The highest count of a column is in bold.}
\label{tab:fixed}
\footnotesize
\setlength{\tabcolsep}{3.5pt}
\begin{tabular}{@{}llrcrrcrcrr@{}}
\toprule
 & & \multicolumn{4}{c}{10 principal components} & & \multicolumn{4}{c}{50 principal components} \\
\cmidrule(lr){3-6}\cmidrule(l){8-11}
 & & \multicolumn{2}{c}{GP/M} & GP/E & GP$_\ell$/M & & \multicolumn{2}{c}{GP/M} & GP/E & GP$_\ell$/M \\
\cmidrule(lr){3-4}\cmidrule(lr){5-5}\cmidrule(lr){6-6}\cmidrule(lr){8-9}\cmidrule(lr){10-10}\cmidrule(l){11-11}
Surrogate & Embedding & Below & Difference & Below & Below & & Below & Difference & Below & Below \\
\midrule
TabPFN-3.5 & MACE & 10 & $-$4.5 to 27.5 & 8 & 9 & & \textbf{12} & 0.1 to 14.3 & 9 & 9 \\
 & ORB & 9 & $-$4.9 to 23.9 & 6 & 8 & & 10 & $-$1.2 to 16.2 & 7 & 9 \\
 & UMA & 9 & $-$3.8 to 9.6 & 6 & 8 & & 11 & $-$1.8 to 15.3 & 10 & 10 \\
\addlinespace
EpICL & MACE & \textbf{11} & $-$1.3 to 17.9 & \textbf{9} & 9 & & \textbf{12} & 1.1 to 20.8 & \textbf{11} & \textbf{12} \\
 & ORB & 10 & $-$1.3 to 16.5 & \textbf{9} & \textbf{10} & & \textbf{12} & 0.7 to 15.9 & 9 & 11 \\
 & UMA & 9 & $-$5.4 to 8.6 & 5 & 9 & & 11 & $-$3.4 to 15.2 & 9 & 10 \\
\bottomrule
\end{tabular}
\end{table*}

%% file: tables/best_per_pool.tex
\begin{table*}[t]
\centering
\caption{Surrogate and descriptor with the lowest mean regret (\%) after 50 iterations of three entries in each dataset, with 10 and with 50 principal components, beside the regret of the GP on Magpie features (GP/M) and that of random selection from the same initial entries (Random). A dagger marks a dataset in which further combinations lie within 0.05 percentage points of the lowest. Tab: TabPFN-3.5; Ep: EpICL; XGB: XGBoost; Gra: graphlet histograms.}
\label{tab:best}
\small
\begin{tabular}{@{}lcrrcrrr@{}}
\toprule
 & \multicolumn{3}{c}{10 components} & \multicolumn{3}{c}{50 components} & \\
\cmidrule(lr){2-4}\cmidrule(lr){5-7}
Dataset & Lowest & Regret & GP/M & Lowest & Regret & GP/M & Random \\
\midrule
JARVIS dielectric & Tab, MACE & \textbf{5.0} & 8.8 & Tab, UMA & \textbf{1.9} & 13.3 & 18.3 \\
JARVIS thermoelectric & Ep, ORB & \textbf{13.1} & 15.2 & Tab, UMA & \textbf{11.6} & 19.6 & 20.4 \\
JARVIS solar absorber & GP, MACE & \textbf{3.6} & 8.2 & Ep, MACE & \textbf{2.1} & 8.2 & 13.2 \\
JARVIS stiff and light & GP, ORB$^{\dagger}$ & \textbf{0.2} & 8.2 & Tab, ORB$^{\dagger}$ & \textbf{0.1} & 7.8 & 28.0 \\
JARVIS high-$\kappa$ & GP, Gra & \textbf{6.8} & 17.1 & Tab, UMA & \textbf{7.9} & 13.5 & 27.4 \\
JARVIS superconductor & GP, UMA$^{\dagger}$ & \textbf{0.1} & 1.6 & GP, ORB & \textbf{0.0} & 1.4 & 12.6 \\
3DSC superconductor & XGB, ORB & \textbf{29.8} & 63.7 & Ep, MACE & \textbf{38.3} & 59.1 & 40.5 \\
GP-Tc superconductor & Ep, MACE & \textbf{3.8} & 5.5 & Ep, ORB & \textbf{3.8} & 8.0 & 17.0 \\
MP dielectric & Tab, MACE & \textbf{7.9} & 15.4 & Ep, UMA & \textbf{6.3} & 20.4 & 24.1 \\
MP strong and ductile & Tab, UMA & \textbf{4.2} & 13.8 & Tab, ORB & \textbf{3.1} & 19.4 & 36.5 \\
OQMD stable wide-gap & Ep, MACE$^{\dagger}$ & \textbf{1.2} & 19.1 & Tab, MACE$^{\dagger}$ & \textbf{0.0} & 11.1 & 28.6 \\
AFLOW thermal & Ep, MACE & \textbf{0.9} & 7.3 & Ep, MACE & \textbf{0.5} & 5.6 & 15.5 \\
\bottomrule
\end{tabular}
\end{table*}

%% file: tables/one_surrogate_selected.tex
\begin{table*}[t]
\centering
\caption{Regret (\%) after 50 iterations of three entries, mean of 10 seeds, for every surrogate and descriptor in four of the twelve datasets. The lowest regret of a dataset at a given number of principal components is in bold, with every value within 0.05 percentage points of it. The supplementary information gives the same table for all datasets, with standard deviations and for five entries per iteration.}
\label{tab:one_selected}
\footnotesize
\setlength{\tabcolsep}{4pt}
\begin{tabular}{@{}llrrrrrrrrrr@{}}
\toprule
 & & \multicolumn{5}{c}{10 principal components} & \multicolumn{5}{c}{50 principal components} \\
\cmidrule(lr){3-7}\cmidrule(l){8-12}
Dataset & Surrogate & Magpie & Graphlet & MACE & ORB & UMA & Magpie & Graphlet & MACE & ORB & UMA \\
\midrule
JARVIS dielectric & GP & 8.8 & 8.7 & 5.8 & 7.1 & 6.2 & 13.3 & 8.1 & 6.9 & 9.2 & 6.9 \\
 & MTGP & 8.4 & 8.6 & 6.4 & 7.6 & 6.1 & 8.9 & 6.7 & 6.0 & 7.0 & 3.5 \\
 & XGBoost & 10.0 & 11.9 & 9.0 & 12.9 & 8.2 & 10.6 & 10.8 & 7.2 & 11.8 & 6.7 \\
 & TabPFN-3.5 & 8.3 & 7.6 & \textbf{5.0} & 5.3 & 5.7 & 9.2 & 6.7 & 4.0 & 4.8 & \textbf{1.9} \\
 & EpICL & 9.9 & 7.5 & 5.1 & 6.3 & 6.3 & 8.5 & 6.7 & 4.2 & 3.9 & 3.1 \\
\addlinespace
JARVIS high-$\kappa$ & GP & 17.1 & \textbf{6.8} & 12.2 & 8.2 & 12.7 & 13.5 & 16.3 & 11.6 & 8.6 & 8.0 \\
 & MTGP & 17.4 & 11.0 & 13.4 & 8.9 & 13.8 & 16.8 & 14.3 & 11.9 & 9.8 & 10.1 \\
 & XGBoost & 13.4 & 7.7 & 14.5 & 10.9 & 14.2 & 15.4 & 11.0 & 9.1 & 9.4 & 17.6 \\
 & TabPFN-3.5 & 14.8 & 9.8 & 12.7 & 9.7 & 14.8 & 9.2 & 16.3 & 10.9 & 9.3 & \textbf{7.9} \\
 & EpICL & 11.8 & 11.9 & 15.0 & 7.5 & 15.5 & 11.5 & 9.4 & 10.9 & 9.1 & 9.1 \\
\addlinespace
3DSC superconductor & GP & 63.7 & 60.4 & 68.3 & 60.5 & 56.1 & 59.1 & 59.7 & 70.4 & 65.2 & 66.0 \\
 & MTGP & 59.5 & 65.6 & 67.9 & 52.0 & 60.6 & 53.2 & 65.8 & 67.0 & 65.9 & 67.4 \\
 & XGBoost & 39.4 & 45.1 & 40.4 & \textbf{29.8} & 61.1 & 58.0 & 56.3 & 55.0 & 56.1 & 64.1 \\
 & TabPFN-3.5 & 53.7 & 44.5 & 36.1 & 39.7 & 67.5 & 54.7 & 54.0 & 56.1 & 60.3 & 55.2 \\
 & EpICL & 51.5 & 42.6 & 53.8 & 47.1 & 61.5 & 50.6 & 49.5 & \textbf{38.3} & 46.3 & 62.5 \\
\addlinespace
GP-Tc superconductor & GP & 5.5 & 9.0 & 23.5 & 8.8 & 10.3 & 8.0 & 11.9 & 4.6 & 7.0 & 10.9 \\
 & MTGP & 10.1 & 10.7 & 23.7 & 10.0 & 15.4 & 6.5 & 19.6 & 16.5 & 7.7 & 16.1 \\
 & XGBoost & 7.2 & 28.2 & 17.1 & 17.4 & 21.2 & 6.9 & 19.8 & 13.2 & 15.9 & 27.0 \\
 & TabPFN-3.5 & 3.8 & 7.3 & 4.2 & 10.4 & 6.6 & 7.8 & 10.1 & 7.9 & 7.0 & 9.8 \\
 & EpICL & 7.3 & 13.2 & \textbf{3.8} & 4.2 & 4.3 & 5.1 & 9.8 & 4.6 & \textbf{3.8} & 5.2 \\
\bottomrule
\end{tabular}
\end{table*}

%% file: tables/batch_per_pool.tex
\begin{table*}[t]
\centering
\caption{Mean hypervolume regret (\%) over 10 seeds after 50 iterations with batches of ten materials. GP, TabPFN-3.5 and EpICL individually select all ten materials. In independent (Indep.) and coordinated (Coord.) batch selection, each surrogate selects two. For each row and dimensionality, bold indicates the minimum and means less than 0.05 percentage points above it before rounding. Values that round to the printed minimum are also bold for display purposes only. The Supplementary Information gives the standard deviations and results for the other three representations.}
\label{tab:batch_pools}
\footnotesize
\setlength{\tabcolsep}{3pt}
\begin{tabular}{@{}llrrrrr@{\hspace{10pt}}rrrrr@{}}
\toprule
 & & \multicolumn{5}{c}{10 principal components} & \multicolumn{5}{c}{50 principal components} \\
\cmidrule(lr){3-7}\cmidrule(l){8-12}
 & & \multicolumn{3}{c}{One surrogate} & \multicolumn{2}{c}{Five surrogates} & \multicolumn{3}{c}{One surrogate} & \multicolumn{2}{c}{Five surrogates} \\
\cmidrule(lr){3-5}\cmidrule(lr){6-7}\cmidrule(lr){8-10}\cmidrule(l){11-12}
Dataset & Descriptor & GP & TabPFN-3.5 & EpICL & Indep. & Coord. & GP & TabPFN-3.5 & EpICL & Indep. & Coord. \\
\midrule
JARVIS dielectric & Magpie & 5.1 & 3.2 & 3.5 & 2.6 & \textbf{2.4} & 5.9 & \textbf{1.8} & 3.1 & 2.7 & 2.8 \\
 & MACE & 1.3 & 1.3 & \textbf{1.1} & 1.2 & 1.3 & 1.4 & \textbf{0.9} & \textbf{0.9} & 1.0 & 1.0 \\
JARVIS thermoelectric & Magpie & \textbf{6.7} & 10.1 & 8.4 & 7.9 & 8.8 & 9.5 & 11.4 & 9.3 & 9.2 & \textbf{8.9} \\
 & MACE & 13.2 & 11.9 & 7.6 & \textbf{7.2} & \textbf{7.3} & 11.9 & 6.5 & 7.8 & \textbf{4.7} & 6.0 \\
JARVIS solar absorber & Magpie & 3.9 & 4.4 & 3.3 & \textbf{2.7} & 3.0 & 3.9 & 3.6 & 3.2 & \textbf{1.1} & \textbf{1.1} \\
 & MACE & 0.4 & 1.7 & 1.1 & 0.7 & \textbf{0.2} & 0.4 & 1.1 & 0.2 & \textbf{0.1} & \textbf{0.1} \\
JARVIS stiff and light & Magpie & 7.3 & \textbf{0.0} & \textbf{0.0} & \textbf{0.0} & \textbf{0.0} & 7.1 & \textbf{0.0} & \textbf{0.0} & \textbf{0.0} & \textbf{0.1} \\
 & MACE & 0.1 & \textbf{0.0} & \textbf{0.0} & \textbf{0.0} & \textbf{0.0} & \textbf{0.0} & \textbf{0.0} & \textbf{0.0} & \textbf{0.0} & \textbf{0.0} \\
JARVIS high-$\kappa$ & Magpie & 4.6 & 4.8 & 4.2 & \textbf{4.1} & \textbf{4.1} & 4.8 & 4.4 & 4.1 & 4.0 & \textbf{3.7} \\
 & MACE & \textbf{1.0} & 1.2 & 2.1 & 2.2 & 5.7 & 1.3 & \textbf{0.4} & 0.5 & 0.9 & 0.7 \\
JARVIS superconductor & Magpie & \textbf{0.0} & \textbf{0.0} & \textbf{0.0} & \textbf{0.0} & \textbf{0.0} & \textbf{0.0} & \textbf{0.0} & \textbf{0.0} & \textbf{0.0} & \textbf{0.0} \\
 & MACE & \textbf{0.0} & \textbf{0.0} & \textbf{0.0} & \textbf{0.0} & \textbf{0.0} & \textbf{0.0} & \textbf{0.0} & \textbf{0.0} & \textbf{0.0} & \textbf{0.0} \\
3DSC superconductor & Magpie & 13.5 & 11.6 & 1.0 & \textbf{0.1} & 0.4 & 17.4 & 6.9 & \textbf{1.2} & 4.4 & 14.7 \\
 & MACE & 47.2 & 8.6 & \textbf{1.1} & 3.2 & 3.0 & 49.1 & 1.6 & \textbf{0.0} & \textbf{0.0} & 0.7 \\
GP-Tc superconductor & Magpie & 2.1 & 1.1 & \textbf{0.7} & \textbf{0.7} & \textbf{0.7} & 2.3 & 2.0 & 1.0 & \textbf{0.3} & 0.7 \\
 & MACE & 12.3 & 0.7 & \textbf{0.3} & \textbf{0.3} & 0.7 & 1.4 & 0.1 & \textbf{0.0} & \textbf{0.0} & \textbf{0.0} \\
MP dielectric & Magpie & 7.0 & 7.8 & 7.6 & \textbf{4.4} & 6.2 & 8.8 & 7.2 & \textbf{6.3} & 6.7 & 7.7 \\
 & MACE & 5.7 & 4.3 & \textbf{3.8} & 5.2 & 4.8 & 5.4 & 5.0 & 4.8 & \textbf{4.6} & \textbf{4.6} \\
MP strong and ductile & Magpie & 8.1 & 2.1 & 3.9 & \textbf{1.6} & \textbf{1.7} & 9.4 & 4.1 & \textbf{1.6} & 1.7 & 2.0 \\
 & MACE & \textbf{1.0} & 1.5 & \textbf{1.0} & 1.7 & 1.2 & 2.0 & \textbf{0.6} & \textbf{0.6} & 1.1 & 1.3 \\
OQMD stable wide-gap & Magpie & 10.6 & \textbf{0.0} & \textbf{0.0} & \textbf{0.0} & \textbf{0.0} & 3.2 & \textbf{0.0} & \textbf{0.0} & \textbf{0.0} & \textbf{0.0} \\
 & MACE & \textbf{0.0} & \textbf{0.0} & \textbf{0.0} & \textbf{0.0} & \textbf{0.0} & \textbf{0.0} & \textbf{0.0} & \textbf{0.0} & \textbf{0.0} & \textbf{0.0} \\
AFLOW thermal & Magpie & 1.6 & 0.3 & 0.1 & \textbf{0.0} & \textbf{0.0} & 1.9 & \textbf{0.0} & \textbf{0.0} & \textbf{0.0} & \textbf{0.0} \\
 & MACE & \textbf{0.1} & \textbf{0.1} & \textbf{0.1} & \textbf{0.1} & \textbf{0.1} & \textbf{0.0} & \textbf{0.0} & \textbf{0.0} & \textbf{0.0} & \textbf{0.0} \\
\bottomrule
\end{tabular}
\end{table*}

%% file: sections/conclusions.tex
\section{Conclusions}
\label{sec:conclusions}

In this work, we have investigated the use of tabular foundation models, a recently developed class of machine learning models, as surrogates for multi-objective Bayesian optimization in materials design.
In doing so, we have taken advantage of the pre-training of universal interatomic potentials to obtain representations of the candidate materials and of the pre-training of tabular foundation models to relate these representations to the properties of interest.

Of particular interest to us was the ability of the two foundation models to estimate the uncertainty associated with their predictions.
In the search for stiff and light materials, for example, there would appear to be little incentive to evaluate a material whose predicted bulk modulus is lower than that of a material of the same density already evaluated.
The epistemic uncertainty associated with this prediction may, however, be sufficiently large to warrant its evaluation, given the possibility of extending the Pareto front.
In the case of EpICL, we were able to estimate the epistemic contribution to the predictive uncertainty separately from the aleatoric contribution and to use the former in the calculation of the acquisition function.
The quantiles of the predictive distribution obtained with TabPFN-3.5 did not allow us to make this distinction.

For the 12 materials design problems investigated in this work, the Pareto fronts were known \emph{a priori}.
It was thus possible to determine how much of the corresponding hypervolume we recovered upon evaluating a prescribed number of materials.
After 50 iterations of BO with three materials selected at a time, the use of EpICL in conjunction with the MACE embedding resulted in a lower mean hypervolume regret than that obtained with the isotropic GP and the Magpie features in 11 of the 12 problems with 10 principal components and in all 12 with 50.
When we also used MACE to represent the materials in the calculations with the GP, the corresponding numbers were nine and 11 for 10 and 50 principal components, respectively.

With 50 principal components, for example, the change from the GP and Magpie to EpICL and MACE reduced the mean regret from 59.1 to 38.3\,\% in the case of the 3DSC superconductors.
It is worth pointing out, however, that by simply selecting the materials at random we obtained a mean regret of 40.5\,\%.

In practice, it is very unlikely that we would know \emph{a priori} which of the five surrogate models to use in a given materials design problem.
We thus investigated whether there was any advantage to having all five participate in the selection of the materials to be evaluated.
Having the five models select two materials apiece in a coordinated manner offered little advantage over having either TabPFN-3.5 or EpICL alone select all ten.

In the search for stiff and light materials, knowledge of the densities of an additional 200 compounds enabled us to improve our estimates of the bulk moduli of compounds for which neither property was known.
More generally, the extent of the improvement depended on the degree of correlation between the two properties.
The availability of this additional information appeared to be of greatest benefit early in the optimization, when relatively few measurements of the property to be predicted were available.

When three materials were selected at a time, each of the six combinations of tabular foundation model and interatomic potential embedding yielded a lower mean regret than the isotropic GP and Magpie in at least 9 of the 12 problems with 10 principal components and in at least 10 with 50.
Given a new materials design problem for which the crystal structures of the candidate materials were known, we would thus be inclined to use one of these combinations.
In only three of the 12 problems was one of the combinations yielding the best ranking according to either property also among those yielding the lowest mean regret when 10 principal components were retained.
Our results provide considerably less guidance, however, as to which of the six combinations to use for a particular materials design problem.

In practice, the cost of determining one of the properties to be optimized may far exceed that of determining the others.
Before undertaking the optimization, we would thus seek to establish to what extent the information available on the latter could improve our estimates of the former.
In deciding which of the more expensive experiments or calculations to carry out next, we could then make use of both the predictions of EpICL and the epistemic uncertainty associated with these predictions.

%% file: tables_si/one_surrogate.tex
\paragraph{Selection of materials using a single surrogate model.}
For the JARVIS dielectric dataset, the first 10 principal components of the MACE and UMA embeddings accounted for 66.5 and 98.6\,\% of their respective variances (Table~\ref{tab:si_variance}).
Upon retaining an additional 40 principal components, we accounted for 95.0\,\% of the variance in the case of MACE and essentially all of it in the case of UMA.
Yet, when we used TabPFN-3.5 to select three materials at a time, retaining the additional 40 principal components reduced the mean hypervolume regret after 50 iterations from 5.7 to 1.9\,\% for UMA and only from 5.0 to 4.0\,\% for MACE (Table~\ref{tab:si_A_first}).
We observed the same reversal in the ranking of the two representations when we selected five materials at a time.

It is worth recalling that in determining the principal components of either embedding we made no use of the values of the electronic dielectric constant or the band gap.
There is thus no reason to expect that the directions along which the embeddings exhibit the greatest variance are necessarily those along which either of the two properties varies most appreciably.
In selecting the number of principal components to retain, the fraction of the variance accounted for may thus be of limited use in deciding how best to represent the materials for the purposes of optimization.

\begin{table}[tbp]
\centering
\caption{Hypervolume regret (\%) after 50 iterations of BO in the search for dielectrics in the JARVIS database (4\,836 materials). We report the mean and standard deviation of $100\,(\mathrm{HV}_{\max}-\mathrm{HV}_{50})/\mathrm{HV}_{\max}$ over the same 10 initial sets of 20 materials. For a given batch size and number of principal components retained, we indicate in bold the lowest mean regret among the 25 combinations of surrogate model and representation, as well as all means differing from it by less than 0.05 percentage points prior to rounding.}\label{tab:si_A01}\label{tab:si_A_first}
\footnotesize
\setlength{\tabcolsep}{7pt}
\begin{tabular}{@{}lrrrrr@{}}
\toprule
Surrogate & Magpie & Graphlet & MACE & ORB & UMA \\
\midrule
\multicolumn{6}{@{}l}{\emph{Three materials selected at a time, 10 principal components}} \\
GP & 8.8\,$\pm$\,1.8 & 8.7\,$\pm$\,2.0 & 5.8\,$\pm$\,4.2 & 7.1\,$\pm$\,1.4 & 6.2\,$\pm$\,0.5 \\
MTGP & 8.4\,$\pm$\,1.6 & 8.6\,$\pm$\,2.4 & 6.4\,$\pm$\,2.1 & 7.6\,$\pm$\,1.3 & 6.1\,$\pm$\,0.9 \\
XGBoost & 10.0\,$\pm$\,3.1 & 11.9\,$\pm$\,3.1 & 9.0\,$\pm$\,3.8 & 12.9\,$\pm$\,4.5 & 8.2\,$\pm$\,2.1 \\
TabPFN-3.5 & 8.3\,$\pm$\,2.8 & 7.6\,$\pm$\,2.4 & \textbf{5.0}\,$\pm$\,1.7 & 5.3\,$\pm$\,1.8 & 5.7\,$\pm$\,0.7 \\
EpICL & 9.9\,$\pm$\,2.2 & 7.5\,$\pm$\,2.9 & 5.1\,$\pm$\,1.6 & 6.3\,$\pm$\,2.2 & 6.3\,$\pm$\,0.9 \\
\addlinespace
\multicolumn{6}{@{}l}{\emph{Three materials selected at a time, 50 principal components}} \\
\bottomrule
\end{tabular}
\end{table}

\begin{table}[tbp]
\centering
\caption{Hypervolume regret (\%) after 50 iterations of BO for the JARVIS thermoelectric dataset (4\,855 materials). We report the mean and standard deviation over the same 10 initial sets of 20 materials. The notation and the criterion for boldface are as in Table~\ref{tab:si_A_first}.}\label{tab:si_A02}
\footnotesize
\setlength{\tabcolsep}{7pt}
\begin{tabular}{@{}lrrrrr@{}}
\toprule
Surrogate & Magpie & Graphlet & MACE & ORB & UMA \\
\midrule
\multicolumn{6}{@{}l}{\emph{Three materials selected at a time, 10 principal components}} \\
GP & 15.2\,$\pm$\,5.6 & 16.7\,$\pm$\,3.7 & 18.3\,$\pm$\,4.6 & 16.8\,$\pm$\,1.7 & 18.4\,$\pm$\,3.0 \\
MTGP & 13.6\,$\pm$\,2.0 & 17.1\,$\pm$\,1.2 & 16.0\,$\pm$\,3.6 & 15.9\,$\pm$\,4.3 & 15.6\,$\pm$\,2.5 \\
XGBoost & 17.9\,$\pm$\,4.8 & 18.7\,$\pm$\,2.8 & 18.9\,$\pm$\,3.1 & 16.9\,$\pm$\,2.5 & 18.4\,$\pm$\,2.3 \\
TabPFN-3.5 & 15.7\,$\pm$\,4.2 & 17.5\,$\pm$\,2.5 & 19.8\,$\pm$\,4.2 & 16.7\,$\pm$\,4.2 & 16.3\,$\pm$\,2.4 \\
EpICL & 15.1\,$\pm$\,4.8 & 15.6\,$\pm$\,1.5 & 16.5\,$\pm$\,5.2 & \textbf{13.1}\,$\pm$\,4.2 & 16.5\,$\pm$\,1.3 \\
\addlinespace
\multicolumn{6}{@{}l}{\emph{Three materials selected at a time, 50 principal components}} \\
\bottomrule
\end{tabular}
\end{table}

\begin{table}[tbp]
\centering
\caption{Hypervolume regret (\%) after 50 iterations of BO for the JARVIS solar absorber dataset (4\,846 materials). We report the mean and standard deviation over the same 10 initial sets of 20 materials. The notation and the criterion for boldface are as in Table~\ref{tab:si_A_first}.}\label{tab:si_A03}
\footnotesize
\setlength{\tabcolsep}{7pt}
\begin{tabular}{@{}lrrrrr@{}}
\toprule
Surrogate & Magpie & Graphlet & MACE & ORB & UMA \\
\midrule
\multicolumn{6}{@{}l}{\emph{Three materials selected at a time, 10 principal components}} \\
GP & 8.2\,$\pm$\,3.5 & 5.4\,$\pm$\,3.7 & \textbf{3.6}\,$\pm$\,3.3 & 6.8\,$\pm$\,4.0 & 7.5\,$\pm$\,4.7 \\
MTGP & 6.5\,$\pm$\,1.7 & 5.5\,$\pm$\,3.6 & 8.0\,$\pm$\,5.2 & 5.7\,$\pm$\,3.5 & 6.1\,$\pm$\,4.3 \\
XGBoost & 6.8\,$\pm$\,2.6 & 8.0\,$\pm$\,4.6 & 5.5\,$\pm$\,6.1 & 12.2\,$\pm$\,3.1 & 8.8\,$\pm$\,4.9 \\
TabPFN-3.5 & 6.6\,$\pm$\,3.5 & 6.2\,$\pm$\,3.0 & 7.2\,$\pm$\,6.5 & 7.0\,$\pm$\,4.2 & 7.3\,$\pm$\,4.9 \\
EpICL & 5.3\,$\pm$\,1.6 & 6.4\,$\pm$\,4.0 & 6.3\,$\pm$\,4.4 & 9.6\,$\pm$\,3.1 & 9.7\,$\pm$\,4.5 \\
\addlinespace
\multicolumn{6}{@{}l}{\emph{Three materials selected at a time, 50 principal components}} \\
\bottomrule
\end{tabular}
\end{table}

\begin{table}[tbp]
\centering
\caption{Hypervolume regret (\%) after 50 iterations of BO for the JARVIS stiff and light dataset (4\,912 materials). We report the mean and standard deviation over the same 10 initial sets of 20 materials. The notation and the criterion for boldface are as in Table~\ref{tab:si_A_first}.}\label{tab:si_A04}
\footnotesize
\setlength{\tabcolsep}{7pt}
\begin{tabular}{@{}lrrrrr@{}}
\toprule
Surrogate & Magpie & Graphlet & MACE & ORB & UMA \\
\midrule
\multicolumn{6}{@{}l}{\emph{Three materials selected at a time, 10 principal components}} \\
GP & 8.2\,$\pm$\,4.5 & 13.7\,$\pm$\,3.6 & 0.7\,$\pm$\,0.1 & \textbf{0.2}\,$\pm$\,0.1 & \textbf{0.2}\,$\pm$\,0.0 \\
MTGP & 8.2\,$\pm$\,4.7 & 8.2\,$\pm$\,10.2 & 0.7\,$\pm$\,0.2 & \textbf{0.2}\,$\pm$\,0.1 & \textbf{0.2}\,$\pm$\,0.1 \\
XGBoost & 7.7\,$\pm$\,9.8 & 5.0\,$\pm$\,7.9 & 8.2\,$\pm$\,11.6 & 0.5\,$\pm$\,0.3 & 0.6\,$\pm$\,0.2 \\
TabPFN-3.5 & 2.1\,$\pm$\,6.0 & 2.5\,$\pm$\,5.1 & 0.3\,$\pm$\,0.1 & \textbf{0.3}\,$\pm$\,0.1 & 0.6\,$\pm$\,0.2 \\
EpICL & 2.0\,$\pm$\,6.0 & 6.4\,$\pm$\,9.7 & 0.3\,$\pm$\,0.1 & 0.4\,$\pm$\,0.1 & 0.6\,$\pm$\,0.2 \\
\addlinespace
\multicolumn{6}{@{}l}{\emph{Three materials selected at a time, 50 principal components}} \\
\bottomrule
\end{tabular}
\end{table}

\begin{table}[tbp]
\centering
\caption{Hypervolume regret (\%) after 50 iterations of BO for the JARVIS high-$\kappa$ dataset (2\,051 materials). We report the mean and standard deviation over the same 10 initial sets of 20 materials. The notation and the criterion for boldface are as in Table~\ref{tab:si_A_first}.}\label{tab:si_A05}
\footnotesize
\setlength{\tabcolsep}{7pt}
\begin{tabular}{@{}lrrrrr@{}}
\toprule
Surrogate & Magpie & Graphlet & MACE & ORB & UMA \\
\midrule
\multicolumn{6}{@{}l}{\emph{Three materials selected at a time, 10 principal components}} \\
GP & 17.1\,$\pm$\,3.6 & \textbf{6.8}\,$\pm$\,5.3 & 12.2\,$\pm$\,5.1 & 8.2\,$\pm$\,0.2 & 12.7\,$\pm$\,3.3 \\
MTGP & 17.4\,$\pm$\,5.7 & 11.0\,$\pm$\,7.2 & 13.4\,$\pm$\,6.2 & 8.9\,$\pm$\,4.2 & 13.8\,$\pm$\,3.7 \\
XGBoost & 13.4\,$\pm$\,4.9 & 7.7\,$\pm$\,4.8 & 14.5\,$\pm$\,3.0 & 10.9\,$\pm$\,4.7 & 14.2\,$\pm$\,7.2 \\
TabPFN-3.5 & 14.8\,$\pm$\,4.7 & 9.8\,$\pm$\,4.7 & 12.7\,$\pm$\,6.0 & 9.7\,$\pm$\,2.9 & 14.8\,$\pm$\,1.7 \\
EpICL & 11.8\,$\pm$\,3.3 & 11.9\,$\pm$\,6.2 & 15.0\,$\pm$\,5.9 & 7.5\,$\pm$\,5.5 & 15.5\,$\pm$\,1.9 \\
\addlinespace
\multicolumn{6}{@{}l}{\emph{Three materials selected at a time, 50 principal components}} \\
\bottomrule
\end{tabular}
\end{table}

\begin{table}[tbp]
\centering
\caption{Hypervolume regret (\%) after 50 iterations of BO for the JARVIS superconductor dataset (615 materials). We report the mean and standard deviation over the same 10 initial sets of 20 materials. The notation and the criterion for boldface are as in Table~\ref{tab:si_A_first}.}\label{tab:si_A06}
\footnotesize
\setlength{\tabcolsep}{7pt}
\begin{tabular}{@{}lrrrrr@{}}
\toprule
Surrogate & Magpie & Graphlet & MACE & ORB & UMA \\
\midrule
\multicolumn{6}{@{}l}{\emph{Three materials selected at a time, 10 principal components}} \\
GP & 1.6\,$\pm$\,2.2 & 1.1\,$\pm$\,1.5 & 2.0\,$\pm$\,3.2 & 4.0\,$\pm$\,4.6 & \textbf{0.1}\,$\pm$\,0.3 \\
MTGP & 0.2\,$\pm$\,0.4 & 2.2\,$\pm$\,3.2 & 2.5\,$\pm$\,2.7 & 1.3\,$\pm$\,0.5 & 0.6\,$\pm$\,0.8 \\
XGBoost & 0.7\,$\pm$\,0.8 & 5.9\,$\pm$\,1.6 & 4.1\,$\pm$\,4.8 & 4.6\,$\pm$\,4.0 & 1.6\,$\pm$\,2.9 \\
TabPFN-3.5 & 2.6\,$\pm$\,2.7 & 3.2\,$\pm$\,2.9 & 3.4\,$\pm$\,2.4 & 5.3\,$\pm$\,3.8 & 1.0\,$\pm$\,0.8 \\
EpICL & \textbf{0.2}\,$\pm$\,0.5 & 0.6\,$\pm$\,0.8 & 1.2\,$\pm$\,1.8 & 2.6\,$\pm$\,3.6 & 0.3\,$\pm$\,0.6 \\
\addlinespace
\multicolumn{6}{@{}l}{\emph{Three materials selected at a time, 50 principal components}} \\
\bottomrule
\end{tabular}
\end{table}

\begin{table}[tbp]
\centering
\caption{Hypervolume regret (\%) after 50 iterations of BO for the 3DSC superconductor dataset (1\,987 materials). We report the mean and standard deviation over the same 10 initial sets of 20 materials. The notation and the criterion for boldface are as in Table~\ref{tab:si_A_first}.}\label{tab:si_A07}
\footnotesize
\setlength{\tabcolsep}{7pt}
\begin{tabular}{@{}lrrrrr@{}}
\toprule
Surrogate & Magpie & Graphlet & MACE & ORB & UMA \\
\midrule
\multicolumn{6}{@{}l}{\emph{Three materials selected at a time, 10 principal components}} \\
GP & 63.7\,$\pm$\,7.4 & 60.4\,$\pm$\,13.8 & 68.3\,$\pm$\,13.0 & 60.5\,$\pm$\,15.4 & 56.1\,$\pm$\,23.7 \\
MTGP & 59.5\,$\pm$\,14.6 & 65.6\,$\pm$\,12.9 & 67.9\,$\pm$\,9.8 & 52.0\,$\pm$\,15.4 & 60.6\,$\pm$\,14.9 \\
XGBoost & 39.4\,$\pm$\,31.6 & 45.1\,$\pm$\,24.2 & 40.4\,$\pm$\,32.1 & \textbf{29.8}\,$\pm$\,14.4 & 61.1\,$\pm$\,17.5 \\
TabPFN-3.5 & 53.7\,$\pm$\,23.7 & 44.5\,$\pm$\,25.2 & 36.1\,$\pm$\,27.4 & 39.7\,$\pm$\,30.0 & 67.5\,$\pm$\,6.3 \\
EpICL & 51.5\,$\pm$\,25.3 & 42.6\,$\pm$\,32.8 & 53.8\,$\pm$\,31.0 & 47.1\,$\pm$\,21.8 & 61.5\,$\pm$\,18.1 \\
\addlinespace
\multicolumn{6}{@{}l}{\emph{Three materials selected at a time, 50 principal components}} \\
\bottomrule
\end{tabular}
\end{table}

\begin{table}[tbp]
\centering
\caption{Hypervolume regret (\%) after 50 iterations of BO for the GP-Tc superconductor dataset (4\,039 materials). We report the mean and standard deviation over the same 10 initial sets of 20 materials. The notation and the criterion for boldface are as in Table~\ref{tab:si_A_first}.}\label{tab:si_A08}
\footnotesize
\setlength{\tabcolsep}{7pt}
\begin{tabular}{@{}lrrrrr@{}}
\toprule
Surrogate & Magpie & Graphlet & MACE & ORB & UMA \\
\midrule
\multicolumn{6}{@{}l}{\emph{Three materials selected at a time, 10 principal components}} \\
GP & 5.5\,$\pm$\,2.0 & 9.0\,$\pm$\,9.5 & 23.5\,$\pm$\,9.0 & 8.8\,$\pm$\,6.4 & 10.3\,$\pm$\,8.6 \\
MTGP & 10.1\,$\pm$\,9.2 & 10.7\,$\pm$\,8.1 & 23.7\,$\pm$\,10.0 & 10.0\,$\pm$\,9.4 & 15.4\,$\pm$\,9.9 \\
XGBoost & 7.2\,$\pm$\,8.1 & 28.2\,$\pm$\,11.9 & 17.1\,$\pm$\,13.0 & 17.4\,$\pm$\,16.2 & 21.2\,$\pm$\,14.1 \\
TabPFN-3.5 & 3.8\,$\pm$\,2.1 & 7.3\,$\pm$\,9.6 & 4.2\,$\pm$\,2.1 & 10.4\,$\pm$\,13.9 & 6.6\,$\pm$\,6.6 \\
EpICL & 7.3\,$\pm$\,9.9 & 13.2\,$\pm$\,13.2 & \textbf{3.8}\,$\pm$\,1.4 & 4.2\,$\pm$\,2.5 & 4.3\,$\pm$\,2.1 \\
\addlinespace
\multicolumn{6}{@{}l}{\emph{Three materials selected at a time, 50 principal components}} \\
\bottomrule
\end{tabular}
\end{table}

\begin{table}[tbp]
\centering
\caption{Hypervolume regret (\%) after 50 iterations of BO for the MP dielectric dataset (4\,820 materials). We report the mean and standard deviation over the same 10 initial sets of 20 materials. The notation and the criterion for boldface are as in Table~\ref{tab:si_A_first}.}\label{tab:si_A09}
\footnotesize
\setlength{\tabcolsep}{7pt}
\begin{tabular}{@{}lrrrrr@{}}
\toprule
Surrogate & Magpie & Graphlet & MACE & ORB & UMA \\
\midrule
\multicolumn{6}{@{}l}{\emph{Three materials selected at a time, 10 principal components}} \\
GP & 15.4\,$\pm$\,2.6 & 14.7\,$\pm$\,2.2 & 8.8\,$\pm$\,2.7 & 9.5\,$\pm$\,2.2 & 9.3\,$\pm$\,2.7 \\
MTGP & 14.8\,$\pm$\,2.8 & 12.3\,$\pm$\,2.9 & 8.9\,$\pm$\,0.7 & 11.0\,$\pm$\,3.5 & 9.7\,$\pm$\,1.9 \\
XGBoost & 15.3\,$\pm$\,5.5 & 18.4\,$\pm$\,4.4 & 12.3\,$\pm$\,2.9 & 10.7\,$\pm$\,3.3 & 11.8\,$\pm$\,3.0 \\
TabPFN-3.5 & 13.9\,$\pm$\,5.4 & 11.4\,$\pm$\,3.4 & \textbf{7.9}\,$\pm$\,2.5 & 9.4\,$\pm$\,1.5 & 9.6\,$\pm$\,2.5 \\
EpICL & 15.5\,$\pm$\,4.5 & 11.7\,$\pm$\,4.0 & 8.8\,$\pm$\,4.3 & 9.2\,$\pm$\,1.7 & 9.2\,$\pm$\,2.3 \\
\addlinespace
\multicolumn{6}{@{}l}{\emph{Three materials selected at a time, 50 principal components}} \\
\bottomrule
\end{tabular}
\end{table}

\begin{table}[tbp]
\centering
\caption{Hypervolume regret (\%) after 50 iterations of BO for the MP strong and ductile dataset (4\,984 materials). We report the mean and standard deviation over the same 10 initial sets of 20 materials. The notation and the criterion for boldface are as in Table~\ref{tab:si_A_first}.}\label{tab:si_A10}
\footnotesize
\setlength{\tabcolsep}{7pt}
\begin{tabular}{@{}lrrrrr@{}}
\toprule
Surrogate & Magpie & Graphlet & MACE & ORB & UMA \\
\midrule
\multicolumn{6}{@{}l}{\emph{Three materials selected at a time, 10 principal components}} \\
GP & 13.8\,$\pm$\,4.1 & 12.5\,$\pm$\,6.6 & 8.7\,$\pm$\,3.3 & 5.3\,$\pm$\,1.1 & 7.0\,$\pm$\,1.4 \\
MTGP & 17.4\,$\pm$\,5.4 & 13.7\,$\pm$\,6.9 & 5.9\,$\pm$\,2.5 & 5.3\,$\pm$\,0.9 & 6.8\,$\pm$\,0.6 \\
XGBoost & 17.4\,$\pm$\,10.3 & 14.0\,$\pm$\,10.2 & 15.4\,$\pm$\,11.9 & 10.3\,$\pm$\,7.6 & 7.3\,$\pm$\,0.6 \\
TabPFN-3.5 & 12.3\,$\pm$\,8.9 & 19.5\,$\pm$\,9.3 & 5.8\,$\pm$\,1.3 & 4.5\,$\pm$\,1.2 & \textbf{4.2}\,$\pm$\,2.3 \\
EpICL & 5.1\,$\pm$\,1.7 & 12.8\,$\pm$\,9.0 & 7.2\,$\pm$\,2.8 & 5.4\,$\pm$\,1.3 & 5.3\,$\pm$\,1.9 \\
\addlinespace
\multicolumn{6}{@{}l}{\emph{Three materials selected at a time, 50 principal components}} \\
\bottomrule
\end{tabular}
\end{table}

\begin{table}[tbp]
\centering
\caption{Hypervolume regret (\%) after 50 iterations of BO for the OQMD stable wide-gap dataset (4\,859 materials). We report the mean and standard deviation over the same 10 initial sets of 20 materials. The notation and the criterion for boldface are as in Table~\ref{tab:si_A_first}.}\label{tab:si_A11}
\footnotesize
\setlength{\tabcolsep}{7pt}
\begin{tabular}{@{}lrrrrr@{}}
\toprule
Surrogate & Magpie & Graphlet & MACE & ORB & UMA \\
\midrule
\multicolumn{6}{@{}l}{\emph{Three materials selected at a time, 10 principal components}} \\
GP & 19.1\,$\pm$\,8.0 & 5.9\,$\pm$\,2.1 & 12.2\,$\pm$\,14.7 & 10.6\,$\pm$\,9.2 & 18.3\,$\pm$\,9.7 \\
MTGP & 22.2\,$\pm$\,9.3 & 13.0\,$\pm$\,11.4 & 2.3\,$\pm$\,5.0 & 5.8\,$\pm$\,10.2 & 16.7\,$\pm$\,9.0 \\
XGBoost & 21.3\,$\pm$\,10.2 & 11.0\,$\pm$\,12.0 & 8.6\,$\pm$\,7.3 & 12.9\,$\pm$\,6.9 & 25.5\,$\pm$\,7.5 \\
TabPFN-3.5 & 19.4\,$\pm$\,9.0 & 2.8\,$\pm$\,2.4 & \textbf{1.2}\,$\pm$\,3.7 & 11.1\,$\pm$\,8.8 & 18.9\,$\pm$\,10.1 \\
EpICL & 9.1\,$\pm$\,8.2 & 4.0\,$\pm$\,2.6 & \textbf{1.2}\,$\pm$\,3.7 & 8.2\,$\pm$\,8.5 & 24.5\,$\pm$\,8.3 \\
\addlinespace
\multicolumn{6}{@{}l}{\emph{Three materials selected at a time, 50 principal components}} \\
\bottomrule
\end{tabular}
\end{table}

\begin{table}[tbp]
\centering
\caption{Hypervolume regret (\%) after 50 iterations of BO for the AFLOW thermal dataset (1\,033 materials). We report the mean and standard deviation over the same 10 initial sets of 20 materials. The notation and the criterion for boldface are as in Table~\ref{tab:si_A_first}.}\label{tab:si_A12}\label{tab:si_A_last}
\footnotesize
\setlength{\tabcolsep}{7pt}
\begin{tabular}{@{}lrrrrr@{}}
\toprule
Surrogate & Magpie & Graphlet & MACE & ORB & UMA \\
\midrule
\multicolumn{6}{@{}l}{\emph{Three materials selected at a time, 10 principal components}} \\
GP & 7.3\,$\pm$\,0.8 & 5.4\,$\pm$\,1.7 & 3.6\,$\pm$\,1.6 & 1.8\,$\pm$\,0.9 & 6.0\,$\pm$\,1.1 \\
MTGP & 7.0\,$\pm$\,0.7 & 7.9\,$\pm$\,1.4 & 3.6\,$\pm$\,1.9 & 3.0\,$\pm$\,1.4 & 5.9\,$\pm$\,0.5 \\
XGBoost & 3.0\,$\pm$\,2.2 & 9.0\,$\pm$\,4.1 & 3.3\,$\pm$\,1.7 & 3.8\,$\pm$\,1.8 & 4.0\,$\pm$\,1.7 \\
TabPFN-3.5 & 1.2\,$\pm$\,0.8 & 1.1\,$\pm$\,0.5 & 2.5\,$\pm$\,1.5 & 1.0\,$\pm$\,0.5 & 3.8\,$\pm$\,1.4 \\
EpICL & 0.9\,$\pm$\,0.1 & 1.2\,$\pm$\,0.5 & \textbf{0.9}\,$\pm$\,0.2 & 1.0\,$\pm$\,0.5 & 4.1\,$\pm$\,1.4 \\
\addlinespace
\multicolumn{6}{@{}l}{\emph{Three materials selected at a time, 50 principal components}} \\
\bottomrule
\end{tabular}
\end{table}

%% file: tables_si/batches.tex
\paragraph{Selection of batches of ten materials.}
In our search for dielectrics in the JARVIS database (Table~\ref{tab:si_B_first}), we used TabPFN-3.5 and EpICL in turn to select all ten materials.
To the precision reported in the table, we obtained the same mean hypervolume regret after 50 iterations with either model, i.e., 2.1\,\% with the first 50 principal components of the graphlet histograms and 0.9\,\% with those of the MACE embedding.
We considered the two models tied only in the former case, since in the latter the mean regret obtained with EpICL was lower by at least 0.05 percentage points prior to rounding.

\begingroup\setlength{\intextsep}{5pt}
\begin{table}[!hbp]
\centering
\caption{Hypervolume regret (\%) after 50 iterations of BO in the search for dielectrics in the JARVIS database (4\,836 materials). We report the mean and standard deviation over the same 10 initial sets of 20 materials. In both coordinated and independent batch selection, each of the five surrogate models selected two materials. In the remaining three cases, a single surrogate model selected all ten materials. In each row, we indicate in bold the lowest mean regret and all means differing from it by less than 0.05 percentage points prior to rounding.}\label{tab:si_B01}\label{tab:si_B_first}
\footnotesize\renewcommand{\arraystretch}{0.93}
\setlength{\tabcolsep}{4pt}
\begin{tabular}{@{}lrrrrr@{}}
\toprule
Representation & \begin{tabular}[b]{@{}c@{}}Coordinated\\selection\end{tabular} & \begin{tabular}[b]{@{}c@{}}Independent\\selection\end{tabular} & \begin{tabular}[b]{@{}c@{}}GP\\alone\end{tabular} & \begin{tabular}[b]{@{}c@{}}TabPFN-3.5\\alone\end{tabular} & \begin{tabular}[b]{@{}c@{}}EpICL\\alone\end{tabular} \\
\midrule
\multicolumn{6}{@{}l}{\emph{10 principal components}} \\
Magpie & \textbf{2.4}\,$\pm$\,0.5 & 2.6\,$\pm$\,0.8 & 5.1\,$\pm$\,0.7 & 3.2\,$\pm$\,0.9 & 3.5\,$\pm$\,1.4 \\
Graphlet & 3.0\,$\pm$\,0.9 & 3.2\,$\pm$\,1.3 & 3.7\,$\pm$\,0.8 & 3.0\,$\pm$\,1.9 & \textbf{2.7}\,$\pm$\,0.7 \\
MACE & 1.3\,$\pm$\,0.5 & 1.2\,$\pm$\,0.5 & 1.3\,$\pm$\,0.2 & 1.3\,$\pm$\,0.2 & \textbf{1.1}\,$\pm$\,0.3 \\
ORB & 2.3\,$\pm$\,0.5 & 2.1\,$\pm$\,0.6 & 3.5\,$\pm$\,0.3 & \textbf{1.2}\,$\pm$\,0.6 & 1.7\,$\pm$\,0.6 \\
UMA & 2.3\,$\pm$\,1.0 & 1.8\,$\pm$\,0.9 & 1.8\,$\pm$\,0.3 & \textbf{1.7}\,$\pm$\,0.9 & 2.2\,$\pm$\,0.7 \\
\addlinespace
\multicolumn{6}{@{}l}{\emph{50 principal components}} \\
Magpie & 2.8\,$\pm$\,0.6 & 2.7\,$\pm$\,0.8 & 5.9\,$\pm$\,1.3 & \textbf{1.8}\,$\pm$\,0.3 & 3.1\,$\pm$\,0.7 \\
Graphlet & 2.4\,$\pm$\,0.8 & 2.6\,$\pm$\,1.2 & 3.8\,$\pm$\,0.5 & \textbf{2.1}\,$\pm$\,0.6 & \textbf{2.1}\,$\pm$\,0.8 \\
MACE & 1.0\,$\pm$\,0.2 & 1.0\,$\pm$\,0.3 & 1.4\,$\pm$\,0.3 & 0.9\,$\pm$\,0.3 & \textbf{0.9}\,$\pm$\,0.2 \\
ORB & 1.4\,$\pm$\,0.5 & 1.1\,$\pm$\,0.4 & 1.7\,$\pm$\,0.7 & \textbf{0.8}\,$\pm$\,0.4 & \textbf{0.8}\,$\pm$\,0.3 \\
UMA & 0.8\,$\pm$\,0.1 & 0.8\,$\pm$\,0.2 & 1.1\,$\pm$\,0.1 & \textbf{0.6}\,$\pm$\,0.1 & 0.8\,$\pm$\,0.2 \\
\bottomrule
\end{tabular}
\end{table}

\begin{table}[!hbp]
\centering
\caption{Hypervolume regret (\%) after 50 iterations of BO for the JARVIS thermoelectric dataset (4\,855 materials). Mean and standard deviation over 10 initial sets of 20 materials for batches of ten. Notation as in Table~\ref{tab:si_B_first}.}\label{tab:si_B02}
\footnotesize\renewcommand{\arraystretch}{0.93}
\setlength{\tabcolsep}{4pt}
\begin{tabular}{@{}lrrrrr@{}}
\toprule
Representation & \begin{tabular}[b]{@{}c@{}}Coordinated\\selection\end{tabular} & \begin{tabular}[b]{@{}c@{}}Independent\\selection\end{tabular} & \begin{tabular}[b]{@{}c@{}}GP\\alone\end{tabular} & \begin{tabular}[b]{@{}c@{}}TabPFN-3.5\\alone\end{tabular} & \begin{tabular}[b]{@{}c@{}}EpICL\\alone\end{tabular} \\
\midrule
\multicolumn{6}{@{}l}{\emph{10 principal components}} \\
Magpie & 8.8\,$\pm$\,0.7 & 7.9\,$\pm$\,1.9 & \textbf{6.7}\,$\pm$\,2.9 & 10.1\,$\pm$\,3.0 & 8.4\,$\pm$\,1.3 \\
Graphlet & 11.4\,$\pm$\,2.5 & \textbf{9.8}\,$\pm$\,3.3 & 11.3\,$\pm$\,2.6 & 12.4\,$\pm$\,2.9 & 10.1\,$\pm$\,1.9 \\
MACE & \textbf{7.3}\,$\pm$\,3.6 & \textbf{7.2}\,$\pm$\,3.5 & 13.2\,$\pm$\,3.7 & 11.9\,$\pm$\,4.2 & 7.6\,$\pm$\,3.8 \\
ORB & 3.9\,$\pm$\,1.6 & \textbf{3.3}\,$\pm$\,1.0 & 12.9\,$\pm$\,1.2 & 6.2\,$\pm$\,3.7 & 5.7\,$\pm$\,3.6 \\
UMA & \textbf{9.3}\,$\pm$\,3.1 & 10.0\,$\pm$\,3.3 & 13.1\,$\pm$\,2.8 & 10.9\,$\pm$\,2.5 & 9.4\,$\pm$\,1.9 \\
\addlinespace
\multicolumn{6}{@{}l}{\emph{50 principal components}} \\
Magpie & \textbf{8.9}\,$\pm$\,1.3 & 9.2\,$\pm$\,1.2 & 9.5\,$\pm$\,3.5 & 11.4\,$\pm$\,0.8 & 9.3\,$\pm$\,1.6 \\
Graphlet & 12.6\,$\pm$\,1.1 & 12.7\,$\pm$\,0.6 & 11.6\,$\pm$\,2.9 & \textbf{10.7}\,$\pm$\,1.9 & 10.8\,$\pm$\,1.9 \\
MACE & 6.0\,$\pm$\,2.7 & \textbf{4.7}\,$\pm$\,3.4 & 11.9\,$\pm$\,4.2 & 6.5\,$\pm$\,3.2 & 7.8\,$\pm$\,5.1 \\
ORB & 6.8\,$\pm$\,3.1 & \textbf{6.4}\,$\pm$\,4.1 & 10.3\,$\pm$\,3.6 & 9.3\,$\pm$\,2.1 & 7.1\,$\pm$\,2.8 \\
UMA & 6.2\,$\pm$\,1.5 & \textbf{5.3}\,$\pm$\,2.6 & 7.5\,$\pm$\,2.6 & 6.5\,$\pm$\,2.4 & 6.3\,$\pm$\,2.1 \\
\bottomrule
\end{tabular}
\end{table}

\begin{table}[!hbp]
\centering
\caption{Hypervolume regret (\%) after 50 iterations of BO for the JARVIS solar absorber dataset (4\,846 materials). Mean and standard deviation over 10 initial sets of 20 materials for batches of ten. Notation as in Table~\ref{tab:si_B_first}.}\label{tab:si_B03}
\footnotesize\renewcommand{\arraystretch}{0.93}
\setlength{\tabcolsep}{4pt}
\begin{tabular}{@{}lrrrrr@{}}
\toprule
Representation & \begin{tabular}[b]{@{}c@{}}Coordinated\\selection\end{tabular} & \begin{tabular}[b]{@{}c@{}}Independent\\selection\end{tabular} & \begin{tabular}[b]{@{}c@{}}GP\\alone\end{tabular} & \begin{tabular}[b]{@{}c@{}}TabPFN-3.5\\alone\end{tabular} & \begin{tabular}[b]{@{}c@{}}EpICL\\alone\end{tabular} \\
\midrule
\multicolumn{6}{@{}l}{\emph{10 principal components}} \\
Magpie & 3.0\,$\pm$\,1.0 & \textbf{2.7}\,$\pm$\,2.0 & 3.9\,$\pm$\,0.5 & 4.4\,$\pm$\,1.6 & 3.3\,$\pm$\,0.2 \\
Graphlet & \textbf{0.9}\,$\pm$\,1.1 & 3.4\,$\pm$\,3.4 & 1.2\,$\pm$\,1.8 & 3.8\,$\pm$\,1.5 & 1.8\,$\pm$\,1.5 \\
MACE & \textbf{0.2}\,$\pm$\,0.1 & 0.7\,$\pm$\,1.4 & 0.4\,$\pm$\,0.2 & 1.7\,$\pm$\,2.0 & 1.1\,$\pm$\,1.6 \\
ORB & 6.0\,$\pm$\,3.9 & 3.5\,$\pm$\,1.8 & \textbf{2.0}\,$\pm$\,0.2 & 5.7\,$\pm$\,2.7 & 3.6\,$\pm$\,2.7 \\
UMA & 3.7\,$\pm$\,3.9 & 1.9\,$\pm$\,2.5 & \textbf{0.6}\,$\pm$\,0.5 & 1.3\,$\pm$\,1.7 & 4.7\,$\pm$\,4.4 \\
\addlinespace
\multicolumn{6}{@{}l}{\emph{50 principal components}} \\
Magpie & \textbf{1.1}\,$\pm$\,1.3 & \textbf{1.1}\,$\pm$\,1.3 & 3.9\,$\pm$\,0.9 & 3.6\,$\pm$\,0.7 & 3.2\,$\pm$\,0.2 \\
Graphlet & 1.8\,$\pm$\,1.6 & 2.5\,$\pm$\,1.6 & 2.4\,$\pm$\,2.8 & 3.4\,$\pm$\,1.2 & \textbf{1.3}\,$\pm$\,1.4 \\
MACE & \textbf{0.1}\,$\pm$\,0.1 & \textbf{0.1}\,$\pm$\,0.1 & 0.4\,$\pm$\,0.1 & 1.1\,$\pm$\,1.6 & 0.2\,$\pm$\,0.4 \\
ORB & 1.2\,$\pm$\,0.7 & \textbf{1.0}\,$\pm$\,0.8 & 1.6\,$\pm$\,0.4 & 1.4\,$\pm$\,0.6 & 1.0\,$\pm$\,0.8 \\
UMA & 1.6\,$\pm$\,2.2 & 1.7\,$\pm$\,2.6 & 1.9\,$\pm$\,2.3 & \textbf{0.9}\,$\pm$\,0.6 & 1.7\,$\pm$\,2.2 \\
\bottomrule
\end{tabular}
\end{table}
\endgroup

\begin{table}[tbp]
\centering
\caption{Hypervolume regret (\%) after 50 iterations of BO for the JARVIS stiff and light dataset (4\,912 materials). Mean and standard deviation over 10 initial sets of 20 materials for batches of ten. Notation as in Table~\ref{tab:si_B_first}.}\label{tab:si_B04}
\footnotesize
\setlength{\tabcolsep}{4pt}
\begin{tabular}{@{}lrrrrr@{}}
\toprule
Representation & \begin{tabular}[b]{@{}c@{}}Coordinated\\selection\end{tabular} & \begin{tabular}[b]{@{}c@{}}Independent\\selection\end{tabular} & \begin{tabular}[b]{@{}c@{}}GP\\alone\end{tabular} & \begin{tabular}[b]{@{}c@{}}TabPFN-3.5\\alone\end{tabular} & \begin{tabular}[b]{@{}c@{}}EpICL\\alone\end{tabular} \\
\midrule
\multicolumn{6}{@{}l}{\emph{10 principal components}} \\
Magpie & \textbf{0.0}\,$\pm$\,0.0 & \textbf{0.0}\,$\pm$\,0.0 & 7.3\,$\pm$\,4.9 & \textbf{0.0}\,$\pm$\,0.0 & \textbf{0.0}\,$\pm$\,0.0 \\
Graphlet & \textbf{0.0}\,$\pm$\,0.0 & \textbf{0.0}\,$\pm$\,0.0 & 10.1\,$\pm$\,5.6 & 2.3\,$\pm$\,4.9 & 1.2\,$\pm$\,3.7 \\
MACE & \textbf{0.0}\,$\pm$\,0.0 & \textbf{0.0}\,$\pm$\,0.0 & 0.1\,$\pm$\,0.0 & \textbf{0.0}\,$\pm$\,0.0 & \textbf{0.0}\,$\pm$\,0.0 \\
ORB & \textbf{0.0}\,$\pm$\,0.0 & \textbf{0.0}\,$\pm$\,0.0 & \textbf{0.0}\,$\pm$\,0.0 & \textbf{0.1}\,$\pm$\,0.0 & \textbf{0.0}\,$\pm$\,0.0 \\
UMA & 0.1\,$\pm$\,0.0 & \textbf{0.1}\,$\pm$\,0.0 & \textbf{0.0}\,$\pm$\,0.0 & 0.2\,$\pm$\,0.1 & \textbf{0.1}\,$\pm$\,0.0 \\
\addlinespace
\multicolumn{6}{@{}l}{\emph{50 principal components}} \\
Magpie & \textbf{0.1}\,$\pm$\,0.0 & \textbf{0.0}\,$\pm$\,0.0 & 7.1\,$\pm$\,4.4 & \textbf{0.0}\,$\pm$\,0.0 & \textbf{0.0}\,$\pm$\,0.0 \\
Graphlet & \textbf{0.0}\,$\pm$\,0.0 & \textbf{0.0}\,$\pm$\,0.0 & 17.5\,$\pm$\,2.0 & \textbf{0.0}\,$\pm$\,0.0 & \textbf{0.0}\,$\pm$\,0.0 \\
MACE & \textbf{0.0}\,$\pm$\,0.0 & \textbf{0.0}\,$\pm$\,0.0 & \textbf{0.0}\,$\pm$\,0.0 & \textbf{0.0}\,$\pm$\,0.0 & \textbf{0.0}\,$\pm$\,0.0 \\
ORB & \textbf{0.0}\,$\pm$\,0.0 & \textbf{0.0}\,$\pm$\,0.0 & \textbf{0.0}\,$\pm$\,0.0 & \textbf{0.0}\,$\pm$\,0.0 & \textbf{0.0}\,$\pm$\,0.0 \\
UMA & \textbf{0.0}\,$\pm$\,0.0 & \textbf{0.0}\,$\pm$\,0.0 & \textbf{0.0}\,$\pm$\,0.0 & \textbf{0.0}\,$\pm$\,0.0 & \textbf{0.0}\,$\pm$\,0.0 \\
\bottomrule
\end{tabular}
\end{table}

\begin{table}[tbp]
\centering
\caption{Hypervolume regret (\%) after 50 iterations of BO for the JARVIS high-$\kappa$ dataset (2\,051 materials). Mean and standard deviation over 10 initial sets of 20 materials for batches of ten. Notation as in Table~\ref{tab:si_B_first}.}\label{tab:si_B05}
\footnotesize
\setlength{\tabcolsep}{4pt}
\begin{tabular}{@{}lrrrrr@{}}
\toprule
Representation & \begin{tabular}[b]{@{}c@{}}Coordinated\\selection\end{tabular} & \begin{tabular}[b]{@{}c@{}}Independent\\selection\end{tabular} & \begin{tabular}[b]{@{}c@{}}GP\\alone\end{tabular} & \begin{tabular}[b]{@{}c@{}}TabPFN-3.5\\alone\end{tabular} & \begin{tabular}[b]{@{}c@{}}EpICL\\alone\end{tabular} \\
\midrule
\multicolumn{6}{@{}l}{\emph{10 principal components}} \\
Magpie & \textbf{4.1}\,$\pm$\,0.1 & \textbf{4.1}\,$\pm$\,0.0 & 4.6\,$\pm$\,0.3 & 4.8\,$\pm$\,0.5 & 4.2\,$\pm$\,0.3 \\
Graphlet & 1.8\,$\pm$\,2.0 & 0.6\,$\pm$\,1.2 & 2.0\,$\pm$\,0.3 & \textbf{0.2}\,$\pm$\,0.0 & 0.8\,$\pm$\,1.3 \\
MACE & 5.7\,$\pm$\,2.2 & 2.2\,$\pm$\,1.9 & \textbf{1.0}\,$\pm$\,0.5 & 1.2\,$\pm$\,2.2 & 2.1\,$\pm$\,2.1 \\
ORB & 0.3\,$\pm$\,0.3 & 0.2\,$\pm$\,0.0 & 1.7\,$\pm$\,2.0 & \textbf{0.1}\,$\pm$\,0.1 & 0.2\,$\pm$\,0.0 \\
UMA & 2.9\,$\pm$\,2.2 & 2.9\,$\pm$\,2.3 & 4.7\,$\pm$\,2.9 & 3.9\,$\pm$\,1.3 & \textbf{0.2}\,$\pm$\,0.0 \\
\addlinespace
\multicolumn{6}{@{}l}{\emph{50 principal components}} \\
Magpie & \textbf{3.7}\,$\pm$\,1.3 & 4.0\,$\pm$\,0.1 & 4.8\,$\pm$\,0.2 & 4.4\,$\pm$\,0.5 & 4.1\,$\pm$\,0.3 \\
Graphlet & 1.2\,$\pm$\,1.6 & 0.6\,$\pm$\,0.7 & 1.7\,$\pm$\,2.2 & 1.9\,$\pm$\,2.3 & \textbf{0.3}\,$\pm$\,0.3 \\
MACE & 0.7\,$\pm$\,0.5 & 0.9\,$\pm$\,0.4 & 1.3\,$\pm$\,0.1 & \textbf{0.4}\,$\pm$\,0.3 & 0.5\,$\pm$\,0.5 \\
ORB & \textbf{0.2}\,$\pm$\,0.0 & \textbf{0.2}\,$\pm$\,0.0 & 1.4\,$\pm$\,0.8 & \textbf{0.2}\,$\pm$\,0.1 & \textbf{0.2}\,$\pm$\,0.0 \\
UMA & 0.2\,$\pm$\,0.0 & 0.2\,$\pm$\,0.0 & 2.5\,$\pm$\,1.6 & \textbf{0.1}\,$\pm$\,0.1 & 0.2\,$\pm$\,0.0 \\
\bottomrule
\end{tabular}
\end{table}

\begin{table}[tbp]
\centering
\caption{Hypervolume regret (\%) after 50 iterations of BO for the JARVIS superconductor dataset (615 materials). Mean and standard deviation over 10 initial sets of 20 materials for batches of ten. Notation as in Table~\ref{tab:si_B_first}.}\label{tab:si_B06}
\footnotesize
\setlength{\tabcolsep}{4pt}
\begin{tabular}{@{}lrrrrr@{}}
\toprule
Representation & \begin{tabular}[b]{@{}c@{}}Coordinated\\selection\end{tabular} & \begin{tabular}[b]{@{}c@{}}Independent\\selection\end{tabular} & \begin{tabular}[b]{@{}c@{}}GP\\alone\end{tabular} & \begin{tabular}[b]{@{}c@{}}TabPFN-3.5\\alone\end{tabular} & \begin{tabular}[b]{@{}c@{}}EpICL\\alone\end{tabular} \\
\midrule
\multicolumn{6}{@{}l}{\emph{10 principal components}} \\
Magpie & \textbf{0.0}\,$\pm$\,0.0 & \textbf{0.0}\,$\pm$\,0.0 & \textbf{0.0}\,$\pm$\,0.0 & \textbf{0.0}\,$\pm$\,0.0 & \textbf{0.0}\,$\pm$\,0.0 \\
Graphlet & \textbf{0.0}\,$\pm$\,0.0 & \textbf{0.0}\,$\pm$\,0.0 & \textbf{0.0}\,$\pm$\,0.0 & \textbf{0.0}\,$\pm$\,0.0 & \textbf{0.0}\,$\pm$\,0.0 \\
MACE & \textbf{0.0}\,$\pm$\,0.0 & \textbf{0.0}\,$\pm$\,0.0 & \textbf{0.0}\,$\pm$\,0.0 & \textbf{0.0}\,$\pm$\,0.0 & \textbf{0.0}\,$\pm$\,0.0 \\
ORB & \textbf{0.0}\,$\pm$\,0.0 & \textbf{0.0}\,$\pm$\,0.0 & \textbf{0.0}\,$\pm$\,0.0 & \textbf{0.0}\,$\pm$\,0.0 & \textbf{0.0}\,$\pm$\,0.0 \\
UMA & \textbf{0.0}\,$\pm$\,0.0 & \textbf{0.0}\,$\pm$\,0.0 & \textbf{0.0}\,$\pm$\,0.0 & \textbf{0.0}\,$\pm$\,0.0 & \textbf{0.0}\,$\pm$\,0.0 \\
\addlinespace
\multicolumn{6}{@{}l}{\emph{50 principal components}} \\
Magpie & \textbf{0.0}\,$\pm$\,0.0 & \textbf{0.0}\,$\pm$\,0.0 & \textbf{0.0}\,$\pm$\,0.0 & \textbf{0.0}\,$\pm$\,0.0 & \textbf{0.0}\,$\pm$\,0.0 \\
Graphlet & \textbf{0.0}\,$\pm$\,0.0 & \textbf{0.0}\,$\pm$\,0.0 & \textbf{0.0}\,$\pm$\,0.0 & \textbf{0.0}\,$\pm$\,0.0 & \textbf{0.0}\,$\pm$\,0.0 \\
MACE & \textbf{0.0}\,$\pm$\,0.0 & \textbf{0.0}\,$\pm$\,0.0 & \textbf{0.0}\,$\pm$\,0.0 & \textbf{0.0}\,$\pm$\,0.0 & \textbf{0.0}\,$\pm$\,0.0 \\
ORB & \textbf{0.0}\,$\pm$\,0.0 & \textbf{0.0}\,$\pm$\,0.0 & \textbf{0.0}\,$\pm$\,0.0 & \textbf{0.0}\,$\pm$\,0.0 & \textbf{0.0}\,$\pm$\,0.0 \\
UMA & \textbf{0.0}\,$\pm$\,0.0 & \textbf{0.0}\,$\pm$\,0.0 & \textbf{0.0}\,$\pm$\,0.0 & \textbf{0.0}\,$\pm$\,0.0 & \textbf{0.0}\,$\pm$\,0.0 \\
\bottomrule
\end{tabular}
\end{table}

\begin{table}[tbp]
\centering
\caption{Hypervolume regret (\%) after 50 iterations of BO for the 3DSC superconductor dataset (1\,987 materials). Mean and standard deviation over 10 initial sets of 20 materials for batches of ten. Notation as in Table~\ref{tab:si_B_first}.}\label{tab:si_B07}
\footnotesize
\setlength{\tabcolsep}{4pt}
\begin{tabular}{@{}lrrrrr@{}}
\toprule
Representation & \begin{tabular}[b]{@{}c@{}}Coordinated\\selection\end{tabular} & \begin{tabular}[b]{@{}c@{}}Independent\\selection\end{tabular} & \begin{tabular}[b]{@{}c@{}}GP\\alone\end{tabular} & \begin{tabular}[b]{@{}c@{}}TabPFN-3.5\\alone\end{tabular} & \begin{tabular}[b]{@{}c@{}}EpICL\\alone\end{tabular} \\
\midrule
\multicolumn{6}{@{}l}{\emph{10 principal components}} \\
Magpie & 0.4\,$\pm$\,0.8 & \textbf{0.1}\,$\pm$\,0.1 & 13.5\,$\pm$\,16.8 & 11.6\,$\pm$\,18.0 & 1.0\,$\pm$\,3.0 \\
Graphlet & 9.9\,$\pm$\,18.4 & 4.8\,$\pm$\,10.9 & 21.9\,$\pm$\,25.5 & 12.0\,$\pm$\,14.2 & \textbf{1.1}\,$\pm$\,0.5 \\
MACE & 3.0\,$\pm$\,2.9 & 3.2\,$\pm$\,3.2 & 47.2\,$\pm$\,19.3 & 8.6\,$\pm$\,16.7 & \textbf{1.1}\,$\pm$\,2.1 \\
ORB & \textbf{11.0}\,$\pm$\,22.8 & 13.2\,$\pm$\,22.3 & 12.9\,$\pm$\,15.5 & 31.3\,$\pm$\,24.7 & 12.9\,$\pm$\,22.1 \\
UMA & \textbf{14.0}\,$\pm$\,24.2 & 18.3\,$\pm$\,23.5 & 25.3\,$\pm$\,27.9 & 27.9\,$\pm$\,28.8 & \textbf{14.0}\,$\pm$\,22.6 \\
\addlinespace
\multicolumn{6}{@{}l}{\emph{50 principal components}} \\
Magpie & 14.7\,$\pm$\,19.8 & 4.4\,$\pm$\,9.6 & 17.4\,$\pm$\,21.6 & 6.9\,$\pm$\,11.3 & \textbf{1.2}\,$\pm$\,3.8 \\
Graphlet & 0.8\,$\pm$\,1.0 & 1.0\,$\pm$\,0.8 & 50.2\,$\pm$\,19.1 & 4.2\,$\pm$\,8.3 & \textbf{0.7}\,$\pm$\,0.4 \\
MACE & 0.7\,$\pm$\,2.1 & \textbf{0.0}\,$\pm$\,0.0 & 49.1\,$\pm$\,21.3 & 1.6\,$\pm$\,3.5 & \textbf{0.0}\,$\pm$\,0.0 \\
ORB & 23.2\,$\pm$\,27.3 & 6.0\,$\pm$\,17.0 & 46.7\,$\pm$\,20.8 & 22.3\,$\pm$\,27.5 & \textbf{5.6}\,$\pm$\,17.1 \\
UMA & 34.8\,$\pm$\,29.4 & 34.4\,$\pm$\,28.9 & 57.9\,$\pm$\,1.6 & 23.2\,$\pm$\,29.4 & \textbf{7.0}\,$\pm$\,16.9 \\
\bottomrule
\end{tabular}
\end{table}

\begin{table}[tbp]
\centering
\caption{Hypervolume regret (\%) after 50 iterations of BO for the GP-Tc superconductor dataset (4\,039 materials). Mean and standard deviation over 10 initial sets of 20 materials for batches of ten. Notation as in Table~\ref{tab:si_B_first}.}\label{tab:si_B08}
\footnotesize
\setlength{\tabcolsep}{4pt}
\begin{tabular}{@{}lrrrrr@{}}
\toprule
Representation & \begin{tabular}[b]{@{}c@{}}Coordinated\\selection\end{tabular} & \begin{tabular}[b]{@{}c@{}}Independent\\selection\end{tabular} & \begin{tabular}[b]{@{}c@{}}GP\\alone\end{tabular} & \begin{tabular}[b]{@{}c@{}}TabPFN-3.5\\alone\end{tabular} & \begin{tabular}[b]{@{}c@{}}EpICL\\alone\end{tabular} \\
\midrule
\multicolumn{6}{@{}l}{\emph{10 principal components}} \\
Magpie & 0.7\,$\pm$\,0.8 & \textbf{0.7}\,$\pm$\,0.8 & 2.1\,$\pm$\,0.4 & 1.1\,$\pm$\,1.4 & \textbf{0.7}\,$\pm$\,0.9 \\
Graphlet & 1.7\,$\pm$\,1.2 & \textbf{1.1}\,$\pm$\,1.7 & 2.2\,$\pm$\,0.7 & 2.2\,$\pm$\,1.1 & 1.5\,$\pm$\,1.5 \\
MACE & 0.7\,$\pm$\,0.8 & \textbf{0.3}\,$\pm$\,0.6 & 12.3\,$\pm$\,4.9 & 0.7\,$\pm$\,0.9 & \textbf{0.3}\,$\pm$\,0.6 \\
ORB & 0.9\,$\pm$\,0.9 & \textbf{0.2}\,$\pm$\,0.6 & 4.7\,$\pm$\,5.7 & 1.4\,$\pm$\,1.0 & 1.4\,$\pm$\,0.7 \\
UMA & \textbf{0.0}\,$\pm$\,0.0 & \textbf{0.0}\,$\pm$\,0.1 & 3.4\,$\pm$\,3.3 & 0.3\,$\pm$\,0.8 & 0.3\,$\pm$\,0.5 \\
\addlinespace
\multicolumn{6}{@{}l}{\emph{50 principal components}} \\
Magpie & 0.7\,$\pm$\,0.9 & \textbf{0.3}\,$\pm$\,0.6 & 2.3\,$\pm$\,1.3 & 2.0\,$\pm$\,1.6 & 1.0\,$\pm$\,1.1 \\
Graphlet & \textbf{0.7}\,$\pm$\,1.1 & 1.0\,$\pm$\,0.9 & 6.8\,$\pm$\,10.1 & 1.0\,$\pm$\,1.1 & 0.9\,$\pm$\,1.1 \\
MACE & \textbf{0.0}\,$\pm$\,0.0 & \textbf{0.0}\,$\pm$\,0.0 & 1.4\,$\pm$\,0.0 & 0.1\,$\pm$\,0.5 & \textbf{0.0}\,$\pm$\,0.0 \\
ORB & 0.5\,$\pm$\,0.9 & \textbf{0.2}\,$\pm$\,0.6 & 3.6\,$\pm$\,1.6 & 1.0\,$\pm$\,1.1 & 0.5\,$\pm$\,0.9 \\
UMA & \textbf{0.0}\,$\pm$\,0.0 & 0.4\,$\pm$\,0.7 & 2.9\,$\pm$\,1.6 & 0.9\,$\pm$\,0.7 & 0.6\,$\pm$\,0.8 \\
\bottomrule
\end{tabular}
\end{table}

\begin{table}[tbp]
\centering
\caption{Hypervolume regret (\%) after 50 iterations of BO for the MP dielectric dataset (4\,820 materials). Mean and standard deviation over 10 initial sets of 20 materials for batches of ten. Notation as in Table~\ref{tab:si_B_first}.}\label{tab:si_B09}
\footnotesize
\setlength{\tabcolsep}{4pt}
\begin{tabular}{@{}lrrrrr@{}}
\toprule
Representation & \begin{tabular}[b]{@{}c@{}}Coordinated\\selection\end{tabular} & \begin{tabular}[b]{@{}c@{}}Independent\\selection\end{tabular} & \begin{tabular}[b]{@{}c@{}}GP\\alone\end{tabular} & \begin{tabular}[b]{@{}c@{}}TabPFN-3.5\\alone\end{tabular} & \begin{tabular}[b]{@{}c@{}}EpICL\\alone\end{tabular} \\
\midrule
\multicolumn{6}{@{}l}{\emph{10 principal components}} \\
Magpie & 6.2\,$\pm$\,1.5 & \textbf{4.4}\,$\pm$\,2.0 & 7.0\,$\pm$\,1.9 & 7.8\,$\pm$\,2.3 & 7.6\,$\pm$\,2.2 \\
Graphlet & 5.6\,$\pm$\,1.6 & \textbf{3.8}\,$\pm$\,1.8 & 6.7\,$\pm$\,1.2 & 4.0\,$\pm$\,2.5 & 4.0\,$\pm$\,1.9 \\
MACE & 4.8\,$\pm$\,1.5 & 5.2\,$\pm$\,1.2 & 5.7\,$\pm$\,0.9 & 4.3\,$\pm$\,1.4 & \textbf{3.8}\,$\pm$\,1.6 \\
ORB & \textbf{4.5}\,$\pm$\,1.2 & 5.3\,$\pm$\,1.1 & 5.7\,$\pm$\,2.3 & 4.8\,$\pm$\,0.4 & 4.6\,$\pm$\,1.3 \\
UMA & 4.5\,$\pm$\,0.7 & 4.4\,$\pm$\,0.5 & 4.3\,$\pm$\,0.4 & 4.3\,$\pm$\,1.4 & \textbf{3.8}\,$\pm$\,1.3 \\
\addlinespace
\multicolumn{6}{@{}l}{\emph{50 principal components}} \\
Magpie & 7.7\,$\pm$\,2.7 & 6.7\,$\pm$\,1.5 & 8.8\,$\pm$\,2.3 & 7.2\,$\pm$\,1.8 & \textbf{6.3}\,$\pm$\,1.5 \\
Graphlet & 6.2\,$\pm$\,1.5 & 4.6\,$\pm$\,1.6 & 5.6\,$\pm$\,1.0 & 5.3\,$\pm$\,2.6 & \textbf{4.4}\,$\pm$\,2.3 \\
MACE & 4.6\,$\pm$\,0.6 & \textbf{4.6}\,$\pm$\,0.3 & 5.4\,$\pm$\,0.6 & 5.0\,$\pm$\,0.5 & 4.8\,$\pm$\,1.0 \\
ORB & 4.3\,$\pm$\,0.8 & 4.2\,$\pm$\,0.9 & 5.8\,$\pm$\,0.8 & 4.5\,$\pm$\,0.3 & \textbf{3.9}\,$\pm$\,1.1 \\
UMA & \textbf{2.6}\,$\pm$\,0.2 & \textbf{2.6}\,$\pm$\,0.1 & 2.7\,$\pm$\,0.1 & 2.7\,$\pm$\,0.7 & 3.0\,$\pm$\,0.6 \\
\bottomrule
\end{tabular}
\end{table}

\begin{table}[tbp]
\centering
\caption{Hypervolume regret (\%) after 50 iterations of BO for the MP strong and ductile dataset (4\,984 materials). Mean and standard deviation over 10 initial sets of 20 materials for batches of ten. Notation as in Table~\ref{tab:si_B_first}.}\label{tab:si_B10}
\footnotesize
\setlength{\tabcolsep}{4pt}
\begin{tabular}{@{}lrrrrr@{}}
\toprule
Representation & \begin{tabular}[b]{@{}c@{}}Coordinated\\selection\end{tabular} & \begin{tabular}[b]{@{}c@{}}Independent\\selection\end{tabular} & \begin{tabular}[b]{@{}c@{}}GP\\alone\end{tabular} & \begin{tabular}[b]{@{}c@{}}TabPFN-3.5\\alone\end{tabular} & \begin{tabular}[b]{@{}c@{}}EpICL\\alone\end{tabular} \\
\midrule
\multicolumn{6}{@{}l}{\emph{10 principal components}} \\
Magpie & \textbf{1.7}\,$\pm$\,0.3 & \textbf{1.6}\,$\pm$\,0.4 & 8.1\,$\pm$\,3.4 & 2.1\,$\pm$\,0.8 & 3.9\,$\pm$\,6.6 \\
Graphlet & \textbf{3.2}\,$\pm$\,0.7 & 3.3\,$\pm$\,0.5 & 4.0\,$\pm$\,0.7 & 5.4\,$\pm$\,6.3 & 4.8\,$\pm$\,6.2 \\
MACE & 1.2\,$\pm$\,1.0 & 1.7\,$\pm$\,1.5 & \textbf{1.0}\,$\pm$\,0.5 & 1.5\,$\pm$\,1.6 & \textbf{1.0}\,$\pm$\,1.5 \\
ORB & 2.8\,$\pm$\,0.8 & 2.3\,$\pm$\,1.1 & 2.5\,$\pm$\,0.6 & \textbf{0.5}\,$\pm$\,0.1 & 1.9\,$\pm$\,1.8 \\
UMA & 1.0\,$\pm$\,0.1 & 1.1\,$\pm$\,0.1 & 4.3\,$\pm$\,0.8 & 1.0\,$\pm$\,0.1 & \textbf{0.7}\,$\pm$\,0.3 \\
\addlinespace
\multicolumn{6}{@{}l}{\emph{50 principal components}} \\
Magpie & 2.0\,$\pm$\,0.8 & 1.7\,$\pm$\,0.5 & 9.4\,$\pm$\,0.6 & 4.1\,$\pm$\,6.4 & \textbf{1.6}\,$\pm$\,0.8 \\
Graphlet & \textbf{2.1}\,$\pm$\,0.5 & \textbf{2.1}\,$\pm$\,0.5 & 2.8\,$\pm$\,1.1 & 7.7\,$\pm$\,9.6 & 3.5\,$\pm$\,5.2 \\
MACE & 1.3\,$\pm$\,0.9 & 1.1\,$\pm$\,1.5 & 2.0\,$\pm$\,1.8 & \textbf{0.6}\,$\pm$\,0.2 & 0.6\,$\pm$\,0.3 \\
ORB & 0.9\,$\pm$\,1.1 & 1.0\,$\pm$\,1.1 & 3.0\,$\pm$\,1.0 & \textbf{0.3}\,$\pm$\,0.0 & \textbf{0.3}\,$\pm$\,0.0 \\
UMA & 2.6\,$\pm$\,1.0 & 1.7\,$\pm$\,1.3 & 3.1\,$\pm$\,0.0 & \textbf{0.3}\,$\pm$\,0.0 & 1.4\,$\pm$\,1.4 \\
\bottomrule
\end{tabular}
\end{table}

\begin{table}[tbp]
\centering
\caption{Hypervolume regret (\%) after 50 iterations of BO for the OQMD stable wide-gap dataset (4\,859 materials). Mean and standard deviation over 10 initial sets of 20 materials for batches of ten. Notation as in Table~\ref{tab:si_B_first}.}\label{tab:si_B11}
\footnotesize
\setlength{\tabcolsep}{4pt}
\begin{tabular}{@{}lrrrrr@{}}
\toprule
Representation & \begin{tabular}[b]{@{}c@{}}Coordinated\\selection\end{tabular} & \begin{tabular}[b]{@{}c@{}}Independent\\selection\end{tabular} & \begin{tabular}[b]{@{}c@{}}GP\\alone\end{tabular} & \begin{tabular}[b]{@{}c@{}}TabPFN-3.5\\alone\end{tabular} & \begin{tabular}[b]{@{}c@{}}EpICL\\alone\end{tabular} \\
\midrule
\multicolumn{6}{@{}l}{\emph{10 principal components}} \\
Magpie & \textbf{0.0}\,$\pm$\,0.0 & \textbf{0.0}\,$\pm$\,0.0 & 10.6\,$\pm$\,6.0 & \textbf{0.0}\,$\pm$\,0.0 & \textbf{0.0}\,$\pm$\,0.0 \\
Graphlet & \textbf{0.0}\,$\pm$\,0.0 & \textbf{0.0}\,$\pm$\,0.0 & 3.3\,$\pm$\,2.3 & \textbf{0.0}\,$\pm$\,0.0 & \textbf{0.0}\,$\pm$\,0.0 \\
MACE & \textbf{0.0}\,$\pm$\,0.0 & \textbf{0.0}\,$\pm$\,0.0 & \textbf{0.0}\,$\pm$\,0.0 & \textbf{0.0}\,$\pm$\,0.0 & \textbf{0.0}\,$\pm$\,0.0 \\
ORB & \textbf{0.0}\,$\pm$\,0.0 & \textbf{0.0}\,$\pm$\,0.0 & 0.1\,$\pm$\,0.4 & \textbf{0.0}\,$\pm$\,0.0 & \textbf{0.0}\,$\pm$\,0.0 \\
UMA & 1.1\,$\pm$\,3.5 & \textbf{0.0}\,$\pm$\,0.0 & 4.7\,$\pm$\,6.1 & \textbf{0.0}\,$\pm$\,0.0 & \textbf{0.0}\,$\pm$\,0.0 \\
\addlinespace
\multicolumn{6}{@{}l}{\emph{50 principal components}} \\
Magpie & \textbf{0.0}\,$\pm$\,0.0 & \textbf{0.0}\,$\pm$\,0.0 & 3.2\,$\pm$\,2.8 & \textbf{0.0}\,$\pm$\,0.0 & \textbf{0.0}\,$\pm$\,0.0 \\
Graphlet & \textbf{0.0}\,$\pm$\,0.0 & \textbf{0.0}\,$\pm$\,0.0 & 1.8\,$\pm$\,5.3 & \textbf{0.0}\,$\pm$\,0.0 & \textbf{0.0}\,$\pm$\,0.0 \\
MACE & \textbf{0.0}\,$\pm$\,0.0 & \textbf{0.0}\,$\pm$\,0.0 & \textbf{0.0}\,$\pm$\,0.0 & \textbf{0.0}\,$\pm$\,0.0 & \textbf{0.0}\,$\pm$\,0.0 \\
ORB & \textbf{0.0}\,$\pm$\,0.0 & \textbf{0.0}\,$\pm$\,0.0 & \textbf{0.0}\,$\pm$\,0.0 & \textbf{0.0}\,$\pm$\,0.0 & \textbf{0.0}\,$\pm$\,0.0 \\
UMA & \textbf{0.0}\,$\pm$\,0.0 & \textbf{0.0}\,$\pm$\,0.0 & \textbf{0.0}\,$\pm$\,0.0 & \textbf{0.0}\,$\pm$\,0.0 & \textbf{0.0}\,$\pm$\,0.0 \\
\bottomrule
\end{tabular}
\end{table}

\begin{table}[tbp]
\centering
\caption{Hypervolume regret (\%) after 50 iterations of BO for the AFLOW thermal dataset (1\,033 materials). Mean and standard deviation over 10 initial sets of 20 materials for batches of ten. Notation as in Table~\ref{tab:si_B_first}.}\label{tab:si_B12}\label{tab:si_B_last}
\footnotesize
\setlength{\tabcolsep}{4pt}
\begin{tabular}{@{}lrrrrr@{}}
\toprule
Representation & \begin{tabular}[b]{@{}c@{}}Coordinated\\selection\end{tabular} & \begin{tabular}[b]{@{}c@{}}Independent\\selection\end{tabular} & \begin{tabular}[b]{@{}c@{}}GP\\alone\end{tabular} & \begin{tabular}[b]{@{}c@{}}TabPFN-3.5\\alone\end{tabular} & \begin{tabular}[b]{@{}c@{}}EpICL\\alone\end{tabular} \\
\midrule
\multicolumn{6}{@{}l}{\emph{10 principal components}} \\
Magpie & \textbf{0.0}\,$\pm$\,0.0 & \textbf{0.0}\,$\pm$\,0.0 & 1.6\,$\pm$\,0.8 & 0.3\,$\pm$\,0.2 & 0.1\,$\pm$\,0.1 \\
Graphlet & \textbf{0.1}\,$\pm$\,0.2 & \textbf{0.1}\,$\pm$\,0.2 & 0.8\,$\pm$\,2.2 & 0.4\,$\pm$\,0.1 & 0.3\,$\pm$\,0.2 \\
MACE & \textbf{0.1}\,$\pm$\,0.1 & \textbf{0.1}\,$\pm$\,0.1 & 0.1\,$\pm$\,0.0 & \textbf{0.1}\,$\pm$\,0.2 & \textbf{0.1}\,$\pm$\,0.0 \\
ORB & \textbf{0.0}\,$\pm$\,0.0 & \textbf{0.0}\,$\pm$\,0.0 & \textbf{0.0}\,$\pm$\,0.0 & \textbf{0.0}\,$\pm$\,0.0 & \textbf{0.0}\,$\pm$\,0.0 \\
UMA & \textbf{0.0}\,$\pm$\,0.0 & 0.3\,$\pm$\,0.9 & 0.3\,$\pm$\,0.9 & 0.3\,$\pm$\,0.9 & \textbf{0.0}\,$\pm$\,0.0 \\
\addlinespace
\multicolumn{6}{@{}l}{\emph{50 principal components}} \\
Magpie & \textbf{0.0}\,$\pm$\,0.0 & \textbf{0.0}\,$\pm$\,0.0 & 1.9\,$\pm$\,0.8 & \textbf{0.0}\,$\pm$\,0.0 & \textbf{0.0}\,$\pm$\,0.1 \\
Graphlet & \textbf{0.0}\,$\pm$\,0.0 & \textbf{0.0}\,$\pm$\,0.0 & \textbf{0.0}\,$\pm$\,0.0 & \textbf{0.0}\,$\pm$\,0.1 & \textbf{0.0}\,$\pm$\,0.1 \\
MACE & \textbf{0.0}\,$\pm$\,0.0 & \textbf{0.0}\,$\pm$\,0.0 & \textbf{0.0}\,$\pm$\,0.0 & \textbf{0.0}\,$\pm$\,0.0 & \textbf{0.0}\,$\pm$\,0.0 \\
ORB & \textbf{0.0}\,$\pm$\,0.0 & \textbf{0.0}\,$\pm$\,0.0 & \textbf{0.0}\,$\pm$\,0.0 & \textbf{0.0}\,$\pm$\,0.0 & \textbf{0.0}\,$\pm$\,0.0 \\
UMA & \textbf{0.0}\,$\pm$\,0.0 & \textbf{0.0}\,$\pm$\,0.0 & \textbf{0.0}\,$\pm$\,0.0 & \textbf{0.0}\,$\pm$\,0.0 & \textbf{0.0}\,$\pm$\,0.0 \\
\bottomrule
\end{tabular}
\end{table}

%% file: tables_si/gptc.tex
\begin{landscape}
\begin{table}[p]
\begin{minipage}{\linewidth}\footnotesize
\textbf{Prediction of the superconducting critical temperature.} In practice, we may have a number of compounds of similar composition for which we have yet to measure the superconducting critical temperature, $T_\mathrm{c}$. In deciding which of these compounds to evaluate first, we would like to identify the one most likely to have the highest $T_\mathrm{c}$.
In order to establish the extent to which we were able to rank such compounds, we excluded from the training set all the compounds belonging to a given cluster and calculated the Spearman rank correlation coefficient between the predicted and measured values of $T_\mathrm{c}$ for these same compounds.
For the 4\,039 compounds for which we were able to assign a unit cell (Table~\ref{tab:si_C_icsd}), the average of the coefficients so obtained using EpICL and the Magpie features was 0.276.
Upon extending the comparison to all 4\,325 entries in the GP-Tc dataset (Table~\ref{tab:si_C_full}), the corresponding value decreased to 0.206.
Interestingly, when we combined the predictions for all the clusters prior to calculating the rank correlation coefficient, we obtained essentially the same value in both cases, i.e., 0.530 and 0.531, respectively.
\end{minipage}\par\medskip
\centering
\caption{Prediction of $T_\mathrm{c}$ for the 4\,039 compounds for which we assigned a unit cell using the ICSD. Of these, 3\,230 belonged to the training set and 809 to the test set of Lesser et al.~\cite{lesser2025gptc}. See the note following Table~\ref{tab:si_C_full}.}\label{tab:si_C_icsd}
\scriptsize
\setlength{\tabcolsep}{3.5pt}
\begin{tabular}{@{}llrrrrrr@{\hspace{10pt}}rrrrrrr@{}}
\toprule
 & & \multicolumn{6}{c}{80/20 split of GP-Tc} & \multicolumn{7}{c}{Leave-one-cluster-out} \\
\cmidrule(lr){3-8}\cmidrule(l){9-15}
Model & Input & Seeds & Train & Test & R$^{2}$ & MAE, K & $\rho$ & $k$ & R$^{2}$ & MAE, K & $\rho$ & $\rho_\mathrm{w}$ & \begin{tabular}[b]{@{}c@{}}MAE, K,\\$k_{\min}$\end{tabular} & \begin{tabular}[b]{@{}c@{}}MAE, K,\\$k_{\max}$\end{tabular} \\
\midrule
GP-Tc model & 4 hist+sym & 3 & 3\,230 & 809 & 0.917 & 3.96 & 0.923 & -- & -- & -- & -- & -- & -- & -- \\
 & 21 hist+sym & 3 & 3\,230 & 809 & 0.925 & 3.58 & 0.930 & 2--10 & $-$0.320 & 16.79 & 0.386 & 0.165 & 16.7 & 16.2 \\
 & 66 hist+sym & 3 & 3\,230 & 809 & 0.932 & 3.39 & 0.926 & -- & -- & -- & -- & -- & -- & -- \\
\addlinespace
GP & Magpie & 3 & 3\,230 & 809 & 0.849 & 5.47 & 0.918 & 2--10 & $-$0.357 & 18.61 & $-$0.281 & 0.230 & 28.5 & 17.6 \\
 & Hist & 3 & 3\,230 & 809 & 0.881 & 4.93 & 0.906 & 2--10 & $-$0.344 & 18.00 & $-$0.559 & 0.138 & 23.7 & 16.8 \\
 & Hist+sym & 3 & 3\,230 & 809 & 0.881 & 4.86 & 0.907 & 2--10 & $-$0.344 & 17.99 & $-$0.559 & 0.104 & 24.4 & 16.9 \\
 & MACE & 3 & 3\,230 & 809 & 0.851 & 5.50 & 0.914 & 2--10 & $-$0.297 & 17.02 & $-$0.189 & 0.195 & 20.1 & 16.4 \\
 & ORB & 3 & 3\,230 & 809 & 0.851 & 5.46 & 0.919 & 2--10 & $-$0.346 & 17.22 & $-$0.428 & 0.139 & 19.9 & 16.3 \\
 & UMA & 3 & 3\,230 & 809 & 0.860 & 5.36 & 0.911 & 2--10 & $-$0.342 & 17.83 & $-$0.490 & 0.177 & 24.3 & 16.5 \\
\addlinespace
MTGP & Magpie & 3 & 3\,230 & 809 & 0.886 & 4.66 & 0.897 & -- & -- & -- & -- & -- & -- & -- \\
 & Hist & 3 & 3\,230 & 809 & 0.878 & 4.71 & 0.904 & -- & -- & -- & -- & -- & -- & -- \\
 & Hist+sym & 3 & 3\,230 & 809 & 0.879 & 4.67 & 0.914 & -- & -- & -- & -- & -- & -- & -- \\
 & MACE & 3 & 3\,230 & 809 & 0.857 & 5.18 & 0.927 & -- & -- & -- & -- & -- & -- & -- \\
 & ORB & 3 & 3\,230 & 809 & 0.854 & 5.22 & 0.927 & -- & -- & -- & -- & -- & -- & -- \\
 & UMA & 3 & 3\,230 & 809 & 0.867 & 5.05 & 0.920 & -- & -- & -- & -- & -- & -- & -- \\
\addlinespace
XGBoost & Magpie & 3 & 3\,230 & 809 & 0.815 & 6.40 & 0.869 & 2--10 & $-$0.189 & 16.24 & 0.372 & 0.026 & 17.1 & 16.7 \\
 & Hist & 3 & 3\,230 & 809 & 0.780 & 6.76 & 0.854 & 2--10 & \textbf{\boldmath$-$0.157} & 16.52 & 0.366 & 0.080 & 19.5 & 15.8 \\
 & Hist+sym & 3 & 3\,230 & 809 & 0.782 & 6.66 & 0.874 & 2--10 & $-$0.224 & 16.78 & 0.327 & 0.041 & 19.0 & 16.6 \\
 & MACE & 3 & 3\,230 & 809 & 0.816 & 5.99 & 0.894 & 2--10 & $-$0.268 & 16.83 & 0.305 & 0.125 & 19.3 & 16.5 \\
 & ORB & 3 & 3\,230 & 809 & 0.818 & 5.78 & 0.893 & 2--10 & $-$0.376 & 17.30 & 0.063 & 0.127 & 18.9 & 16.6 \\
 & UMA & 3 & 3\,230 & 809 & 0.793 & 6.38 & 0.881 & 2--10 & $-$0.297 & 16.92 & 0.260 & 0.099 & 19.6 & 16.4 \\
\addlinespace
TabPFN-3.5 & Magpie & 3 & 3\,230 & 809 & 0.942 & 2.72 & \textbf{0.952} & 2--10 & $-$0.369 & 17.17 & 0.399 & 0.233 & 17.2 & 17.1 \\
 & Hist & 3 & 3\,230 & 809 & 0.916 & 3.39 & 0.945 & 2--10 & $-$0.389 & 17.23 & 0.308 & 0.151 & 17.4 & 16.6 \\
 & Hist+sym & 3 & 3\,230 & 809 & 0.917 & 3.40 & 0.946 & 2--10 & $-$0.340 & 16.99 & 0.458 & 0.117 & 16.9 & 16.4 \\
 & MACE & 3 & 3\,230 & 809 & 0.892 & 4.16 & 0.943 & 2--10 & $-$0.387 & 17.06 & 0.237 & 0.240 & 17.4 & 16.4 \\
 & ORB & 3 & 3\,230 & 809 & 0.889 & 4.19 & 0.938 & 2--10 & $-$0.451 & 17.65 & $-$0.210 & 0.103 & 17.5 & 16.8 \\
 & UMA & 3 & 3\,230 & 809 & 0.890 & 4.22 & 0.937 & 2--10 & $-$0.383 & 17.08 & 0.370 & 0.181 & 16.8 & 16.4 \\
\addlinespace
EpICL & Magpie & 3 & 3\,230 & 809 & \textbf{0.946} & \textbf{2.66} & 0.947 & 2--10 & $-$0.177 & \textbf{15.81} & \textbf{0.530} & \textbf{0.276} & 16.6 & 15.8 \\
 & Hist & 3 & 3\,230 & 809 & 0.930 & 3.19 & 0.949 & 2--10 & $-$0.305 & 16.57 & 0.414 & 0.170 & 16.9 & 16.1 \\
 & Hist+sym & 3 & 3\,230 & 809 & 0.925 & 3.26 & 0.948 & 2--10 & $-$0.213 & 16.07 & 0.496 & 0.159 & 16.4 & \textbf{15.7} \\
 & MACE & 3 & 3\,230 & 809 & 0.891 & 4.39 & 0.942 & 2--10 & $-$0.296 & 16.37 & 0.434 & 0.268 & 17.3 & 16.0 \\
 & ORB & 3 & 3\,230 & 809 & 0.893 & 4.41 & 0.938 & 2--10 & $-$0.391 & 17.07 & $-$0.006 & 0.143 & 17.2 & 16.2 \\
 & UMA & 3 & 3\,230 & 809 & 0.893 & 4.37 & 0.938 & 2--10 & $-$0.309 & 16.36 & 0.389 & 0.228 & \textbf{16.3} & 15.9 \\
\addlinespace
1-NN & Magpie & 1 & 3\,230 & 809 & 0.890 & 3.75 & 0.921 & 2--10 & $-$0.414 & 17.89 & 0.009 & 0.110 & 17.7 & 17.9 \\
 & Hist & 1 & 3\,230 & 809 & 0.884 & 4.20 & 0.905 & 2--10 & $-$0.362 & 17.68 & 0.070 & 0.057 & 18.5 & 17.0 \\
 & Hist+sym & 1 & 3\,230 & 809 & 0.868 & 4.29 & 0.914 & 2--10 & $-$0.379 & 17.83 & 0.109 & 0.055 & 18.2 & 16.8 \\
 & MACE & 1 & 3\,230 & 809 & 0.727 & 6.52 & 0.848 & 2--10 & $-$0.216 & 16.29 & 0.253 & 0.170 & 17.6 & 16.2 \\
 & ORB & 1 & 3\,230 & 809 & 0.801 & 5.36 & 0.887 & 2--10 & $-$0.475 & 18.18 & $-$0.230 & $-$0.021 & 18.2 & 17.0 \\
 & UMA & 1 & 3\,230 & 809 & 0.790 & 5.61 & 0.882 & 2--10 & $-$0.383 & 17.41 & 0.115 & 0.138 & 18.8 & 16.6 \\
\bottomrule
\end{tabular}
\end{table}

\begin{table}[p]
\centering
\caption{Prediction of $T_\mathrm{c}$ for all 4\,325 entries in the GP-Tc dataset. Of the 3\,460 entries used to train the GP-Tc model, 72 lacked raw-material prices. We used the remaining 3\,388 to train the five surrogate models and for the nearest-neighbor approximation. We retained all 865 test entries in all cases.}\label{tab:si_C_full}
\scriptsize
\setlength{\tabcolsep}{3.5pt}
\begin{tabular}{@{}llrrrrrr@{\hspace{10pt}}rrrrrrr@{}}
\toprule
 & & \multicolumn{6}{c}{80/20 split of GP-Tc} & \multicolumn{7}{c}{Leave-one-cluster-out} \\
\cmidrule(lr){3-8}\cmidrule(l){9-15}
Model & Input & Seeds & Train & Test & R$^{2}$ & MAE, K & $\rho$ & $k$ & R$^{2}$ & MAE, K & $\rho$ & $\rho_\mathrm{w}$ & \begin{tabular}[b]{@{}c@{}}MAE, K,\\$k_{\min}$\end{tabular} & \begin{tabular}[b]{@{}c@{}}MAE, K,\\$k_{\max}$\end{tabular} \\
\midrule
GP-Tc model & 4 hist+sym & 3 & 3\,460 & 865 & 0.911 & 3.95 & 0.920 & -- & -- & -- & -- & -- & -- & -- \\
 & 21 hist+sym & 3 & 3\,460 & 865 & 0.920 & 3.59 & 0.928 & 2--10 & $-$0.316 & 16.36 & 0.325 & 0.120 & \textbf{16.4} & 15.7 \\
 & 66 hist+sym & 3 & 3\,460 & 865 & 0.931 & 3.37 & 0.923 & -- & -- & -- & -- & -- & -- & -- \\
\addlinespace
GP & Magpie & 3 & 3\,388 & 865 & 0.849 & 5.46 & 0.901 & 2--10 & $-$0.300 & 17.30 & $-$0.313 & 0.172 & 18.0 & 17.3 \\
 & Hist & 3 & 3\,388 & 865 & 0.875 & 5.01 & 0.889 & 2--10 & $-$0.312 & 16.94 & $-$0.525 & 0.158 & 18.7 & 16.4 \\
 & Hist+sym & 3 & 3\,388 & 865 & 0.877 & 4.96 & 0.887 & 2--10 & $-$0.309 & 16.96 & $-$0.543 & 0.137 & 18.8 & 16.5 \\
\addlinespace
MTGP & Magpie & 3 & 3\,388 & 865 & 0.883 & 4.87 & 0.861 & -- & -- & -- & -- & -- & -- & -- \\
 & Hist & 3 & 3\,388 & 865 & 0.883 & 4.70 & 0.905 & -- & -- & -- & -- & -- & -- & -- \\
 & Hist+sym & 3 & 3\,388 & 865 & 0.877 & 4.74 & 0.901 & -- & -- & -- & -- & -- & -- & -- \\
\addlinespace
XGBoost & Magpie & 3 & 3\,388 & 865 & 0.807 & 6.27 & 0.865 & 2--10 & $-$0.100 & 15.30 & 0.406 & 0.019 & 16.9 & 15.1 \\
 & Hist & 3 & 3\,388 & 865 & 0.777 & 6.59 & 0.845 & 2--10 & $-$0.229 & 16.52 & 0.267 & 0.062 & 17.4 & 16.1 \\
 & Hist+sym & 3 & 3\,388 & 865 & 0.766 & 6.98 & 0.847 & 2--10 & $-$0.169 & 15.78 & 0.379 & 0.092 & 16.5 & 15.1 \\
\addlinespace
TabPFN-3.5 & Magpie & 3 & 3\,388 & 865 & \textbf{0.946} & \textbf{2.64} & \textbf{0.946} & 2--10 & $-$0.263 & 16.07 & 0.528 & \textbf{0.242} & 17.0 & 16.3 \\
 & Hist & 3 & 3\,388 & 865 & 0.912 & 3.41 & 0.942 & 2--10 & $-$0.391 & 16.73 & 0.101 & 0.189 & 16.8 & 16.4 \\
 & Hist+sym & 3 & 3\,388 & 865 & 0.914 & 3.41 & 0.941 & 2--10 & $-$0.307 & 16.31 & 0.468 & 0.194 & 16.6 & 15.8 \\
\addlinespace
EpICL & Magpie & 3 & 3\,388 & 865 & 0.943 & 2.72 & 0.941 & 2--10 & \textbf{\boldmath$-$0.082} & \textbf{14.81} & \textbf{0.531} & 0.206 & 17.1 & \textbf{14.9} \\
 & Hist & 3 & 3\,388 & 865 & 0.934 & 3.17 & 0.942 & 2--10 & $-$0.317 & 16.15 & 0.282 & 0.191 & 16.5 & 15.7 \\
 & Hist+sym & 3 & 3\,388 & 865 & 0.930 & 3.21 & 0.940 & 2--10 & $-$0.206 & 15.61 & 0.432 & 0.201 & 16.6 & 15.0 \\
\addlinespace
1-NN & Magpie & 1 & 3\,388 & 865 & 0.893 & 3.64 & 0.920 & 2--10 & $-$0.269 & 16.53 & 0.196 & 0.148 & 18.0 & 15.8 \\
 & Hist & 1 & 3\,388 & 865 & 0.881 & 4.19 & 0.900 & 2--10 & $-$0.298 & 16.80 & 0.257 & 0.140 & 16.5 & 15.9 \\
 & Hist+sym & 1 & 3\,388 & 865 & 0.860 & 4.38 & 0.901 & 2--10 & $-$0.274 & 16.62 & 0.259 & 0.142 & \textbf{16.4} & 15.9 \\
\bottomrule
\end{tabular}
\par\medskip
\begin{minipage}{\linewidth}\footnotesize
\textit{Note to Tables~\ref{tab:si_C_icsd} and~\ref{tab:si_C_full}.}
For the partition of Lesser et al., we report the averages over the number of seeds indicated. For leave-one-cluster-out cross-validation we used one seed and the same clusters for all models and representations within a given dataset. We grouped the compounds on the basis of the standardized Magpie features, varying the number of clusters, $k$, from 2 to 10.

For a given $k$, we combined the predictions for all the withheld clusters and calculated the coefficient of determination ($R^2$), the mean absolute error (MAE, in K) and the Spearman rank correlation coefficient ($\rho$). We report the averages over the nine values of $k$. The last two columns give the MAE for $k=2$ and $k=10$, respectively. To obtain $\rho_\mathrm{w}$, we calculated the rank correlation coefficient separately for each withheld cluster and averaged these coefficients over all clusters and all values of $k$.

Hist denotes the normalized cumulative graphlet histograms published by Lesser et al.\ and Hist+sym includes the 11 site-symmetry features. For the GP-Tc model we used 4, 21 or 66 histograms with these features and retained only the set of 21 for cross-validation. We omitted the MTGP from cross-validation because of the cost of fitting the model. 1-NN denotes the nearest-neighbor approximation. Boldface indicates the best result in a column, including ties at the precision shown. A dash indicates that no result is available.
\end{minipage}
\end{table}

\end{landscape}

%% file: tables_si/regression.tex
\newgeometry{top=1.5cm,bottom=1.5cm,left=2cm,right=2cm}
\begin{landscape}
\begin{table}[p]
\begin{minipage}{\linewidth}\footnotesize
\textbf{Prediction of the properties of the materials.} In selecting the materials to be evaluated at a given iteration of the optimization, we may be more interested in the extent to which we are able to rank the materials according to the property of interest than in the accuracy with which we are able to predict the value of this property.
For the 4\,836 materials in the JARVIS dielectric dataset (Table~\ref{tab:si_E01}), we obtained the highest rank correlation coefficient for the electronic dielectric constant using EpICL in conjunction with the ORB embedding, irrespective of whether we used 20 or 520 materials to train the model.
In neither case did we obtain the lowest mean absolute error with this combination of model and representation.
Of the 24 combinations of dataset and property considered in this work, the same combination of model and representation yielded both the highest rank correlation coefficient and the lowest mean absolute error in 9 cases when we used 20 materials for training and in 17 cases when we used 520.
Values equal at the precision reported in the tables were considered ties for the purpose of these counts.
\end{minipage}\par\smallskip
\centering
\caption{Prediction of the base-10 logarithm of the electronic dielectric constant (TBmBJ) of the 4\,836 materials in the JARVIS dielectric dataset. The standard deviation of the logarithm of the electronic dielectric constant was 0.257 decades. MAE in decades.}\label{tab:si_E01}\label{tab:si_E_first}
\scriptsize
\setlength{\tabcolsep}{1.8pt}
\begin{tabular}{@{}lrrrrrrrr@{\hspace{5pt}}rrrrrrrr@{\hspace{5pt}}rrrrrrrr@{}}
\toprule
 & \multicolumn{8}{c}{Spearman correlation} & \multicolumn{8}{c}{R$^{2}$} & \multicolumn{8}{c}{MAE} \\
\cmidrule(lr){2-9}\cmidrule(lr){10-17}\cmidrule(l){18-25}
Model & 20 & 50 & 100 & 170 & 520 & CV & LOCO-s & LOCO-o & 20 & 50 & 100 & 170 & 520 & CV & LOCO-s & LOCO-o & 20 & 50 & 100 & 170 & 520 & CV & LOCO-s & LOCO-o \\
\midrule
\multicolumn{25}{@{}l}{\emph{Magpie}} \\
GP & 0.599 & 0.719 & 0.792 & 0.814 & 0.848 & 0.874 & 0.718 & 0.706 & 0.213 & 0.455 & 0.600 & 0.639 & 0.696 & 0.739 & 0.377 & 0.416 & 0.172 & 0.142 & 0.118 & 0.111 & 0.099 & 0.091 & 0.121 & 0.133 \\
MTGP & 0.513 & 0.597 & 0.767 & 0.805 & 0.849 & 0.874 & 0.700 & 0.702 & 0.161 & 0.303 & 0.529 & 0.615 & 0.693 & 0.743 & 0.333 & 0.436 & 0.174 & 0.159 & 0.124 & 0.114 & 0.100 & 0.092 & 0.122 & 0.135 \\
XGBoost & 0.495 & 0.618 & 0.688 & 0.748 & 0.806 & 0.816 & 0.691 & 0.690 & 0.163 & 0.347 & 0.446 & 0.525 & 0.607 & 0.639 & 0.335 & 0.403 & 0.176 & 0.157 & 0.141 & 0.128 & 0.112 & 0.105 & 0.139 & 0.152 \\
TabPFN-3.5 & 0.638 & 0.747 & 0.815 & 0.839 & 0.882 & 0.900 & 0.806 & \textbf{0.798} & 0.305 & 0.539 & 0.633 & 0.674 & 0.750 & 0.787 & 0.570 & \textbf{0.574} & 0.160 & 0.128 & 0.110 & 0.103 & 0.086 & 0.075 & 0.102 & 0.120 \\
EpICL & 0.583 & 0.752 & 0.810 & 0.839 & 0.882 & 0.906 & 0.788 & 0.784 & 0.271 & 0.526 & 0.629 & 0.683 & 0.754 & 0.791 & 0.591 & 0.564 & 0.170 & 0.131 & 0.113 & 0.103 & 0.087 & 0.076 & 0.104 & 0.125 \\
1-NN & 0.489 & 0.546 & 0.603 & 0.666 & 0.737 & 0.773 & 0.496 & 0.570 & $-$0.086 & 0.121 & 0.208 & 0.298 & 0.448 & 0.557 & 0.005 & 0.078 & 0.200 & 0.180 & 0.169 & 0.152 & 0.130 & 0.113 & 0.157 & 0.175 \\
\addlinespace[2pt]
\multicolumn{25}{@{}l}{\emph{Graphlet}} \\
GP & 0.641 & 0.746 & 0.798 & 0.837 & 0.869 & 0.884 & 0.774 & 0.643 & 0.260 & 0.458 & 0.570 & 0.644 & 0.715 & 0.766 & 0.480 & 0.320 & 0.168 & 0.138 & 0.122 & 0.109 & 0.096 & 0.088 & 0.114 & 0.141 \\
MTGP & 0.461 & 0.727 & 0.783 & 0.819 & 0.866 & 0.885 & 0.795 & 0.666 & 0.030 & 0.356 & 0.508 & 0.612 & 0.700 & 0.774 & 0.514 & 0.309 & 0.197 & 0.150 & 0.132 & 0.113 & 0.098 & 0.087 & 0.117 & 0.147 \\
XGBoost & 0.554 & 0.684 & 0.758 & 0.792 & 0.833 & 0.851 & 0.725 & 0.608 & 0.181 & 0.405 & 0.509 & 0.540 & 0.627 & 0.660 & 0.436 & 0.215 & 0.179 & 0.151 & 0.130 & 0.123 & 0.109 & 0.102 & 0.129 & 0.146 \\
TabPFN-3.5 & 0.636 & 0.770 & 0.814 & 0.848 & 0.892 & 0.911 & 0.823 & 0.752 & 0.238 & 0.520 & 0.597 & 0.662 & 0.760 & 0.811 & 0.633 & 0.463 & 0.168 & 0.130 & 0.114 & 0.103 & 0.085 & 0.074 & 0.099 & 0.110 \\
EpICL & 0.625 & 0.775 & 0.810 & 0.849 & 0.892 & 0.909 & 0.822 & 0.725 & 0.224 & 0.528 & 0.606 & 0.671 & 0.764 & 0.810 & 0.627 & 0.466 & 0.176 & 0.130 & 0.116 & 0.104 & 0.085 & 0.075 & 0.103 & 0.112 \\
1-NN & 0.532 & 0.617 & 0.691 & 0.710 & 0.791 & 0.821 & 0.598 & 0.542 & $-$0.021 & 0.213 & 0.277 & 0.340 & 0.502 & 0.599 & 0.157 & $-$0.249 & 0.191 & 0.167 & 0.157 & 0.147 & 0.122 & 0.105 & 0.157 & 0.159 \\
\addlinespace[2pt]
\multicolumn{25}{@{}l}{\emph{MACE}} \\
GP & 0.706 & 0.755 & 0.817 & 0.841 & 0.881 & 0.891 & 0.816 & 0.490 & 0.418 & 0.515 & 0.587 & 0.641 & 0.724 & 0.778 & 0.533 & 0.018 & \textbf{0.142} & 0.128 & 0.115 & 0.106 & 0.090 & 0.082 & 0.113 & 0.168 \\
MTGP & 0.571 & 0.676 & 0.798 & 0.828 & 0.879 & 0.896 & 0.810 & 0.497 & 0.269 & 0.401 & 0.577 & 0.622 & 0.719 & 0.783 & 0.534 & $-$0.019 & 0.161 & 0.143 & 0.118 & 0.110 & 0.090 & 0.080 & 0.106 & 0.161 \\
XGBoost & 0.491 & 0.704 & 0.776 & 0.809 & 0.851 & 0.855 & 0.786 & 0.539 & 0.194 & 0.458 & 0.532 & 0.572 & 0.652 & 0.669 & 0.520 & 0.055 & 0.175 & 0.140 & 0.125 & 0.116 & 0.103 & 0.096 & 0.119 & 0.141 \\
TabPFN-3.5 & 0.692 & 0.807 & 0.851 & 0.875 & 0.911 & 0.925 & 0.864 & 0.680 & 0.350 & \textbf{0.601} & 0.655 & 0.700 & 0.785 & 0.832 & 0.655 & 0.310 & 0.150 & \textbf{0.114} & 0.103 & 0.092 & 0.075 & 0.065 & 0.095 & 0.120 \\
EpICL & 0.710 & 0.805 & 0.849 & 0.871 & 0.911 & 0.926 & 0.848 & 0.675 & 0.381 & 0.584 & 0.655 & \textbf{0.704} & 0.789 & 0.829 & 0.637 & 0.137 & 0.152 & 0.118 & 0.103 & 0.093 & 0.076 & 0.065 & 0.098 & 0.139 \\
1-NN & 0.563 & 0.677 & 0.735 & 0.762 & 0.820 & 0.849 & 0.680 & 0.438 & 0.142 & 0.346 & 0.437 & 0.456 & 0.584 & 0.669 & 0.324 & $-$0.509 & 0.173 & 0.150 & 0.133 & 0.129 & 0.109 & 0.094 & 0.132 & 0.174 \\
\addlinespace[2pt]
\multicolumn{25}{@{}l}{\emph{ORB}} \\
GP & 0.659 & 0.737 & 0.818 & 0.857 & 0.878 & 0.894 & 0.786 & 0.470 & 0.315 & 0.495 & 0.554 & 0.650 & 0.717 & 0.774 & 0.492 & $-$0.006 & 0.153 & 0.131 & 0.117 & 0.101 & 0.089 & 0.082 & 0.113 & 0.167 \\
MTGP & 0.510 & 0.701 & 0.797 & 0.852 & 0.882 & 0.893 & 0.780 & 0.513 & 0.093 & 0.431 & 0.545 & 0.647 & 0.719 & 0.768 & 0.477 & 0.030 & 0.187 & 0.138 & 0.122 & 0.106 & 0.089 & 0.080 & 0.112 & 0.163 \\
XGBoost & 0.596 & 0.718 & 0.779 & 0.804 & 0.847 & 0.866 & 0.750 & 0.690 & 0.258 & 0.439 & 0.509 & 0.542 & 0.612 & 0.625 & 0.378 & 0.303 & 0.164 & 0.140 & 0.124 & 0.116 & 0.102 & 0.097 & 0.111 & 0.128 \\
TabPFN-3.5 & 0.715 & \textbf{0.818} & \textbf{0.853} & \textbf{0.878} & 0.916 & \textbf{0.933} & 0.851 & 0.779 & 0.416 & 0.559 & 0.638 & 0.680 & 0.777 & 0.831 & 0.635 & 0.479 & 0.145 & 0.115 & \textbf{0.100} & \textbf{0.089} & 0.072 & \textbf{0.060} & 0.084 & \textbf{0.105} \\
EpICL & \textbf{0.721} & 0.816 & 0.852 & \textbf{0.878} & \textbf{0.917} & \textbf{0.933} & 0.855 & 0.756 & \textbf{0.424} & 0.550 & 0.624 & 0.691 & 0.787 & 0.835 & 0.656 & 0.372 & 0.143 & 0.115 & 0.104 & 0.090 & 0.072 & 0.061 & 0.085 & 0.121 \\
1-NN & 0.482 & 0.625 & 0.687 & 0.726 & 0.813 & 0.851 & 0.698 & 0.488 & $-$0.032 & 0.167 & 0.279 & 0.350 & 0.553 & 0.635 & 0.137 & $-$0.242 & 0.196 & 0.165 & 0.145 & 0.138 & 0.109 & 0.094 & 0.135 & 0.177 \\
\addlinespace[2pt]
\multicolumn{25}{@{}l}{\emph{UMA}} \\
GP & 0.671 & 0.736 & 0.798 & 0.827 & 0.877 & 0.898 & 0.773 & 0.579 & 0.360 & 0.522 & 0.592 & 0.628 & 0.731 & 0.787 & 0.524 & 0.181 & 0.149 & 0.128 & 0.113 & 0.107 & 0.088 & 0.077 & 0.104 & 0.137 \\
MTGP & 0.524 & 0.632 & 0.738 & 0.820 & 0.872 & 0.901 & 0.794 & 0.511 & 0.104 & 0.351 & 0.508 & 0.626 & 0.727 & 0.793 & 0.536 & 0.144 & 0.183 & 0.152 & 0.128 & 0.108 & 0.089 & 0.074 & 0.104 & 0.131 \\
XGBoost & 0.464 & 0.666 & 0.745 & 0.789 & 0.840 & 0.854 & 0.772 & 0.555 & 0.108 & 0.393 & 0.502 & 0.539 & 0.636 & 0.668 & 0.413 & 0.200 & 0.187 & 0.147 & 0.130 & 0.121 & 0.104 & 0.097 & 0.117 & 0.136 \\
TabPFN-3.5 & 0.627 & 0.771 & 0.835 & 0.858 & 0.912 & 0.927 & 0.842 & 0.708 & 0.354 & 0.564 & 0.651 & 0.691 & 0.794 & 0.842 & 0.675 & 0.361 & 0.153 & 0.120 & 0.105 & 0.094 & \textbf{0.071} & 0.061 & 0.085 & 0.115 \\
EpICL & 0.628 & 0.769 & 0.836 & 0.861 & 0.913 & 0.928 & \textbf{0.868} & 0.699 & 0.316 & 0.564 & \textbf{0.658} & \textbf{0.704} & \textbf{0.804} & \textbf{0.850} & \textbf{0.678} & 0.203 & 0.162 & 0.122 & 0.103 & 0.092 & \textbf{0.071} & \textbf{0.060} & \textbf{0.082} & 0.125 \\
1-NN & 0.472 & 0.606 & 0.675 & 0.718 & 0.796 & 0.825 & 0.655 & 0.488 & 0.019 & 0.202 & 0.371 & 0.426 & 0.572 & 0.651 & 0.197 & $-$0.057 & 0.187 & 0.165 & 0.143 & 0.134 & 0.110 & 0.094 & 0.137 & 0.164 \\
\bottomrule
\end{tabular}
\par\smallskip
\begin{minipage}{\linewidth}\footnotesize
\textit{Note to Tables~\ref{tab:si_E_first}--\ref{tab:si_E_last}.}
For each of the five representations, we used the first 10 principal components. In addition to the five surrogate models, we included the nearest-neighbor approximation (1-NN). We report the median Spearman rank correlation coefficient, coefficient of determination ($R^2$) and mean absolute error (MAE) obtained upon selecting at random 20, 50, 100, 170 and 520 materials for training and using the remaining materials for testing. We repeated this procedure 10 times for a given training set size.

For five-fold cross-validation (CV) and leave-one-cluster-out cross-validation, we limited the training set to 1\,000 materials and excluded partitions having fewer than 20 materials for training or 10 for testing. In LOCO-s, we used the same 10 clusters obtained from the standardized Magpie features irrespective of the representation used to predict the properties. In LOCO-o, we used the representation in question to define the clusters and varied their number from 2 to 10. In the latter case, we report the median over the nine values of $k$ of the medians obtained over the clusters for a given $k$.

Boldface indicates the best value in a column, including ties at the precision reported.
\end{minipage}
\end{table}

\begin{table}[p]
\centering
\caption{Prediction of the band gap (TBmBJ) of the 4\,836 materials in the JARVIS dielectric dataset. The standard deviation of the band gap was 2.24 eV. MAE in eV.}\label{tab:si_E02}
\scriptsize
\setlength{\tabcolsep}{1.8pt}
\begin{tabular}{@{}lrrrrrrrr@{\hspace{5pt}}rrrrrrrr@{\hspace{5pt}}rrrrrrrr@{}}
\toprule
 & \multicolumn{8}{c}{Spearman correlation} & \multicolumn{8}{c}{R$^{2}$} & \multicolumn{8}{c}{MAE} \\
\cmidrule(lr){2-9}\cmidrule(lr){10-17}\cmidrule(l){18-25}
Model & 20 & 50 & 100 & 170 & 520 & CV & LOCO-s & LOCO-o & 20 & 50 & 100 & 170 & 520 & CV & LOCO-s & LOCO-o & 20 & 50 & 100 & 170 & 520 & CV & LOCO-s & LOCO-o \\
\midrule
\multicolumn{25}{@{}l}{\emph{Magpie}} \\
GP & 0.491 & 0.565 & 0.677 & 0.707 & 0.766 & 0.793 & 0.637 & 0.589 & 0.170 & 0.303 & 0.452 & 0.531 & 0.627 & 0.664 & 0.368 & 0.275 & 1.57 & 1.43 & 1.26 & 1.18 & 1.04 & 0.971 & 1.03 & 1.34 \\
MTGP & 0.412 & 0.519 & 0.647 & 0.699 & 0.765 & 0.794 & 0.631 & 0.593 & 0.017 & 0.182 & 0.431 & 0.524 & 0.620 & 0.661 & 0.342 & 0.280 & 1.75 & 1.55 & 1.29 & 1.19 & 1.04 & 0.972 & 1.06 & 1.34 \\
XGBoost & 0.412 & 0.526 & 0.592 & 0.657 & 0.721 & 0.737 & 0.574 & 0.577 & 0.098 & 0.243 & 0.352 & 0.438 & 0.539 & 0.582 & 0.228 & 0.227 & 1.65 & 1.48 & 1.37 & 1.28 & 1.15 & 1.10 & 1.27 & 1.33 \\
TabPFN-3.5 & 0.508 & 0.614 & 0.703 & 0.745 & 0.806 & 0.836 & 0.717 & 0.706 & 0.186 & 0.341 & 0.499 & 0.576 & 0.688 & 0.739 & 0.505 & 0.471 & 1.57 & 1.36 & 1.18 & 1.08 & 0.905 & 0.808 & 0.989 & 1.20 \\
EpICL & 0.502 & 0.615 & 0.704 & 0.744 & 0.807 & 0.837 & 0.713 & \textbf{0.710} & 0.177 & 0.366 & 0.506 & 0.585 & 0.693 & 0.750 & 0.492 & \textbf{0.477} & 1.55 & 1.36 & 1.19 & 1.08 & 0.914 & 0.806 & 0.980 & 1.14 \\
\bottomrule
\end{tabular}
\end{table}

\begin{table}[p]
\centering
\caption{Prediction of the negative n-type Seebeck coefficient of the 4\,855 materials in the JARVIS thermoelectric dataset. The standard deviation of the negative n-type Seebeck coefficient was 110 $\mu$V\,K$^{-1}$. MAE in $\mu$V\,K$^{-1}$.}\label{tab:si_E03}
\scriptsize
\setlength{\tabcolsep}{1.8pt}
\begin{tabular}{@{}lrrrrrrrr@{\hspace{5pt}}rrrrrrrr@{\hspace{5pt}}rrrrrrrr@{}}
\toprule
 & \multicolumn{8}{c}{Spearman correlation} & \multicolumn{8}{c}{R$^{2}$} & \multicolumn{8}{c}{MAE} \\
\cmidrule(lr){2-9}\cmidrule(lr){10-17}\cmidrule(l){18-25}
Model & 20 & 50 & 100 & 170 & 520 & CV & LOCO-s & LOCO-o & 20 & 50 & 100 & 170 & 520 & CV & LOCO-s & LOCO-o & 20 & 50 & 100 & 170 & 520 & CV & LOCO-s & LOCO-o \\
\midrule
\multicolumn{25}{@{}l}{\emph{Magpie}} \\
GP & 0.171 & 0.266 & 0.334 & 0.394 & 0.446 & 0.476 & 0.306 & 0.294 & $-$0.043 & 0.012 & 0.094 & 0.144 & 0.192 & 0.231 & 0.056 & 0.014 & 92.0 & 89.3 & 85.9 & 83.8 & 80.1 & 77.2 & 80.4 & 83.7 \\
MTGP & 0.110 & 0.265 & 0.347 & 0.370 & 0.443 & 0.482 & 0.310 & 0.280 & $-$0.225 & $-$0.067 & 0.076 & 0.100 & 0.191 & 0.235 & 0.041 & 0.030 & 98.5 & 91.5 & 85.3 & 83.9 & 79.6 & 75.9 & 78.8 & 83.3 \\
XGBoost & 0.151 & 0.260 & 0.303 & 0.339 & 0.406 & 0.431 & 0.236 & 0.212 & $-$0.153 & $-$0.054 & 0.022 & 0.068 & 0.139 & 0.177 & $-$0.027 & $-$0.033 & 93.8 & 91.0 & 87.0 & 84.4 & 80.6 & 77.0 & 82.1 & 85.3 \\
TabPFN-3.5 & 0.210 & 0.316 & 0.376 & 0.417 & 0.480 & 0.536 & 0.358 & 0.330 & $-$0.032 & 0.059 & 0.125 & 0.161 & 0.208 & 0.259 & 0.105 & 0.102 & 91.8 & 86.3 & 82.3 & 80.2 & 75.0 & 70.7 & 75.4 & 82.1 \\
EpICL & 0.206 & 0.302 & 0.371 & 0.424 & 0.492 & 0.545 & 0.385 & 0.321 & $-$0.037 & 0.065 & 0.124 & 0.169 & 0.234 & 0.303 & 0.119 & 0.057 & 91.9 & 86.8 & 83.2 & 81.3 & 76.7 & 71.2 & 76.3 & 82.9 \\
\bottomrule
\end{tabular}
\end{table}

\begin{table}[p]
\centering
\caption{Prediction of the base-10 logarithm of the n-type conductivity of the 4\,855 materials in the JARVIS thermoelectric dataset. The standard deviation of the logarithm of the n-type conductivity was 0.569 decades. MAE in decades.}\label{tab:si_E04}
\scriptsize
\setlength{\tabcolsep}{1.8pt}
\begin{tabular}{@{}lrrrrrrrr@{\hspace{5pt}}rrrrrrrr@{\hspace{5pt}}rrrrrrrr@{}}
\toprule
 & \multicolumn{8}{c}{Spearman correlation} & \multicolumn{8}{c}{R$^{2}$} & \multicolumn{8}{c}{MAE} \\
\cmidrule(lr){2-9}\cmidrule(lr){10-17}\cmidrule(l){18-25}
Model & 20 & 50 & 100 & 170 & 520 & CV & LOCO-s & LOCO-o & 20 & 50 & 100 & 170 & 520 & CV & LOCO-s & LOCO-o & 20 & 50 & 100 & 170 & 520 & CV & LOCO-s & LOCO-o \\
\midrule
\multicolumn{25}{@{}l}{\emph{Magpie}} \\
GP & 0.331 & 0.453 & 0.513 & 0.554 & 0.603 & 0.639 & 0.397 & 0.406 & 0.029 & 0.167 & 0.235 & 0.286 & 0.346 & 0.372 & 0.116 & 0.088 & 0.425 & 0.393 & 0.369 & 0.357 & 0.335 & 0.322 & 0.329 & 0.362 \\
MTGP & 0.189 & 0.377 & 0.494 & 0.531 & 0.603 & 0.644 & 0.404 & 0.387 & $-$0.196 & 0.020 & 0.216 & 0.264 & 0.352 & 0.387 & 0.137 & 0.089 & 0.448 & 0.419 & 0.380 & 0.358 & 0.333 & 0.318 & 0.338 & 0.364 \\
XGBoost & 0.249 & 0.392 & 0.467 & 0.507 & 0.569 & 0.615 & 0.367 & 0.363 & $-$0.131 & 0.083 & 0.175 & 0.214 & 0.266 & 0.300 & 0.079 & 0.020 & 0.444 & 0.397 & 0.371 & 0.356 & 0.336 & 0.322 & 0.343 & 0.375 \\
TabPFN-3.5 & 0.361 & 0.497 & 0.551 & 0.593 & 0.663 & 0.692 & 0.537 & 0.482 & 0.074 & 0.179 & 0.252 & 0.311 & 0.401 & 0.439 & 0.177 & 0.151 & 0.396 & 0.363 & 0.345 & 0.328 & 0.302 & 0.277 & 0.296 & 0.341 \\
EpICL & 0.332 & 0.464 & 0.535 & 0.598 & 0.671 & 0.700 & 0.537 & 0.467 & 0.057 & 0.193 & 0.265 & 0.349 & 0.424 & 0.449 & 0.161 & 0.150 & 0.429 & 0.378 & 0.355 & 0.336 & 0.308 & 0.288 & 0.311 & 0.354 \\
\bottomrule
\end{tabular}
\end{table}

\begin{table}[p]
\centering
\caption{Prediction of the SLME of the 4\,846 materials in the JARVIS solar absorber dataset. The standard deviation of the SLME was 12.7 \%. MAE in \%.}\label{tab:si_E05}
\scriptsize
\setlength{\tabcolsep}{1.8pt}
\begin{tabular}{@{}lrrrrrrrr@{\hspace{5pt}}rrrrrrrr@{\hspace{5pt}}rrrrrrrr@{}}
\toprule
 & \multicolumn{8}{c}{Spearman correlation} & \multicolumn{8}{c}{R$^{2}$} & \multicolumn{8}{c}{MAE} \\
\cmidrule(lr){2-9}\cmidrule(lr){10-17}\cmidrule(l){18-25}
Model & 20 & 50 & 100 & 170 & 520 & CV & LOCO-s & LOCO-o & 20 & 50 & 100 & 170 & 520 & CV & LOCO-s & LOCO-o & 20 & 50 & 100 & 170 & 520 & CV & LOCO-s & LOCO-o \\
\midrule
\multicolumn{25}{@{}l}{\emph{Magpie}} \\
GP & 0.449 & 0.509 & 0.603 & 0.628 & 0.695 & 0.725 & 0.504 & 0.551 & 0.038 & 0.151 & 0.312 & 0.343 & 0.419 & 0.444 & 0.194 & 0.241 & 10.2 & 9.17 & 8.72 & 8.21 & 7.63 & 7.22 & 9.38 & 8.93 \\
MTGP & 0.237 & 0.358 & 0.515 & 0.558 & 0.684 & 0.714 & 0.358 & 0.380 & $-$0.085 & 0.037 & 0.177 & 0.236 & 0.409 & 0.455 & 0.014 & 0.064 & 10.6 & 9.88 & 8.97 & 8.52 & 7.62 & 7.21 & 10.4 & 10.5 \\
XGBoost & 0.335 & 0.472 & 0.492 & 0.560 & 0.612 & 0.633 & 0.382 & 0.437 & $-$0.097 & 0.125 & 0.162 & 0.242 & 0.280 & 0.300 & 0.024 & 0.095 & 10.5 & 9.22 & 8.93 & 8.28 & 7.76 & 7.52 & 9.11 & 9.71 \\
TabPFN-3.5 & 0.411 & 0.578 & 0.635 & 0.665 & 0.740 & 0.770 & 0.513 & \textbf{0.601} & $-$0.011 & 0.072 & 0.252 & 0.300 & 0.420 & 0.436 & 0.153 & 0.233 & 10.3 & 8.10 & 7.56 & 7.12 & 6.23 & 5.97 & 7.55 & 7.71 \\
EpICL & 0.365 & 0.552 & 0.623 & 0.660 & 0.743 & 0.774 & 0.511 & 0.570 & 0.109 & 0.242 & 0.309 & 0.373 & 0.478 & 0.513 & 0.237 & \textbf{0.286} & 10.2 & 8.69 & 8.19 & 7.63 & 6.76 & 6.27 & 8.33 & 8.49 \\
\bottomrule
\end{tabular}
\end{table}

\begin{table}[p]
\centering
\caption{Prediction of the base-10 logarithm of the raw-material cost of the 4\,846 materials in the JARVIS solar absorber dataset. The standard deviation of the logarithm of the raw-material cost was 1.23 decades. MAE in decades.}\label{tab:si_E06}
\scriptsize
\setlength{\tabcolsep}{1.8pt}
\begin{tabular}{@{}lrrrrrrrr@{\hspace{5pt}}rrrrrrrr@{\hspace{5pt}}rrrrrrrr@{}}
\toprule
 & \multicolumn{8}{c}{Spearman correlation} & \multicolumn{8}{c}{R$^{2}$} & \multicolumn{8}{c}{MAE} \\
\cmidrule(lr){2-9}\cmidrule(lr){10-17}\cmidrule(l){18-25}
Model & 20 & 50 & 100 & 170 & 520 & CV & LOCO-s & LOCO-o & 20 & 50 & 100 & 170 & 520 & CV & LOCO-s & LOCO-o & 20 & 50 & 100 & 170 & 520 & CV & LOCO-s & LOCO-o \\
\midrule
\multicolumn{25}{@{}l}{\emph{Magpie}} \\
GP & 0.271 & 0.402 & 0.460 & 0.514 & 0.653 & 0.716 & 0.236 & 0.209 & $-$0.017 & 0.129 & 0.207 & 0.262 & 0.416 & 0.527 & $-$0.041 & $-$0.094 & 0.962 & 0.904 & 0.864 & 0.801 & 0.678 & 0.599 & 1.04 & 1.02 \\
MTGP & 0.132 & 0.321 & 0.447 & 0.512 & 0.687 & 0.757 & 0.248 & 0.236 & $-$0.128 & 0.002 & 0.187 & 0.271 & 0.483 & 0.579 & $-$0.014 & $-$0.057 & 1.05 & 0.965 & 0.877 & 0.810 & 0.672 & 0.561 & 0.970 & 1.01 \\
XGBoost & 0.209 & 0.345 & 0.418 & 0.493 & 0.580 & 0.597 & 0.231 & 0.279 & $-$0.190 & 0.076 & 0.169 & 0.260 & 0.341 & 0.393 & 0.004 & $-$0.047 & 1.08 & 0.937 & 0.884 & 0.828 & 0.768 & 0.730 & 0.961 & 0.990 \\
TabPFN-3.5 & 0.244 & 0.427 & 0.554 & 0.601 & 0.776 & 0.840 & \textbf{0.582} & 0.463 & 0.018 & 0.146 & 0.292 & 0.366 & 0.589 & 0.685 & 0.168 & 0.041 & 0.957 & 0.891 & 0.785 & 0.712 & \textbf{0.489} & \textbf{0.382} & \textbf{0.702} & 0.878 \\
EpICL & 0.268 & 0.424 & 0.548 & 0.617 & \textbf{0.792} & \textbf{0.843} & 0.535 & 0.445 & 0.033 & 0.154 & \textbf{0.322} & 0.400 & \textbf{0.640} & \textbf{0.743} & 0.096 & 0.152 & 0.954 & 0.902 & 0.799 & 0.722 & 0.504 & 0.385 & 0.746 & 0.846 \\
\bottomrule
\end{tabular}
\end{table}

\begin{table}[p]
\centering
\caption{Prediction of the bulk modulus (Reuss) of the 4\,912 materials in the JARVIS stiff and light dataset. The standard deviation of the bulk modulus was 67.1 GPa. MAE in GPa.}\label{tab:si_E07}
\scriptsize
\setlength{\tabcolsep}{1.8pt}
\begin{tabular}{@{}lrrrrrrrr@{\hspace{5pt}}rrrrrrrr@{\hspace{5pt}}rrrrrrrr@{}}
\toprule
 & \multicolumn{8}{c}{Spearman correlation} & \multicolumn{8}{c}{R$^{2}$} & \multicolumn{8}{c}{MAE} \\
\cmidrule(lr){2-9}\cmidrule(lr){10-17}\cmidrule(l){18-25}
Model & 20 & 50 & 100 & 170 & 520 & CV & LOCO-s & LOCO-o & 20 & 50 & 100 & 170 & 520 & CV & LOCO-s & LOCO-o & 20 & 50 & 100 & 170 & 520 & CV & LOCO-s & LOCO-o \\
\midrule
\multicolumn{25}{@{}l}{\emph{Magpie}} \\
GP & 0.386 & 0.528 & 0.707 & 0.751 & 0.804 & 0.821 & 0.682 & 0.712 & 0.021 & 0.189 & 0.435 & 0.532 & 0.633 & 0.671 & 0.415 & 0.357 & 52.0 & 44.9 & 36.1 & 32.4 & 28.1 & 26.9 & 35.7 & 34.9 \\
MTGP & 0.271 & 0.564 & 0.715 & 0.734 & 0.794 & 0.819 & 0.674 & 0.703 & $-$0.019 & 0.243 & 0.458 & 0.517 & 0.627 & 0.663 & 0.381 & 0.452 & 53.7 & 43.4 & 35.7 & 33.2 & 28.6 & 27.0 & 34.8 & 34.0 \\
XGBoost & 0.373 & 0.511 & 0.626 & 0.672 & 0.725 & 0.745 & 0.531 & 0.562 & 0.030 & 0.224 & 0.332 & 0.400 & 0.480 & 0.504 & 0.179 & 0.218 & 49.7 & 43.9 & 39.2 & 37.6 & 34.0 & 33.1 & 39.9 & 42.0 \\
TabPFN-3.5 & 0.484 & 0.621 & 0.724 & 0.779 & 0.833 & 0.857 & 0.729 & 0.797 & 0.120 & 0.311 & 0.464 & 0.560 & 0.668 & 0.732 & 0.493 & 0.549 & 46.7 & 39.8 & 33.2 & 29.3 & 24.7 & 22.1 & 28.1 & 30.4 \\
EpICL & 0.467 & 0.612 & 0.737 & 0.789 & 0.833 & 0.860 & 0.736 & 0.801 & 0.155 & 0.313 & 0.492 & 0.584 & 0.679 & 0.730 & 0.541 & 0.570 & 47.0 & 41.1 & 33.5 & 29.1 & 25.1 & 21.8 & 26.1 & 31.7 \\
\bottomrule
\end{tabular}
\end{table}

\begin{table}[p]
\centering
\caption{Prediction of the density of the 4\,912 materials in the JARVIS stiff and light dataset. The standard deviation of the density was 3.00 g\,cm$^{-3}$. MAE in g\,cm$^{-3}$.}\label{tab:si_E08}
\scriptsize
\setlength{\tabcolsep}{1.8pt}
\begin{tabular}{@{}lrrrrrrrr@{\hspace{5pt}}rrrrrrrr@{\hspace{5pt}}rrrrrrrr@{}}
\toprule
 & \multicolumn{8}{c}{Spearman correlation} & \multicolumn{8}{c}{R$^{2}$} & \multicolumn{8}{c}{MAE} \\
\cmidrule(lr){2-9}\cmidrule(lr){10-17}\cmidrule(l){18-25}
Model & 20 & 50 & 100 & 170 & 520 & CV & LOCO-s & LOCO-o & 20 & 50 & 100 & 170 & 520 & CV & LOCO-s & LOCO-o & 20 & 50 & 100 & 170 & 520 & CV & LOCO-s & LOCO-o \\
\midrule
\multicolumn{25}{@{}l}{\emph{Magpie}} \\
GP & 0.785 & 0.877 & 0.919 & 0.935 & 0.947 & 0.954 & 0.837 & 0.879 & 0.538 & 0.761 & 0.836 & 0.875 & 0.908 & 0.919 & 0.647 & 0.748 & 1.49 & 1.06 & 0.880 & 0.763 & 0.663 & 0.625 & 0.984 & 0.978 \\
MTGP & 0.631 & 0.852 & 0.920 & 0.932 & 0.947 & 0.954 & 0.813 & 0.877 & 0.357 & 0.697 & 0.829 & 0.862 & 0.907 & 0.919 & 0.505 & 0.715 & 1.81 & 1.14 & 0.878 & 0.790 & 0.663 & 0.620 & 0.907 & 0.910 \\
XGBoost & 0.676 & 0.807 & 0.858 & 0.874 & 0.912 & 0.912 & 0.751 & 0.844 & 0.424 & 0.578 & 0.680 & 0.758 & 0.825 & 0.844 & 0.217 & 0.619 & 1.66 & 1.39 & 1.17 & 1.05 & 0.881 & 0.862 & 1.07 & 1.14 \\
TabPFN-3.5 & 0.796 & 0.897 & 0.925 & 0.939 & 0.956 & 0.966 & 0.864 & 0.914 & 0.574 & 0.795 & 0.849 & 0.887 & 0.921 & 0.937 & 0.736 & 0.812 & 1.41 & 0.974 & 0.824 & 0.725 & 0.600 & 0.528 & 0.709 & 0.768 \\
EpICL & 0.801 & 0.894 & 0.923 & 0.939 & 0.958 & 0.966 & 0.861 & 0.920 & 0.573 & 0.768 & 0.848 & 0.888 & 0.923 & 0.939 & 0.719 & 0.822 & 1.45 & 1.03 & 0.834 & 0.723 & 0.587 & 0.515 & 0.736 & \textbf{0.736} \\
\bottomrule
\end{tabular}
\end{table}

\begin{table}[p]
\centering
\caption{Prediction of the base-10 logarithm of the largest element of the static dielectric tensor (DFPT) of the 2\,051 materials in the JARVIS high-$\kappa$ dataset. The standard deviation of the logarithm of the largest element of the static dielectric tensor was 0.340 decades. MAE in decades.}\label{tab:si_E09}
\scriptsize
\setlength{\tabcolsep}{1.8pt}
\begin{tabular}{@{}lrrrrrrrr@{\hspace{5pt}}rrrrrrrr@{\hspace{5pt}}rrrrrrrr@{}}
\toprule
 & \multicolumn{8}{c}{Spearman correlation} & \multicolumn{8}{c}{R$^{2}$} & \multicolumn{8}{c}{MAE} \\
\cmidrule(lr){2-9}\cmidrule(lr){10-17}\cmidrule(l){18-25}
Model & 20 & 50 & 100 & 170 & 520 & CV & LOCO-s & LOCO-o & 20 & 50 & 100 & 170 & 520 & CV & LOCO-s & LOCO-o & 20 & 50 & 100 & 170 & 520 & CV & LOCO-s & LOCO-o \\
\midrule
\multicolumn{25}{@{}l}{\emph{Magpie}} \\
GP & 0.333 & 0.492 & 0.549 & 0.606 & 0.671 & 0.686 & 0.458 & 0.388 & 0.021 & 0.186 & 0.260 & 0.315 & 0.407 & 0.438 & 0.153 & 0.048 & 0.247 & 0.229 & 0.212 & 0.204 & 0.187 & 0.174 & 0.210 & 0.235 \\
MTGP & 0.269 & 0.467 & 0.561 & 0.592 & 0.674 & 0.694 & 0.453 & 0.355 & $-$0.109 & 0.137 & 0.243 & 0.303 & 0.403 & 0.449 & 0.155 & 0.012 & 0.273 & 0.235 & 0.215 & 0.207 & 0.184 & 0.172 & 0.211 & 0.238 \\
XGBoost & 0.292 & 0.463 & 0.518 & 0.582 & 0.646 & 0.681 & 0.404 & 0.444 & $-$0.034 & 0.159 & 0.219 & 0.284 & 0.345 & 0.364 & 0.108 & 0.122 & 0.266 & 0.227 & 0.217 & 0.202 & 0.187 & 0.184 & 0.214 & 0.224 \\
TabPFN-3.5 & 0.405 & 0.553 & 0.600 & 0.650 & 0.728 & 0.772 & 0.598 & 0.558 & 0.097 & 0.244 & 0.310 & 0.350 & 0.470 & 0.552 & 0.187 & 0.208 & 0.239 & 0.211 & 0.201 & 0.189 & 0.162 & 0.145 & 0.191 & 0.209 \\
EpICL & 0.415 & 0.553 & 0.594 & 0.646 & 0.726 & 0.774 & 0.577 & 0.537 & 0.113 & 0.242 & 0.305 & 0.355 & 0.473 & 0.578 & 0.281 & 0.143 & 0.237 & 0.219 & 0.206 & 0.196 & 0.173 & 0.149 & 0.197 & 0.212 \\
\bottomrule
\end{tabular}
\end{table}

\begin{table}[p]
\centering
\caption{Prediction of the band gap (OptB88vdW) of the 2\,051 materials in the JARVIS high-$\kappa$ dataset. The standard deviation of the band gap was 1.87 eV. MAE in eV.}\label{tab:si_E10}
\scriptsize
\setlength{\tabcolsep}{1.8pt}
\begin{tabular}{@{}lrrrrrrrr@{\hspace{5pt}}rrrrrrrr@{\hspace{5pt}}rrrrrrrr@{}}
\toprule
 & \multicolumn{8}{c}{Spearman correlation} & \multicolumn{8}{c}{R$^{2}$} & \multicolumn{8}{c}{MAE} \\
\cmidrule(lr){2-9}\cmidrule(lr){10-17}\cmidrule(l){18-25}
Model & 20 & 50 & 100 & 170 & 520 & CV & LOCO-s & LOCO-o & 20 & 50 & 100 & 170 & 520 & CV & LOCO-s & LOCO-o & 20 & 50 & 100 & 170 & 520 & CV & LOCO-s & LOCO-o \\
\midrule
\multicolumn{25}{@{}l}{\emph{Magpie}} \\
GP & 0.542 & 0.610 & 0.717 & 0.745 & 0.804 & 0.825 & 0.558 & 0.621 & 0.256 & 0.395 & 0.529 & 0.603 & 0.699 & 0.760 & 0.370 & 0.289 & 1.23 & 1.09 & 0.977 & 0.897 & 0.757 & 0.681 & 0.857 & 1.08 \\
MTGP & 0.394 & 0.528 & 0.689 & 0.718 & 0.799 & 0.819 & 0.542 & 0.621 & 0.114 & 0.264 & 0.479 & 0.566 & 0.696 & 0.752 & 0.345 & 0.299 & 1.34 & 1.20 & 1.04 & 0.934 & 0.762 & 0.689 & 0.866 & 1.11 \\
XGBoost & 0.434 & 0.549 & 0.654 & 0.711 & 0.763 & 0.782 & 0.536 & 0.594 & 0.033 & 0.305 & 0.438 & 0.515 & 0.601 & 0.648 & 0.110 & 0.318 & 1.34 & 1.16 & 1.05 & 0.968 & 0.849 & 0.789 & 1.04 & 1.06 \\
TabPFN-3.5 & 0.491 & 0.655 & 0.744 & 0.776 & 0.844 & 0.871 & 0.581 & 0.701 & 0.108 & 0.467 & 0.584 & 0.653 & 0.769 & 0.823 & 0.395 & 0.426 & 1.28 & 1.02 & 0.885 & 0.805 & 0.617 & 0.513 & 0.782 & 0.913 \\
EpICL & 0.494 & 0.629 & 0.740 & 0.774 & 0.844 & 0.872 & 0.608 & 0.700 & 0.189 & 0.432 & 0.587 & 0.661 & 0.772 & 0.823 & 0.476 & 0.445 & 1.28 & 1.07 & 0.909 & 0.813 & 0.624 & 0.524 & 0.741 & 0.846 \\
\bottomrule
\end{tabular}
\end{table}

\begin{table}[p]
\centering
\caption{Prediction of the computed $T_\mathrm{c}$ of the 615 materials in the JARVIS superconductor dataset. The standard deviation of the computed $T_\mathrm{c}$ was 4.78 K. MAE in K.}\label{tab:si_E11}
\scriptsize
\setlength{\tabcolsep}{1.8pt}
\begin{tabular}{@{}lrrrrrrrr@{\hspace{5pt}}rrrrrrrr@{\hspace{5pt}}rrrrrrrr@{}}
\toprule
 & \multicolumn{8}{c}{Spearman correlation} & \multicolumn{8}{c}{R$^{2}$} & \multicolumn{8}{c}{MAE} \\
\cmidrule(lr){2-9}\cmidrule(lr){10-17}\cmidrule(l){18-25}
Model & 20 & 50 & 100 & 170 & 520 & CV & LOCO-s & LOCO-o & 20 & 50 & 100 & 170 & 520 & CV & LOCO-s & LOCO-o & 20 & 50 & 100 & 170 & 520 & CV & LOCO-s & LOCO-o \\
\midrule
\multicolumn{25}{@{}l}{\emph{Magpie}} \\
GP & 0.161 & 0.191 & 0.245 & 0.265 & 0.308 & 0.332 & 0.231 & 0.154 & $-$0.075 & $-$0.020 & 0.071 & 0.089 & 0.078 & 0.123 & $-$0.025 & $-$0.072 & 3.05 & 2.94 & 2.87 & 2.89 & 2.99 & 2.80 & 2.24 & 2.83 \\
MTGP & 0.047 & 0.143 & 0.174 & 0.260 & 0.300 & 0.272 & 0.205 & 0.102 & $-$0.262 & $-$0.087 & $-$0.057 & 0.019 & 0.067 & 0.031 & $-$0.101 & $-$0.152 & 3.59 & 3.05 & 2.97 & 2.95 & 2.94 & 2.89 & 2.58 & 2.90 \\
XGBoost & 0.138 & 0.141 & 0.271 & 0.268 & 0.379 & 0.339 & 0.191 & 0.170 & $-$0.101 & $-$0.047 & 0.008 & $-$0.016 & $-$0.006 & $-$0.001 & $-$0.021 & $-$0.101 & 2.96 & 2.87 & 2.70 & 2.64 & 2.60 & 2.48 & 2.24 & 2.57 \\
TabPFN-3.5 & 0.175 & 0.282 & 0.318 & 0.361 & 0.547 & 0.510 & 0.395 & 0.233 & $-$0.062 & $-$0.043 & $-$0.047 & $-$0.057 & 0.298 & 0.047 & $-$0.057 & $-$0.112 & 2.56 & 2.50 & 2.49 & 2.50 & 2.04 & 2.17 & 2.01 & \textbf{2.36} \\
EpICL & 0.181 & 0.254 & 0.302 & 0.356 & 0.481 & 0.490 & 0.327 & 0.245 & $-$0.088 & $-$0.039 & 0.033 & 0.035 & 0.214 & 0.181 & 0.055 & $-$0.038 & 3.42 & 3.28 & 3.06 & 2.94 & 2.71 & 2.78 & 2.31 & 3.10 \\
\bottomrule
\end{tabular}
\end{table}

\begin{table}[p]
\centering
\caption{Prediction of the base-10 logarithm of the raw-material cost of the 615 materials in the JARVIS superconductor dataset. The standard deviation of the logarithm of the raw-material cost was 1.41 decades. MAE in decades.}\label{tab:si_E12}
\scriptsize
\setlength{\tabcolsep}{1.8pt}
\begin{tabular}{@{}lrrrrrrrr@{\hspace{5pt}}rrrrrrrr@{\hspace{5pt}}rrrrrrrr@{}}
\toprule
 & \multicolumn{8}{c}{Spearman correlation} & \multicolumn{8}{c}{R$^{2}$} & \multicolumn{8}{c}{MAE} \\
\cmidrule(lr){2-9}\cmidrule(lr){10-17}\cmidrule(l){18-25}
Model & 20 & 50 & 100 & 170 & 520 & CV & LOCO-s & LOCO-o & 20 & 50 & 100 & 170 & 520 & CV & LOCO-s & LOCO-o & 20 & 50 & 100 & 170 & 520 & CV & LOCO-s & LOCO-o \\
\midrule
\multicolumn{25}{@{}l}{\emph{Magpie}} \\
GP & 0.450 & 0.562 & 0.654 & 0.706 & 0.799 & 0.785 & 0.411 & 0.427 & 0.115 & 0.260 & 0.402 & 0.484 & 0.630 & 0.622 & $-$0.105 & $-$0.003 & 1.07 & 0.949 & 0.844 & 0.774 & 0.637 & 0.654 & 1.05 & 1.02 \\
MTGP & 0.315 & 0.493 & 0.656 & 0.704 & 0.828 & 0.808 & 0.477 & 0.497 & $-$0.063 & 0.150 & 0.409 & 0.474 & 0.684 & 0.647 & 0.056 & 0.158 & 1.17 & 0.982 & 0.821 & 0.776 & 0.592 & 0.634 & 0.918 & 0.904 \\
XGBoost & 0.452 & 0.536 & 0.649 & 0.697 & 0.739 & 0.736 & 0.371 & 0.528 & 0.046 & 0.227 & 0.406 & 0.472 & 0.551 & 0.537 & 0.075 & 0.210 & 1.10 & 0.919 & 0.843 & 0.792 & 0.695 & 0.724 & 0.963 & 0.912 \\
TabPFN-3.5 & 0.472 & 0.586 & 0.696 & 0.781 & 0.875 & 0.870 & 0.569 & 0.567 & 0.134 & 0.254 & 0.453 & 0.602 & 0.769 & 0.756 & \textbf{0.475} & 0.373 & 1.10 & 0.894 & 0.724 & 0.582 & 0.350 & 0.371 & 0.599 & 0.686 \\
EpICL & 0.500 & 0.583 & 0.717 & 0.798 & 0.880 & 0.871 & 0.564 & 0.555 & 0.205 & 0.311 & 0.507 & 0.647 & 0.790 & 0.798 & 0.463 & \textbf{0.414} & 1.05 & 0.924 & 0.753 & 0.592 & 0.365 & 0.372 & 0.605 & 0.674 \\
\bottomrule
\end{tabular}
\end{table}

\begin{table}[p]
\centering
\caption{Prediction of the measured $T_\mathrm{c}$ of the 1\,987 materials in the 3DSC superconductor dataset. The standard deviation of the measured $T_\mathrm{c}$ was 8.16 K. MAE in K.}\label{tab:si_E13}
\scriptsize
\setlength{\tabcolsep}{1.8pt}
\begin{tabular}{@{}lrrrrrrrr@{\hspace{5pt}}rrrrrrrr@{\hspace{5pt}}rrrrrrrr@{}}
\toprule
 & \multicolumn{8}{c}{Spearman correlation} & \multicolumn{8}{c}{R$^{2}$} & \multicolumn{8}{c}{MAE} \\
\cmidrule(lr){2-9}\cmidrule(lr){10-17}\cmidrule(l){18-25}
Model & 20 & 50 & 100 & 170 & 520 & CV & LOCO-s & LOCO-o & 20 & 50 & 100 & 170 & 520 & CV & LOCO-s & LOCO-o & 20 & 50 & 100 & 170 & 520 & CV & LOCO-s & LOCO-o \\
\midrule
\multicolumn{25}{@{}l}{\emph{Magpie}} \\
GP & 0.066 & 0.046 & 0.053 & 0.097 & 0.264 & 0.376 & 0.165 & 0.193 & $-$0.027 & $-$0.005 & $-$0.008 & $-$0.001 & 0.317 & 0.409 & $-$0.029 & $-$0.014 & 3.00 & 3.24 & 3.12 & 3.13 & 3.04 & 2.64 & 2.20 & 2.36 \\
MTGP & 0.063 & 0.094 & 0.093 & 0.144 & 0.253 & 0.370 & 0.210 & 0.147 & $-$0.046 & $-$0.042 & $-$0.087 & 0.072 & 0.189 & 0.391 & $-$0.090 & $-$0.097 & 3.19 & 3.38 & 3.48 & 3.26 & 3.26 & 2.58 & 2.07 & 2.30 \\
XGBoost & 0.068 & 0.089 & 0.121 & 0.172 & 0.270 & 0.311 & 0.189 & 0.127 & $-$0.063 & $-$0.046 & $-$0.065 & $-$0.034 & $-$0.041 & $-$0.001 & $-$0.170 & $-$0.119 & 3.04 & 3.15 & 2.95 & 2.83 & 2.66 & 2.45 & 2.02 & 2.05 \\
TabPFN-3.5 & 0.077 & 0.173 & 0.190 & 0.271 & 0.420 & 0.499 & 0.277 & \textbf{0.231} & $-$0.081 & $-$0.088 & $-$0.079 & $-$0.076 & 0.098 & 0.099 & $-$0.203 & $-$0.211 & 2.69 & 2.67 & 2.67 & \textbf{2.64} & 2.47 & 2.18 & 1.68 & 2.01 \\
EpICL & 0.062 & 0.117 & 0.124 & 0.211 & 0.318 & 0.408 & 0.266 & 0.208 & $-$0.034 & $-$0.029 & 0.039 & 0.116 & 0.289 & 0.418 & $-$0.016 & $-$0.037 & 3.10 & 3.25 & 3.52 & 3.34 & 3.28 & 2.68 & 1.95 & 2.41 \\
\bottomrule
\end{tabular}
\end{table}

\begin{table}[p]
\centering
\caption{Prediction of the base-10 logarithm of the raw-material cost of the 1\,987 materials in the 3DSC superconductor dataset. The standard deviation of the logarithm of the raw-material cost was 1.17 decades. MAE in decades.}\label{tab:si_E14}
\scriptsize
\setlength{\tabcolsep}{1.8pt}
\begin{tabular}{@{}lrrrrrrrr@{\hspace{5pt}}rrrrrrrr@{\hspace{5pt}}rrrrrrrr@{}}
\toprule
 & \multicolumn{8}{c}{Spearman correlation} & \multicolumn{8}{c}{R$^{2}$} & \multicolumn{8}{c}{MAE} \\
\cmidrule(lr){2-9}\cmidrule(lr){10-17}\cmidrule(l){18-25}
Model & 20 & 50 & 100 & 170 & 520 & CV & LOCO-s & LOCO-o & 20 & 50 & 100 & 170 & 520 & CV & LOCO-s & LOCO-o & 20 & 50 & 100 & 170 & 520 & CV & LOCO-s & LOCO-o \\
\midrule
\multicolumn{25}{@{}l}{\emph{Magpie}} \\
GP & 0.499 & 0.521 & 0.574 & 0.654 & 0.737 & 0.803 & 0.450 & 0.505 & 0.137 & 0.212 & 0.305 & 0.418 & 0.537 & 0.648 & $-$0.047 & 0.062 & 0.891 & 0.838 & 0.768 & 0.700 & 0.604 & 0.505 & 0.804 & 0.825 \\
MTGP & 0.306 & 0.382 & 0.457 & 0.606 & 0.710 & 0.818 & 0.453 & 0.468 & $-$0.119 & 0.058 & 0.194 & 0.347 & 0.493 & 0.661 & 0.024 & $-$0.004 & 0.986 & 0.925 & 0.851 & 0.740 & 0.643 & 0.519 & 0.815 & 0.798 \\
XGBoost & 0.366 & 0.483 & 0.555 & 0.604 & 0.664 & 0.693 & 0.483 & 0.430 & $-$0.017 & 0.173 & 0.271 & 0.349 & 0.419 & 0.466 & 0.216 & 0.090 & 0.950 & 0.849 & 0.794 & 0.747 & 0.683 & 0.659 & 0.741 & 0.867 \\
TabPFN-3.5 & 0.491 & 0.562 & 0.640 & 0.677 & 0.812 & 0.880 & 0.634 & 0.674 & 0.161 & 0.237 & 0.368 & 0.424 & 0.630 & 0.773 & 0.336 & 0.269 & 0.873 & 0.799 & 0.688 & 0.637 & 0.440 & 0.318 & 0.555 & 0.635 \\
EpICL & 0.477 & 0.536 & 0.646 & 0.692 & 0.829 & \textbf{0.898} & 0.715 & 0.687 & 0.167 & 0.253 & 0.408 & 0.471 & 0.674 & \textbf{0.796} & 0.357 & 0.346 & 0.874 & 0.804 & 0.709 & 0.648 & 0.463 & 0.315 & 0.575 & 0.666 \\
\bottomrule
\end{tabular}
\end{table}

\begin{table}[p]
\centering
\caption{Prediction of the measured $T_\mathrm{c}$ of the 4\,039 materials in the GP-Tc superconductor dataset. The standard deviation of the measured $T_\mathrm{c}$ was 25.8 K. MAE in K.}\label{tab:si_E15}
\scriptsize
\setlength{\tabcolsep}{1.8pt}
\begin{tabular}{@{}lrrrrrrrr@{\hspace{5pt}}rrrrrrrr@{\hspace{5pt}}rrrrrrrr@{}}
\toprule
 & \multicolumn{8}{c}{Spearman correlation} & \multicolumn{8}{c}{R$^{2}$} & \multicolumn{8}{c}{MAE} \\
\cmidrule(lr){2-9}\cmidrule(lr){10-17}\cmidrule(l){18-25}
Model & 20 & 50 & 100 & 170 & 520 & CV & LOCO-s & LOCO-o & 20 & 50 & 100 & 170 & 520 & CV & LOCO-s & LOCO-o & 20 & 50 & 100 & 170 & 520 & CV & LOCO-s & LOCO-o \\
\midrule
\multicolumn{25}{@{}l}{\emph{Magpie}} \\
GP & 0.556 & 0.666 & 0.761 & 0.798 & 0.844 & 0.864 & 0.040 & 0.153 & 0.441 & 0.557 & 0.661 & 0.699 & 0.760 & 0.790 & $-$1.31 & $-$0.692 & 13.3 & 11.4 & 10.1 & 9.11 & 7.70 & 7.13 & 7.21 & 6.82 \\
MTGP & 0.535 & 0.643 & 0.729 & 0.761 & 0.817 & 0.824 & 0.083 & 0.072 & 0.281 & 0.539 & 0.645 & 0.672 & 0.762 & 0.805 & $-$1.41 & $-$0.730 & 14.4 & 11.7 & 10.3 & 9.44 & 7.84 & 7.02 & 6.88 & 8.28 \\
XGBoost & 0.573 & 0.653 & 0.738 & 0.773 & 0.820 & 0.837 & 0.068 & 0.067 & 0.421 & 0.474 & 0.627 & 0.662 & 0.737 & 0.766 & $-$1.87 & $-$0.675 & 13.0 & 11.5 & 9.99 & 9.31 & 7.98 & 7.45 & 6.67 & 7.25 \\
TabPFN-3.5 & 0.654 & 0.740 & 0.808 & 0.838 & 0.885 & 0.909 & 0.256 & 0.128 & 0.376 & 0.531 & 0.667 & 0.721 & 0.840 & 0.889 & $-$0.726 & $-$0.562 & 12.2 & 10.4 & 8.57 & 7.67 & \textbf{5.50} & 4.42 & 6.92 & 7.38 \\
EpICL & 0.578 & 0.730 & 0.803 & 0.836 & 0.880 & 0.908 & 0.255 & 0.191 & 0.393 & 0.587 & 0.691 & 0.742 & \textbf{0.851} & \textbf{0.896} & $-$0.433 & \textbf{\boldmath$-$0.354} & 14.1 & 10.7 & 9.00 & 7.66 & 5.51 & \textbf{4.39} & 6.30 & 7.18 \\
\bottomrule
\end{tabular}
\end{table}

\begin{table}[p]
\centering
\caption{Prediction of the base-10 logarithm of the raw-material cost of the 4\,039 materials in the GP-Tc superconductor dataset. The standard deviation of the logarithm of the raw-material cost was 1.09 decades. MAE in decades.}\label{tab:si_E16}
\scriptsize
\setlength{\tabcolsep}{1.8pt}
\begin{tabular}{@{}lrrrrrrrr@{\hspace{5pt}}rrrrrrrr@{\hspace{5pt}}rrrrrrrr@{}}
\toprule
 & \multicolumn{8}{c}{Spearman correlation} & \multicolumn{8}{c}{R$^{2}$} & \multicolumn{8}{c}{MAE} \\
\cmidrule(lr){2-9}\cmidrule(lr){10-17}\cmidrule(l){18-25}
Model & 20 & 50 & 100 & 170 & 520 & CV & LOCO-s & LOCO-o & 20 & 50 & 100 & 170 & 520 & CV & LOCO-s & LOCO-o & 20 & 50 & 100 & 170 & 520 & CV & LOCO-s & LOCO-o \\
\midrule
\multicolumn{25}{@{}l}{\emph{Magpie}} \\
GP & 0.403 & 0.525 & 0.646 & 0.685 & 0.788 & 0.828 & 0.113 & 0.214 & 0.081 & 0.194 & 0.386 & 0.449 & 0.577 & 0.639 & $-$0.530 & $-$0.201 & 0.796 & 0.695 & 0.598 & 0.555 & 0.428 & 0.351 & 0.941 & 1.01 \\
MTGP & 0.292 & 0.500 & 0.652 & 0.690 & 0.795 & 0.850 & 0.249 & 0.252 & $-$0.022 & 0.165 & 0.408 & 0.487 & 0.648 & 0.677 & $-$0.549 & $-$0.180 & 0.831 & 0.726 & 0.586 & 0.540 & 0.384 & 0.323 & 0.966 & 1.05 \\
XGBoost & 0.318 & 0.542 & 0.638 & 0.693 & 0.760 & 0.778 & 0.172 & 0.380 & 0.001 & 0.286 & 0.415 & 0.469 & 0.575 & 0.601 & $-$0.477 & $-$0.203 & 0.839 & 0.684 & 0.608 & 0.574 & 0.479 & 0.446 & 0.946 & 0.963 \\
TabPFN-3.5 & 0.429 & \textbf{0.586} & 0.694 & 0.755 & 0.857 & \textbf{0.917} & 0.448 & 0.534 & 0.135 & 0.328 & 0.469 & 0.571 & 0.747 & 0.846 & $-$0.103 & 0.069 & 0.792 & 0.623 & 0.521 & 0.441 & \textbf{0.270} & \textbf{0.177} & 0.714 & 0.743 \\
EpICL & 0.413 & 0.575 & 0.697 & \textbf{0.760} & \textbf{0.867} & 0.915 & 0.421 & 0.528 & 0.069 & 0.340 & 0.496 & 0.599 & \textbf{0.773} & \textbf{0.864} & $-$0.081 & 0.193 & 0.807 & 0.638 & 0.533 & 0.448 & 0.280 & 0.183 & 0.702 & 0.725 \\
\bottomrule
\end{tabular}
\end{table}

\begin{table}[p]
\centering
\caption{Prediction of the base-10 logarithm of the refractive index (DFPT) of the 4\,820 materials in the MP dielectric dataset. The standard deviation of the logarithm of the refractive index was 0.137 decades. MAE in decades.}\label{tab:si_E17}
\scriptsize
\setlength{\tabcolsep}{1.8pt}
\begin{tabular}{@{}lrrrrrrrr@{\hspace{5pt}}rrrrrrrr@{\hspace{5pt}}rrrrrrrr@{}}
\toprule
 & \multicolumn{8}{c}{Spearman correlation} & \multicolumn{8}{c}{R$^{2}$} & \multicolumn{8}{c}{MAE} \\
\cmidrule(lr){2-9}\cmidrule(lr){10-17}\cmidrule(l){18-25}
Model & 20 & 50 & 100 & 170 & 520 & CV & LOCO-s & LOCO-o & 20 & 50 & 100 & 170 & 520 & CV & LOCO-s & LOCO-o & 20 & 50 & 100 & 170 & 520 & CV & LOCO-s & LOCO-o \\
\midrule
\multicolumn{25}{@{}l}{\emph{Magpie}} \\
GP & 0.665 & 0.759 & 0.825 & 0.848 & 0.875 & 0.890 & 0.771 & 0.756 & 0.386 & 0.507 & 0.656 & 0.674 & 0.736 & 0.789 & 0.330 & 0.416 & 0.081 & 0.067 & 0.056 & 0.053 & 0.048 & 0.043 & 0.073 & 0.076 \\
MTGP & 0.578 & 0.765 & 0.814 & 0.843 & 0.879 & 0.886 & 0.758 & 0.739 & 0.273 & 0.516 & 0.607 & 0.655 & 0.733 & 0.783 & 0.360 & 0.445 & 0.085 & 0.067 & 0.059 & 0.055 & 0.048 & 0.043 & 0.072 & 0.073 \\
XGBoost & 0.548 & 0.723 & 0.774 & 0.800 & 0.847 & 0.856 & 0.745 & 0.764 & 0.251 & 0.454 & 0.542 & 0.593 & 0.668 & 0.685 & 0.500 & 0.544 & 0.086 & 0.072 & 0.065 & 0.061 & 0.053 & 0.051 & 0.065 & 0.066 \\
TabPFN-3.5 & 0.694 & 0.822 & 0.857 & 0.878 & 0.906 & 0.926 & 0.838 & 0.842 & 0.343 & 0.610 & 0.673 & 0.733 & 0.790 & 0.833 & 0.644 & 0.658 & 0.078 & 0.058 & 0.053 & 0.048 & 0.041 & 0.036 & 0.049 & 0.052 \\
EpICL & 0.695 & 0.819 & 0.862 & 0.880 & 0.908 & 0.925 & 0.849 & \textbf{0.846} & 0.350 & 0.619 & 0.691 & 0.737 & 0.794 & 0.836 & 0.631 & \textbf{0.674} & 0.080 & 0.059 & 0.052 & 0.048 & 0.042 & 0.037 & 0.055 & 0.054 \\
\bottomrule
\end{tabular}
\end{table}

\begin{table}[p]
\centering
\caption{Prediction of the band gap of the 4\,820 materials in the MP dielectric dataset. The standard deviation of the band gap was 1.62 eV. MAE in eV.}\label{tab:si_E18}
\scriptsize
\setlength{\tabcolsep}{1.8pt}
\begin{tabular}{@{}lrrrrrrrr@{\hspace{5pt}}rrrrrrrr@{\hspace{5pt}}rrrrrrrr@{}}
\toprule
 & \multicolumn{8}{c}{Spearman correlation} & \multicolumn{8}{c}{R$^{2}$} & \multicolumn{8}{c}{MAE} \\
\cmidrule(lr){2-9}\cmidrule(lr){10-17}\cmidrule(l){18-25}
Model & 20 & 50 & 100 & 170 & 520 & CV & LOCO-s & LOCO-o & 20 & 50 & 100 & 170 & 520 & CV & LOCO-s & LOCO-o & 20 & 50 & 100 & 170 & 520 & CV & LOCO-s & LOCO-o \\
\midrule
\multicolumn{25}{@{}l}{\emph{Magpie}} \\
GP & 0.386 & 0.514 & 0.639 & 0.682 & 0.722 & 0.766 & 0.509 & 0.559 & 0.085 & 0.255 & 0.418 & 0.473 & 0.566 & 0.617 & 0.177 & 0.217 & 1.25 & 1.10 & 0.980 & 0.923 & 0.838 & 0.754 & 1.03 & 1.03 \\
MTGP & 0.295 & 0.586 & 0.635 & 0.670 & 0.728 & 0.763 & 0.531 & 0.558 & $-$0.105 & 0.328 & 0.423 & 0.474 & 0.574 & 0.613 & 0.118 & 0.192 & 1.35 & 1.05 & 0.979 & 0.925 & 0.830 & 0.759 & 1.07 & 1.06 \\
XGBoost & 0.360 & 0.544 & 0.591 & 0.624 & 0.692 & 0.716 & 0.480 & 0.566 & 0.022 & 0.289 & 0.355 & 0.392 & 0.492 & 0.531 & 0.130 & 0.203 & 1.28 & 1.10 & 1.02 & 0.983 & 0.892 & 0.849 & 0.868 & 1.01 \\
TabPFN-3.5 & 0.410 & 0.626 & 0.682 & 0.716 & 0.777 & 0.818 & 0.633 & 0.677 & 0.129 & 0.397 & 0.499 & 0.549 & 0.656 & 0.705 & 0.369 & 0.424 & 1.19 & 0.976 & 0.888 & 0.838 & 0.712 & 0.634 & 0.804 & 0.818 \\
EpICL & 0.372 & 0.628 & 0.682 & 0.713 & 0.782 & 0.819 & 0.626 & 0.683 & 0.075 & 0.398 & 0.500 & 0.558 & 0.665 & 0.725 & 0.399 & 0.451 & 1.23 & 1.00 & 0.912 & 0.836 & 0.711 & 0.635 & 0.834 & 0.822 \\
\bottomrule
\end{tabular}
\end{table}

\begin{table}[p]
\centering
\caption{Prediction of the shear modulus (VRH) of the 4\,984 materials in the MP strong and ductile dataset. The standard deviation of the shear modulus was 42.4 GPa. MAE in GPa.}\label{tab:si_E19}
\scriptsize
\setlength{\tabcolsep}{1.8pt}
\begin{tabular}{@{}lrrrrrrrr@{\hspace{5pt}}rrrrrrrr@{\hspace{5pt}}rrrrrrrr@{}}
\toprule
 & \multicolumn{8}{c}{Spearman correlation} & \multicolumn{8}{c}{R$^{2}$} & \multicolumn{8}{c}{MAE} \\
\cmidrule(lr){2-9}\cmidrule(lr){10-17}\cmidrule(l){18-25}
Model & 20 & 50 & 100 & 170 & 520 & CV & LOCO-s & LOCO-o & 20 & 50 & 100 & 170 & 520 & CV & LOCO-s & LOCO-o & 20 & 50 & 100 & 170 & 520 & CV & LOCO-s & LOCO-o \\
\midrule
\multicolumn{25}{@{}l}{\emph{Magpie}} \\
GP & 0.445 & 0.599 & 0.679 & 0.728 & 0.789 & 0.807 & 0.605 & 0.646 & 0.097 & 0.334 & 0.414 & 0.522 & 0.611 & 0.676 & 0.298 & 0.304 & 28.3 & 24.3 & 22.4 & 20.0 & 17.8 & 16.6 & 19.5 & 22.0 \\
MTGP & 0.245 & 0.454 & 0.628 & 0.705 & 0.786 & 0.810 & 0.573 & 0.626 & $-$0.045 & 0.179 & 0.347 & 0.476 & 0.606 & 0.677 & 0.323 & 0.260 & 30.8 & 28.2 & 23.9 & 20.7 & 17.8 & 16.6 & 20.9 & 21.8 \\
XGBoost & 0.322 & 0.525 & 0.611 & 0.672 & 0.742 & 0.768 & 0.545 & 0.608 & 0.033 & 0.224 & 0.322 & 0.386 & 0.441 & 0.489 & 0.195 & 0.224 & 30.1 & 25.5 & 23.6 & 22.0 & 20.4 & 19.1 & 24.6 & 22.6 \\
TabPFN-3.5 & 0.474 & 0.667 & 0.736 & 0.779 & 0.827 & 0.848 & 0.714 & 0.738 & 0.124 & 0.335 & 0.485 & 0.567 & 0.666 & 0.716 & 0.442 & 0.463 & 26.6 & 22.7 & 20.0 & 18.0 & 15.5 & 14.2 & 18.7 & 19.1 \\
EpICL & 0.458 & 0.664 & 0.726 & 0.776 & 0.823 & 0.844 & 0.712 & 0.731 & 0.164 & 0.389 & 0.493 & 0.572 & 0.672 & 0.727 & 0.491 & 0.467 & 27.1 & 23.1 & 20.8 & 18.4 & 15.8 & 14.6 & 18.2 & 19.6 \\
\bottomrule
\end{tabular}
\end{table}

\begin{table}[p]
\centering
\caption{Prediction of the Pugh ratio $K/G$ of the 4\,984 materials in the MP strong and ductile dataset. The standard deviation of the Pugh ratio $K/G$ was 1.00. The MAE is dimensionless.}\label{tab:si_E20}
\scriptsize
\setlength{\tabcolsep}{1.8pt}
\begin{tabular}{@{}lrrrrrrrr@{\hspace{5pt}}rrrrrrrr@{\hspace{5pt}}rrrrrrrr@{}}
\toprule
 & \multicolumn{8}{c}{Spearman correlation} & \multicolumn{8}{c}{R$^{2}$} & \multicolumn{8}{c}{MAE} \\
\cmidrule(lr){2-9}\cmidrule(lr){10-17}\cmidrule(l){18-25}
Model & 20 & 50 & 100 & 170 & 520 & CV & LOCO-s & LOCO-o & 20 & 50 & 100 & 170 & 520 & CV & LOCO-s & LOCO-o & 20 & 50 & 100 & 170 & 520 & CV & LOCO-s & LOCO-o \\
\midrule
\multicolumn{25}{@{}l}{\emph{Magpie}} \\
GP & 0.301 & 0.297 & 0.369 & 0.426 & 0.497 & 0.552 & 0.456 & 0.371 & $-$0.054 & 0.026 & 0.083 & 0.084 & 0.172 & 0.223 & 0.110 & 0.035 & 0.703 & 0.648 & 0.643 & 0.617 & 0.584 & 0.558 & 0.623 & 0.650 \\
MTGP & 0.194 & 0.205 & 0.342 & 0.413 & 0.491 & 0.544 & 0.427 & 0.364 & $-$0.244 & $-$0.092 & 0.039 & 0.103 & 0.175 & 0.207 & 0.090 & 0.043 & 0.766 & 0.706 & 0.655 & 0.618 & 0.584 & 0.568 & 0.663 & 0.637 \\
XGBoost & 0.287 & 0.321 & 0.355 & 0.419 & 0.502 & 0.537 & 0.446 & 0.336 & $-$0.079 & 0.014 & 0.043 & 0.091 & 0.140 & 0.157 & 0.070 & 0.033 & 0.723 & 0.648 & 0.625 & 0.595 & 0.553 & 0.542 & 0.579 & 0.591 \\
TabPFN-3.5 & 0.316 & 0.381 & 0.443 & 0.486 & 0.575 & 0.623 & 0.529 & 0.432 & 0.044 & 0.049 & 0.094 & 0.114 & 0.196 & 0.231 & 0.141 & 0.080 & 0.629 & 0.605 & 0.579 & 0.560 & 0.520 & 0.497 & 0.551 & 0.554 \\
EpICL & 0.299 & 0.326 & 0.404 & 0.471 & 0.562 & 0.624 & 0.513 & 0.376 & 0.003 & 0.032 & 0.071 & 0.132 & 0.219 & 0.268 & 0.151 & 0.042 & 0.680 & 0.663 & 0.670 & 0.634 & 0.575 & 0.539 & 0.667 & 0.671 \\
\bottomrule
\end{tabular}
\end{table}

\begin{table}[p]
\centering
\caption{Prediction of the decomposition energy of the 4\,859 materials in the OQMD stable wide-gap dataset. The standard deviation of the decomposition energy was 0.0903 eV\,atom$^{-1}$. MAE in eV\,atom$^{-1}$.}\label{tab:si_E21}
\scriptsize
\setlength{\tabcolsep}{1.8pt}
\begin{tabular}{@{}lrrrrrrrr@{\hspace{5pt}}rrrrrrrr@{\hspace{5pt}}rrrrrrrr@{}}
\toprule
 & \multicolumn{8}{c}{Spearman correlation} & \multicolumn{8}{c}{R$^{2}$} & \multicolumn{8}{c}{MAE} \\
\cmidrule(lr){2-9}\cmidrule(lr){10-17}\cmidrule(l){18-25}
Model & 20 & 50 & 100 & 170 & 520 & CV & LOCO-s & LOCO-o & 20 & 50 & 100 & 170 & 520 & CV & LOCO-s & LOCO-o & 20 & 50 & 100 & 170 & 520 & CV & LOCO-s & LOCO-o \\
\midrule
\multicolumn{25}{@{}l}{\emph{Magpie}} \\
GP & 0.049 & 0.130 & 0.129 & 0.168 & 0.307 & 0.380 & 0.204 & 0.175 & $-$0.043 & $-$0.025 & $-$0.007 & 0.026 & 0.114 & 0.179 & $-$0.026 & $-$0.015 & 0.068 & 0.067 & 0.066 & 0.066 & 0.063 & 0.061 & 0.065 & 0.062 \\
MTGP & 0.022 & 0.094 & 0.149 & 0.190 & 0.330 & 0.400 & 0.189 & 0.198 & $-$0.280 & $-$0.156 & $-$0.066 & 0.009 & 0.112 & 0.168 & $-$0.069 & $-$0.006 & 0.078 & 0.074 & 0.070 & 0.067 & 0.064 & 0.062 & 0.068 & 0.065 \\
XGBoost & 0.038 & 0.104 & 0.136 & 0.172 & 0.252 & 0.302 & 0.091 & 0.081 & $-$0.222 & $-$0.079 & $-$0.049 & 0.005 & 0.060 & 0.088 & $-$0.042 & $-$0.045 & 0.075 & 0.071 & 0.069 & 0.067 & 0.064 & 0.063 & 0.069 & 0.067 \\
TabPFN-3.5 & 0.044 & 0.137 & 0.192 & 0.247 & 0.412 & 0.500 & 0.216 & 0.246 & $-$0.029 & 0.012 & 0.031 & 0.050 & 0.191 & 0.352 & 0.016 & 0.052 & 0.068 & 0.066 & 0.065 & 0.064 & 0.059 & 0.053 & 0.062 & \textbf{0.061} \\
EpICL & 0.059 & 0.135 & 0.180 & 0.247 & 0.420 & 0.504 & 0.278 & 0.214 & $-$0.031 & $-$0.002 & 0.014 & 0.054 & 0.220 & 0.365 & 0.046 & 0.040 & 0.068 & 0.067 & 0.066 & 0.065 & 0.059 & 0.054 & 0.063 & 0.063 \\
\bottomrule
\end{tabular}
\end{table}

\begin{table}[p]
\centering
\caption{Prediction of the band gap of the 4\,859 materials in the OQMD stable wide-gap dataset. The standard deviation of the band gap was 1.45 eV. MAE in eV.}\label{tab:si_E22}
\scriptsize
\setlength{\tabcolsep}{1.8pt}
\begin{tabular}{@{}lrrrrrrrr@{\hspace{5pt}}rrrrrrrr@{\hspace{5pt}}rrrrrrrr@{}}
\toprule
 & \multicolumn{8}{c}{Spearman correlation} & \multicolumn{8}{c}{R$^{2}$} & \multicolumn{8}{c}{MAE} \\
\cmidrule(lr){2-9}\cmidrule(lr){10-17}\cmidrule(l){18-25}
Model & 20 & 50 & 100 & 170 & 520 & CV & LOCO-s & LOCO-o & 20 & 50 & 100 & 170 & 520 & CV & LOCO-s & LOCO-o & 20 & 50 & 100 & 170 & 520 & CV & LOCO-s & LOCO-o \\
\midrule
\multicolumn{25}{@{}l}{\emph{Magpie}} \\
GP & 0.271 & 0.468 & 0.584 & 0.610 & 0.675 & 0.713 & 0.397 & 0.348 & 0.060 & 0.176 & 0.351 & 0.398 & 0.496 & 0.559 & $-$0.150 & 0.039 & 1.17 & 1.07 & 0.948 & 0.911 & 0.821 & 0.750 & 1.08 & 1.10 \\
MTGP & 0.231 & 0.331 & 0.482 & 0.591 & 0.684 & 0.721 & 0.415 & 0.422 & $-$0.148 & 0.022 & 0.191 & 0.367 & 0.522 & 0.570 & 0.009 & 0.083 & 1.25 & 1.15 & 1.04 & 0.917 & 0.794 & 0.744 & 1.04 & 1.05 \\
XGBoost & 0.267 & 0.470 & 0.518 & 0.573 & 0.636 & 0.663 & 0.505 & 0.474 & $-$0.016 & 0.183 & 0.277 & 0.345 & 0.441 & 0.469 & 0.161 & 0.145 & 1.19 & 1.05 & 0.996 & 0.950 & 0.868 & 0.843 & 1.01 & 0.989 \\
TabPFN-3.5 & 0.426 & 0.531 & 0.614 & 0.658 & 0.745 & 0.789 & 0.560 & 0.586 & 0.148 & 0.255 & 0.401 & 0.470 & 0.601 & 0.657 & 0.278 & 0.278 & 1.10 & 0.996 & 0.892 & 0.835 & 0.699 & 0.619 & 0.846 & 0.835 \\
EpICL & 0.399 & 0.524 & 0.615 & 0.663 & 0.749 & 0.805 & 0.536 & 0.562 & 0.156 & 0.236 & 0.410 & 0.483 & 0.605 & 0.683 & 0.322 & 0.271 & 1.09 & 1.02 & 0.887 & 0.829 & 0.706 & 0.614 & 0.876 & 0.885 \\
\bottomrule
\end{tabular}
\end{table}

\begin{table}[p]
\centering
\caption{Prediction of the base-10 logarithm of the lattice thermal conductivity (AGL, 300\,K) of the 1\,033 materials in the AFLOW thermal dataset. The standard deviation of the logarithm of the lattice thermal conductivity was 0.493 decades. MAE in decades.}\label{tab:si_E23}
\scriptsize
\setlength{\tabcolsep}{1.8pt}
\begin{tabular}{@{}lrrrrrrrr@{\hspace{5pt}}rrrrrrrr@{\hspace{5pt}}rrrrrrrr@{}}
\toprule
 & \multicolumn{8}{c}{Spearman correlation} & \multicolumn{8}{c}{R$^{2}$} & \multicolumn{8}{c}{MAE} \\
\cmidrule(lr){2-9}\cmidrule(lr){10-17}\cmidrule(l){18-25}
Model & 20 & 50 & 100 & 170 & 520 & CV & LOCO-s & LOCO-o & 20 & 50 & 100 & 170 & 520 & CV & LOCO-s & LOCO-o & 20 & 50 & 100 & 170 & 520 & CV & LOCO-s & LOCO-o \\
\midrule
\multicolumn{25}{@{}l}{\emph{Magpie}} \\
GP & 0.523 & 0.655 & 0.741 & 0.758 & 0.814 & 0.844 & 0.606 & 0.530 & 0.232 & 0.420 & 0.580 & 0.617 & 0.707 & 0.748 & 0.251 & 0.059 & 0.329 & 0.288 & 0.248 & 0.235 & 0.204 & 0.194 & 0.252 & 0.300 \\
MTGP & 0.529 & 0.625 & 0.721 & 0.755 & 0.814 & 0.843 & 0.635 & 0.568 & 0.194 & 0.398 & 0.537 & 0.603 & 0.707 & 0.742 & 0.258 & 0.139 & 0.337 & 0.290 & 0.258 & 0.239 & 0.202 & 0.194 & 0.240 & 0.272 \\
XGBoost & 0.501 & 0.613 & 0.682 & 0.703 & 0.760 & 0.792 & 0.513 & 0.535 & 0.267 & 0.400 & 0.493 & 0.551 & 0.630 & 0.671 & 0.136 & 0.196 & 0.327 & 0.298 & 0.276 & 0.258 & 0.229 & 0.218 & 0.262 & 0.280 \\
TabPFN-3.5 & 0.614 & 0.705 & 0.752 & 0.790 & 0.847 & 0.861 & 0.713 & 0.697 & 0.324 & 0.519 & 0.610 & 0.660 & 0.751 & 0.780 & 0.380 & 0.235 & 0.313 & 0.266 & 0.237 & 0.219 & 0.184 & 0.163 & 0.239 & 0.254 \\
EpICL & 0.605 & 0.686 & 0.766 & 0.791 & 0.856 & 0.865 & 0.721 & 0.713 & 0.332 & 0.507 & 0.619 & 0.664 & 0.766 & 0.802 & 0.407 & 0.273 & 0.311 & 0.274 & 0.234 & 0.218 & 0.180 & 0.161 & 0.230 & 0.278 \\
\bottomrule
\end{tabular}
\end{table}

\begin{table}[p]
\centering
\caption{Prediction of the bulk modulus (AEL) of the 1\,033 materials in the AFLOW thermal dataset. The standard deviation of the bulk modulus was 72.2 GPa. MAE in GPa.}\label{tab:si_E24}\label{tab:si_E_last}
\scriptsize
\setlength{\tabcolsep}{1.8pt}
\begin{tabular}{@{}lrrrrrrrr@{\hspace{5pt}}rrrrrrrr@{\hspace{5pt}}rrrrrrrr@{}}
\toprule
 & \multicolumn{8}{c}{Spearman correlation} & \multicolumn{8}{c}{R$^{2}$} & \multicolumn{8}{c}{MAE} \\
\cmidrule(lr){2-9}\cmidrule(lr){10-17}\cmidrule(l){18-25}
Model & 20 & 50 & 100 & 170 & 520 & CV & LOCO-s & LOCO-o & 20 & 50 & 100 & 170 & 520 & CV & LOCO-s & LOCO-o & 20 & 50 & 100 & 170 & 520 & CV & LOCO-s & LOCO-o \\
\midrule
\multicolumn{25}{@{}l}{\emph{Magpie}} \\
GP & 0.714 & 0.807 & 0.869 & 0.899 & 0.936 & 0.948 & 0.687 & 0.668 & 0.371 & 0.509 & 0.646 & 0.778 & 0.870 & 0.899 & 0.371 & 0.398 & 39.1 & 32.5 & 27.7 & 23.0 & 17.3 & 15.1 & 24.1 & 31.4 \\
MTGP & 0.712 & 0.771 & 0.861 & 0.899 & 0.937 & 0.950 & 0.654 & 0.665 & 0.375 & 0.483 & 0.657 & 0.772 & 0.874 & 0.903 & 0.197 & 0.144 & 39.3 & 34.2 & 27.5 & 22.8 & 17.0 & 15.0 & 29.6 & 39.0 \\
XGBoost & 0.744 & 0.799 & 0.843 & 0.870 & 0.906 & 0.914 & 0.654 & 0.664 & 0.437 & 0.546 & 0.634 & 0.706 & 0.788 & 0.825 & 0.330 & 0.325 & 37.3 & 33.0 & 29.1 & 26.3 & 21.8 & 20.4 & 30.4 & 32.8 \\
TabPFN-3.5 & 0.795 & 0.847 & 0.902 & 0.926 & 0.958 & 0.967 & 0.815 & 0.849 & 0.513 & 0.619 & 0.744 & 0.830 & 0.900 & 0.918 & 0.581 & 0.608 & 35.1 & 28.2 & 22.6 & 18.9 & 13.3 & 11.7 & 21.8 & 24.7 \\
EpICL & 0.814 & 0.832 & 0.907 & 0.930 & 0.960 & 0.969 & 0.799 & 0.844 & 0.494 & 0.618 & 0.759 & 0.847 & 0.905 & 0.930 & 0.569 & 0.599 & 33.6 & 29.0 & 22.5 & 18.8 & 13.2 & 11.2 & 21.6 & 24.9 \\
\bottomrule
\end{tabular}
\end{table}

\end{landscape}
\restoregeometry

%% file: tables_si/variance.tex
\begin{table}[tbp]
\centering
\caption{Fraction of the variance of the features used to represent the materials accounted for by the first 10 and 50 principal components.}\label{tab:si_variance}
\footnotesize
\setlength{\tabcolsep}{5pt}
\begin{tabular}{@{}lrrrrrr@{\hspace{10pt}}rrrrrr@{}}
\toprule
 & \multicolumn{6}{c}{10 principal components} & \multicolumn{6}{c}{50 principal components} \\
\cmidrule(lr){2-7}\cmidrule(l){8-13}
Dataset & M & U & G & MACE & ORB & UMA & M & U & G & MACE & ORB & UMA \\
\midrule
JARVIS dielectric & 0.728 & 0.998 & 0.768 & 0.665 & 0.620 & 0.986 & 0.986 & 1.000 & 0.937 & 0.950 & 0.871 & 1.000 \\
JARVIS thermoelectric & 0.727 & 0.998 & 0.768 & 0.662 & 0.605 & 0.986 & 0.985 & 1.000 & 0.936 & 0.947 & 0.864 & 1.000 \\
JARVIS solar absorber & 0.727 & 0.998 & 0.769 & 0.670 & 0.625 & 0.987 & 0.986 & 1.000 & 0.938 & 0.951 & 0.875 & 1.000 \\
JARVIS stiff and light & 0.720 & 0.999 & 0.759 & 0.616 & 0.410 & 0.973 & 0.985 & 1.000 & 0.927 & 0.926 & 0.717 & 0.999 \\
JARVIS high-$\kappa$ & 0.732 & 0.998 & 0.759 & 0.664 & 0.616 & 0.986 & 0.988 & 1.000 & 0.934 & 0.952 & 0.881 & 1.000 \\
JARVIS superconductor & 0.745 & 0.999 & 0.739 & 0.702 & 0.416 & 0.969 & 0.992 & 1.000 & 0.939 & 0.966 & 0.793 & 0.999 \\
3DSC superconductor & 0.723 & 0.999 & 0.737 & 0.652 & 0.410 & 0.970 & 0.987 & 1.000 & 0.930 & 0.955 & 0.755 & 0.999 \\
GP-Tc superconductor$^{a}$ & 0.778 & 0.999 & 0.794 & 0.750 & 0.539 & 0.969 & 0.988 & 1.000 & 0.942 & 0.974 & 0.867 & 1.000 \\
MP dielectric & 0.734 & 0.998 & 0.773 & 0.652 & 0.606 & 0.985 & 0.986 & 1.000 & 0.937 & 0.946 & 0.865 & 1.000 \\
MP strong and ductile & 0.708 & 0.999 & 0.744 & 0.619 & 0.395 & 0.971 & 0.985 & 1.000 & 0.924 & 0.929 & 0.712 & 0.999 \\
OQMD stable wide-gap & 0.758 & 0.999 & 0.808 & 0.730 & 0.622 & 0.992 & 0.993 & 1.000 & 0.957 & 0.957 & 0.895 & 1.000 \\
AFLOW thermal & 0.764 & 0.999 & 0.782 & 0.657 & 0.599 & 0.982 & 0.992 & 1.000 & 0.942 & 0.950 & 0.875 & 1.000 \\
\midrule
Mean & 0.737 & 0.999 & 0.767 & 0.670 & 0.539 & 0.980 & 0.988 & 1.000 & 0.937 & 0.950 & 0.831 & 1.000 \\
\bottomrule
\end{tabular}
\par\smallskip
\begin{minipage}{\linewidth}\footnotesize
M and U denote the standardized and unstandardized Magpie features, respectively, and G denotes the graphlet histograms.
We standardized the Magpie features to zero mean and unit variance prior to the principal component analysis.
We used the graphlet histograms and the three embeddings without standardization.

\noindent$^{a}$ For the GP-Tc dataset, we calculated the principal components of the Magpie features and graphlet histograms using 4\,067 compounds and those of the embeddings using the 4\,039 compounds for which we were able to assign a unit cell.
\end{minipage}
\end{table}

%% file: tables_si/magpie_z.tex
\begin{table}[tbp]
\centering
\caption{Effect of standardizing the Magpie features prior to principal component analysis on the mean hypervolume regret (\%) after 50 iterations of the optimization, selecting three materials at a time. Results are averages over 10 runs with different random seeds.}\label{tab:si_magpie_z}
\footnotesize
\setlength{\tabcolsep}{3pt}
\begin{tabular}{@{}lrr@{\hspace{8pt}}rr@{\hspace{8pt}}rr@{\hspace{8pt}}rr@{\hspace{8pt}}rr@{}}
\toprule
Dataset & \multicolumn{2}{c}{GP} & \multicolumn{2}{c}{MTGP} & \multicolumn{2}{c}{XGBoost} & \multicolumn{2}{c}{TabPFN-3.5} & \multicolumn{2}{c}{EpICL} \\
\cmidrule(lr){2-3}\cmidrule(lr){4-5}\cmidrule(lr){6-7}\cmidrule(lr){8-9}\cmidrule(l){10-11}
 & M & U & M & U & M & U & M & U & M & U \\
\midrule
\multicolumn{11}{@{}l}{\emph{10 principal components}} \\
JARVIS dielectric & \textbf{8.8} & 9.9 & 8.4 & \textbf{7.0} & \textbf{10.0} & 12.2 & \textbf{8.3} & 9.8 & \textbf{9.9} & 10.5 \\
JARVIS thermoelectric & \textbf{15.2} & 18.2 & \textbf{13.6} & 13.7 & \textbf{17.9} & 20.8 & \textbf{15.7} & 18.1 & \textbf{15.1} & 16.6 \\
JARVIS solar absorber & \textbf{8.2} & 8.4 & \textbf{6.5} & 8.4 & \textbf{6.8} & 9.9 & 6.6 & \textbf{6.3} & \textbf{5.3} & 7.2 \\
JARVIS stiff and light & 8.2 & \textbf{8.1} & 8.2 & \textbf{8.0} & 7.7 & \textbf{0.4} & \textbf{2.1} & \textbf{2.0} & \textbf{2.0} & \textbf{2.0} \\
JARVIS high-$\kappa$ & \textbf{17.1} & 21.9 & \textbf{17.4} & 20.2 & \textbf{13.4} & 14.6 & 14.8 & \textbf{11.9} & 11.8 & \textbf{11.7} \\
JARVIS superconductor & \textbf{1.6} & 2.7 & \textbf{0.2} & 1.5 & \textbf{0.7} & 2.3 & \textbf{2.6} & 4.8 & \textbf{0.2} & 1.0 \\
3DSC superconductor & 63.7 & \textbf{63.2} & \textbf{59.5} & 65.7 & \textbf{39.4} & 51.0 & \textbf{53.7} & 54.8 & \textbf{51.5} & 65.1 \\
GP-Tc superconductor & \textbf{5.5} & 8.2 & 10.1 & \textbf{8.7} & \textbf{7.2} & 10.4 & \textbf{3.8} & 5.1 & 7.3 & \textbf{4.7} \\
MP dielectric & \textbf{15.4} & 15.9 & \textbf{14.8} & 16.2 & \textbf{15.3} & 16.7 & \textbf{13.9} & 14.5 & \textbf{15.5} & 17.0 \\
MP strong and ductile & 13.8 & \textbf{10.1} & 17.4 & \textbf{10.0} & 17.4 & \textbf{9.2} & 12.3 & \textbf{9.1} & \textbf{5.1} & 7.0 \\
OQMD stable wide-gap & \textbf{19.1} & 25.3 & 22.2 & \textbf{21.4} & 21.3 & \textbf{21.0} & 19.4 & \textbf{17.2} & \textbf{9.1} & 15.1 \\
AFLOW thermal & 7.3 & \textbf{5.9} & 7.0 & \textbf{6.1} & \textbf{3.0} & 4.4 & \textbf{1.2} & \textbf{1.2} & \textbf{0.9} & 1.2 \\
Embedding lowest, of 12 & 8 & 8 & 8 & 9 & 8 & 9 & 9 & 11 & 8 & 11 \\
\addlinespace
\multicolumn{11}{@{}l}{\emph{50 principal components}} \\
JARVIS dielectric & \textbf{13.3} & \textbf{13.2} & \textbf{8.9} & 10.0 & \textbf{10.6} & 12.8 & 9.2 & \textbf{8.4} & \textbf{8.5} & 9.1 \\
JARVIS thermoelectric & 19.6 & \textbf{17.3} & \textbf{14.4} & 17.1 & \textbf{17.0} & 17.5 & 15.1 & \textbf{14.4} & \textbf{15.5} & 16.3 \\
JARVIS solar absorber & \textbf{8.2} & 10.4 & \textbf{8.5} & 9.1 & \textbf{8.5} & 9.3 & 8.6 & \textbf{6.6} & 7.3 & \textbf{6.6} \\
JARVIS stiff and light & \textbf{7.8} & 9.2 & 8.1 & \textbf{7.9} & \textbf{0.3} & 2.1 & \textbf{1.9} & 2.0 & \textbf{2.1} & \textbf{2.1} \\
JARVIS high-$\kappa$ & \textbf{13.5} & 13.6 & 16.8 & \textbf{13.4} & \textbf{15.4} & 17.1 & \textbf{9.2} & 9.6 & 11.5 & \textbf{11.3} \\
JARVIS superconductor & \textbf{1.4} & 2.2 & \textbf{2.3} & 2.6 & 2.7 & \textbf{1.3} & \textbf{2.3} & 4.2 & \textbf{0.8} & 1.2 \\
3DSC superconductor & \textbf{59.1} & 59.6 & 53.2 & \textbf{47.6} & 58.0 & \textbf{52.5} & 54.7 & \textbf{45.7} & \textbf{50.6} & 56.6 \\
GP-Tc superconductor & 8.0 & \textbf{4.9} & 6.5 & \textbf{3.5} & \textbf{6.9} & 17.7 & 7.8 & \textbf{6.2} & 5.1 & \textbf{3.5} \\
MP dielectric & 20.4 & \textbf{19.5} & \textbf{17.3} & 19.1 & \textbf{15.7} & 18.7 & \textbf{13.5} & 15.5 & \textbf{16.3} & 18.6 \\
MP strong and ductile & 19.4 & \textbf{16.5} & \textbf{15.2} & 15.7 & 13.7 & \textbf{8.0} & 13.3 & \textbf{8.7} & \textbf{5.7} & 8.3 \\
OQMD stable wide-gap & \textbf{11.1} & 14.7 & \textbf{10.4} & 14.7 & \textbf{17.8} & 19.2 & \textbf{5.6} & 19.8 & \textbf{4.4} & 8.3 \\
AFLOW thermal & \textbf{5.6} & 6.7 & \textbf{5.5} & 5.7 & \textbf{3.8} & 5.3 & \textbf{1.0} & 1.4 & \textbf{0.9} & 1.2 \\
Embedding lowest, of 12 & 11 & 11 & 9 & 10 & 9 & 10 & 11 & 10 & 11 & 10 \\
\bottomrule
\end{tabular}
\par\smallskip
\begin{minipage}{\linewidth}\footnotesize
M and U denote the standardized and unstandardized Magpie features, respectively.
For a given dataset, surrogate model and number of principal components, the lower mean regret is indicated in bold.
Both values are indicated in bold when they differ by less than 0.05 percentage points prior to rounding.

The last row of each block gives the number of datasets for which one of the three interatomic potential embeddings yielded a lower mean regret than any of the remaining four representations by at least 0.05 percentage points.
\end{minipage}
\end{table}

%% file: tables_si/run_time.tex
\begin{table}[tbp]
\centering
\caption{Time required to complete 50 iterations of the optimization using the first 10 and 50 principal components of the five representations of the materials.}\label{tab:si_run_time}
\small
\setlength{\tabcolsep}{6pt}
\begin{tabular}{@{}lrlrl@{}}
\toprule
 & \multicolumn{2}{c}{10 principal components} & \multicolumn{2}{c}{50 principal components} \\
\cmidrule(lr){2-3}\cmidrule(l){4-5}
Surrogate or batch & Seconds & GPU & Seconds & GPU \\
\midrule
\multicolumn{5}{@{}l}{\emph{Three entries per iteration}} \\
GP & 46 (36--50) & A100, H200 & 49 (38--55) & A100, H200 \\
MTGP & 189 (148--250) & A100, H200 & 538 (422--686) & A100, H200 \\
XGBoost & 49 (31--51) & A100, H200 & 94 (54--98) & A100, H200 \\
TabPFN-3.5 & 244 (133--252) & A100, H200 & 307 (158--318) & A100, H200 \\
EpICL & 128 (85--132) & A100, H200 & 196 (118--203) & A100, H200 \\
\addlinespace
\multicolumn{5}{@{}l}{\emph{Batches of ten entries}} \\
Coordinated & 787 (611--1011) & H200, A100, A40 & 1455 (1134--1849) & H200 \\
Independent & 744 (564--955) & H200, A100, A40 & 1423 (1092--1751) & H200 \\
GP alone & 465 (286--583) & H200, A100, A40 & 510 (334--578) & H200 \\
TabPFN-3.5 alone & 330 (176--354) & H200 & 584 (284--626) & H200 \\
EpICL alone & 243 (155--258) & H200 & 547 (259--593) & H200 \\
\bottomrule
\end{tabular}
\par\smallskip
\begin{minipage}{\linewidth}\footnotesize
We report the median computing time in seconds and, in parentheses, the first and third quartiles of the distribution of computing times for the 600 calculations corresponding to the 12 datasets, five representations and 10 initial sets of materials.

The GPU types are listed in order of decreasing frequency of use. Since in some instances several calculations were carried out concurrently on the same GPU, the reported times are only indicative of the relative computational cost of the different procedures.

The sum of the elapsed times of the 18\,000 optimization runs, including those in which we selected five materials at a time, amounted to 1\,927\,h. This value constitutes an upper bound on the aggregate GPU time.
\end{minipage}
\end{table}

%% file: tables_si/calibration.tex
\begin{table}[tbp]
\centering
\caption{Fraction of the property values withheld from training that fell within the central 95\,\% interval calculated using the mean and variance employed in the optimization.}\label{tab:si_calibration}
\small
\setlength{\tabcolsep}{6pt}
\begin{tabular}{@{}llrr@{}}
\toprule
Surrogate & Predictive variance & 170 training entries & Leave-one-cluster-out \\
\midrule
GP & latent function & 0.76 (0.64--0.80) & 0.84 (0.77--0.94) \\
MTGP & latent function & 0.73 (0.65--0.78) & 0.84 (0.76--0.92) \\
XGBoost & 0.16--0.84 quantiles & 0.83 (0.82--0.85) & 0.86 (0.84--0.89) \\
TabPFN-3.5 & 0.16--0.84 quantiles & 0.92 (0.91--0.94) & 0.93 (0.90--0.94) \\
EpICL & epistemic part & 0.90 (0.86--0.92) & 0.92 (0.88--0.94) \\
\bottomrule
\end{tabular}
\par\smallskip
\begin{minipage}{\linewidth}\footnotesize
The first 10 principal components were retained. For a given dataset, property and representation, we took the median of the fractions obtained over the random selections of 170 training materials or over the clusters withheld in turn (LOCO-s). We report the median and, in parentheses, the first and third quartiles over the 120 combinations of dataset, property and representation. For XGBoost and TabPFN-3.5, the variance was $[(q_{0.84}-q_{0.16})/2]^2$.
\end{minipage}

\end{table}

%% file: tables_si/references.tex
\begin{table}[p]\centering\footnotesize\setlength{\tabcolsep}{3.0pt}
\caption{Effect of the assumption of isotropy of the GP kernel on the hypervolume regret (\%) after 50 iterations of BO with batches of three materials and 10 principal components.}
\label{tab:si_gp_ard_10}
\begin{tabular}{lrrrrrrrrrr}\toprule
 & \multicolumn{2}{c}{Magpie} & \multicolumn{2}{c}{Graphlet} & \multicolumn{2}{c}{MACE} & \multicolumn{2}{c}{ORB} & \multicolumn{2}{c}{UMA} \\
\cmidrule(lr){2-3} \cmidrule(lr){4-5} \cmidrule(lr){6-7} \cmidrule(lr){8-9} \cmidrule(lr){10-11}
Dataset & one & per input & one & per input & one & per input & one & per input & one & per input \\ \midrule
JARVIS dielectric & 8.8\,$\pm$\,1.8 & 8.9\,$\pm$\,2.0 & 8.7\,$\pm$\,2.0 & \textbf{7.8}\,$\pm$\,2.0 & \textbf{5.8}\,$\pm$\,4.2 & 7.4\,$\pm$\,2.6 & 7.1\,$\pm$\,1.4 & \textbf{6.4}\,$\pm$\,1.5 & 6.2\,$\pm$\,0.5 & \textbf{5.4}\,$\pm$\,0.9 \\
JARVIS thermoelectric & 15.2\,$\pm$\,5.6 & \textbf{13.3}\,$\pm$\,1.3 & \textbf{16.7}\,$\pm$\,3.7 & 17.4\,$\pm$\,0.8 & 18.3\,$\pm$\,4.6 & \textbf{18.2}\,$\pm$\,1.8 & 16.8\,$\pm$\,1.7 & \textbf{14.9}\,$\pm$\,2.1 & 18.4\,$\pm$\,3.0 & \textbf{15.7}\,$\pm$\,1.1 \\
JARVIS solar absorber & 8.2\,$\pm$\,3.5 & \textbf{5.9}\,$\pm$\,0.5 & 5.4\,$\pm$\,3.7 & \textbf{3.8}\,$\pm$\,3.2 & 3.6\,$\pm$\,3.3 & \textbf{1.6}\,$\pm$\,1.8 & 6.8\,$\pm$\,4.0 & \textbf{5.6}\,$\pm$\,4.0 & 7.5\,$\pm$\,4.7 & \textbf{3.6}\,$\pm$\,2.8 \\
JARVIS stiff and light & \textbf{8.2}\,$\pm$\,4.5 & 8.4\,$\pm$\,5.3 & 13.7\,$\pm$\,3.6 & \textbf{11.6}\,$\pm$\,9.9 & 0.7\,$\pm$\,0.1 & 0.7\,$\pm$\,0.1 & 0.2\,$\pm$\,0.1 & 0.2\,$\pm$\,0.1 & 0.2\,$\pm$\,0.0 & 0.2\,$\pm$\,0.1 \\
JARVIS high-$\kappa$ & 17.1\,$\pm$\,3.6 & \textbf{16.2}\,$\pm$\,7.2 & \textbf{6.8}\,$\pm$\,5.3 & 12.9\,$\pm$\,7.0 & \textbf{12.2}\,$\pm$\,5.1 & 12.7\,$\pm$\,7.2 & \textbf{8.2}\,$\pm$\,0.2 & 8.5\,$\pm$\,3.1 & 12.7\,$\pm$\,3.3 & \textbf{11.8}\,$\pm$\,3.5 \\
JARVIS superconductor & 1.6\,$\pm$\,2.2 & \textbf{0.3}\,$\pm$\,0.5 & \textbf{1.1}\,$\pm$\,1.5 & 2.7\,$\pm$\,2.7 & \textbf{2.0}\,$\pm$\,3.2 & 2.1\,$\pm$\,3.1 & \textbf{4.0}\,$\pm$\,4.6 & 5.8\,$\pm$\,4.7 & \textbf{0.1}\,$\pm$\,0.3 & 0.3\,$\pm$\,0.5 \\
3DSC superconductor & \textbf{63.7}\,$\pm$\,7.4 & 64.9\,$\pm$\,7.5 & \textbf{60.4}\,$\pm$\,13.8 & 63.5\,$\pm$\,5.4 & \textbf{68.3}\,$\pm$\,13.0 & 73.4\,$\pm$\,5.2 & 60.5\,$\pm$\,15.4 & \textbf{60.1}\,$\pm$\,13.7 & \textbf{56.1}\,$\pm$\,23.7 & 71.5\,$\pm$\,5.1 \\
GP-Tc superconductor & \textbf{5.5}\,$\pm$\,2.0 & 9.0\,$\pm$\,10.0 & \textbf{9.0}\,$\pm$\,9.5 & 10.8\,$\pm$\,11.3 & \textbf{23.5}\,$\pm$\,9.0 & 24.8\,$\pm$\,7.3 & 8.8\,$\pm$\,6.4 & \textbf{8.2}\,$\pm$\,6.5 & \textbf{10.3}\,$\pm$\,8.6 & 22.7\,$\pm$\,7.2 \\
MP dielectric & 15.4\,$\pm$\,2.6 & \textbf{14.0}\,$\pm$\,2.7 & 14.7\,$\pm$\,2.2 & \textbf{13.1}\,$\pm$\,2.1 & \textbf{8.8}\,$\pm$\,2.7 & 9.0\,$\pm$\,1.9 & \textbf{9.5}\,$\pm$\,2.2 & 10.8\,$\pm$\,2.2 & 9.3\,$\pm$\,2.7 & \textbf{9.1}\,$\pm$\,1.5 \\
MP strong and ductile & \textbf{13.8}\,$\pm$\,4.1 & 15.2\,$\pm$\,6.8 & 12.5\,$\pm$\,6.6 & \textbf{9.3}\,$\pm$\,1.7 & 8.7\,$\pm$\,3.3 & \textbf{8.3}\,$\pm$\,7.2 & \textbf{5.3}\,$\pm$\,1.1 & 5.5\,$\pm$\,1.3 & \textbf{7.0}\,$\pm$\,1.4 & 7.3\,$\pm$\,0.7 \\
OQMD stable wide-gap & \textbf{19.1}\,$\pm$\,8.0 & 22.9\,$\pm$\,5.2 & \textbf{5.9}\,$\pm$\,2.1 & 10.4\,$\pm$\,6.6 & 12.2\,$\pm$\,14.7 & \textbf{5.5}\,$\pm$\,7.7 & \textbf{10.6}\,$\pm$\,9.2 & 24.9\,$\pm$\,12.6 & \textbf{18.3}\,$\pm$\,9.7 & 27.7\,$\pm$\,8.8 \\
AFLOW thermal & \textbf{7.3}\,$\pm$\,0.8 & 7.8\,$\pm$\,2.0 & \textbf{5.4}\,$\pm$\,1.7 & 8.2\,$\pm$\,1.9 & \textbf{3.6}\,$\pm$\,1.6 & 3.7\,$\pm$\,1.5 & \textbf{1.8}\,$\pm$\,0.9 & 3.1\,$\pm$\,1.7 & 6.0\,$\pm$\,1.1 & \textbf{5.4}\,$\pm$\,1.6 \\
\bottomrule\end{tabular}
\par\smallskip
\begin{minipage}{\linewidth}\footnotesize
We report the mean and standard deviation over the 10 initial sets of materials. We used a single length scale for all principal components (one) or a separate length scale for each (per input). We indicate the lower mean in bold unless the two means differed by less than 0.05 percentage points prior to rounding.
\end{minipage}
\end{table}

\begin{table}[p]\centering\footnotesize\setlength{\tabcolsep}{3.0pt}
\caption{Effect of the assumption of isotropy of the GP kernel on the hypervolume regret (\%) after 50 iterations of BO with batches of three materials and 50 principal components.}
\label{tab:si_gp_ard_50}
\begin{tabular}{lrrrrrrrrrr}\toprule
 & \multicolumn{2}{c}{Magpie} & \multicolumn{2}{c}{Graphlet} & \multicolumn{2}{c}{MACE} & \multicolumn{2}{c}{ORB} & \multicolumn{2}{c}{UMA} \\
\cmidrule(lr){2-3} \cmidrule(lr){4-5} \cmidrule(lr){6-7} \cmidrule(lr){8-9} \cmidrule(lr){10-11}
Dataset & one & per input & one & per input & one & per input & one & per input & one & per input \\ \midrule
JARVIS dielectric & 13.3\,$\pm$\,4.8 & \textbf{8.9}\,$\pm$\,1.3 & 8.1\,$\pm$\,3.8 & \textbf{7.7}\,$\pm$\,2.3 & 6.9\,$\pm$\,2.9 & \textbf{6.3}\,$\pm$\,3.0 & 9.2\,$\pm$\,2.8 & \textbf{8.3}\,$\pm$\,2.8 & 6.9\,$\pm$\,5.1 & \textbf{3.9}\,$\pm$\,1.1 \\
JARVIS thermoelectric & 19.6\,$\pm$\,5.4 & \textbf{15.4}\,$\pm$\,3.0 & 20.7\,$\pm$\,2.8 & \textbf{17.1}\,$\pm$\,2.2 & 19.8\,$\pm$\,3.1 & \textbf{15.1}\,$\pm$\,4.3 & 15.5\,$\pm$\,5.7 & \textbf{13.9}\,$\pm$\,3.5 & 17.5\,$\pm$\,3.4 & \textbf{16.4}\,$\pm$\,1.4 \\
JARVIS solar absorber & 8.2\,$\pm$\,2.3 & \textbf{4.5}\,$\pm$\,0.5 & 9.9\,$\pm$\,1.5 & \textbf{9.2}\,$\pm$\,3.9 & 4.9\,$\pm$\,3.4 & \textbf{2.5}\,$\pm$\,2.8 & 6.5\,$\pm$\,4.7 & \textbf{3.2}\,$\pm$\,3.0 & 8.9\,$\pm$\,3.3 & \textbf{5.2}\,$\pm$\,4.3 \\
JARVIS stiff and light & \textbf{7.8}\,$\pm$\,3.9 & 8.0\,$\pm$\,4.2 & \textbf{16.1}\,$\pm$\,8.7 & 19.5\,$\pm$\,4.2 & \textbf{0.2}\,$\pm$\,0.1 & 0.3\,$\pm$\,0.1 & 0.1\,$\pm$\,0.1 & 0.1\,$\pm$\,0.1 & \textbf{0.2}\,$\pm$\,0.0 & 0.2\,$\pm$\,0.1 \\
JARVIS high-$\kappa$ & \textbf{13.5}\,$\pm$\,5.4 & 14.5\,$\pm$\,3.9 & 16.3\,$\pm$\,3.5 & \textbf{15.5}\,$\pm$\,6.1 & 11.6\,$\pm$\,4.0 & 11.7\,$\pm$\,4.4 & \textbf{8.6}\,$\pm$\,2.8 & 9.8\,$\pm$\,2.9 & \textbf{8.0}\,$\pm$\,0.3 & 9.4\,$\pm$\,2.7 \\
JARVIS superconductor & 1.4\,$\pm$\,0.5 & \textbf{1.0}\,$\pm$\,1.3 & \textbf{1.9}\,$\pm$\,2.1 & 3.6\,$\pm$\,2.3 & \textbf{0.4}\,$\pm$\,0.7 & 0.9\,$\pm$\,0.5 & \textbf{0.0}\,$\pm$\,0.0 & 0.2\,$\pm$\,0.5 & \textbf{0.9}\,$\pm$\,0.3 & 1.0\,$\pm$\,0.6 \\
3DSC superconductor & \textbf{59.1}\,$\pm$\,1.5 & 61.6\,$\pm$\,5.1 & \textbf{59.7}\,$\pm$\,0.8 & 66.4\,$\pm$\,6.8 & \textbf{70.4}\,$\pm$\,6.2 & 72.8\,$\pm$\,5.0 & \textbf{65.2}\,$\pm$\,7.5 & 66.8\,$\pm$\,7.6 & \textbf{66.0}\,$\pm$\,7.6 & 70.9\,$\pm$\,5.8 \\
GP-Tc superconductor & 8.0\,$\pm$\,8.5 & \textbf{6.5}\,$\pm$\,3.1 & 11.9\,$\pm$\,15.0 & \textbf{8.7}\,$\pm$\,8.4 & \textbf{4.6}\,$\pm$\,1.5 & 21.0\,$\pm$\,7.3 & 7.0\,$\pm$\,4.3 & \textbf{5.4}\,$\pm$\,1.0 & \textbf{10.9}\,$\pm$\,11.1 & 24.5\,$\pm$\,9.1 \\
MP dielectric & 20.4\,$\pm$\,2.1 & \textbf{19.4}\,$\pm$\,2.8 & \textbf{14.8}\,$\pm$\,1.9 & 16.5\,$\pm$\,2.5 & 10.9\,$\pm$\,4.8 & \textbf{9.8}\,$\pm$\,2.5 & 16.1\,$\pm$\,4.0 & \textbf{12.6}\,$\pm$\,3.6 & 7.7\,$\pm$\,2.9 & 7.8\,$\pm$\,1.8 \\
MP strong and ductile & 19.4\,$\pm$\,8.2 & \textbf{9.1}\,$\pm$\,3.8 & 21.7\,$\pm$\,7.5 & \textbf{15.7}\,$\pm$\,9.6 & 7.5\,$\pm$\,2.7 & \textbf{7.2}\,$\pm$\,3.0 & \textbf{4.9}\,$\pm$\,0.4 & 5.6\,$\pm$\,0.8 & \textbf{5.5}\,$\pm$\,0.7 & 5.6\,$\pm$\,0.9 \\
OQMD stable wide-gap & \textbf{11.1}\,$\pm$\,8.9 & 18.4\,$\pm$\,7.6 & 17.6\,$\pm$\,8.9 & \textbf{7.4}\,$\pm$\,9.9 & 2.2\,$\pm$\,1.9 & \textbf{0.4}\,$\pm$\,1.1 & \textbf{0.8}\,$\pm$\,1.8 & 1.0\,$\pm$\,2.1 & 2.4\,$\pm$\,5.9 & \textbf{2.3}\,$\pm$\,6.0 \\
AFLOW thermal & 5.6\,$\pm$\,2.1 & \textbf{5.5}\,$\pm$\,1.4 & 3.6\,$\pm$\,0.4 & \textbf{3.4}\,$\pm$\,0.3 & 1.8\,$\pm$\,0.6 & \textbf{1.4}\,$\pm$\,0.9 & 1.6\,$\pm$\,0.4 & \textbf{1.6}\,$\pm$\,0.4 & 1.6\,$\pm$\,0.6 & \textbf{1.5}\,$\pm$\,0.6 \\
\bottomrule\end{tabular}
\par\smallskip
\begin{minipage}{\linewidth}\footnotesize
We report the mean and standard deviation over the 10 initial sets of materials. We used a single length scale for all principal components (one) or a separate length scale for each (per input). We indicate the lower mean in bold unless the two means differed by less than 0.05 percentage points prior to rounding.
\end{minipage}
\end{table}

\begin{table}[p]\centering\footnotesize
\caption{Hypervolume regret (\%) after 50 iterations of random selection of batches of three, five or ten materials.}
\label{tab:si_random}
\begin{tabular}{lrrrrrr}\toprule
 & \multicolumn{3}{c}{Random selection, entries per iteration} & \multicolumn{3}{c}{25 combinations, three entries} \\
\cmidrule(lr){2-4} \cmidrule(lr){5-7}
Dataset & 3 & 5 & 10 & lowest & highest & below random \\ \midrule
JARVIS dielectric & 18.3\,$\pm$\,1.4 & 15.0\,$\pm$\,0.9 & 10.9\,$\pm$\,0.7 & 5.0 & 12.9 & 25 \\
JARVIS thermoelectric & 20.4\,$\pm$\,1.0 & 17.8\,$\pm$\,0.5 & 13.8\,$\pm$\,0.5 & 13.1 & 19.8 & 25 \\
JARVIS solar absorber & 13.2\,$\pm$\,1.2 & 11.2\,$\pm$\,0.8 & 8.7\,$\pm$\,0.5 & 3.6 & 12.2 & 25 \\
JARVIS stiff and light & 28.0\,$\pm$\,1.2 & 24.1\,$\pm$\,1.4 & 17.3\,$\pm$\,1.7 & 0.2 & 13.7 & 25 \\
JARVIS high-$\kappa$ & 27.4\,$\pm$\,2.2 & 22.2\,$\pm$\,1.5 & 15.2\,$\pm$\,0.8 & 6.8 & 17.4 & 25 \\
JARVIS superconductor & 12.6\,$\pm$\,3.9 & 6.8\,$\pm$\,1.5 & 1.2\,$\pm$\,0.1 & 0.1 & 5.9 & 25 \\
3DSC superconductor & 40.5\,$\pm$\,1.8 & 31.1\,$\pm$\,1.6 & 20.6\,$\pm$\,0.8 & 29.8 & 68.3 & 5 \\
GP-Tc superconductor & 17.0\,$\pm$\,3.0 & 12.9\,$\pm$\,1.8 & 7.6\,$\pm$\,0.8 & 3.8 & 28.2 & 19 \\
MP dielectric & 24.1\,$\pm$\,1.3 & 20.4\,$\pm$\,0.6 & 15.5\,$\pm$\,0.7 & 7.9 & 18.4 & 25 \\
MP strong and ductile & 36.5\,$\pm$\,2.1 & 31.1\,$\pm$\,1.5 & 23.6\,$\pm$\,1.0 & 4.2 & 19.5 & 25 \\
OQMD stable wide-gap & 28.6\,$\pm$\,2.2 & 22.7\,$\pm$\,1.6 & 15.0\,$\pm$\,0.8 & 1.2 & 25.5 & 25 \\
AFLOW thermal & 15.5\,$\pm$\,0.9 & 11.0\,$\pm$\,0.7 & 5.4\,$\pm$\,0.3 & 0.9 & 9.0 & 25 \\
\bottomrule\end{tabular}
\par\smallskip
\begin{minipage}{\linewidth}\footnotesize
For each of the 10 initial sets of materials used in the optimization, we averaged the regret over 100 repetitions of the random selection procedure. We report the mean and standard deviation of these 10 averages. The last three columns refer to BO with batches of three materials and 10 principal components. We give the lowest and highest mean regrets among the 25 combinations of surrogate model and representation and the number yielding a lower mean regret than random selection.
\end{minipage}
\end{table}

%% file: tables_si/batch_tests.tex
\begin{table}[tbp]
\centering
\caption{Mean hypervolume regret after 50 iterations of BO for the different procedures used to select batches of ten materials, compared in pairs.}
\label{tab:si_batch_tests}
\footnotesize
\setlength{\tabcolsep}{3pt}
\begin{tabular}{@{}llrrrrr@{\hspace{9pt}}r@{\hspace{8pt}}rrrrr@{\hspace{9pt}}r@{}}
\toprule
 & & \multicolumn{6}{c}{10 principal components} & \multicolumn{6}{c}{50 principal components} \\
\cmidrule(r{6pt}){3-8}\cmidrule{9-14}
 & & \multicolumn{2}{c}{Datasets} & \multicolumn{3}{c}{Pairs} & & \multicolumn{2}{c}{Datasets} & \multicolumn{3}{c}{Pairs} & \\
\cmidrule(lr){3-4}\cmidrule(lr){5-7}\cmidrule(lr){9-10}\cmidrule(lr){11-13}
Batch & Compared with & Better & Worse & Better & Worse & Equal & $p$ & Better & Worse & Better & Worse & Equal & $p$ \\
\midrule
Coordinated & GP alone & 9 & 2 & 41 & 10 & 9 & 0.21 & 11 & 0 & 43 & 2 & 15 & 0.030 \\
 & Independent & 1 & 7 & 13 & 22 & 25 & 0.57 & 1 & 4 & 12 & 19 & 29 & 0.57 \\
 & TabPFN-3.5 alone & 7 & 4 & 29 & 13 & 18 & 1.00 & 5 & 3 & 22 & 17 & 21 & 1.00 \\
 & EpICL alone & 5 & 4 & 20 & 22 & 18 & 1.00 & 3 & 5 & 15 & 21 & 24 & 1.00 \\
\addlinespace
EpICL alone & GP alone & 10 & 1 & 39 & 9 & 12 & 0.12 & 11 & 0 & 43 & 2 & 15 & 0.030 \\
TabPFN-3.5 alone & GP alone & 10 & 1 & 33 & 16 & 11 & 0.17 & 10 & 0 & 39 & 6 & 15 & 0.051 \\
\bottomrule
\end{tabular}
\par\smallskip
\begin{minipage}{\linewidth}\footnotesize
For each dataset and representation we averaged the regret over the 10 initial sets of materials. Under \emph{Datasets} we first averaged over the five representations and counted the datasets in which the first procedure yielded a lower (Better) or higher (Worse) mean regret than the second. Under \emph{Pairs} we counted the 60 combinations of dataset and representation separately. For both counts, two means were considered tied if their absolute difference prior to rounding was less than 0.05 percentage points. The two-sided Wilcoxon signed-rank tests used the 12 unrounded differences. We give the $p$-values adjusted for the 40 comparisons of Table~\ref{tab:si_family_tests} using Holm’s procedure.
\end{minipage}

\end{table}

%% file: tables_si/family_tests.tex
\begin{table}[H]
\centering
\caption{Two-sided Wilcoxon signed-rank tests of the differences in mean hypervolume regret after 50 iterations of BO over the 12 datasets.}
\label{tab:si_family_tests}
\footnotesize
\begin{tabular}{@{}rllccll@{}}
\toprule
 & First method & Second method & $q$ & $d$ & $p$ & $p_{\mathrm{Holm}}$ \\
\midrule
1 & Coordinated batch selection & GP alone & 10 & 10 & 0.014 & 0.21 \\
2 & Coordinated batch selection & GP alone & 10 & 50 & 0.00098 & 0.030 \\
3 & Coordinated batch selection & Independent batch selection & 10 & 10 & 0.058 & 0.57 \\
4 & Coordinated batch selection & Independent batch selection & 10 & 50 & 0.057 & 0.57 \\
5 & Coordinated batch selection & TabPFN-3.5 alone & 10 & 10 & 0.25 & 1.0 \\
6 & Coordinated batch selection & TabPFN-3.5 alone & 10 & 50 & 0.49 & 1.0 \\
7 & Coordinated batch selection & EpICL alone & 10 & 10 & 0.88 & 1.0 \\
8 & Coordinated batch selection & EpICL alone & 10 & 50 & 0.54 & 1.0 \\
9 & EpICL alone & GP alone & 10 & 10 & 0.0059 & 0.12 \\
10 & EpICL alone & GP alone & 10 & 50 & 0.00098 & 0.030 \\
11 & TabPFN-3.5 alone & GP alone & 10 & 10 & 0.011 & 0.17 \\
12 & TabPFN-3.5 alone & GP alone & 10 & 50 & 0.0020 & 0.051 \\
\addlinespace
13 & EpICL & GP & 3 & 10 & 0.016 & 0.23 \\
14 & EpICL & GP & 3 & 50 & 0.00049 & 0.020 \\
15 & TabPFN-3.5 & GP & 3 & 10 & 0.064 & 0.57 \\
16 & TabPFN-3.5 & GP & 3 & 50 & 0.0024 & 0.061 \\
\addlinespace
17 & TabPFN-3.5, MACE & GP, Magpie & 3 & 10 & 0.016 & 0.23 \\
18 & TabPFN-3.5, MACE & GP, Magpie & 3 & 50 & 0.00049 & 0.020 \\
19 & TabPFN-3.5, ORB & GP, Magpie & 3 & 10 & 0.027 & 0.32 \\
20 & TabPFN-3.5, ORB & GP, Magpie & 3 & 50 & 0.0049 & 0.11 \\
21 & TabPFN-3.5, UMA & GP, Magpie & 3 & 10 & 0.11 & 0.57 \\
22 & TabPFN-3.5, UMA & GP, Magpie & 3 & 50 & 0.0015 & 0.042 \\
23 & EpICL, MACE & GP, Magpie & 3 & 10 & 0.0015 & 0.042 \\
24 & EpICL, MACE & GP, Magpie & 3 & 50 & 0.00049 & 0.020 \\
25 & EpICL, ORB & GP, Magpie & 3 & 10 & 0.0034 & 0.082 \\
26 & EpICL, ORB & GP, Magpie & 3 & 50 & 0.00049 & 0.020 \\
27 & EpICL, UMA & GP, Magpie & 3 & 10 & 0.064 & 0.57 \\
28 & EpICL, UMA & GP, Magpie & 3 & 50 & 0.0034 & 0.082 \\
\addlinespace
29 & TabPFN-3.5, MACE & GP, Magpie & 5 & 10 & 0.0068 & 0.13 \\
30 & TabPFN-3.5, MACE & GP, Magpie & 5 & 50 & 0.00049 & 0.020 \\
31 & TabPFN-3.5, ORB & GP, Magpie & 5 & 10 & 0.0068 & 0.13 \\
32 & TabPFN-3.5, ORB & GP, Magpie & 5 & 50 & 0.0015 & 0.042 \\
33 & TabPFN-3.5, UMA & GP, Magpie & 5 & 10 & 0.042 & 0.47 \\
34 & TabPFN-3.5, UMA & GP, Magpie & 5 & 50 & 0.0049 & 0.11 \\
35 & EpICL, MACE & GP, Magpie & 5 & 10 & 0.00049 & 0.020 \\
36 & EpICL, MACE & GP, Magpie & 5 & 50 & 0.00049 & 0.020 \\
37 & EpICL, ORB & GP, Magpie & 5 & 10 & 0.0068 & 0.13 \\
38 & EpICL, ORB & GP, Magpie & 5 & 50 & 0.00049 & 0.020 \\
39 & EpICL, UMA & GP, Magpie & 5 & 10 & 0.064 & 0.57 \\
40 & EpICL, UMA & GP, Magpie & 5 & 50 & 0.00049 & 0.020 \\
\bottomrule
\end{tabular}
\par\smallskip
\begin{minipage}{\linewidth}\footnotesize
We report the unadjusted $p$-values and those obtained upon applying Holm’s procedure to all 40 comparisons as a single family ($p_{\mathrm{Holm}}$). In comparisons 1--16 we averaged the differences over the five representations. In comparisons 17--40 we used the representations indicated. Comparisons 1--12 correspond to Table~\ref{tab:si_batch_tests}, where \emph{alone} denotes the selection of all ten materials by the same model. $q$ and $d$ denote the batch size and number of principal components, respectively.
\end{minipage}

\end{table}

%% file: tables_si/within_dataset.tex
\begin{table}[H]
\centering
\caption{Comparison of the 25 combinations of surrogate model and representation for a given dataset after 50 iterations of BO with batches of three materials.}
\label{tab:si_within_dataset}
\footnotesize
\begin{tabular}{@{}llrrlrr@{}}
\toprule
 & \multicolumn{3}{c}{10 principal components} & \multicolumn{3}{c}{50 principal components} \\
\cmidrule(lr){2-4}\cmidrule(l){5-7}
Dataset & Lowest mean regret & $n$ & Other & Lowest mean regret & $n$ & Other \\
\midrule
JARVIS dielectric & TabPFN-3.5, MACE & 10 & 3 & TabPFN-3.5, UMA & 0 & 0 \\
JARVIS thermoelectric & EpICL, ORB & 11 & 6 & TabPFN-3.5, UMA & 11 & 4 \\
JARVIS solar absorber & GP, MACE & 15 & 8 & EpICL, MACE & 1 & 0 \\
JARVIS stiff and light & GP, ORB & 9 & 3 & TabPFN-3.5, ORB & 3 & 1 \\
JARVIS high-$\kappa$ & GP, Graphlet & 12 & 6 & TabPFN-3.5, UMA & 14 & 6 \\
JARVIS superconductor & GP, UMA & 7 & 3 & GP, ORB & 12 & 4 \\
3DSC superconductor & XGBoost, ORB & 10 & 3 & EpICL, MACE & 8 & 3 \\
GP-Tc superconductor & EpICL, MACE & 10 & 2 & EpICL, ORB & 14 & 5 \\
MP dielectric & TabPFN-3.5, MACE & 12 & 6 & EpICL, UMA & 3 & 1 \\
MP strong and ductile & TabPFN-3.5, UMA & 8 & 3 & TabPFN-3.5, ORB & 3 & 0 \\
OQMD stable wide-gap & EpICL, MACE & 7 & 3 & TabPFN-3.5, MACE & 10 & 3 \\
AFLOW thermal & EpICL, MACE & 5 & 0 & EpICL, MACE & 3 & 0 \\
\bottomrule
\end{tabular}
\par\smallskip
\begin{minipage}{\linewidth}\footnotesize
For each dataset and number of principal components, we compared the combination yielding the lowest mean regret with the remaining 24 combinations in turn. We applied the two-sided Wilcoxon signed-rank test to the 10 differences in regret between calculations initiated with the same 20 materials. We report the number $n$ of comparisons for which $p\geq 0.05$ without adjustment for multiple comparisons. Of these $n$ combinations, the number involving the GP, the MTGP or XGBoost is given under \emph{Other}. Failure to detect a difference does not establish equivalence.
\end{minipage}

\end{table}

%% file: tables_si/multitask.tex
\begin{table}[p]\centering\footnotesize\setlength{\tabcolsep}{3.2pt}
\caption{Prediction of the target property using TabPFN-3.5 when the auxiliary property was known for a larger number of materials.}
\label{tab:si_mt_reg_tabpfn}
\begin{tabular}{ll rrrr rr rrrr rr}\toprule
 & & \multicolumn{6}{c}{30 entries with the target, 200 more with the auxiliary} & \multicolumn{6}{c}{50 entries with the target, 500 more with the auxiliary} \\
\cmidrule(lr){3-8} \cmidrule(lr){9-14}
 & & \multicolumn{4}{c}{Spearman correlation} & \multicolumn{2}{c}{$\Delta$MAE (\%)} & \multicolumn{4}{c}{Spearman correlation} & \multicolumn{2}{c}{$\Delta$MAE (\%)} \\
Dataset & Target & alone & pred. & meas. & MTGP & pred. & meas. & alone & pred. & meas. & MTGP & pred. & meas. \\ \midrule
JARVIS dielectric & dielectric constant & 0.745 & 0.830 & \textbf{0.901} & 0.677 & $-$17.4 & $-$34.0 & 0.786 & 0.859 & \textbf{0.909} & 0.719 & $-$18.1 & $-$32.3 \\
 & band gap & 0.637 & 0.756 & \textbf{0.867} & 0.592 & $-$18.5 & $-$35.2 & 0.680 & 0.786 & \textbf{0.873} & 0.619 & $-$18.2 & $-$33.0 \\
JARVIS thermoelectric & Seebeck coefficient & 0.227 & 0.406 & \textbf{0.788} & 0.203 & $-$8.0 & $-$40.8 & 0.273 & 0.477 & \textbf{0.806} & 0.258 & $-$11.4 & $-$43.6 \\
 & conductivity & 0.379 & 0.510 & \textbf{0.821} & 0.252 & $-$8.6 & $-$39.7 & 0.434 & 0.587 & \textbf{0.835} & 0.380 & $-$12.1 & $-$41.0 \\
JARVIS solar absorber & SLME & \textbf{0.505} & 0.501 & 0.501 & 0.355 & 0.1 & 0.2 & \textbf{0.586} & 0.585 & \textbf{0.586} & 0.411 & $-$0.1 & $-$0.1 \\
 & raw-material cost & \textbf{0.294} & 0.291 & 0.290 & 0.250 & 0.1 & 0.0 & 0.358 & \textbf{0.361} & 0.358 & 0.310 & $-$0.2 & $-$0.1 \\
JARVIS stiff and light & bulk modulus & 0.674 & 0.740 & \textbf{0.784} & 0.640 & $-$10.9 & $-$16.8 & 0.738 & 0.800 & \textbf{0.837} & 0.698 & $-$11.6 & $-$18.9 \\
 & density & 0.723 & 0.755 & \textbf{0.785} & 0.683 & $-$7.5 & $-$12.7 & 0.783 & 0.810 & \textbf{0.830} & 0.758 & $-$8.4 & $-$13.7 \\
JARVIS high-$\kappa$ & static dielectric element & 0.467 & 0.528 & \textbf{0.575} & 0.408 & $-$4.6 & $-$7.5 & 0.518 & 0.575 & \textbf{0.611} & 0.434 & $-$4.9 & $-$7.7 \\
 & band gap & 0.654 & 0.698 & \textbf{0.720} & 0.539 & $-$5.9 & $-$8.6 & 0.715 & 0.748 & \textbf{0.764} & 0.593 & $-$5.5 & $-$8.2 \\
JARVIS superconductor & $T_\mathrm{c}$$^{a}$ & \textbf{0.291} & 0.283 & 0.278 & 0.213 & 0.3 & 0.2 & 0.362 & \textbf{0.363} & 0.362 & 0.253 & 0.1 & $-$0.2 \\
 & raw-material cost$^{a}$ & 0.490 & \textbf{0.492} & 0.487 & 0.324 & 0.1 & 0.3 & \textbf{0.569} & 0.568 & \textbf{0.569} & 0.404 & 0.2 & 0.1 \\
3DSC superconductor & $T_\mathrm{c}$ & \textbf{0.108} & 0.104 & 0.105 & 0.068 & 0.0 & 0.0 & 0.144 & \textbf{0.146} & \textbf{0.146} & 0.084 & $-$0.3 & $-$0.2 \\
 & raw-material cost & \textbf{0.452} & 0.451 & \textbf{0.452} & 0.261 & $-$0.1 & 0.1 & 0.521 & 0.523 & \textbf{0.525} & 0.259 & $-$0.3 & $-$0.4 \\
GP-Tc superconductor & $T_\mathrm{c}$ & 0.732 & \textbf{0.748} & 0.744 & 0.669 & 0.2 & 0.7 & 0.782 & \textbf{0.787} & 0.785 & 0.699 & 0.3 & 0.2 \\
 & raw-material cost & 0.498 & \textbf{0.508} & \textbf{0.507} & 0.415 & $-$0.4 & $-$0.2 & 0.576 & 0.581 & \textbf{0.582} & 0.485 & $-$0.4 & $-$0.4 \\
MP dielectric & refractive index & 0.774 & 0.839 & \textbf{0.877} & 0.726 & $-$13.8 & $-$23.2 & 0.837 & 0.875 & \textbf{0.903} & 0.782 & $-$11.3 & $-$20.6 \\
 & band gap & 0.566 & 0.682 & \textbf{0.776} & 0.541 & $-$13.0 & $-$23.3 & 0.638 & 0.724 & \textbf{0.799} & 0.602 & $-$10.8 & $-$21.1 \\
MP strong and ductile & shear modulus & 0.705 & 0.728 & \textbf{0.763} & 0.536 & $-$3.5 & $-$9.3 & 0.763 & 0.782 & \textbf{0.825} & 0.651 & $-$6.3 & $-$17.1 \\
 & Pugh ratio & 0.332 & 0.347 & \textbf{0.424} & 0.254 & $-$1.2 & $-$3.8 & 0.387 & 0.426 & \textbf{0.540} & 0.318 & $-$2.3 & $-$8.5 \\
OQMD stable wide-gap & decomposition energy & 0.129 & 0.162 & \textbf{0.216} & 0.168 & 0.3 & $-$0.6 & 0.174 & 0.216 & \textbf{0.262} & 0.188 & $-$0.0 & $-$1.1 \\
 & band gap & 0.534 & 0.545 & \textbf{0.570} & 0.376 & $-$1.1 & $-$2.9 & 0.598 & 0.615 & \textbf{0.636} & 0.442 & $-$2.0 & $-$3.7 \\
AFLOW thermal & thermal conductivity & 0.677 & 0.741 & \textbf{0.765} & 0.653 & $-$9.3 & $-$13.3 & 0.733 & 0.788 & \textbf{0.801} & 0.710 & $-$10.2 & $-$13.0 \\
 & bulk modulus & 0.874 & 0.900 & \textbf{0.907} & 0.842 & $-$10.2 & $-$12.9 & 0.900 & 0.923 & \textbf{0.928} & 0.860 & $-$11.0 & $-$13.5 \\
\bottomrule\end{tabular}
\par\smallskip
\begin{minipage}{\linewidth}\footnotesize
The Spearman rank correlation coefficients correspond to the single-task model (alone), the chain using the predicted (pred.) or known (meas.) value of the auxiliary property for the materials in the test set and the multi-task GP (MTGP). The highest coefficient for a given row and training set size is indicated in bold. A negative value of $\Delta$MAE denotes a decrease in the mean absolute error relative to the single-task model. We averaged over the five representations and 10 random seeds.

\noindent $^{a}$ For the JARVIS superconductor dataset, the second set of columns corresponds to 50 materials for which both properties were known and 200 additional materials for which only the auxiliary property was known.
\end{minipage}
\end{table}

\begin{table}[p]\centering\footnotesize\setlength{\tabcolsep}{3.2pt}
\caption{Prediction of the target property using EpICL when the auxiliary property was known for a larger number of materials.}
\label{tab:si_mt_reg_epicl}
\begin{tabular}{ll rrrr rr rrrr rr}\toprule
 & & \multicolumn{6}{c}{30 entries with the target, 200 more with the auxiliary} & \multicolumn{6}{c}{50 entries with the target, 500 more with the auxiliary} \\
\cmidrule(lr){3-8} \cmidrule(lr){9-14}
 & & \multicolumn{4}{c}{Spearman correlation} & \multicolumn{2}{c}{$\Delta$MAE (\%)} & \multicolumn{4}{c}{Spearman correlation} & \multicolumn{2}{c}{$\Delta$MAE (\%)} \\
Dataset & Target & alone & pred. & meas. & MTGP & pred. & meas. & alone & pred. & meas. & MTGP & pred. & meas. \\ \midrule
JARVIS dielectric & dielectric constant & 0.739 & 0.833 & \textbf{0.902} & 0.677 & $-$18.6 & $-$34.6 & 0.780 & 0.860 & \textbf{0.910} & 0.719 & $-$19.7 & $-$33.7 \\
 & band gap & 0.625 & 0.758 & \textbf{0.864} & 0.592 & $-$20.0 & $-$35.6 & 0.671 & 0.789 & \textbf{0.870} & 0.619 & $-$19.8 & $-$33.5 \\
JARVIS thermoelectric & Seebeck coefficient & 0.223 & 0.413 & \textbf{0.798} & 0.203 & $-$7.7 & $-$41.4 & 0.272 & 0.474 & \textbf{0.808} & 0.258 & $-$10.1 & $-$42.8 \\
 & conductivity & 0.346 & 0.513 & \textbf{0.814} & 0.252 & $-$11.3 & $-$40.6 & 0.424 & 0.586 & \textbf{0.831} & 0.380 & $-$12.1 & $-$41.0 \\
JARVIS solar absorber & SLME & \textbf{0.493} & 0.489 & 0.490 & 0.355 & 0.1 & 0.2 & \textbf{0.580} & 0.577 & 0.576 & 0.411 & 0.3 & 0.5 \\
 & raw-material cost & 0.296 & \textbf{0.298} & 0.297 & 0.250 & 0.2 & 0.0 & 0.357 & \textbf{0.362} & 0.361 & 0.310 & 0.0 & $-$0.0 \\
JARVIS stiff and light & bulk modulus & 0.666 & 0.734 & \textbf{0.780} & 0.640 & $-$10.4 & $-$17.1 & 0.733 & 0.797 & \textbf{0.834} & 0.698 & $-$12.1 & $-$19.0 \\
 & density & 0.717 & 0.756 & \textbf{0.788} & 0.683 & $-$9.3 & $-$14.9 & 0.779 & 0.812 & \textbf{0.833} & 0.758 & $-$9.7 & $-$14.8 \\
JARVIS high-$\kappa$ & static dielectric element & 0.452 & 0.513 & \textbf{0.558} & 0.408 & $-$4.4 & $-$6.8 & 0.487 & 0.556 & \textbf{0.593} & 0.434 & $-$4.6 & $-$6.9 \\
 & band gap & 0.656 & 0.694 & \textbf{0.718} & 0.539 & $-$5.3 & $-$8.3 & 0.712 & 0.743 & \textbf{0.762} & 0.593 & $-$5.3 & $-$8.5 \\
JARVIS superconductor & $T_\mathrm{c}$$^{a}$ & \textbf{0.290} & 0.286 & 0.285 & 0.213 & $-$0.4 & 0.0 & \textbf{0.359} & 0.358 & 0.357 & 0.253 & $-$0.0 & 0.7 \\
 & raw-material cost$^{a}$ & \textbf{0.485} & 0.482 & 0.477 & 0.324 & 0.5 & 0.8 & 0.568 & \textbf{0.569} & 0.565 & 0.404 & 0.0 & 0.5 \\
3DSC superconductor & $T_\mathrm{c}$ & \textbf{0.101} & 0.099 & 0.097 & 0.068 & 1.5 & 1.3 & 0.118 & \textbf{0.119} & 0.117 & 0.084 & $-$3.7 & $-$3.7 \\
 & raw-material cost & \textbf{0.444} & 0.440 & 0.443 & 0.261 & 0.1 & 0.3 & 0.522 & 0.522 & \textbf{0.523} & 0.259 & 0.1 & 0.1 \\
GP-Tc superconductor & $T_\mathrm{c}$ & 0.690 & \textbf{0.709} & 0.706 & 0.669 & $-$1.4 & $-$0.7 & 0.755 & \textbf{0.761} & 0.760 & 0.699 & $-$0.6 & $-$0.4 \\
 & raw-material cost & 0.499 & \textbf{0.511} & 0.508 & 0.415 & $-$0.1 & 0.1 & 0.580 & \textbf{0.583} & 0.582 & 0.485 & $-$0.3 & $-$0.2 \\
MP dielectric & refractive index & 0.763 & 0.836 & \textbf{0.871} & 0.726 & $-$15.8 & $-$24.2 & 0.833 & 0.877 & \textbf{0.903} & 0.782 & $-$13.2 & $-$22.1 \\
 & band gap & 0.569 & 0.685 & \textbf{0.778} & 0.541 & $-$12.9 & $-$23.4 & 0.643 & 0.732 & \textbf{0.804} & 0.602 & $-$11.4 & $-$21.5 \\
MP strong and ductile & shear modulus & 0.698 & 0.716 & \textbf{0.752} & 0.536 & $-$5.9 & $-$10.8 & 0.751 & 0.778 & \textbf{0.819} & 0.651 & $-$8.8 & $-$18.3 \\
 & Pugh ratio & 0.306 & 0.337 & \textbf{0.426} & 0.254 & $-$2.6 & $-$6.2 & 0.363 & 0.414 & \textbf{0.546} & 0.318 & $-$4.6 & $-$12.6 \\
OQMD stable wide-gap & decomposition energy & 0.128 & 0.161 & \textbf{0.220} & 0.168 & $-$0.0 & $-$0.7 & 0.171 & 0.210 & \textbf{0.260} & 0.188 & $-$0.2 & $-$1.5 \\
 & band gap & 0.532 & 0.549 & \textbf{0.566} & 0.376 & $-$1.5 & $-$2.8 & 0.595 & 0.617 & \textbf{0.633} & 0.442 & $-$1.8 & $-$3.1 \\
AFLOW thermal & thermal conductivity & 0.677 & 0.744 & \textbf{0.769} & 0.653 & $-$10.0 & $-$14.3 & 0.731 & 0.790 & \textbf{0.803} & 0.710 & $-$11.7 & $-$14.6 \\
 & bulk modulus & 0.878 & 0.900 & \textbf{0.907} & 0.842 & $-$9.4 & $-$12.4 & 0.900 & 0.924 & \textbf{0.929} & 0.860 & $-$12.1 & $-$14.5 \\
\bottomrule\end{tabular}
\par\smallskip
\begin{minipage}{\linewidth}\footnotesize
The Spearman rank correlation coefficients correspond to the single-task model (alone), the chain using the predicted (pred.) or known (meas.) value of the auxiliary property for the materials in the test set and the multi-task GP (MTGP). The highest coefficient for a given row and training set size is indicated in bold. A negative value of $\Delta$MAE denotes a decrease in the mean absolute error relative to the single-task model. We averaged over the five representations and 10 random seeds.

\noindent $^{a}$ For the JARVIS superconductor dataset, the second set of columns corresponds to 50 materials for which both properties were known and 200 additional materials for which only the auxiliary property was known.
\end{minipage}
\end{table}

\begin{table}[p]\centering\footnotesize\setlength{\tabcolsep}{3.6pt}
\caption{Hypervolume regret (\%) after 10, 20, 30 and 50 iterations of BO using TabPFN-3.5 to select batches of three materials.}
\label{tab:si_mt_bo_tabpfn}
\begin{tabular}{ll rr rr rr rr}\toprule
 & & \multicolumn{2}{c}{10 iterations} & \multicolumn{2}{c}{20 iterations} & \multicolumn{2}{c}{30 iterations} & \multicolumn{2}{c}{50 iterations} \\
\cmidrule(lr){3-4} \cmidrule(lr){5-6} \cmidrule(lr){7-8} \cmidrule(lr){9-10}
Dataset & Target & single & chain & single & chain & single & chain & single & chain \\ \midrule
JARVIS dielectric & dielectric constant & 17.5\,$\pm$\,3.0 & \textbf{15.2}\,$\pm$\,1.7 & 13.6\,$\pm$\,2.6 & \textbf{10.8}\,$\pm$\,1.3 & 10.0\,$\pm$\,3.1 & \textbf{7.7}\,$\pm$\,1.9 & 7.4\,$\pm$\,2.8 & \textbf{5.0}\,$\pm$\,1.3 \\
 & band gap & 24.2\,$\pm$\,5.7 & \textbf{15.7}\,$\pm$\,4.5 & 14.7\,$\pm$\,4.2 & \textbf{9.7}\,$\pm$\,2.9 & 8.4\,$\pm$\,2.0 & \textbf{8.2}\,$\pm$\,2.2 & \textbf{5.8}\,$\pm$\,1.5 & 6.0\,$\pm$\,2.7 \\
JARVIS thermoelectric & Seebeck coefficient & 24.7\,$\pm$\,4.1 & \textbf{21.1}\,$\pm$\,2.4 & 21.0\,$\pm$\,4.0 & \textbf{18.6}\,$\pm$\,2.7 & 18.9\,$\pm$\,2.3 & \textbf{17.6}\,$\pm$\,2.8 & 15.8\,$\pm$\,2.2 & \textbf{14.9}\,$\pm$\,4.2 \\
 & conductivity & 22.4\,$\pm$\,1.9 & \textbf{21.0}\,$\pm$\,3.6 & 19.8\,$\pm$\,3.2 & \textbf{18.1}\,$\pm$\,3.5 & \textbf{16.2}\,$\pm$\,4.4 & 16.8\,$\pm$\,3.7 & 14.0\,$\pm$\,4.7 & 14.1\,$\pm$\,3.3 \\
JARVIS solar absorber & SLME & 13.3\,$\pm$\,3.0 & \textbf{13.1}\,$\pm$\,4.0 & 10.5\,$\pm$\,4.8 & \textbf{9.9}\,$\pm$\,4.9 & 9.7\,$\pm$\,4.8 & \textbf{8.8}\,$\pm$\,4.6 & 8.5\,$\pm$\,3.7 & \textbf{7.4}\,$\pm$\,3.9 \\
 & raw-material cost & 16.3\,$\pm$\,3.6 & \textbf{14.0}\,$\pm$\,5.7 & 13.7\,$\pm$\,4.6 & \textbf{12.0}\,$\pm$\,5.1 & 12.9\,$\pm$\,4.4 & \textbf{11.2}\,$\pm$\,4.4 & 10.1\,$\pm$\,4.7 & \textbf{9.4}\,$\pm$\,4.5 \\
JARVIS stiff and light & bulk modulus & \textbf{3.0}\,$\pm$\,6.7 & 5.3\,$\pm$\,9.3 & 0.5\,$\pm$\,0.3 & \textbf{0.4}\,$\pm$\,0.1 & 0.3\,$\pm$\,0.2 & \textbf{0.2}\,$\pm$\,0.1 & 0.1\,$\pm$\,0.1 & 0.1\,$\pm$\,0.1 \\
 & density & 1.5\,$\pm$\,0.4 & \textbf{1.4}\,$\pm$\,0.3 & 1.0\,$\pm$\,0.4 & \textbf{0.9}\,$\pm$\,0.5 & 0.6\,$\pm$\,0.3 & 0.5\,$\pm$\,0.4 & 0.3\,$\pm$\,0.1 & \textbf{0.2}\,$\pm$\,0.1 \\
JARVIS high-$\kappa$ & static dielectric element & 21.7\,$\pm$\,6.7 & \textbf{20.1}\,$\pm$\,5.8 & 16.7\,$\pm$\,7.2 & \textbf{15.4}\,$\pm$\,4.8 & \textbf{13.2}\,$\pm$\,4.8 & 14.1\,$\pm$\,4.5 & \textbf{8.9}\,$\pm$\,4.8 & 10.8\,$\pm$\,3.0 \\
 & band gap & 22.0\,$\pm$\,8.2 & \textbf{20.5}\,$\pm$\,7.8 & \textbf{13.8}\,$\pm$\,4.5 & 13.8\,$\pm$\,4.9 & 10.6\,$\pm$\,3.7 & \textbf{9.2}\,$\pm$\,4.3 & 5.6\,$\pm$\,3.2 & \textbf{5.5}\,$\pm$\,3.4 \\
JARVIS superconductor & $T_\mathrm{c}$ & 28.6\,$\pm$\,16.3 & \textbf{28.2}\,$\pm$\,17.5 & 13.4\,$\pm$\,15.2 & \textbf{10.5}\,$\pm$\,11.9 & 10.3\,$\pm$\,11.8 & \textbf{7.1}\,$\pm$\,5.6 & \textbf{4.6}\,$\pm$\,4.1 & 5.6\,$\pm$\,3.8 \\
 & raw-material cost & \textbf{5.5}\,$\pm$\,6.5 & 5.8\,$\pm$\,5.8 & 3.9\,$\pm$\,3.7 & 3.9\,$\pm$\,3.7 & \textbf{3.4}\,$\pm$\,3.7 & 3.9\,$\pm$\,3.7 & 3.2\,$\pm$\,3.7 & \textbf{2.5}\,$\pm$\,3.0 \\
3DSC superconductor & $T_\mathrm{c}$ & \textbf{66.0}\,$\pm$\,19.7 & 68.9\,$\pm$\,16.4 & 60.0\,$\pm$\,24.9 & \textbf{58.0}\,$\pm$\,20.9 & \textbf{55.5}\,$\pm$\,26.1 & 56.6\,$\pm$\,23.1 & \textbf{39.4}\,$\pm$\,29.3 & 47.5\,$\pm$\,30.9 \\
 & raw-material cost & \textbf{32.1}\,$\pm$\,21.0 & 33.6\,$\pm$\,20.1 & \textbf{26.1}\,$\pm$\,23.3 & 29.6\,$\pm$\,22.5 & \textbf{24.5}\,$\pm$\,24.3 & 24.7\,$\pm$\,25.0 & \textbf{17.8}\,$\pm$\,27.0 & 20.3\,$\pm$\,26.2 \\
GP-Tc superconductor & $T_\mathrm{c}$ & \textbf{12.9}\,$\pm$\,7.3 & 13.8\,$\pm$\,10.6 & \textbf{5.9}\,$\pm$\,2.0 & 8.1\,$\pm$\,8.1 & 5.3\,$\pm$\,2.1 & \textbf{5.1}\,$\pm$\,1.7 & \textbf{3.4}\,$\pm$\,1.9 & 4.1\,$\pm$\,1.4 \\
 & raw-material cost & 12.1\,$\pm$\,8.4 & \textbf{11.6}\,$\pm$\,8.5 & 8.8\,$\pm$\,7.7 & \textbf{8.6}\,$\pm$\,8.0 & 5.6\,$\pm$\,1.1 & \textbf{5.4}\,$\pm$\,1.5 & 4.9\,$\pm$\,1.5 & \textbf{4.6}\,$\pm$\,1.5 \\
MP dielectric & refractive index & 21.8\,$\pm$\,4.6 & \textbf{19.0}\,$\pm$\,2.4 & 17.1\,$\pm$\,3.4 & \textbf{13.9}\,$\pm$\,3.8 & 13.6\,$\pm$\,2.0 & \textbf{10.1}\,$\pm$\,2.9 & 9.7\,$\pm$\,1.5 & \textbf{7.2}\,$\pm$\,1.9 \\
 & band gap & 27.7\,$\pm$\,7.4 & \textbf{21.8}\,$\pm$\,3.9 & 17.7\,$\pm$\,7.2 & \textbf{13.0}\,$\pm$\,3.5 & 12.8\,$\pm$\,4.2 & \textbf{10.3}\,$\pm$\,3.3 & 8.0\,$\pm$\,1.6 & 8.0\,$\pm$\,1.9 \\
MP strong and ductile & shear modulus & 21.5\,$\pm$\,9.9 & \textbf{10.3}\,$\pm$\,6.1 & 10.1\,$\pm$\,7.1 & \textbf{6.0}\,$\pm$\,1.5 & 5.5\,$\pm$\,1.6 & \textbf{5.1}\,$\pm$\,1.5 & 4.5\,$\pm$\,1.5 & 4.5\,$\pm$\,1.7 \\
 & Pugh ratio & 14.6\,$\pm$\,7.1 & \textbf{14.1}\,$\pm$\,5.9 & 9.1\,$\pm$\,2.3 & \textbf{6.8}\,$\pm$\,1.5 & 7.0\,$\pm$\,1.2 & \textbf{5.6}\,$\pm$\,1.4 & 4.5\,$\pm$\,2.1 & \textbf{3.7}\,$\pm$\,1.5 \\
OQMD stable wide-gap & decomposition energy & \textbf{19.3}\,$\pm$\,13.7 & 21.7\,$\pm$\,11.9 & 11.0\,$\pm$\,8.9 & \textbf{10.8}\,$\pm$\,10.4 & 6.8\,$\pm$\,8.1 & \textbf{5.2}\,$\pm$\,5.6 & 4.6\,$\pm$\,7.6 & \textbf{1.0}\,$\pm$\,1.6 \\
 & band gap & \textbf{14.2}\,$\pm$\,7.9 & 16.4\,$\pm$\,9.7 & 10.2\,$\pm$\,6.7 & \textbf{10.0}\,$\pm$\,5.7 & \textbf{5.9}\,$\pm$\,5.2 & 6.8\,$\pm$\,7.4 & \textbf{2.8}\,$\pm$\,5.2 & 4.4\,$\pm$\,6.5 \\
AFLOW thermal & thermal conductivity & \textbf{5.4}\,$\pm$\,2.7 & 6.0\,$\pm$\,2.4 & 3.1\,$\pm$\,2.2 & \textbf{2.0}\,$\pm$\,0.4 & 2.2\,$\pm$\,1.4 & \textbf{1.6}\,$\pm$\,0.5 & \textbf{0.7}\,$\pm$\,0.4 & 1.0\,$\pm$\,0.4 \\
 & bulk modulus & 4.2\,$\pm$\,1.9 & 4.2\,$\pm$\,2.0 & 2.3\,$\pm$\,1.5 & \textbf{1.7}\,$\pm$\,0.4 & 1.3\,$\pm$\,0.5 & \textbf{1.2}\,$\pm$\,0.5 & \textbf{0.4}\,$\pm$\,0.2 & 0.5\,$\pm$\,0.3 \\
\bottomrule\end{tabular}
\par\smallskip
\begin{minipage}{\linewidth}\footnotesize
Both properties were initially known for 20 materials and the auxiliary property alone for an additional 200. We used the first 10 principal components of the ORB embedding. The target property was predicted using the representation alone (single) or in conjunction with the auxiliary property (chain). We give the mean and standard deviation over 10 initial sets of materials. The lower mean is indicated in bold unless the absolute difference prior to rounding was less than 0.05 percentage points.
\end{minipage}
\end{table}

\begin{table}[p]\centering\footnotesize\setlength{\tabcolsep}{3.6pt}
\caption{Hypervolume regret (\%) after 10, 20, 30 and 50 iterations of BO using EpICL to select batches of three materials.}
\label{tab:si_mt_bo_epicl}
\begin{tabular}{ll rr rr rr rr}\toprule
 & & \multicolumn{2}{c}{10 iterations} & \multicolumn{2}{c}{20 iterations} & \multicolumn{2}{c}{30 iterations} & \multicolumn{2}{c}{50 iterations} \\
\cmidrule(lr){3-4} \cmidrule(lr){5-6} \cmidrule(lr){7-8} \cmidrule(lr){9-10}
Dataset & Target & single & chain & single & chain & single & chain & single & chain \\ \midrule
JARVIS dielectric & dielectric constant & 17.0\,$\pm$\,3.7 & \textbf{14.8}\,$\pm$\,2.7 & 13.3\,$\pm$\,3.4 & \textbf{10.3}\,$\pm$\,2.8 & 10.3\,$\pm$\,3.4 & \textbf{7.9}\,$\pm$\,2.3 & 7.2\,$\pm$\,2.3 & \textbf{4.3}\,$\pm$\,1.3 \\
 & band gap & 27.1\,$\pm$\,5.0 & \textbf{15.2}\,$\pm$\,1.8 & 16.9\,$\pm$\,5.1 & \textbf{10.8}\,$\pm$\,2.4 & 13.7\,$\pm$\,5.2 & \textbf{8.1}\,$\pm$\,2.3 & 7.7\,$\pm$\,3.5 & \textbf{6.1}\,$\pm$\,2.2 \\
JARVIS thermoelectric & Seebeck coefficient & 22.7\,$\pm$\,4.2 & \textbf{19.1}\,$\pm$\,2.5 & 19.8\,$\pm$\,3.4 & \textbf{15.2}\,$\pm$\,4.1 & 19.1\,$\pm$\,3.3 & \textbf{13.4}\,$\pm$\,4.4 & 16.4\,$\pm$\,4.4 & \textbf{11.6}\,$\pm$\,4.9 \\
 & conductivity & 21.2\,$\pm$\,2.1 & \textbf{18.8}\,$\pm$\,4.1 & 19.4\,$\pm$\,2.6 & \textbf{15.8}\,$\pm$\,3.7 & 17.6\,$\pm$\,3.3 & \textbf{13.9}\,$\pm$\,4.9 & 14.8\,$\pm$\,3.0 & \textbf{11.5}\,$\pm$\,4.5 \\
JARVIS solar absorber & SLME & 15.4\,$\pm$\,3.6 & \textbf{12.7}\,$\pm$\,3.4 & 11.5\,$\pm$\,4.1 & \textbf{9.5}\,$\pm$\,4.2 & 10.7\,$\pm$\,3.9 & \textbf{9.1}\,$\pm$\,4.3 & 9.1\,$\pm$\,3.9 & \textbf{7.3}\,$\pm$\,3.7 \\
 & raw-material cost & 15.2\,$\pm$\,4.3 & \textbf{15.0}\,$\pm$\,5.5 & 13.8\,$\pm$\,4.0 & \textbf{12.2}\,$\pm$\,5.9 & 12.4\,$\pm$\,5.1 & \textbf{10.0}\,$\pm$\,5.4 & \textbf{8.2}\,$\pm$\,4.4 & 8.8\,$\pm$\,5.0 \\
JARVIS stiff and light & bulk modulus & 5.6\,$\pm$\,10.0 & \textbf{0.8}\,$\pm$\,0.3 & 2.6\,$\pm$\,6.8 & \textbf{0.4}\,$\pm$\,0.1 & 0.4\,$\pm$\,0.2 & \textbf{0.3}\,$\pm$\,0.1 & 0.2\,$\pm$\,0.1 & 0.1\,$\pm$\,0.0 \\
 & density & \textbf{1.4}\,$\pm$\,0.3 & 1.5\,$\pm$\,0.5 & \textbf{0.8}\,$\pm$\,0.3 & 0.8\,$\pm$\,0.3 & 0.5\,$\pm$\,0.3 & \textbf{0.4}\,$\pm$\,0.2 & 0.2\,$\pm$\,0.1 & 0.2\,$\pm$\,0.1 \\
JARVIS high-$\kappa$ & static dielectric element & 23.0\,$\pm$\,8.6 & \textbf{22.6}\,$\pm$\,7.6 & 18.0\,$\pm$\,4.7 & \textbf{13.8}\,$\pm$\,5.6 & 15.0\,$\pm$\,7.0 & \textbf{11.5}\,$\pm$\,5.8 & 7.5\,$\pm$\,4.2 & \textbf{7.3}\,$\pm$\,5.1 \\
 & band gap & 22.4\,$\pm$\,7.0 & \textbf{21.6}\,$\pm$\,2.7 & 14.6\,$\pm$\,6.2 & \textbf{11.6}\,$\pm$\,5.1 & 10.5\,$\pm$\,6.3 & \textbf{7.8}\,$\pm$\,4.9 & 5.6\,$\pm$\,4.2 & \textbf{4.5}\,$\pm$\,3.9 \\
JARVIS superconductor & $T_\mathrm{c}$ & \textbf{18.9}\,$\pm$\,15.6 & 19.3\,$\pm$\,15.2 & 12.4\,$\pm$\,15.2 & \textbf{11.4}\,$\pm$\,11.7 & 10.2\,$\pm$\,15.4 & \textbf{8.3}\,$\pm$\,11.9 & \textbf{2.0}\,$\pm$\,2.6 & 3.5\,$\pm$\,4.0 \\
 & raw-material cost & \textbf{5.0}\,$\pm$\,6.0 & 5.7\,$\pm$\,5.8 & \textbf{3.4}\,$\pm$\,3.7 & 4.1\,$\pm$\,3.7 & \textbf{2.8}\,$\pm$\,3.5 & 2.9\,$\pm$\,3.4 & \textbf{1.8}\,$\pm$\,2.7 & 2.6\,$\pm$\,3.6 \\
3DSC superconductor & $T_\mathrm{c}$ & 69.0\,$\pm$\,15.2 & \textbf{67.3}\,$\pm$\,18.8 & \textbf{60.2}\,$\pm$\,20.5 & 62.6\,$\pm$\,21.4 & 56.7\,$\pm$\,21.3 & 56.7\,$\pm$\,19.8 & 49.2\,$\pm$\,23.6 & \textbf{42.8}\,$\pm$\,23.2 \\
 & raw-material cost & \textbf{34.0}\,$\pm$\,22.7 & 34.2\,$\pm$\,23.1 & 24.9\,$\pm$\,28.3 & \textbf{21.3}\,$\pm$\,25.5 & 23.2\,$\pm$\,27.6 & \textbf{17.5}\,$\pm$\,27.1 & 19.9\,$\pm$\,26.2 & \textbf{16.0}\,$\pm$\,25.7 \\
GP-Tc superconductor & $T_\mathrm{c}$ & 14.6\,$\pm$\,11.2 & \textbf{11.6}\,$\pm$\,10.9 & 7.2\,$\pm$\,3.6 & \textbf{5.4}\,$\pm$\,2.1 & 4.5\,$\pm$\,2.0 & \textbf{4.4}\,$\pm$\,2.0 & \textbf{3.0}\,$\pm$\,2.2 & 3.6\,$\pm$\,1.9 \\
 & raw-material cost & \textbf{12.4}\,$\pm$\,9.8 & 13.3\,$\pm$\,9.9 & 6.6\,$\pm$\,2.1 & \textbf{6.5}\,$\pm$\,1.8 & \textbf{5.1}\,$\pm$\,1.7 & 5.9\,$\pm$\,2.0 & 3.9\,$\pm$\,2.2 & \textbf{3.5}\,$\pm$\,2.2 \\
MP dielectric & refractive index & 19.7\,$\pm$\,3.8 & \textbf{18.0}\,$\pm$\,3.9 & 15.5\,$\pm$\,3.7 & \textbf{13.3}\,$\pm$\,2.7 & 13.0\,$\pm$\,2.8 & \textbf{10.7}\,$\pm$\,2.0 & 9.6\,$\pm$\,1.5 & \textbf{7.8}\,$\pm$\,1.4 \\
 & band gap & 26.0\,$\pm$\,7.7 & \textbf{21.3}\,$\pm$\,3.4 & 19.7\,$\pm$\,5.7 & \textbf{15.1}\,$\pm$\,2.6 & 14.7\,$\pm$\,4.4 & \textbf{11.8}\,$\pm$\,3.0 & \textbf{9.1}\,$\pm$\,1.6 & 9.5\,$\pm$\,2.4 \\
MP strong and ductile & shear modulus & 25.5\,$\pm$\,10.9 & \textbf{14.5}\,$\pm$\,8.8 & 19.4\,$\pm$\,10.0 & \textbf{6.6}\,$\pm$\,1.5 & 9.9\,$\pm$\,8.8 & \textbf{5.8}\,$\pm$\,1.4 & 4.6\,$\pm$\,1.6 & \textbf{4.4}\,$\pm$\,1.5 \\
 & Pugh ratio & 15.2\,$\pm$\,9.2 & \textbf{9.5}\,$\pm$\,0.9 & 8.7\,$\pm$\,2.7 & \textbf{6.6}\,$\pm$\,1.6 & 6.7\,$\pm$\,1.4 & \textbf{5.7}\,$\pm$\,1.6 & 5.4\,$\pm$\,1.1 & \textbf{4.0}\,$\pm$\,1.6 \\
OQMD stable wide-gap & decomposition energy & 19.9\,$\pm$\,11.6 & \textbf{16.7}\,$\pm$\,8.6 & 11.4\,$\pm$\,8.6 & \textbf{8.7}\,$\pm$\,8.4 & 6.2\,$\pm$\,7.0 & \textbf{3.4}\,$\pm$\,5.6 & \textbf{0.3}\,$\pm$\,1.1 & 0.5\,$\pm$\,1.6 \\
 & band gap & 19.4\,$\pm$\,11.9 & \textbf{18.9}\,$\pm$\,10.3 & \textbf{6.8}\,$\pm$\,8.4 & 10.0\,$\pm$\,7.7 & \textbf{3.6}\,$\pm$\,8.0 & 6.2\,$\pm$\,8.9 & 1.6\,$\pm$\,5.1 & 1.7\,$\pm$\,5.2 \\
AFLOW thermal & thermal conductivity & 5.3\,$\pm$\,1.9 & \textbf{4.7}\,$\pm$\,2.1 & 2.6\,$\pm$\,0.9 & \textbf{2.1}\,$\pm$\,0.9 & 2.0\,$\pm$\,0.9 & \textbf{1.6}\,$\pm$\,0.7 & \textbf{0.8}\,$\pm$\,0.7 & 1.1\,$\pm$\,0.6 \\
 & bulk modulus & 4.5\,$\pm$\,2.1 & 4.5\,$\pm$\,1.9 & 2.3\,$\pm$\,1.5 & \textbf{2.0}\,$\pm$\,0.6 & 1.5\,$\pm$\,0.3 & \textbf{1.4}\,$\pm$\,0.4 & 0.8\,$\pm$\,0.6 & 0.8\,$\pm$\,0.4 \\
\bottomrule\end{tabular}
\par\smallskip
\begin{minipage}{\linewidth}\footnotesize
Both properties were initially known for 20 materials and the auxiliary property alone for an additional 200. We used the first 10 principal components of the ORB embedding. The target property was predicted using the representation alone (single) or in conjunction with the auxiliary property (chain). We give the mean and standard deviation over 10 initial sets of materials. The lower mean is indicated in bold unless the absolute difference prior to rounding was less than 0.05 percentage points.
\end{minipage}
\end{table}

%% file: tables_si/gptc_selection.tex
\begin{table}[tbp]
\centering
\caption{Prediction of the superconducting critical temperature of the 4\,039 compounds for which a unit cell could be assigned. Selected results from Table~\ref{tab:si_C_icsd}.}
\label{tab:si_gptc_selected}
\small
\begin{tabular}{@{}llrrrr@{}}
\toprule
 & & \multicolumn{2}{c}{Split} & \multicolumn{2}{c}{LOCO} \\
\cmidrule(lr){3-4}\cmidrule(l){5-6}
Model & Input & \Rtwo{} & MAE, K & MAE, K & $\rho_\mathrm{w}$ \\
\midrule
GP-Tc & 4 / 21 / 66 hist+sym & 0.917 / 0.925 / 0.932 & 3.96 / 3.58 / 3.39 & 16.8$^{a}$ & 0.17$^{a}$ \\
EpICL & Magpie & \textbf{0.946} & \textbf{2.66} & \textbf{15.8} & \textbf{0.28} \\
EpICL & Hist+sym & 0.925 & 3.26 & 16.1 & 0.16 \\
EpICL & MACE & 0.891 & 4.39 & 16.4 & 0.27 \\
EpICL & ORB & 0.893 & 4.41 & 17.1 & 0.14 \\
EpICL & UMA & 0.893 & 4.37 & 16.4 & 0.23 \\
TabPFN-3.5 & Magpie & 0.942 & 2.72 & 17.2 & 0.23 \\
TabPFN-3.5 & Hist+sym & 0.917 & 3.40 & 17.0 & 0.12 \\
TabPFN-3.5 & MACE & 0.892 & 4.16 & 17.1 & 0.24 \\
TabPFN-3.5 & ORB & 0.889 & 4.19 & 17.6 & 0.10 \\
TabPFN-3.5 & UMA & 0.890 & 4.22 & 17.1 & 0.18 \\
GP & Hist+sym & 0.881 & 4.86 & 18.0 & 0.10 \\
GP & MACE & 0.851 & 5.50 & 17.0 & 0.19 \\
XGBoost & Magpie & 0.815 & 6.40 & 16.2 & 0.03 \\
XGBoost & MACE & 0.816 & 5.99 & 16.8 & 0.13 \\
1-NN & Magpie & 0.890 & 3.75 & 17.9 & 0.11 \\
1-NN & MACE & 0.727 & 6.52 & 16.3 & 0.17 \\
\bottomrule
\end{tabular}

\par\smallskip
\begin{minipage}{\linewidth}\footnotesize
Split refers to the 809 compounds assigned to the test set by Lesser et al. We report the averages over three seeds except for the nearest-neighbor approximation (1-NN), for which one seed was used. In leave-one-cluster-out cross-validation (LOCO), we combined the predictions for all the withheld clusters for a given $k$ and averaged the MAE over $k=2,\ldots,10$. The Spearman rank correlation coefficient was calculated separately for the compounds in a given cluster and averaged over all withheld clusters ($\rho_\mathrm{w}$). Hist+sym denotes the published graphlet histograms and the 11 site-symmetry features. The best value in a column is indicated in bold.

\noindent $^{a}$For the GP-Tc model, only the 21 histograms of the published all-site feature set and the 11 site-symmetry features were used in the LOCO calculations.
\end{minipage}
\end{table}